\documentclass[11pt,letterpaper,dvipsnames]{article}
\usepackage[margin=1in]{geometry}
\usepackage[T1]{fontenc}
\usepackage{lmodern}
\usepackage{setspace}
\usepackage{amsmath,amssymb,amsfonts,amsthm,mathrsfs,mathtools,bbm}
\usepackage{booktabs,tabularx,longtable,multirow}
\usepackage{graphicx,subcaption,float,placeins}
\makeatletter
\@ifundefined{ifGread@transgroup}{\let\llm@readpdf\Gread@pdf
  \let\llm@imageprimitive\pdfximage
  \def\llm@pdfimage{\llm@imageprimitive attr {/Group << /S /Transparency /I false /K false >>}}
  \def\Gread@pdf#1{\let\pdfximage\llm@pdfimage
    \llm@readpdf{#1}\let\pdfximage\llm@imageprimitive}
}{}
\makeatother
\usepackage{xcolor,enumerate,csquotes,verbatim,listings}
\usepackage[round,authoryear]{natbib}
\usepackage[breaklinks,colorlinks,allcolors=blue,hypertexnames=false]{hyperref}
\usepackage{cleveref}
\hypersetup{
  pdftitle={Expected Returns and Large Language Models},
  pdfauthor={Yifei Chen, Bryan Kelly, and Dacheng Xiu},
  pdfsubject={Economic embeddings of financial news and earnings releases},
  pdfkeywords={Economic Embeddings, Financial News, Information Incorporation, Language Models, Textual Analysis},
  bookmarksnumbered=true, bookmarksopen=false
}
\newcolumntype{Y}{>{\centering\arraybackslash}X}

\graphicspath{{Figures/}}
\allowdisplaybreaks
\title{Expected Returns and Large Language Models\thanks{We benefited from discussions with Serhiy Kozak, Zhengzi (Sophia) Li, and Antoine Didisheim as well as seminar and conference participants at NYU Courant Institute, Booth School of Business at University of Chicago, the Federal Reserve Board of Governors, the Federal Reserve Banks of Philadelphia and Atlanta, UIC College of Business, Banco de Portugal, Brazilian Stock Exchange, Macquarie University, University of Sydney, Australian National University, Singapore Management University, PBC School of Finance at Tsinghua University, Balyasny Asset Management, Bloomberg, WorldQuant, Stanford Institute for Theoretical Economics, Frontiers in Quantitative Finance Conference at Wharton, 5th Annual NLP and Machine Learning in Investment Management Conference, China International Conference in Finance, AAAI Summer Symposium, Workshop on Frontiers of Statistics and Data Science, NLP SoDaS conference, Wolfe Research, Risk Day at ETH, GSU-RFS FinTech Conference, SQA/CQA Joint Webinar, IAQF \& Thalesians Seminar Series, ESSEC and Amundi Webinar, and EFA Annual Meeting. We gratefully acknowledge funding from the SCOR Corporate Foundation for Science, the University of Chicago's Research Computing Center, and the Fama-Miller Center for Research in Finance at Chicago Booth. AQR Capital Management is a global investment management firm, which may or may not apply similar investment techniques or methods of analysis as described herein.}}
\author{Yifei Chen\thanks{Address: 5807 S Woodlawn Avenue, Chicago, IL 60637 USA. Email: \href{mailto:yifei.chen@chicagobooth.edu}{\texttt{yifei.chen@chicagobooth.edu}}.}\\
  \footnotesize Booth School of Business\\
  \footnotesize University of Chicago
  \and
  Bryan Kelly\thanks{Address: 165 Whitney Ave, New Haven, CT 06511. Email: \href{mailto:bryan.kelly@yale.edu}{\texttt{bryan.kelly@yale.edu}}.}\\
  \footnotesize Yale University, AQR Capital\\
  \footnotesize Management, and NBER
  \and
  Dacheng Xiu\thanks{Address: 5807 S Woodlawn Avenue, Chicago, IL 60637, USA. Email: \href{mailto:dacheng.xiu@chicagobooth.edu}{\texttt{dacheng.xiu@chicagobooth.edu}}.}\\
  \footnotesize Booth School of Business\\
  \footnotesize University of Chicago and NBER}
\date{Revised December 1, 2026}
\begin{document}
\begin{spacing}{1.0}
\maketitle
\thispagestyle{empty}
\begin{abstract}
We develop economic embeddings of financial news in two parallel forms. Off-the-shelf embeddings (OSE) retain flexible contextual representations, while regularized interpretable embeddings (RIE) measure prespecified economic attributes through conditional answer probabilities. The representations extract complementary signals about short-horizon returns from U.S.\ news articles. Among the attributes RIE measures, cash-flow news and revisions to expectations are most closely associated with next-day returns. News-based continuation coexists with short-term reversal and persists longer among smaller firms. In earnings releases, RIE textual surprise predicts subsequent drift beyond numerical surprises and initial announcement returns. In both applications, predictability persists after reported model knowledge cutoffs.


\smallskip\noindent{\small We used ChatGPT, Codex, and Claude to revise the prose and help write analysis code. We reviewed the text and code and verified the results.}
\end{abstract}
\end{spacing}
\clearpage
\section{Introduction}

Financial markets receive a continuous flow of textual information about firms' demand, investment, financing, risks, and expectations. Measuring this content is central to studying price adjustment: which information in financial text predicts subsequent returns, and how quickly is it incorporated into prices? We study these questions using two numerical representations of financial text. One preserves the context in which words appear, and the other records explicitly defined economic attributes.

Existing text measures in finance capture this content only partially. Dictionaries, sentiment measures, and bag-of-words representations are transparent, but they discard word order and context, which carry much of the economic content of a statement. For instance, a statement about operating margins can distinguish a realized outcome from managerial guidance and can compare that outcome with analyst expectations, prior guidance, or a lagged realization. A word count method can register that margins are discussed, and perhaps the tone of the sentence, but not which of these comparisons the statement makes. Contextual language models close this gap. Their representations preserve the relations among statements and encode semantic content that no fixed word list anticipates. What their latent coordinates do not provide is an ex ante economic interpretation. A return regression on these coordinates can establish that a document is return-relevant, but it cannot attribute that predictability to cash-flow news, discount-rate news, expectation revisions, information quality, or interpretive complexity. Studying price adjustment channel by channel requires measurements whose economic meaning is fixed before returns enter the analysis.

In this paper, we develop \emph{economic embeddings}, a framework that converts pretrained language models into reusable economic variables. We implement the framework in two complementary forms. An \emph{off-the-shelf embedding} (OSE) uses a pretrained model's latent document representation directly. We construct OSE from six pretrained language models: BERT, RoBERTa, three generations of LLaMA, and OpenAI's text-embedding-3-large, which we label ChatGPT. OSE can preserve linguistic features and interactions that the researcher did not specify ex ante, but its coordinates have no intrinsic economic interpretation. A \emph{regularized interpretable embedding} (RIE) poses a fixed library of economic questions to the pretrained model and records the probability it assigns to each permitted answer. Each coordinate is the probability of a specific answer, for example that an article reports improving margins or a downward revision to guidance. A separate language model generates the library from a researcher-authored prompt that specifies the economic mechanisms to cover. We retain the generated questions without manual edits and fix them before estimating any return model.

RIE provides a general method for measuring economic attributes in text. Researchers specify the attributes relevant to their setting and use the resulting answer probabilities as economic variables, either individually or jointly in a model of the outcome of interest. OSE and RIE differ in when they impose economic structure. OSE defers structure to the downstream econometric model: the representation is flexible, and the return regression identifies the relevant latent directions. RIE imposes structure at the measurement stage: the question set determines which economic attributes are recorded before returns enter the analysis. Therefore, OSE can retain unanticipated interactions and narrative features, whereas RIE coordinates can be assigned economic signs, aggregated into modules, and related to specific mechanisms.

In the first public draft of this paper in \citeyear{chen2022expected}, we used pretrained contextual representations as document-level economic variables. We subsequently developed RIE to relate return predictability to named attributes of the news. Therefore, the current paper places both implementations in a common framework and evaluates the empirical consequences of their flexibility-structure tradeoff. They provide different ways of specifying the representation, whose empirical value and complementarity can be examined under a common outcome model.

Our first application compares OSE and RIE in a common news-return prediction design using approximately 4.2 million U.S.\ firm-news articles matched to CRSP returns. The return application serves two purposes. First, it compares the information retained by the flexible and structured representations under one outcome model and tests whether that information is complementary. Second, it characterizes the speed of price adjustment to news, including how continuation in the direction of news relates to short-term reversal in past returns and how long that continuation persists across firms of different sizes.

In this application, RIE records conditional answer probabilities for 90 questions organized into 17 economic modules, yielding 309 coordinates. The questions cover cash-flow news, discount-rate news, expectations, information frictions and other related channels.

An individual RIE coordinate may predict returns only weakly, but ridge regression can combine many such signals into a stronger forecast. We also use ridge regression for OSE so that we compare the two representations using a common forecasting method. We select the penalty separately for each representation on rolling validation samples. The combined RIE signal remains predictive when we randomly subsample questions, omit a module or an entire layer, or use an independently generated question library.

Our first result is that both representations contain substantial information about short-horizon returns. A daily RIE long-short quintile portfolio has gross annualized Sharpe ratios of 5.98 under equal weighting and 1.72 under value weighting. Equal-weighted Sharpe ratios range from 3.87 to 4.47 across the LLaMA OSE portfolios. The predictability persists when the return targets are adjusted using the CAPM and Fama-French three- and six-factor models. Gradual portfolio rebalancing also preserves positive performance after transaction costs for both representations. Across the reported rebalancing specifications, the highest net annualized Sharpe ratios are 1.66 for RIE and 1.02 for the LLaMA3 OSE portfolio. Both OSE and RIE also retain positive alphas relative to the three Fama-French factors, momentum, and the reversal factors, and all equal-weighted alphas are statistically significant.

RIE also lets us examine how individual questions relate to returns. Economic reasoning assigns an ex ante sign to the return relation of 41 questions. For 40 of these questions, the trailing seven-year mean of daily rank correlations matches the assigned sign on every evaluation date. The remaining question, concerning leverage and balance-sheet risk, only fails to match its assigned sign on 5.3 percent of days. Beyond this comparison of signs, the module analysis shows which economic attributes are most closely associated with returns. The Cash-Flow Level module ranks first and the Expectations, Surprise and Analyst Revisions module ranks second, and both remain prominent in every year, whereas the ranking of the other modules changes over time.

Our second result is that the two implementations contain complementary information. We regress the daily RIE long-short return on the long-short returns of the six OSE portfolios and three word-based benchmarks, first on each comparison portfolio separately and then on all nine jointly. The intercept, which measures the mean RIE return not explained by the included portfolios, is positive and significant at the 1 percent level in both the individual and joint regressions under equal and value weighting. In the reverse regressions, all six contextual OSE portfolios retain positive and significant alphas under equal weighting, as do ChatGPT and the three LLaMA portfolios under value weighting. Neither representation therefore spans the other.

Our third result relates short-term reversal to news-based momentum. In the full stock universe, stocks with high recent returns tend to underperform those with low recent returns. Within each past-return quintile, however, stocks with more favorable OSE or RIE forecasts earn higher next-day returns, so prices move in the direction indicated by the news. This continuation weakens as portfolio formation is delayed. It persists for several days among smaller firms but largely dissipates within one to two days among larger firms. The evidence thus distinguishes reversal associated with recent price changes from continuation associated with the directional information in news \citep{chan2003news}.

Applying pretrained models to historical news raises a concern about look-ahead bias, since model knowledge may include information learned after an article was published. RIE is plausibly more exposed, since OSE reads the hidden-state representation of the contemporaneous article, whereas RIE's questions elicit the model's stored knowledge, which for a historical article may include outcomes realized after publication. We assess the concern in three ways: by evaluating OSE and RIE after their respective cutoff windows, by estimating article-level exposure regressions, and by anonymizing RIE inputs before inference. Both representations remain predictive after their respective cutoff windows, although RIE's equal-weighted Sharpe ratio declines from 6.38 before its December 2023 cutoff to 3.73 afterward, the largest decline among the reported representations. In tests adapted from \citet{nageltsengxiu2026}, the generally higher pre-cutoff errors for OSE and the word-based placebos suggest that calendar effects could mask gains from exposure. RIE's lower pre-cutoff errors are consistent with look-ahead bias, though three of the four estimates are statistically insignificant. Every RIE input is anonymized before inference, and RIE retains a Sharpe ratio of 5.20 in a stricter sample that excludes articles for which the model can still infer the firm. Predictability therefore persists after the reported cutoffs and under stricter anonymization.

In our second application, we apply the same RIE method to a separate sample of issuer-authored earnings releases to examine what their text adds to numerical earnings news. Standardized unexpected earnings (SUE) provides the conventional benchmark for post-earnings-announcement drift (PEAD). RIE extends this analysis with variables measuring demand, margins, earnings persistence, cash conversion, guidance, and disclosure attributes. We reuse the construction method with a separate earnings question list tailored to these dimensions. A ridge regression maps the resulting coordinates into an out-of-sample prediction of the announcement response, $\mathrm{CAR}[0,1]$, which we call \emph{RIE textual surprise}. Module-level forecasts further connect subsequent returns to specific announcement attributes.

The earnings results show that these measurements contain information beyond the numerical earnings surprise. The highest-minus-lowest textual-surprise quintile spread reaches 1.84 percentage points by Day$+60$, compared with 1.06 percentage points for SUE. When we sort announcements independently into quintiles on each measure, we find that the two measures reinforce each other where they agree and that the text prevails where they conflict. Subsequent returns are most positive when both measures place an announcement in their highest quintiles and most negative when both place it in their lowest quintiles. When the measures disagree at the extremes, subsequent returns follow the textual ranking. A further regression analysis shows that textual surprise remains informative after controlling for SUE, the initial announcement response, and firm characteristics. To address look-ahead bias, we repeat the analysis for 2024--2025, after the December 2023 knowledge cutoff of LLaMA 3.1 8B Instruct. In this period the textual-surprise spread remains positive throughout the event window, whereas the SUE spread turns negative.

The paper makes three contributions. First, it introduces economic embeddings as a general measurement framework with two parallel implementations: OSE transfers flexible contextual representations into economic covariates, while RIE produces structured variables with prespecified meanings. Both can be constructed independently of the downstream outcome model. RIE's named coordinates additionally allow researchers to check return relations against ex ante economic signs and examine the roles of cash-flow news, expectation revisions, and other measured attributes. Second, the common news-return design establishes the empirical value and complementarity of the two representations. Third, the paper connects these measurements to three patterns in the anomaly literature: short-term reversal, news-based momentum, and PEAD. The news application shows how continuation in the direction of measured information coexists with reversal in recent returns, with news-based continuation persisting longer among smaller firms. The earnings application introduces interpretable announcement variables that predict drift beyond numerical earnings surprise, including in recent years when the SUE spread reverses.

\subsection*{Related Literature}

The paper relates to three literatures. The first represents economic text using dictionaries, bag-of-words models, estimated sentiment measures, and topic models \citep{loughran2011liability,Jegadeesh:2013fb,ke2019predicting,Kelly_Manela_Moreira_2018_text_selection,bybee2020structure,lopezlira2023riskfactors,li2024corporateclimate}.
These approaches make text amenable to econometric analysis but discard much of the contextual structure learned during language-model pretraining. OSE preserves this structure and can be applied across corpora and downstream outcomes. We introduced OSE in the 2022 draft of this paper: a pretrained contextual document representation formed independently of the downstream return model and then mapped into expected returns. Subsequent work has applied embeddings to representations of assets, production networks, historical sentiment, product demand, and asset valuation \citep{Gabaix2024Asset,BREITUNG2025104007,societybenefit,bach2024adventuresdemandanalysisusing,sarkar2025economic}.

The second literature uses LLM prompts to classify or measure economic text. \citet{lopez2023can} classify a headline as good, bad, or neutral news for a stock, yielding a single directional signal. RIE measures distinct economic attributes of the same article, such as changes in margins and revisions to guidance. The answer probabilities give each signal an economic interpretation. Even when individual signals are weak predictors, ridge regression can combine their predictive content into a single return forecast. Related applications use generated responses for economic prediction and measurement.\footnote{Examples include \citet{bybee2023ghost}, \citet{fedyk2024chatgpt}, \citet{ludwig2025large}, and \citet{chen2025chatgptdeepseekpredictstock}.} Independently, \citet{benara2024crafting} develop question-answering embeddings with binary features selected to explain neural responses to language. RIE differs in its prespecified economic hierarchy, categorical probability coordinates, validation against ex ante economic signs, and application as a reusable measurement instrument for price formation. The paper's methodological contribution therefore includes both the original flexible OSE construction and the subsequent structured RIE construction. Our RIE novelty claim concerns this economic construction and validation, not the general proposition that question answering can generate interpretable features.

The paper also relates to research on news and price adjustment. \citet{boudoukh2019information} identify fundamental information in firm-specific news, establishing that its economic content matters for understanding price movements. Studies of news continuation and limited attention document gradual adjustment in settings where relevant information is publicly available \citep{chan2003news,hirshleifer2009driven,dellavignapollet2009}. We use OSE and RIE to study the return-relevant information in news and the timing of its incorporation. OSE allows the outcome model to use a flexible contextual representation, while RIE makes specified economic attributes available for separate analysis. The two-way spanning evidence connects this measurement choice to the incremental returns retained by the resulting portfolios.

The RIE earnings application provides a further connection to PEAD. Numerical surprises summarize reported earnings relative to expectations \citep{bernardthomas1989,livnatmendenhall2006}, while textual approaches identify additional announcement information associated with later returns \citep{engelberg2008costly,demersvega2010soft,feldman2010tone,meursault2023peadtxt}. In this application, our contribution is a prespecified set of named measurements that permits these relations to be examined across economic dimensions of the release. The evidence isolates information incremental to the headline EPS surprise.

 More broadly, \citet{engelberg2018anomalies} relate anomaly returns to news arrival. Our evidence complements theirs by examining returns after news and the announcement attributes associated with them. The comparison with JKP characteristic-theme portfolios tests whether those portfolios span news-based returns.

 The remainder of the paper proceeds as follows. Section~\ref{sec:embeddings} develops the economic-embedding framework. Section~\ref{sec:data_method} uses both methods to study how prices incorporate financial news and closes with tests of look-ahead bias in the news forecasts. Section~\ref{sec:earnings_application} applies RIE to issuer-authored earnings releases to study post-earnings-announcement drift. Section~\ref{sec:conclusion} concludes.

\section{Economic Embeddings\label{sec:embeddings}}
We develop two ways to measure the economic content of a document. OSE uses the model's hidden state as a flexible, high-dimensional representation. RIE applies a fixed set of economic questions, thereby imposing structure at the measurement stage. We illustrate both methods with financial news and adapt RIE to earnings releases by changing the question library.

\subsection{Text as Measurement\label{sec:text_measurement}}

Economic text contains information about firms, investors, and aggregate conditions that is difficult to observe in structured data. News articles, analyst reports, regulatory filings, earnings-call transcripts, and policy statements describe these economic states in natural language. We define an economic embedding as a numerical representation that converts such text into variables suitable for econometric analysis.

Let $d$ index documents and let $z_d$ denote the raw text of document $d$. An embedding procedure maps text into a numerical vector,
\[
e_d = \mathcal{E}(z_d),
\]
where $e_d \in \mathbb{R}^P$ denotes the economic embedding. Stacking $e_d$ across documents produces a matrix of text-derived covariates for downstream econometric models.

A pretrained LLM encodes statistical regularities learned from its training corpus. Conditioning the model on document $z_d$ produces an internal representation of the document in light of those learned regularities, and an economic embedding is a finite-dimensional function of that representation. OSE uses a document vector derived directly from the pretrained neural network whereas RIE poses a fixed set of economic questions and records the model's conditional probabilities over the allowed answers.

This framework separates measurement from outcome modeling. The measurement stage converts text into economic variables. The outcome stage relates those variables to a downstream target, such as returns, volatility, investment, or aggregate activity. Once an embedding procedure is fixed, the same embedding can be reused across applications since the measurement does not depend on a particular outcome.

\subsection{Regularized Interpretable Embeddings\label{sec:rie_framework}}

RIE represents a document by the conditional probabilities that a pretrained model assigns to the permitted answers of a fixed library of economic questions, each posed as a multiple-choice item.
The term regularized refers to the restriction the library imposes at the measurement stage, not the ridge penalty which enters later in the return model.

We construct each library in a design stage that precedes any downstream analysis, using a researcher-authored prompt grounded in the literatures on valuation, accounting, asset pricing, and information processing. The prompt instructs the generative model to translate economic mechanisms into modules and questions. Therefore, each resulting question carries a stated theoretical or empirical rationale.
The prompt also requires each question to specify its valid answer set and to be answerable from the document itself, and it rules out near-duplicate questions.
Internet Appendix~\ref{app:question_generation_prompt} reproduces the news prompt.

The resulting modules follow economic themes. For instance, in the news library, the modules follow the components of firm value and the frictions that govern how information enters prices: cash-flow levels, growth, margins, and discount rates motivate questions about valuation, while expectation revisions, attention, information quality, and limits to arbitrage motivate questions about information incorporation.
Table~\ref{tab:module_anchors} lists the economic object each module measures and the literature that motivated it.

\begin{table}[!htbp]
\begin{center}
\caption{Economic Anchors of the Question-Library Modules\label{tab:module_anchors}}
\scriptsize
\setlength{\tabcolsep}{3pt}
\begin{tabularx}{\textwidth}{c >{\raggedright\arraybackslash}p{3.7cm} X >{\raggedright\arraybackslash}p{3.6cm}}
\toprule
Module & Name & Economic object measured & Literature \\
\midrule
\multicolumn{4}{l}{\emph{Panel A: Cash flows and investment}}\\
1 & Cash-Flow Level & Realized and expected cash-flow levels & \citealp{ballbrown1968,jegadeeshlivnat2006} \\
2 & Cash-Flow Growth and Demand Trajectory & Growth expectations and demand dynamics & \citealp{skinnersloan2002,hou2007industry} \\
3 & Profitability, Margins and Pricing Power & Profitability news and durable margins & \citealp{novymarx2013,famafrench2015} \\
4 & Reinvestment, Capital Allocation and ROIC & Investment, capital allocation, and value creation & \citealp{titmanweixie2004,coopergulenschill2008} \\
5 & Earnings Quality, Persistence and Accounting Credibility & Earnings persistence and reporting credibility & \citealp{bernardthomas1990,tetlock2008words} \\
10 & Growth Options, Intangibles and Innovation Milestones & Intangible investment and innovation outcomes & \citealp{kogan2017innovation,cohendiethermalloy2013} \\
\midrule
\multicolumn{4}{l}{\emph{Panel B: Financing, discount rates, and aggregate risk}}\\
6 & Balance-Sheet Risk, Distress and Financial Flexibility & Distress risk, liquidity, and financing capacity & \citealp{myersmajluf1984,bloom2009uncertainty} \\
7 & Financing, Issuance and Payout Signaling & Issuance and payout signals & \citealp{myersmajluf1984,loughranritter1995,ikenberry1995repurchases,lintner1956} \\
8 & Discount Rate, Risk and Tail Risk & Required-return and tail-risk news & \citealp{campbellshiller1988,campbell1991variance,vuolteenaho2002} \\
12 & Litigation, Regulation and Political Risk & Legal, regulatory, and political uncertainty & \citealp{pastorveronesi2013,bakerbloomdavis2016} \\
13 & Industry, Macro and Spillover Channels & Industry transfer, macro exposure, and propagation & \citealp{hou2007industry,hobergphillips2016,chenrollross1986,barrotsauvagnat2016} \\
\midrule
\multicolumn{4}{l}{\emph{Panel C: Expectations and corporate events}}\\
9 & Expectations, Surprise and Analyst Revisions & Expectation errors and belief revisions & \citealp{bernardthomas1990,bouchaud2019sticky,barberis1998model,savorwilson2016} \\
11 & Corporate Control, Insider and Governance Events & Control, governance, and managerial events & \citealp{myersmajluf1984,jenterkanaan2015} \\
\midrule
\multicolumn{4}{l}{\emph{Panel D: Information and trading frictions}}\\
14 & Information Diffusion, Attention and Ease of Pricing & Attention and information-processing costs & \citealp{hirshleifer2009driven,dellavignapollet2009,cohenlou2012} \\
15 & Sentiment, Narrative and Behavioral Reaction & Narrative tone and behavioral response & \citealp{loughran2011liability,tetlock2008words} \\
16 & Information Quality, Novelty and Hard-versus-Soft Information & Novelty, credibility, and hard versus soft information & \citealp{libertipetersen2019,tetlock2011stale,blankespoor2020disclosure,loughran2016textual} \\
17 & Liquidity, Microstructure and Limits to Arbitrage & Price pressure, liquidity, and arbitrage limits & \citealp{chan2003news,campbell1993} \\
\bottomrule
\end{tabularx}
\end{center}
\footnotesize{Note: For each of the 17 generated modules, the table reports the economic object it measures and the strand of asset-pricing or information-economics literature used to motivate that object, grouped by the channel through which it affects firm value or information incorporation. These references motivated the module and question generation. Question-level provenance notes in Internet Appendix Table~\ref{tab:full_question_library} report the specific reference literature used to generate each question.}
\end{table}

Within the library, questions are arranged in three layers, which separate whether a topic is present (A), what economic signal the document conveys (B), and how novel, ambiguous, or difficult to process that information is (C). For example, in the news library, the cash-flow module asks whether the article discusses revenue, earnings, or cash flow (A) and whether it implies an upward or downward revision to expected near-term cash flows (B). It then asks whether that information is new, a confirmation of prior expectations, a revision of prior estimates, a rumor, or mostly noise/background (C). All questions are evaluated independently.

We used Claude Fable 5 to generate the news question library and retained the first generated question list without manual edits. We fixed the library before estimating the return model and apply it consistently throughout the news application. The resulting news library contains 90 questions in 17 modules. Each module has one binary layer-A question. All layer-B and layer-C questions have five permitted answers, which are either economically ordered or nominal categories. Table~\ref{tab:question_library_summary} summarizes the architecture by module. Table~\ref{tab:full_question_library} lists every question and answer set.

\begin{table}[!htbp]
\begin{center}
\caption{Regularized Interpretable Embedding Library\label{tab:question_library_summary}}
\fontsize{9}{11}\selectfont
\setlength{\tabcolsep}{2.2pt}
\begin{tabularx}{\textwidth}{r X c c c}
\toprule
Module & Name & Questions & Layers (A/B/C) & Past Context \\
\midrule
1 & Cash-Flow Level & 6 & 1/4/1 & 4 \\
2 & Cash-Flow Growth and Demand Trajectory & 6 & 1/4/1 & 3 \\
3 & Profitability, Margins and Pricing Power & 6 & 1/4/1 & 4 \\
4 & Reinvestment, Capital Allocation and ROIC & 5 & 1/3/1 & 2 \\
5 & Earnings Quality, Persistence and Accounting Credibility & 5 & 1/3/1 & 2 \\
6 & Balance-Sheet Risk, Distress and Financial Flexibility & 5 & 1/3/1 & 2 \\
7 & Financing, Issuance and Payout Signaling & 5 & 1/3/1 & 2 \\
8 & Discount Rate, Risk and Tail Risk & 5 & 1/3/1 & 1 \\
9 & Expectations, Surprise and Analyst Revisions & 6 & 1/3/2 & 5 \\
10 & Growth Options, Intangibles and Innovation Milestones & 6 & 1/3/2 & 1 \\
11 & Corporate Control, Insider and Governance Events & 5 & 1/3/1 & 1 \\
12 & Litigation, Regulation and Political Risk & 4 & 1/2/1 & 1 \\
13 & Industry, Macro and Spillover Channels & 6 & 1/3/2 & 1 \\
14 & Information Diffusion, Attention and Ease of Pricing & 6 & 1/0/5 & 0 \\
15 & Sentiment, Narrative and Behavioral Reaction & 5 & 1/2/2 & 0 \\
16 & Information Quality, Novelty and Hard-versus-Soft Information & 5 & 1/2/2 & 0 \\
17 & Liquidity, Microstructure and Limits to Arbitrage & 4 & 1/1/2 & 0 \\
\bottomrule
\end{tabularx}
\end{center}
\footnotesize{Note: \emph{Questions} is the number of questions in the module and \emph{Past Context} is the number with a nonblank prior-news field. \emph{Layers (A/B/C)} reports the counts of layer-A, layer-B, and layer-C questions: layer A identifies module-relevant content, layer B measures module-specific economic signals, and layer C captures information status or processing features. }
\end{table}

\begingroup
\clubpenalty=10000
We apply each question library using LLaMA 3.1 8B Instruct, whose documented pretraining cutoff is December 2023. Publicly available weights give us access to the output logits and permit the inference model to be held fixed.

We first prepare the inputs used to construct each document's embedding. To mitigate look-ahead bias from entity recognition, we anonymize every input before inference. The current document and any prior-news inputs pass through a procedure that removes company names, individual names, dates, and other identifiers.\footnote{Internet Appendix~\ref{app:anonymization} provides details.} For each question, we then form a document-question prompt containing the question, its answer options, each labeled with a letter, and the current document. For a question that specifies a prior-context field, the prompt also includes a block of prior news about the same firm when such news is available. Internet Appendix~\ref{app:prompt_details} shows the article-question prompt format used to apply the fixed library to news.
\par\endgroup

In the news application, 29 questions permit prior context: 16 with a one-month window, four with a one-quarter window, and nine with a one-year window. For each of these questions, we retrieve same-firm news published within the lookback window and place it in a \emph{Past Articles (context)} block that precedes the current article in the prompt. If no such news exists, the prompt uses the current article alone. Prior articles are replaced with anonymized summaries generated by LLaMA 3.1 8B Instruct, the same model that extracts the RIE coordinates.\footnote{The source articles predate the current article, but the summarizer's pretrained information, with a documented pretraining cutoff of December 2023, may extend beyond the current article's publication date, so earlier source dates do not by themselves eliminate look-ahead through the summarizer. Section~\ref{sec:lookahead} examines the remaining exposure.} If many prior articles are available, we sample among them with a fixed random seed and cap the total prompt at 6{,}000 characters. Since the longest lookback is one year and the news data begin in 1996, articles published in 1996 lack a full lookback window. We therefore restrict the RIE coordinates to articles published in 1997 and later, whereas OSE, which uses the current article alone, begins in 1996.

Second, we extract the conditional answer probabilities from the model's output and retain them as continuous coordinates. For document $d$ and question $q$, let $K_q$ be the number of permitted answers and $\ell_{d,q,k}$ the model's output logit for the token labeling answer $k$. Restricting the logits to those options and applying the softmax transformation gives
\[
p_{d,q,k} \;=\; \frac{\exp(\ell_{d,q,k})}{\sum_{j=1}^{K_q}\exp(\ell_{d,q,j})},\qquad k=1,\dots,K_q .
\]
We retain the full distribution over the permitted answers.

The probabilities for a question sum to one, so one of them is redundant and keeping all of them would make the coordinates perfectly collinear. We therefore drop one answer per question and keep the remaining $K_q-1$ probabilities. For binary questions we drop the probability of ``no'', and for the other categorical questions we drop the first listed answer. Stacking the retained probabilities across the $Q$ questions in the library gives the embedding $e_d\in\mathbb{R}^{P}$, where $P=\sum_{q=1}^{Q}(K_q-1)$. Each coordinate is therefore the model-assigned probability of a named answer, conditional on the prompt and the permitted answer set. For the news library, dropping one reference answer per question yields $17(2-1)+73(5-1)=309$ coordinates.

Different questions capture distinct aspects of the same news. For example, a July 22, 2025 Reuters article reported that D.R.\ Horton's quarterly revenue fell 7.4\% from a year earlier to \$9.23 billion, above the \$8.76 billion analysts had forecast. Earnings per share also fell, from \$4.10 to \$3.36, but exceeded the \$2.88 consensus. Asked how revenue compared with the same quarter a year earlier, the model assigned the highest probability to ``below prior year.'' Asked how reported results compared with analysts' expectations, it favored ``beat.'' By using the benchmark specified in each question, the model captures both the decline in sales and the favorable surprise in the same report.

On July 31, Reuters reported that MPLX planned to buy Northwind Midstream for \$2.38 billion to expand its gas gathering and processing operations in the Permian Basin. MPLX would borrow to finance the purchase and expected it to raise distributable cash flow immediately. The model favored an ``upward revision'' in expected near-term cash flows and a ``sharp increase'' in leverage risk. Although management described the expected benefit, the article gave no analyst forecast or prior guidance against which to compare it. Asked whether the article made such a comparison, the model favored ``no.'' The article also contained no news about audits or financial reporting, and the most likely answer on accounting credibility was ``unchanged.'' The answers thus record what an article leaves unaddressed as well as what it reports.

Because the library reflects researcher judgment, a natural concern is whether the results depend on the particular questions selected. The library's design limits researcher discretion before any results are seen. The library discloses the economic rationale and permitted answers for each question. For example, the news question on year-over-year revenue offers five choices ranging from far below to far above the prior year, even when the article gives no comparison. Its probabilities must therefore be interpreted in light of what the article discloses. We also keep the library fixed as a conservative design choice, avoiding the selection or revision of questions based on realized return performance and the associated risk of data mining. The reported performance is therefore a lower bound on what the approach can achieve, since the library is never tuned to returns. Fine-tuning the question library to improve predictive performance is a direction for future research. Still, the library is neither unique nor optimal, and a different list could in principle yield different results. Internet Appendix~\ref{app:library_robustness} shows that predictability persists in the smaller libraries and module deletions reported there, so the results do not hinge on the exact list.

\subsection{Off-the-Shelf Economic Embeddings\label{sec:ose}}

Large language models are transformer-based neural networks trained on large text corpora. Their contextual representations provide the flexible implementation of our economic-embedding framework.

For each document, we construct a single vector. A tokenizer first partitions the text into tokens, which can be words, word fragments, or punctuation marks depending on the model.

The model maps the token sequence into contextual representations using an attention-based transformer architecture \citep{bahdanau2014neural,luong2015effective,vaswani2017attention}. Attention allows each token's representation to depend on other tokens in the sequence, including distant tokens. The model consequently produces a fixed-length contextual vector for each token.

\begin{figure}[t!]
\begin{center}
\caption{Construction of an Off-the-Shelf Document Embedding\label{fig:embedding_pipeline}}
\includegraphics[width=\linewidth]{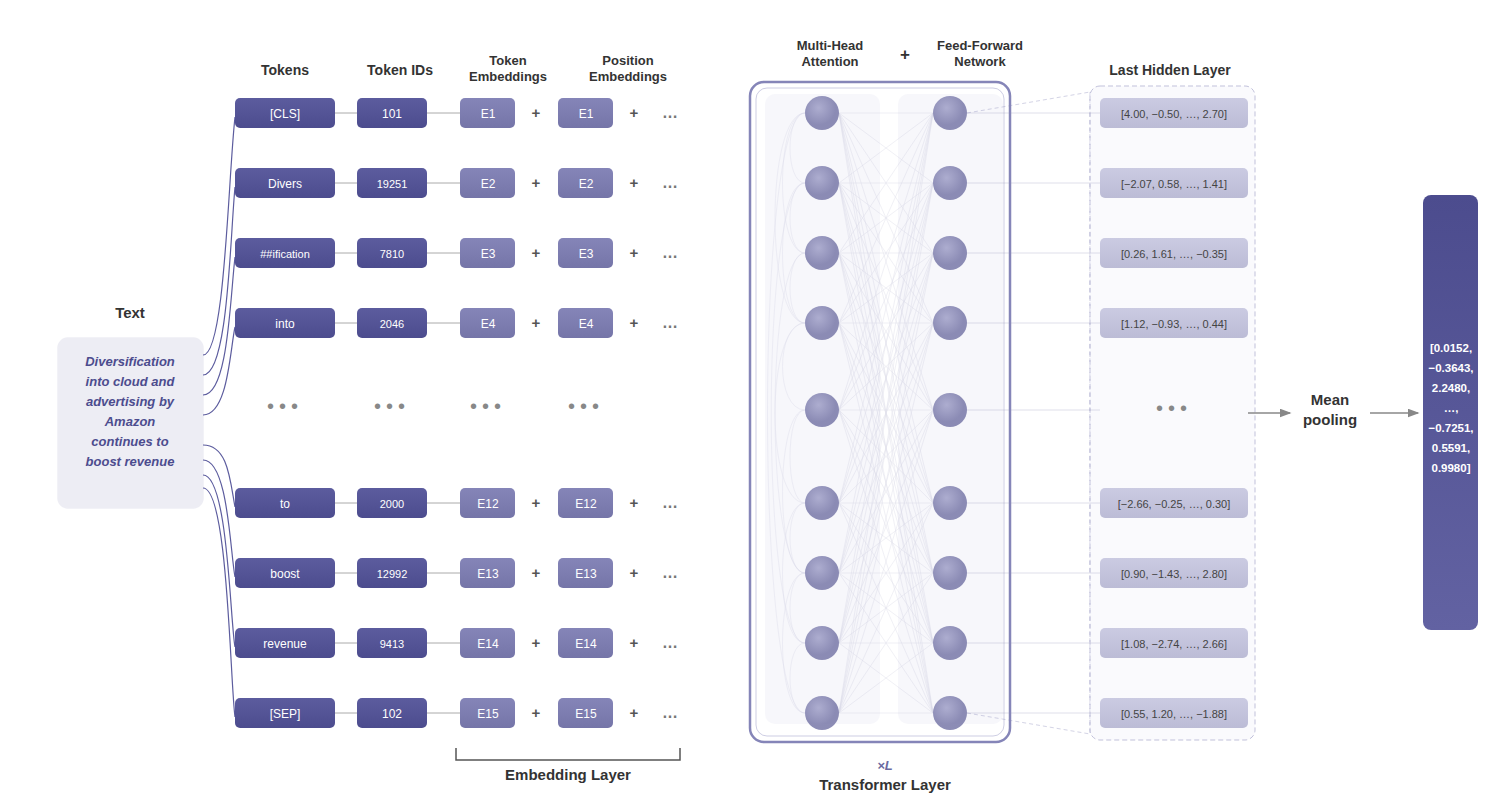}
\end{center}
\footnotesize{Note: This figure illustrates mean pooling for the open-weight OSE models. The input text is tokenized and processed through the transformer layers. We aggregate the resulting contextual token representations to obtain the fixed-length document embedding used in the return-prediction model.}
\end{figure}

For the open-weight models, let $P$ denote the token-embedding dimension. A document $d$ with $A_d$ tokens produces an $A_d\times P$ matrix of contextual token vectors. We define its embedding $e_d\in\mathbb{R}^{P}$ as the equally weighted mean of these token vectors.\footnote{Mean pooling over token embeddings is also used by \citet{li2020sentenceembeddingspretrainedlanguage} and \citet{reimers2019sentencebertsentenceembeddingsusing}.} Stacking $e_d$ across $D$ documents produces the $D\times P$ matrix $X$. Figure~\ref{fig:embedding_pipeline} illustrates this construction. For the ChatGPT representation we use the document vector returned directly by the embedding API.

The models differ in their tokenizers, transformer architectures, and maximum input lengths. Encoder-only models use bidirectional context, whereas decoder-only models use autoregressive architectures developed for next-token prediction. These design differences do not change our document-level construction, but they can affect the information contained in the resulting embeddings and hence their return-predictive performance.

We refer to these representations as off-the-shelf embeddings because the model is pretrained outside the economic application and we use its internal representation without imposing any economic regularization. OSE coordinates are therefore anonymous directions in the representation space rather than named economic quantities. The term \emph{economic} describes both their construction as reusable variables and their empirical use: we apply them to measure the economic content of news and to study economic outcomes. OSE defers structure to the outcome model, which identifies the return-relevant directions in the flexible representation. Internet Appendix~\ref{app:offtheshelf_models} describes the details of the language models we use.\footnote{The LLaMA3 OSE uses the LLaMA 3 8B base model, which is distinct from the LLaMA 3.1 8B Instruct model that extracts the RIE coordinates.}

\subsection{The Flexibility-Structure Tradeoff\label{sec:tradeoff}}

OSE uses the model's hidden state directly. It is high dimensional and can retain semantic attributes and interactions not specified by the researcher, but its individual coordinates lack economic labels. RIE restricts the representation to a fixed set of economic questions. In Bayesian terms, both representations carry a prior. OSE inherits its prior from the pretraining corpus, which fixes the coordinate system in which news is represented. RIE layers an economic prior on top of that corpus prior, since the question library confines the model's stored knowledge to prespecified economic dimensions. The restriction discards information that the questions do not explicitly ask about, but the coordinates it retains are low-dimensional, named, and grouped into economic modules. Therefore, RIE's named coordinates let us trace predictive associations to particular questions and modules.

Eliciting the model's accumulated knowledge also raises a separate concern. For a historical event, the pretraining corpus may contain information about outcomes realized after the article was published. RIE may draw more heavily on this information than a direct hidden-state representation of the contemporaneous article, so it is plausibly more exposed to look-ahead bias than OSE. We mitigate this exposure by anonymizing every RIE input before inference and test it directly using knowledge cutoffs and exposure regressions in Section~\ref{sec:lookahead}.

\subsection{Word-Based Benchmarks\label{sec:word_benchmarks}}

In the intervening era between bag-of-words models and LLMs, textual analysis centered on vector representations of words, and is epitomized by Word2vec \citep{mikolov2013efficient}. Rooted in distributional semantics \citep{harris1954distributional,Firth57}, word vectors build on the concept that ``you shall know a word by the company it keeps.'' Using large training sets, word vectors are trained to summarize the meaning of words in light of frequent neighboring words. However, unlike the token embeddings in modern LLMs, Word2vec produces a single static vector that does not change based on the surrounding words. In other words, Word2vec produces unconditional word embeddings, rather than context-conditional word embeddings like those in LLMs.

We use pretrained word vectors from the \href{https://fasttext.cc/docs/en/english-vectors.html}{fastText} platform.\footnote{Although we adopted the fastText package developed by \citet{bojanowski2017enriching}, we consistently use the term ``Word2vec'' for convenient reference.} Word vectors are 300-dimensional, and we average the vectors for all words in an article to obtain an article-level Word2vec embedding.\footnote{We specifically use the \texttt{wiki-news-300d-1M} model \citep{mikolov2018advances}, comprising one million word vectors trained on Wikipedia 2017, the UMBC webbase corpus, and the statmt.org news dataset (totaling 16 billion tokens).} Like the contextual models, these vectors are pretrained outside our application, and the same downstream return-prediction model, estimated on rolling training and validation samples, maps them into forecasts.

Two further benchmarks use bag-of-words representations without any pretrained model. The first is a dictionary-based methodology from \citet{loughran2011liability} (LMMD henceforth). These authors construct the Loughran-McDonald Master Dictionary using human domain knowledge regarding financial text, manually assigning sentiment scores to individual tokens. To apply the LMMD method, we first condense each article into its bag-of-words representation using a standard tokenizer. Then, following the procedure in \citet{loughran2011liability}, we construct an article-level scaled sentiment score by aggregating the sentiment scores for all tokens in the article. The article sentiment score serves as the scalar article embedding $e_d$. The second is the SESTM model for predicting returns with text data from \citet{ke2019predicting}. SESTM begins with the same bag-of-words tokenization and estimates a low-dimensional dictionary of tokens that most strongly predict returns, together with their sign coefficients. For each article, it aggregates tokens using these estimated coefficients to produce a scalar sentiment score, which, like LMMD, is treated as the scalar article embedding $e_d$. We estimate SESTM recursively on the Refinitiv news sample described in Section~\ref{sec:news_data}, using only information available at each forecast date. Internet Appendix~\ref{app:SESTM} discusses the structure and training of SESTM in more detail.

\section{Financial News and Return Prediction\label{sec:data_method}}
We use return prediction from financial news to evaluate the information captured by economic embeddings and how that information is incorporated into prices. Using a common prediction and portfolio framework, we examine the economic channels measured by RIE and compare its predictive content with that of OSE. We then assess whether the two representations contain complementary information and how quickly prices incorporate their signals. We evaluate portfolio performance relative to benchmark factors, after transaction costs, and under alternative predictive models. We close with tests of look-ahead bias in the news forecasts.

\subsection{Financial News Data\label{sec:news_data}}

The news corpus combines Refinitiv's RTRS (Reuters News) and 3PTY (Third Party News) data from January 1996 through March 2026.\footnote{The original sample ended in June 2019. We subsequently extended the U.S.\ article data through 2026, permitting out-of-sample evaluation through March 2026.} We retain U.S.\ news articles containing both a headline and body text.

We match the articles to U.S.\ equity returns and market capitalization from the Center for Research in Security Prices (CRSP). The analysis requires that an article map to one publicly traded firm and that the corresponding return data be available. We index each article by firm and publication timestamp, standardize the body text, remove duplicates, and truncate text only when required by the model's input-length constraint.

We apply three principal filters. First, we retain articles that Refinitiv associates with a single stock and for which the stock has nonmissing open-to-open returns around the publication date. Second, we require article length to be between 100 and 100{,}000 characters. Third, we remove duplicate and near-duplicate documents. Specifically, we exclude an article if its text representation has cosine similarity of at least 0.8 with an article published during the preceding five business days.

   \begin{table}[!htbp]
\begin{center}
\caption{Summary Statistics of U.S.\ News Articles\label{tab:news_smry_stat}}
\fontsize{9}{11}\selectfont
\begin{tabular*}{\textwidth}{@{\extracolsep{\fill}}lcccccc}
\toprule
 & Raw (RTRS) & Raw (3PTY) & Raw Total & Single-Stock & With Returns & Length \& Dedup \\
\midrule
\# Articles & 4,154,086 & 7,307,579 & 11,461,665 & 6,276,794 & 6,168,881 & 4,169,007 \\
\bottomrule
\end{tabular*}
\end{center}
\footnotesize{Note: The table reports counts of U.S.\ news articles after successive filters: raw documents from Refinitiv RTRS and 3PTY; documents tagged to a single stock; documents matched to nonmissing open-to-open returns; and documents surviving the length screen and near-duplicate removal (cosine similarity below 0.8 relative to the prior five business days). The sample period is 1996--2026.}
\end{table}

Table~\ref{tab:news_smry_stat} reports article counts after each filter. The raw corpus contains more than 11 million articles. Requiring a unique firm association is the most restrictive screen: most excluded articles have no firm tag, while a smaller number refer to multiple firms. We exclude multi-firm articles because the same disclosure can have different implications for the firms it mentions. The return-data, length, and duplication screens yield a final sample of approximately 4.2 million articles.

\begin{figure}[t!]
\begin{center}
\caption{U.S.\ News Article Counts\label{fig:us_news_art_count}}
\begin{subfigure}{0.32\textwidth}
\centering
\includegraphics[width=\textwidth]{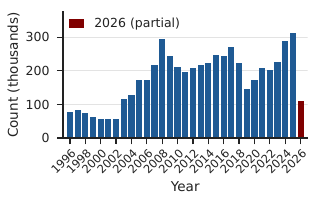}
\subcaption{By year}
\end{subfigure}\hfill
\begin{subfigure}{0.32\textwidth}
\centering
\includegraphics[width=\textwidth]{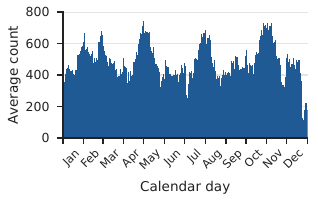}
\subcaption{By calendar day}
\end{subfigure}\hfill
\begin{subfigure}{0.32\textwidth}
\centering
\includegraphics[width=\textwidth]{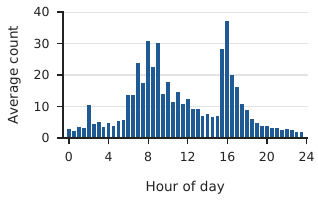}
\subcaption{By half-hour}
\end{subfigure}
\end{center}
\footnotesize{Note: The figure counts 5.52 million U.S.\ news articles that map to a single stock, have matched returns, and pass the length screen. Removing duplicate and near-duplicate articles leaves 4.17 million for the return analysis (Table~\ref{tab:news_smry_stat}). The panels show annual counts (left) and average counts by calendar day of the year (center) and half-hour of the day (right).}
\end{figure}

Figure~\ref{fig:us_news_art_count} shows how news coverage varies over time. Annual article counts increase over the sample and rise around the financial crisis.\footnote{Counts fall in 2019 and recover thereafter. The dip coincides with a change in the article feed, as the articles from 2019 onward are drawn from a new data source.} Publication is seasonal across calendar months, with peaks in months containing many earnings announcements, and clusters intraday around the market open and close.

\subsection{Return Prediction and Portfolio Construction\label{sec:prediction_framework}}

\subsubsection{From Embeddings to Expected Returns\label{sec:return_prediction}}

We use econometric prediction models to translate news article embeddings into expected stock returns. Our main model specification is a linear panel regression that expresses returns as a function of article-level features. Let $x_{i,t}$ denote the $P\times1$ embedding $e_d$ of a news article associated with stock \(i\) at time \(t\). The model is defined as
\begin{align} \label{eqn:squarederr}
\mathbb{E}(r_{i, t+1} \mid x_{i,t}) = x_{i,t}^\prime \theta,
\end{align}
where \(r_{i,t+1}\) represents the next period return and \(\theta\) is a $P\times1$ coefficient vector.

Inspired by the empirical framework in \citet{gu2020empirical}, we train this pooled panel regression model across all stocks and time periods in the training set and evaluate its predictive performance on out-of-sample data. To control overfitting in the high-dimensional embedding space, we use ridge regularization for both RIE and OSE. For each representation, we select the penalty on the rolling validation sample from a log-uniform grid scaled by sample size and feature dimension. Applying the same estimator and a comparable tuning procedure keeps the prediction method common across representations. The linear formulation provides a transparent and tractable benchmark for assessing the predictive power of various text embeddings.

While the linear specification provides a useful starting point, it may lack sufficient flexibility to accurately map text embeddings to future returns. To capture nonlinear dependencies between text and returns (including interactions among different entries of the embedding vector), we also consider nonlinear models of the form
\begin{equation}
\mathbb{E}(r_{i, t+1} \mid x_{i,t}) = f(x_{i,t}),
\end{equation}
where \(f(\cdot)\) denotes a nonlinear prediction function that we estimate with various machine learning techniques including random forest and neural networks.

We focus at first on one-day-ahead return predictability. Our objective in this analysis is to assess whether information in financial news systematically anticipates subsequent price movements, thus providing insight into the short-horizon efficiency of financial markets.

We train all models using an annually updated rolling window. For OSE and the word-based benchmarks, each window spans an eight-year period, with the first six years allocated for training and the following two for validation. The subsequent one-year dataset is reserved for out-of-sample testing. RIE coordinates begin in 1997 because the first year of the corpus serves as prior context for the lookback questions (Section~\ref{sec:rie_framework}), so seven years precede the first out-of-sample year. Its training cycles therefore use four years for training and the subsequent three for validation, with the same annual reestimation. The out-of-sample period extends from 2004 through March 2026 for every representation.

\subsubsection{From Expected Returns to Portfolios\label{sec:portform}}

To evaluate the out-of-sample predictive performance of the embeddings in economic terms, we design trading strategies that use models' estimated expected returns to make investment decisions. The prediction model produces one forecast per article. When a stock has several articles on the same day, we average their forecasts, so each stock enters the cross-section once per date. Our trading strategies follow a standard procedure of constructing a zero-net-investment portfolio that takes long positions in the top quintile of stocks with the highest expected returns on each date and short positions in stocks in the bottom quintile of expected returns. We consider both equal-weighted and value-weighted portfolio schemes. Equal weighting assigns identical weights to all stocks, providing a broad test of predictive power across firms of different sizes. Value weighting assigns weights proportional to market capitalization, placing greater emphasis on larger and more liquid firms and reflecting economically scalable investment opportunities.

Additionally, in line with a similar choice made by \citet{ke2019predicting}, we forecast open-to-open returns, which closely mirrors how quantitative strategies are implemented in practice. Large portfolio managers typically do not adjust positions instantaneously as firm-specific news arrives, owing to technological and liquidity constraints. The overnight interval thus serves as a natural window to aggregate information accumulated during the prior day. Overnight news is processed and incorporated at the next market open, whereas news released during the previous trading session may already be reflected in prices, making our specification conservative.

\begin{figure}[t!]
\begin{center}
\caption{Trading Timeline\label{fig:timeline}}
\includegraphics[width=0.9\textwidth]{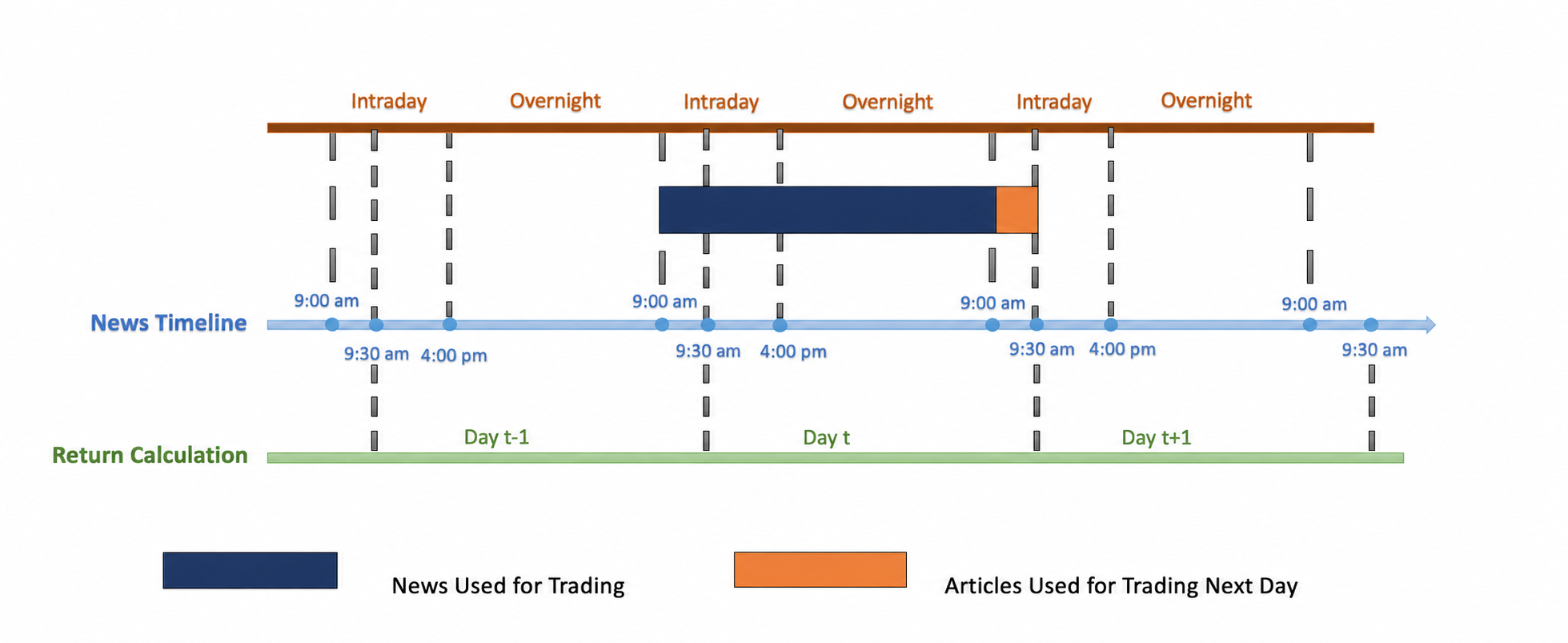}
\end{center}
\footnotesize{Note: This figure illustrates the news and trading timeline. To ensure a conservative implementation, news released between 9:00 and 9:30 a.m.\ Eastern Time is shifted to the next trading day. News arriving on day $t$ determines portfolio positions formed at the market open on day $t+1$, which are held throughout the trading day and rebalanced at the subsequent market open.}
\end{figure}

Following the finance text-analysis literature \citep{ke2019predicting}, we assign articles published between 9:00 a.m.\ and 9:30 a.m.\ Eastern Time to the next trading day's input set. This convention reflects realistic operational frictions: traders need time to ingest data, update or refit models, and compute positions before the opening auction. The adjustment facilitates execution when liquidity is deepest at the open while preserving the full information set, avoiding the need to discard potentially informative content. We illustrate the timing convention in Figure~\ref{fig:timeline}.

\subsection{RIE: Interpretable Economic Channels\label{sec:rie_results}}

RIE's named coordinates make it possible to identify not only whether news predicts returns but which economic attributes of news carry that predictability. We first evaluate the complete news RIE using the prediction and portfolio framework developed above. We then examine how predictability varies across modules and individual questions, and whether the return relations accord with ex ante economic reasoning. Lastly we compare the Sharpe ratios of these question- and module-level portfolios with those of characteristic-sorted portfolios.

\subsubsection{Portfolio Performance of RIE\label{sec:rie_portfolio}}

Following the procedure described in Sections~\ref{sec:return_prediction} and~\ref{sec:portform}, we evaluate the out-of-sample predictive performance of RIE in economic terms by implementing a trading strategy that relies exclusively on model-implied expected return forecasts. All 309 RIE coordinates enter the ridge return-prediction model jointly.

\begin{figure}[t!]
\begin{center}
\caption{Portfolio Performance of RIE Return Forecasts}
\label{fig:question_strategy_breakdown}
\includegraphics[width=0.8\textwidth]{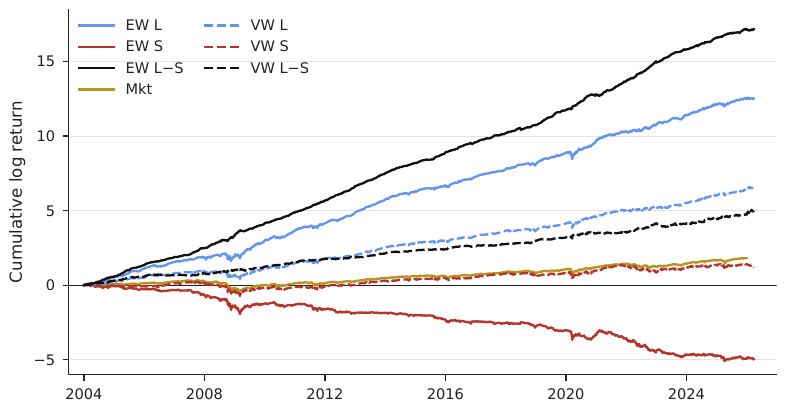}
\end{center}
\footnotesize{Note: The figure reports out-of-sample cumulative log returns for portfolios sorted on RIE expected-return forecasts. Black, blue, and red lines denote the long-short portfolio and its long and short legs. Solid and dashed lines denote equal- and value-weighted portfolios. The yellow line reports the S\&P 500 cumulative return for reference.}
\end{figure}

Figure~\ref{fig:question_strategy_breakdown} decomposes the cumulative returns of the RIE strategy into their long and short legs and compares the equal-weighted and value-weighted implementations. The annualized long-short Sharpe ratio is 5.98 under equal weighting and 1.72 under value weighting.

We further conduct robustness checks in Table~\ref{tab:portfolio_alt} by varying certain implementation details when constructing portfolios. To begin with, we reduce the number of stocks traded each day from the top/bottom quintiles (20\%) to deciles (10\%). The equal-weighted Sharpe ratio remains at 5.98, while the value-weighted Sharpe ratio declines from 1.72 to 1.59. We also exclude all news that occurs around earnings announcement days to examine the effect of non-earnings-related news. In doing so, we select again the top/bottom quintile of stocks on each day $t$, but avoid those whose earnings announcements are scheduled on days $t-1$ through $t+1$. The resulting Sharpe ratios, 4.55 (EW) and 1.57 (VW), compared to 5.98 (EW) and 1.72 (VW) in the benchmark, indicate that a substantial portion of the predictive content in news is not mechanically driven by earnings announcements. Finally, we evaluate strategy performance when embeddings forecast residual open-to-open returns, computed from CAPM and Fama-French models with factor returns constructed from the intraday Fama-French factors of \citet{aitsahalia-jacod-xiu}, instead of total returns. Forecasting residuals leaves performance essentially unchanged, with equal-weighted long-short Sharpe ratios between 5.61 and 5.72.

\FloatBarrier
\begin{table}[!htbp]
  \begin{center}
  \fontsize{9}{11}\selectfont
  \caption{RIE Portfolio Performance}\label{tab:portfolio_alt}
 \begin{tabular*}{\textwidth}{@{\extracolsep{\fill}}lccccccccc}
\toprule
Type &  & \multicolumn{2}{c}{Baseline} &  & \multicolumn{2}{c}{Trading Top Decile} &  & \multicolumn{2}{c}{Ex-Earnings Days} \\
\cmidrule(lr){3-4}  \cmidrule(lr){6-7} \cmidrule(lr){9-10}
{} &  & Sharpe Ratio & Avg. Ret. &  &       Sharpe Ratio & Avg. Ret. &  &      Sharpe Ratio & Avg. Ret. \\
\midrule
EW L-S &      &         5.98 &      0.78 &      &               5.98 &      1.13 &      &              4.55 &      0.58 \\
EW L   &      &         2.56 &      0.57 &      &               3.03 &      0.72 &      &              2.23 &      0.50 \\
EW S   &      &        -0.87 &     -0.21 &      &              -1.54 &     -0.41 &      &             -0.33 &     -0.08 \\
VW L-S &      &         1.72 &      0.23 &      &               1.59 &      0.29 &      &              1.57 &      0.21 \\
VW L   &      &         1.45 &      0.29 &      &               1.62 &      0.36 &      &              1.36 &      0.28 \\
VW S   &      &         0.28 &      0.06 &      &               0.30 &      0.07 &      &              0.32 &      0.07 \\
\midrule\addlinespace[3pt]
Type &  & \multicolumn{2}{c}{CAPM Resid.} &  & \multicolumn{2}{c}{FF3 Resid.} &  & \multicolumn{2}{c}{FF6 Resid.} \\
\cmidrule(lr){3-4}  \cmidrule(lr){6-7} \cmidrule(lr){9-10}
{} &  & Sharpe Ratio & Avg. Ret. &  & Sharpe Ratio & Avg. Ret. &  & Sharpe Ratio & Avg. Ret. \\
\midrule
EW L-S &      &         5.61 &      0.74 &      &         5.72 &      0.75 &      &         5.66 &      0.74 \\
EW L   &      &         2.45 &      0.54 &      &         2.47 &      0.55 &      &         2.46 &      0.54 \\
EW S   &      &        -0.80 &     -0.19 &      &        -0.85 &     -0.20 &      &        -0.81 &     -0.19 \\
VW L-S &      &         1.55 &      0.21 &      &         1.55 &      0.20 &      &         1.63 &      0.21 \\
VW L   &      &         1.46 &      0.29 &      &         1.49 &      0.30 &      &         1.54 &      0.31 \\
VW S   &      &         0.40 &      0.09 &      &         0.46 &      0.10 &      &         0.45 &      0.10 \\
\bottomrule

\end{tabular*}

  \end{center}
  \footnotesize{Note: This table reports the performance of equal-weighted and value-weighted long-short RIE portfolios, including their long and short legs. The first panel is the baseline quintile portfolio. The next two panels restrict trading to the extreme deciles or exclude firms with earnings announcements on days $t-1$ through $t+1$. The last three panels forecast CAPM, FF3, and FF6 residual returns instead of total returns. Average returns are annualized and in decimal units, and Sharpe ratios are annualized.}
\end{table}

\subsubsection{Module-Level Factors\label{sec:rie_modules}}

To take a closer look at the economic channels pooled in the 309-coordinate full model, we next estimate 17 return models, one per module, each using only that module's coordinates. Each module contains between 13 and 21 coordinates, so we estimate these models by OLS rather than ridge. Applying the portfolio procedure of Section~\ref{sec:portform} to each module's forecast yields 17 long-short portfolios, one for each economic channel. These module portfolios measure the stand-alone predictability of each channel instead of decomposing the return of the complete model.

\begin{figure}
\begin{center}
\caption{Module-Level Portfolio Performance\label{fig:module_overlay}}
\includegraphics[width=0.9\textwidth]{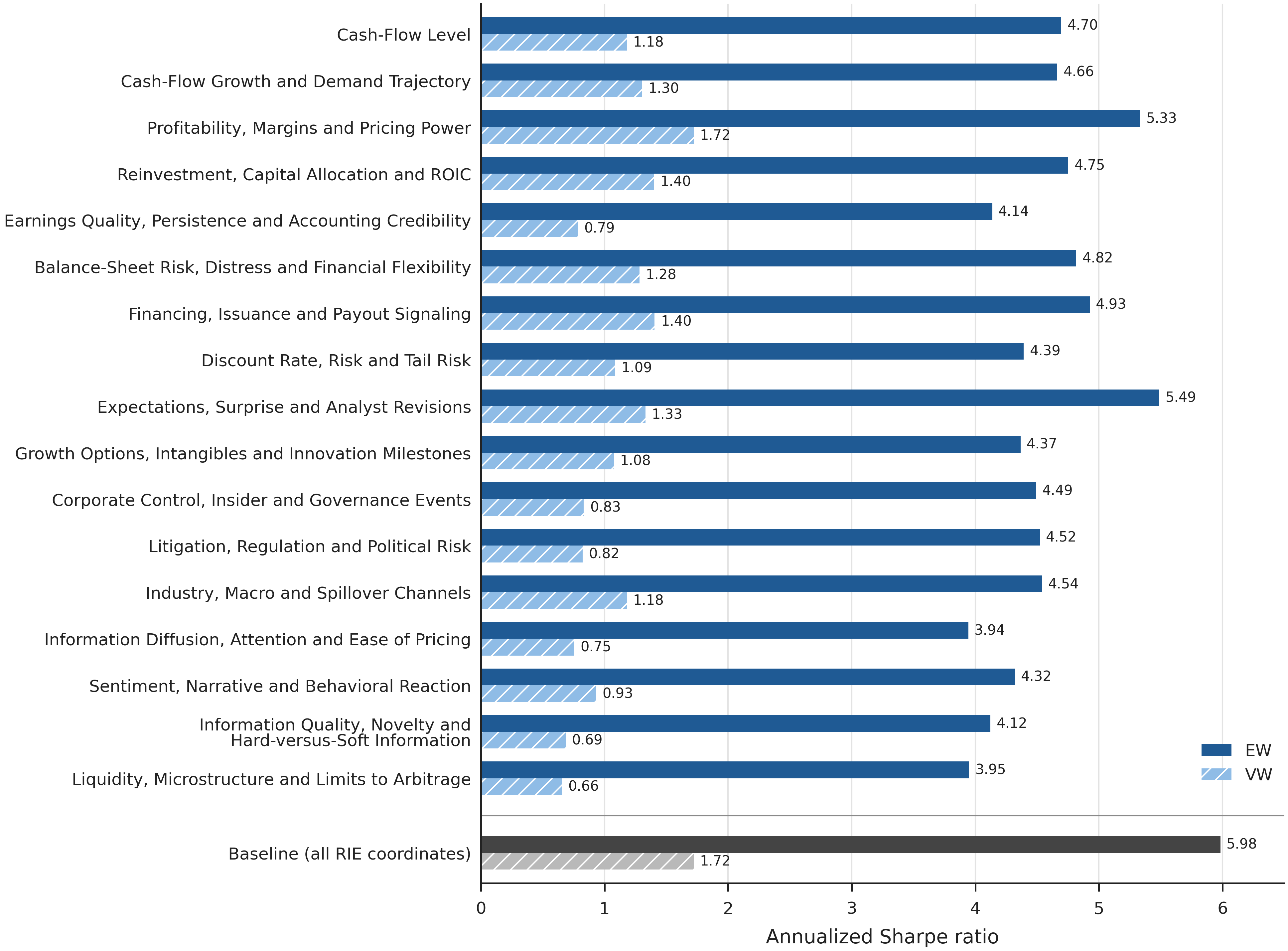}

\end{center}

\footnotesize{Note: This figure reports annualized Sharpe ratios of out-of-sample long-short portfolios formed from the 17 RIE modules. Solid and hatched bars denote equal- and value-weighted portfolios, respectively. The bottom pair of bars reports the baseline portfolio using all RIE coordinates.}
\end{figure}

Figure~\ref{fig:module_overlay} compares the annualized Sharpe ratios of the 17 module portfolios with those of the complete RIE portfolio. All modules have positive Sharpe ratios under both weighting schemes. Expectations, Surprise and Analyst Revisions leads under equal weighting, with equal- and value-weighted Sharpe ratios of 5.49 and 1.33, respectively. Profitability, Margins and Pricing Power follows at 5.33 and 1.72 and has the highest value-weighted Sharpe ratio. Internet Appendix Table~\ref{tab:top_modules} reports detailed performance.

The complete RIE portfolio has an equal-weighted Sharpe ratio of 5.98, exceeding every individual module. This gain indicates that the modules contain partially distinct return-predictive information. The strongest module's value-weighted Sharpe ratio is comparable to that of the complete model. As in the complete RIE portfolio, every module performs better under equal weighting than under value weighting.

\begin{figure}[t!]
\begin{center}
\caption{Correlation of Module-Level Portfolio Returns\label{fig:module_pf_corr}}
\includegraphics[width=0.82\textwidth]{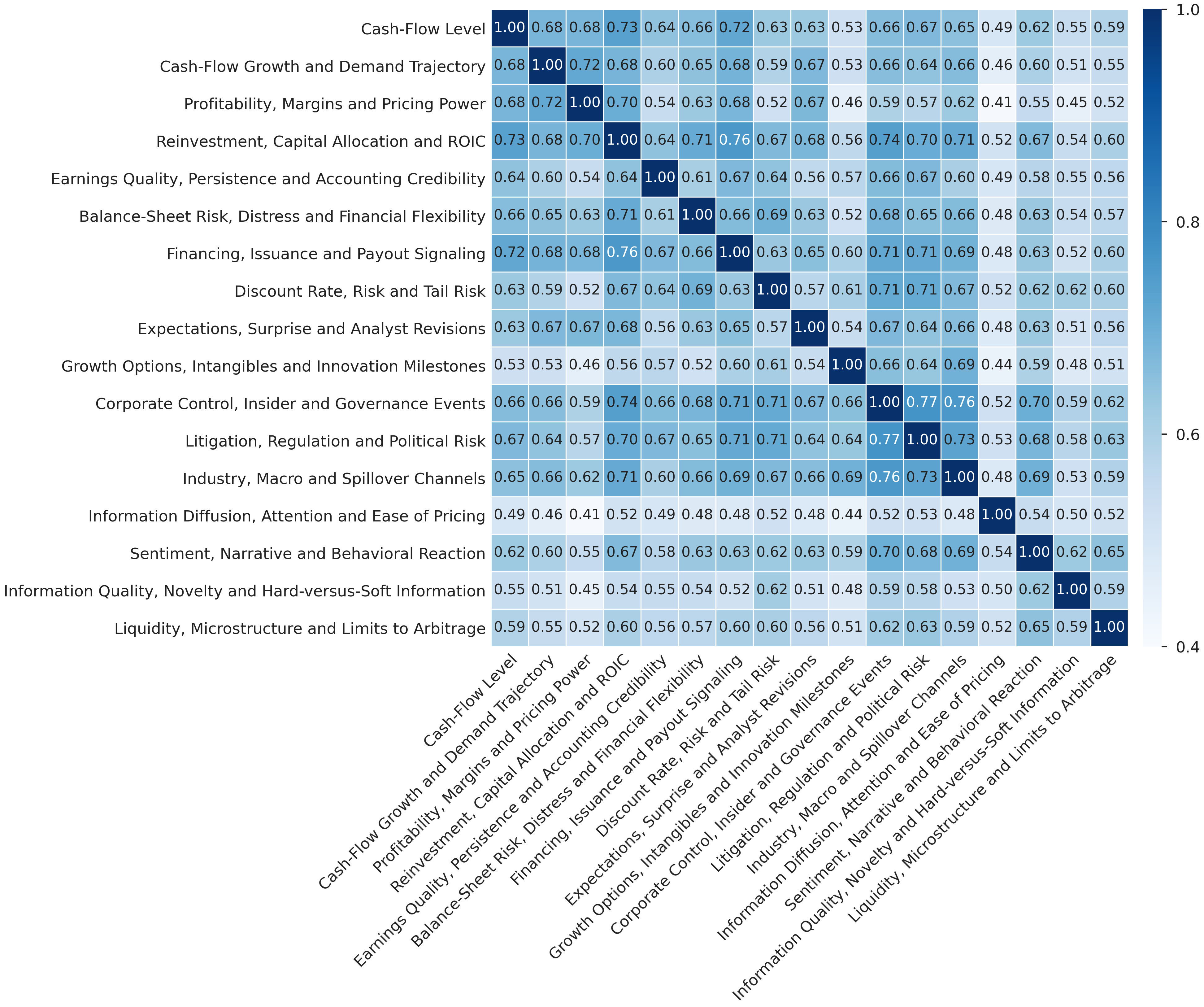}
\end{center}

\footnotesize{Note: This figure reports pairwise Pearson correlations among the daily equal-weighted long-short returns of the 17 module-level RIE portfolios. Darker shading indicates higher correlations. The out-of-sample period is 2004--2026.}
\end{figure}

Figure~\ref{fig:module_pf_corr} reports pairwise correlations among equal-weighted module-portfolio returns. The off-diagonal correlations range from 0.41 to 0.77. The highest correlations are between Corporate Control, Insider and Governance Events and Litigation, Regulation and Political Risk (0.77); Reinvestment, Capital Allocation and ROIC and Financing, Issuance and Payout Signaling (0.76); and Corporate Control, Insider and Governance Events and Industry, Macro and Spillover Channels (0.76).
These relations are consistent with the content overlap across modules and with a common directional component shared by the modules.
Information Diffusion, Attention and Ease of Pricing has the lowest average correlation with the other modules, approximately 0.49. Its relatively lower comovement is consistent with measuring processing attributes that differ conceptually from news about firm fundamentals. Nevertheless, the uniformly positive correlations show substantial overlap, while the absence of near-unit correlations indicates that the module portfolios are not identical replications of a single generic sentiment signal.

\subsubsection{Which Questions and Modules Matter?\label{sec:rie_question_evidence}}

The named coordinates allow the return-predictive content of news to be traced to specific economic attributes. To measure the importance of each question, we compute the time-series mean of the adjusted $R^2$ from daily cross-sectional regressions of next-day returns on its coordinates. The adjustment makes importance comparable across questions with different numbers of answer options.

\begin{figure}
\begin{center}
\caption{Question- and Module-Level Importance Based on Future One-Day Returns\label{fig:corr_importance}}
\begin{subfigure}{\textwidth}
\centering
\includegraphics[width=0.85\textwidth]{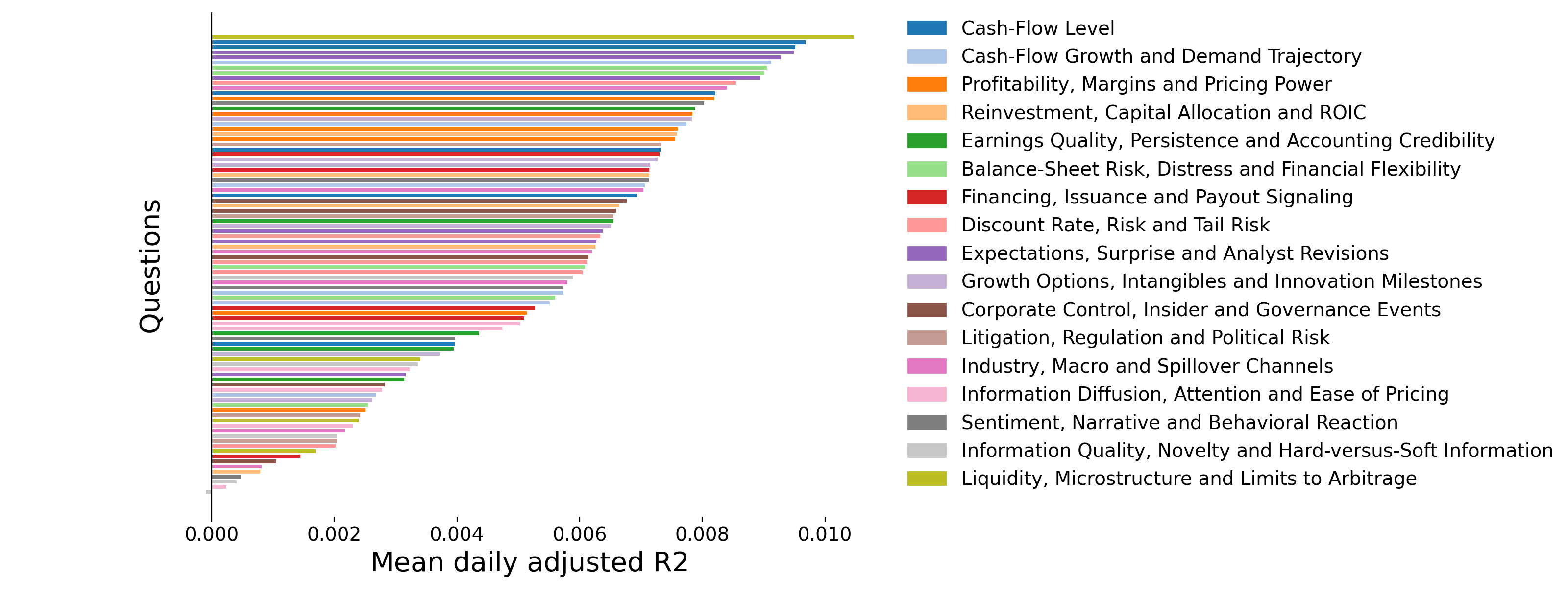}
\subcaption{By question\label{fig:question_importance_panel}}
\end{subfigure}

\medskip

\begin{subfigure}{\textwidth}
\centering
\includegraphics[width=0.85\textwidth]{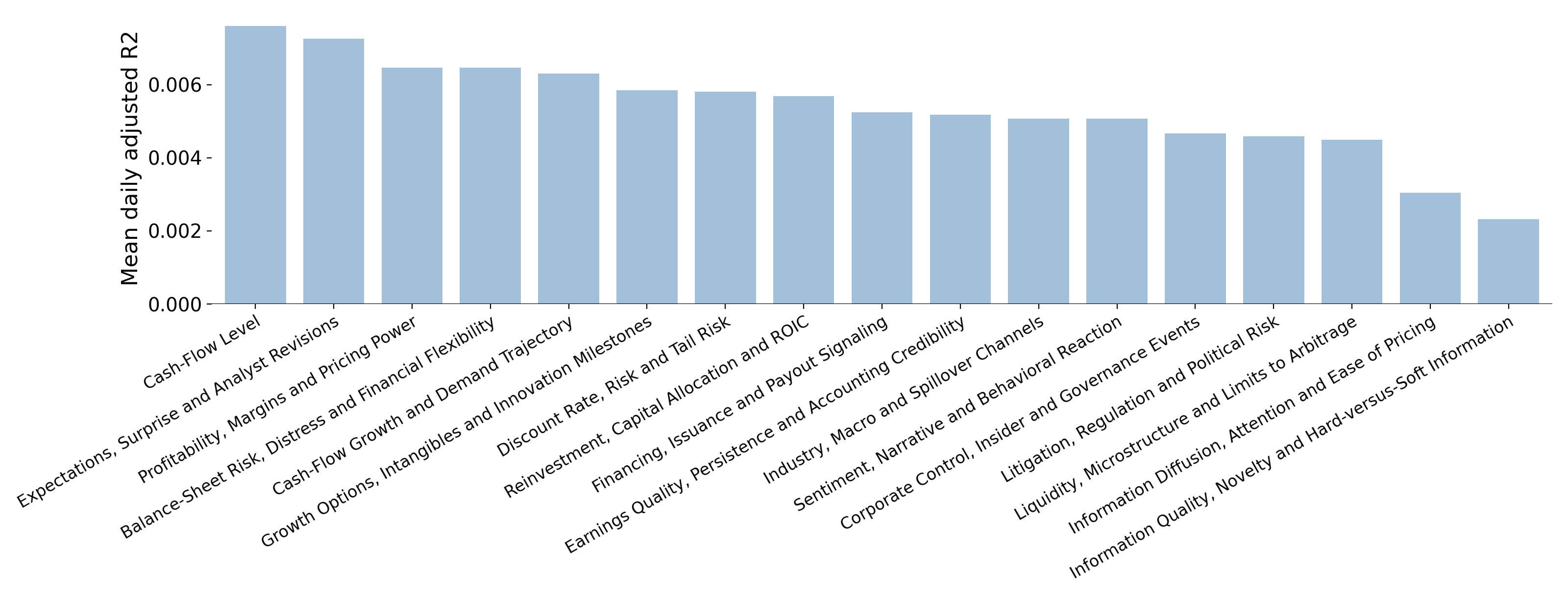}
\subcaption{By module\label{fig:module_importance_panel}}
\end{subfigure}
\end{center}
\footnotesize{Note: This figure reports the importance of interpretable questions and modules for future one-day stock returns over the 2004--2026 evaluation sample. Panel (a) reports question-level importance: each bar is the time-series mean daily adjusted $R^2$ from a cross-sectional regression of the next-day return on the question's answer-probability coordinate(s), with bars ordered by importance and colored by module. Panel (b) reports module-level importance as the arithmetic mean across a module's questions of each question's time-series mean daily adjusted $R^2$.}
\end{figure}

Panel (a) of Figure~\ref{fig:corr_importance} ranks questions by importance, with colors identifying modules, and panel (b) aggregates to the module level. The dispersion across questions shows that named economic attributes differ substantially in their univariate association with next-day returns. Module-level importance is the arithmetic mean of the importance scores of the questions in that module.\footnote{Importance aggregates question-level fit, whereas the Sharpe ratios in Figure~\ref{fig:module_overlay} reflect joint estimation within modules, portfolio weighting, and return volatility. The rankings therefore need not coincide.} Cash-Flow Level ranks first and Expectations, Surprise and Analyst Revisions second, followed by Profitability, Margins and Pricing Power. Questions in these three modules, which mostly concern firm fundamentals, therefore have the strongest univariate associations with next-day returns on average. The Information Diffusion, Attention and Ease of Pricing module and the Information Quality, Novelty and Hard-versus-Soft Information module, which measure how that news is disseminated and processed, rank near the bottom.

\begin{figure}
\begin{center}
\caption{Time-Varying Question Importance\label{fig:question_importance_heatmap}}
\includegraphics[width=0.95\textwidth]{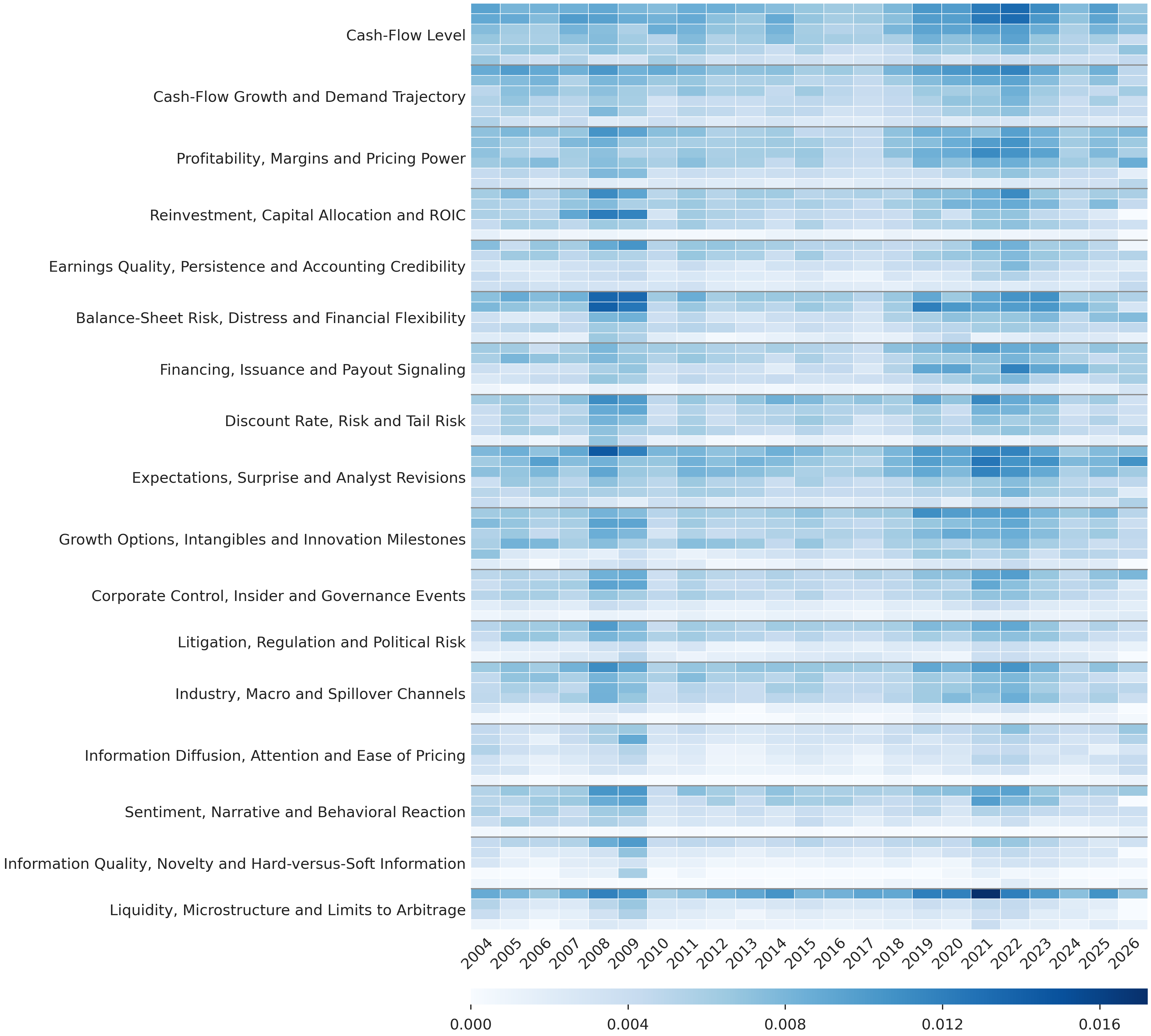}
\end{center}
\footnotesize{Note: This figure reports time-varying question importance over the 2004--2026 evaluation sample. Each cell is the question's importance in that year, defined as in Figure~\ref{fig:corr_importance}. Questions are grouped by module, and darker cells indicate that the question explains more of the cross-section of next-day returns in that year. }
\end{figure}

\begin{figure}
\begin{center}
\caption{Time-Varying Module Importance\label{fig:module_importance_heatmap}}
\includegraphics[width=0.95\textwidth]{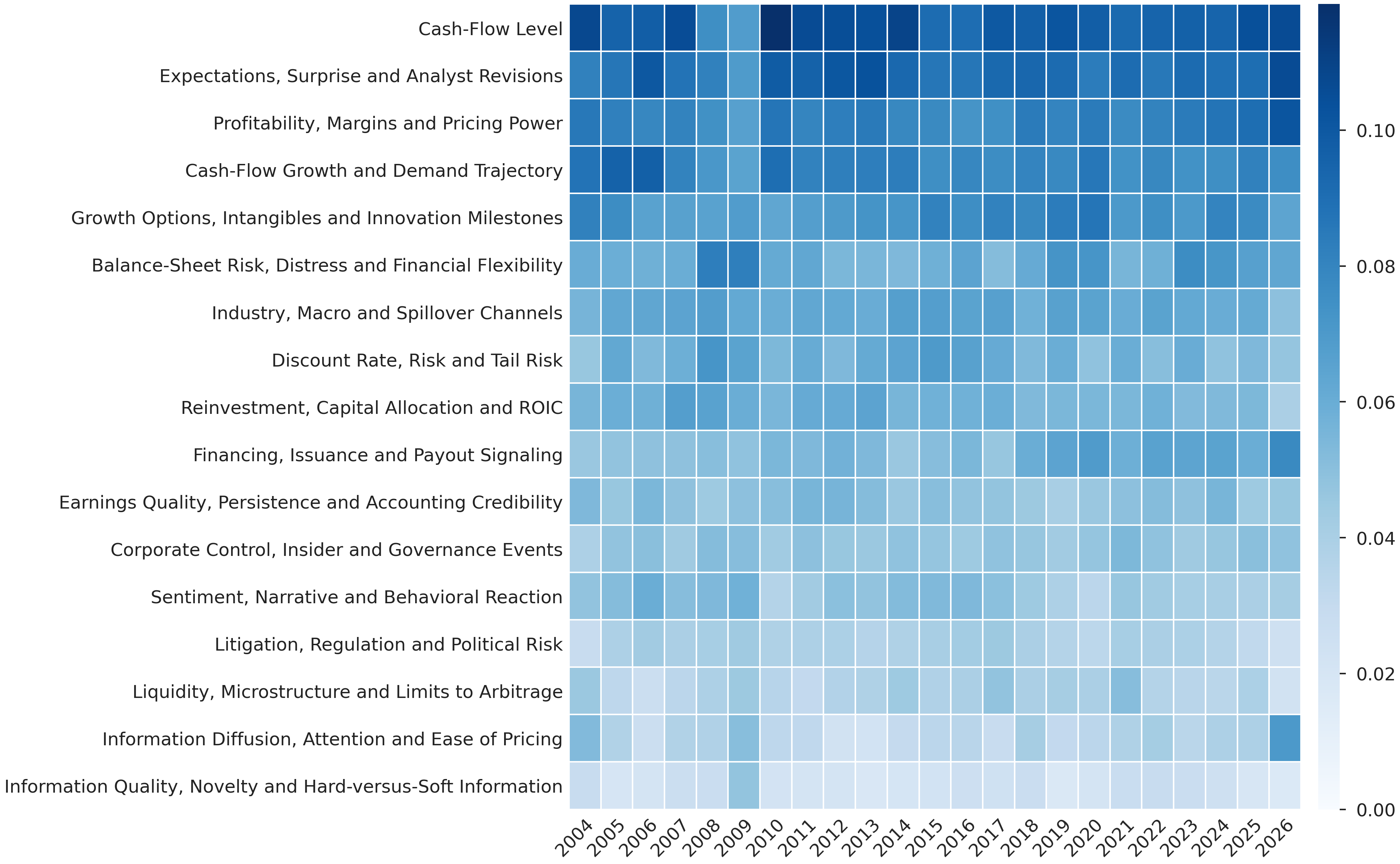}
\end{center}
\footnotesize{Note: This figure reports time-varying module importance over the 2004--2026 evaluation sample. Importance is defined as in Figure~\ref{fig:corr_importance} and computed within each year. Each cell reports module importance as a share of the total across modules in that year. Darker cells indicate larger shares.}

\end{figure}

Figures~\ref{fig:question_importance_heatmap} and~\ref{fig:module_importance_heatmap} report annual question- and module-level importance over the 2004--2026 evaluation sample. The two leading channels are stable over time: Cash-Flow Level has the largest share in nearly every year, and Expectations, Surprise and Analyst Revisions ranks second. The shares of the remaining modules move with market conditions. Around the financial crisis and again around 2021, the explanatory power of most questions rises. The largest increases are in the questions on balance-sheet risk, discount-rate risk, liquidity and price pressure, and sentiment, the attributes that become return-relevant when uncertainty is high. The two episodes therefore leave the same signature in the named coordinates.

\begin{figure}
\begin{center}
\caption{Annualized Sharpe Ratios of Question-Level Portfolios\label{fig:question_factors}}

\includegraphics[width=0.9\textwidth]{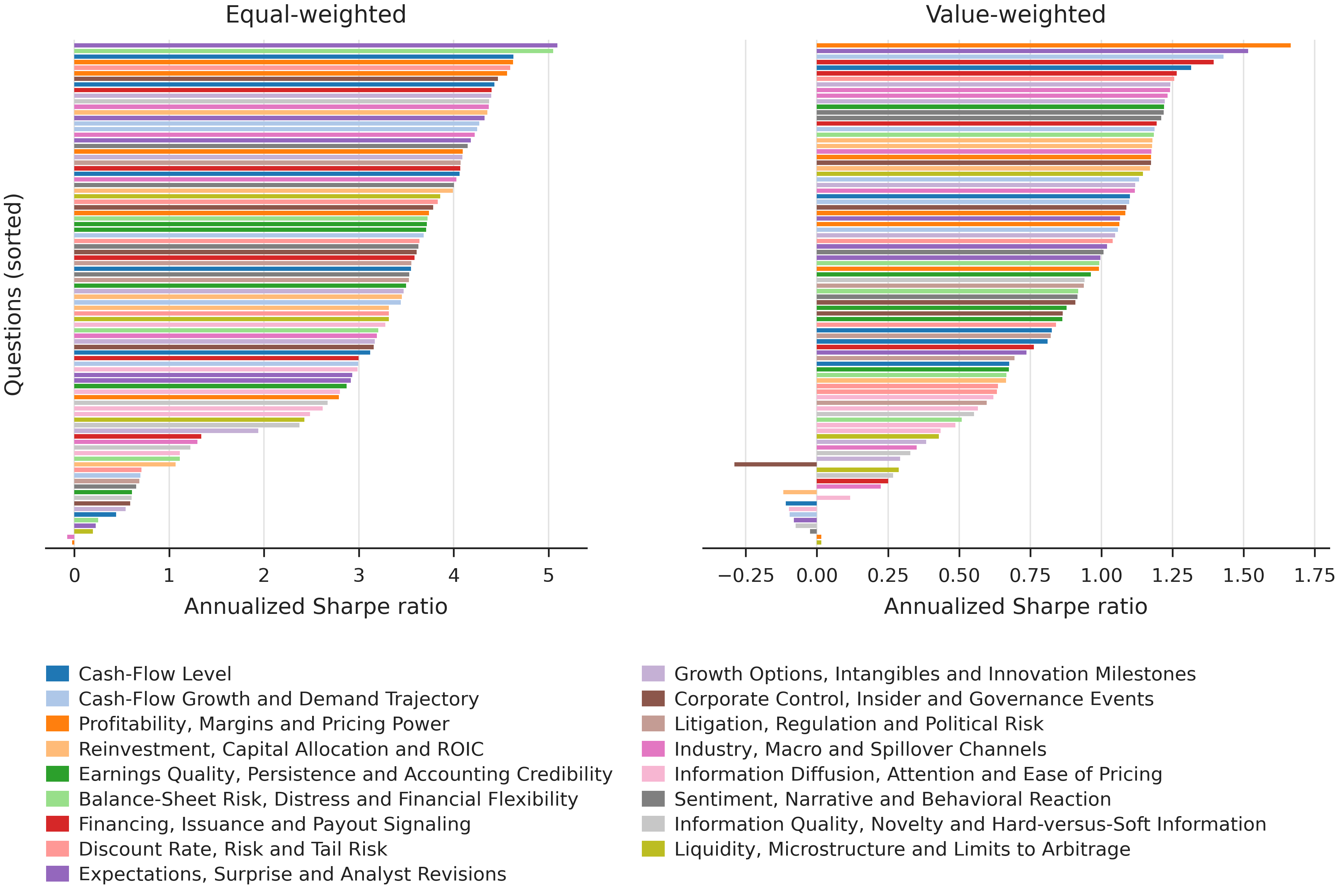}
\end{center}
\footnotesize{Note: This figure reports annualized Sharpe ratios of out-of-sample long-short portfolios formed from the 90 RIE questions. The left and right panels report equal- and value-weighted results, respectively, with bars colored by module.}
\end{figure}

To gauge economic magnitude, we form a univariate long-short portfolio for each of the 90 questions. For each question, we estimate an OLS return-prediction regression on its retained answer-probability coordinates and use the predicted return as the question-level signal. We then apply the portfolio procedure of Section~\ref{sec:portform} to this signal. Figure~\ref{fig:question_factors} reports annualized Sharpe ratios for these portfolios under equal and value weighting with bars colored by module. Performance varies across questions, but many portfolios earn positive returns under both equal and value weighting.

Table~\ref{tab:top_r2} lists the 20 questions with the largest importance and reports the annualized Sharpe ratios of their equal- and value-weighted long-short portfolios. The leading questions cover liquidity and short-term price pressure, cash-flow levels and growth, analyst revisions and surprises, balance-sheet flexibility, profitability, discount-rate risk, and macroeconomic spillovers. Across the 20 questions, long-short Sharpe ratios range from 2.79 to 5.09 under equal weighting and from 0.68 to 1.67 under value weighting. Return-relevant information is therefore distributed across several named economic channels. Apart from the price-pressure question in first place, cash-flow and expectation-revision questions lead the ranking, followed by financing, risk, sentiment, innovation, and capital-allocation measures.
Internet Appendix Figure~\ref{fig:question_pf_corr} also reports pairwise correlations among the 90 question-level portfolio returns. The heatmap displays visible within-module blocks together with substantial cross-module correlation.

\begin{table}[!htbp]
\begin{center}

\scriptsize
\caption{Top 20 RIE Questions by Mean Daily Adjusted $R^2$}
\label{tab:top_r2}
\begin{tabular}{lp{3.6cm}p{7cm}rrr}
\toprule
\multicolumn{4}{c}{} & \multicolumn{2}{c}{Univariate} \\
\cmidrule(lr){5-6}
Rank & Module & Question & $R^2$ & EW & VW \\
\midrule
1 & Liquidity, Microstructure and Limits to Arbitrage & Does the article describe near-term price-pressure forces (forced selling, fund flows, index inclusion or exclusion, block trades)? & 0.010 & 3.86 & 1.15 \\
2 & Cash-Flow Level & What level of operating or free cash flow does the article imply relative to the prior period? & 0.010 & 4.43 & 0.83 \\
3 & Cash-Flow Level & How does the article imply realized earnings or net income compares to the prior period? & 0.010 & 4.06 & 0.81 \\
4 & Expectations, Surprise and Analyst Revisions & What direction of analyst estimate or rating revisions does the article describe or clearly imply? & 0.009 & 5.09 & 1.52 \\
5 & Expectations, Surprise and Analyst Revisions & When the article states it, how do reported results or new guidance compare to the firm's prior guidance? & 0.009 & 4.32 & 1.00 \\
6 & Cash-Flow Growth and Demand Trajectory & What does the article imply about underlying demand or unit/volume trends as distinct from price? & 0.009 & 4.25 & 1.10 \\
7 & Balance-Sheet Risk, Distress and Financial Flexibility & What change in the firm's liquidity, refinancing capacity, or distress risk does the article imply? & 0.009 & 5.05 & 1.18 \\
8 & Balance-Sheet Risk, Distress and Financial Flexibility & Does the article describe a change in the firm's access to or cost of external financing? & 0.009 & 3.72 & 0.92 \\
9 & Expectations, Surprise and Analyst Revisions & When the article states it, how does the reported result compare to analyst consensus expectations? & 0.009 & 4.18 & 1.07 \\
10 & Discount Rate, Risk and Tail Risk & Does the article describe developments that would raise or lower investors' perceived required return or cost of capital for the firm? & 0.009 & 3.64 & 1.26 \\
11 & Industry, Macro and Spillover Channels & What is the net effect on the firm of the described macro or geopolitical development (rates, inflation, FX, commodities, trade, conflict)? & 0.008 & 4.37 & 1.23 \\
12 & Cash-Flow Level & When the article states it, how does realized revenue compare to the same quarter one year ago? & 0.008 & 3.55 & 0.68 \\
13 & Profitability, Margins and Pricing Power & What change in cost pressure or input costs does the article imply for future margins? & 0.008 & 4.63 & 1.67 \\
14 & Sentiment, Narrative and Behavioral Reaction & What is the overall sentiment or tone of the article toward the firm's prospects? & 0.008 & 4.15 & 1.21 \\
15 & Earnings Quality, Persistence and Accounting Credibility & Does the article describe developments affecting the credibility of the firm's accounting (restatements, auditor or control issues, aggressive recognition)? & 0.008 & 3.72 & 0.96 \\
16 & Profitability, Margins and Pricing Power & Is the profitability and margin information in this article new to the market, a confirmation of prior expectations, a revision of prior estimates, a rumor, or mostly noise/background? & 0.008 & 2.79 & 0.99 \\
17 & Growth Options, Intangibles and Innovation Milestones & For a milestone event (trial result, approval, launch, patent decision), how favorable is the described outcome for future cash flows? & 0.008 & 4.40 & 1.22 \\
18 & Cash-Flow Growth and Demand Trajectory & What change in revenue growth momentum does the article imply versus the prior quarter? & 0.008 & 4.27 & 1.43 \\
19 & Profitability, Margins and Pricing Power & What change in the firm's operating profitability or capital efficiency does the article imply? & 0.008 & 4.56 & 1.06 \\
20 & Reinvestment, Capital Allocation and ROIC & Does the article describe developments implying the firm's returns on invested capital are improving or deteriorating relative to its cost of capital? & 0.008 & 4.36 & 1.17 \\
\bottomrule
\end{tabular}
\end{center}
\footnotesize{Note: This table reports the 20 RIE questions with the highest mean daily adjusted \(R^2\) from cross-sectional regressions of next-day stock returns on each question's retained answer-probability coordinates. EW and VW report annualized Sharpe ratios of equal- and value-weighted long-short portfolios.}

\end{table}

For many questions, economic reasoning can determine the sign of the return relation before any data are examined. For instance, consider the question ``What change in cost pressure or input costs does the article imply for future margins?'', whose permitted answers range from strong margin pressure to strong margin tailwind. An article describing a margin tailwind conveys better news about future cash flows, so the question is assigned a positive sign. Comparing the realized sign with this assigned sign therefore provides a criterion validity check on the measurement. As in this example, economic reasoning assigns an ex ante sign to 41 questions whose answer options are ordinal, so that the answer index is a ranking rather than a label. These include revenue and margin realizations relative to expectations or prior benchmarks, changes in managerial guidance, and the direction of analyst revisions. Thirty-six questions carry a positive sign and five carry a negative sign, as reported in Internet Appendix Table~\ref{tab:expected_sign_questions}.

To estimate the realized direction of each signed question, we form an \emph{expectation score} $S$. For a binary question, $S$ is the probability assigned to ``yes.'' For an ordered categorical question, we index responses from $0$ to $K_q-1$ and set $S=\sum_k k p_k$, with the omitted reference response assigned index zero.\footnote{In the running margin example, the permitted answers range from strong margin pressure to strong margin tailwind, so the increasing index preserves the economic ordering, and a higher $S$ indicates a more favorable outlook.} We then compute the daily cross-sectional Spearman rank correlation between $S$ and the next-day return and take the sign of its trailing seven-year mean as the estimated sign.

We compare this estimated sign with the ex ante sign. The two signs agree on every evaluation day for 40 of the 41 signed questions. For the remaining question, they disagree on 5.3 percent of evaluation days. Internet Appendix Table~\ref{tab:expected_sign_questions} reports the agreement rate for each signed question. Furthermore, we construct sign-constrained portfolios following \citet{campbell2008predicting}.\footnote{For question $q$, let $r_{q,t}^{\mathrm{raw}}$ denote the top-minus-bottom quintile return based on the question-specific OLS-predicted return, $s_q\in\{-1,0,+1\}$ the assigned sign, and $\hat{\sigma}_{q,t}=\mathrm{sign}\!\big(\overline{\rho}_{q,t}^{\,7\mathrm{y}}\big)$ the sign of the trailing seven-year mean daily Spearman correlation between the expectation score and the next-day return, calculated on $[t-7\mathrm{y},t)$. We set $r_{q,t}^{\mathrm{sc}}=r_{q,t}^{\mathrm{raw}}$ when $s_q=0$ or $s_q\hat{\sigma}_{q,t}>0$, and set it to zero otherwise.} The constraint permits the univariate position only when the trailing correlation agrees with the ex ante sign. Because the signs almost always agree, unconstrained and sign-constrained portfolio returns are nearly identical. Internet Appendix Figure~\ref{fig:question_factors_signed} plots the sign-constrained cumulative returns. These results show that the model responses generally relate to returns in the direction implied by the questions.

\subsubsection{Comparison with Characteristic Factors\label{sec:jkp_comparison}}

\begin{figure}[!htbp]
\begin{center}
\caption{Sharpe Ratio Distribution: News-Based Signals and JKP Factors\label{fig:module_jkp_sr_distribution}}
\begin{subfigure}{0.49\textwidth}
\centering
\includegraphics[width=\textwidth]{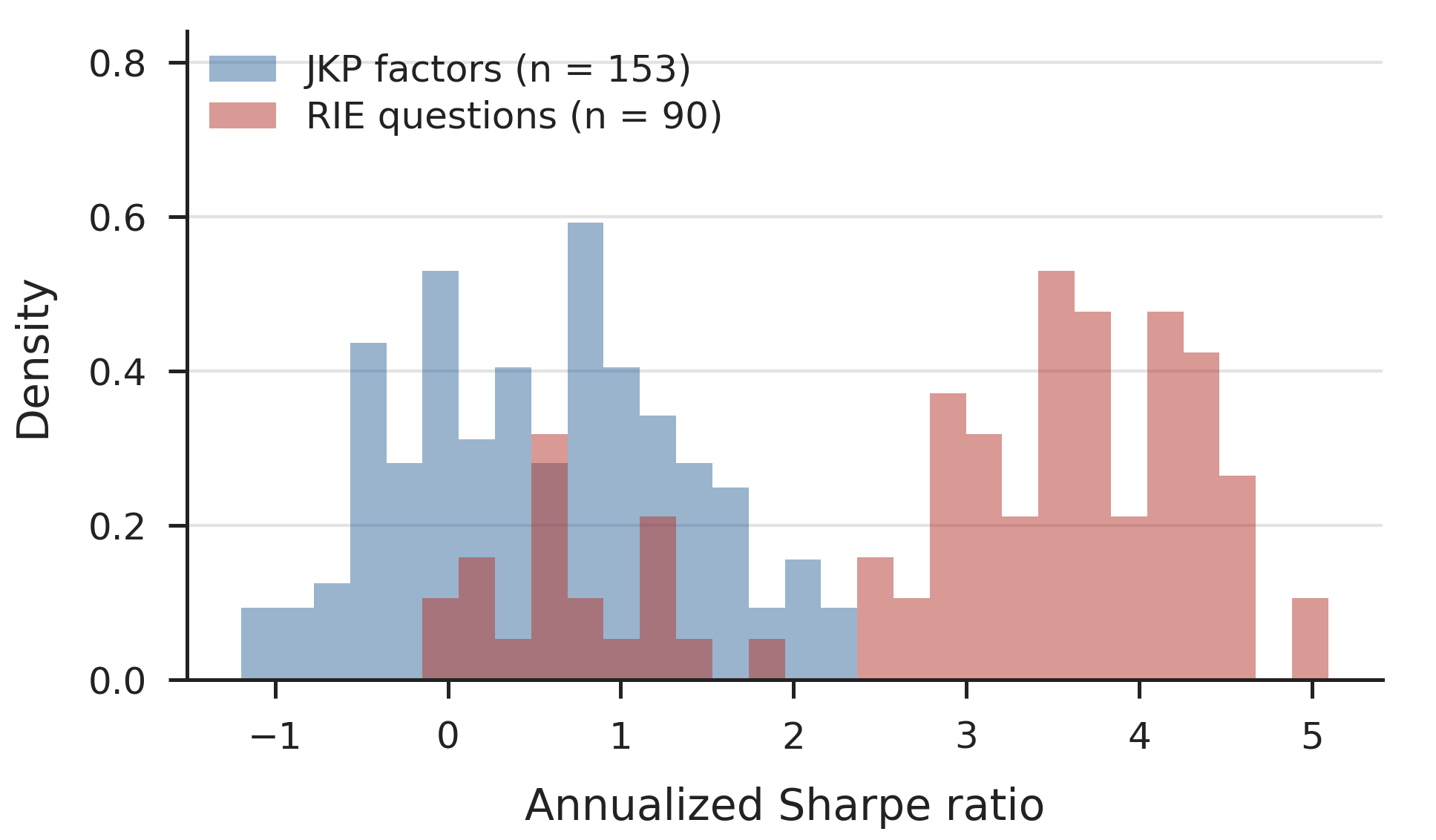}
\subcaption{By question, equal-weighted}
\end{subfigure}\hfill
\begin{subfigure}{0.49\textwidth}
\centering
\includegraphics[width=\textwidth]{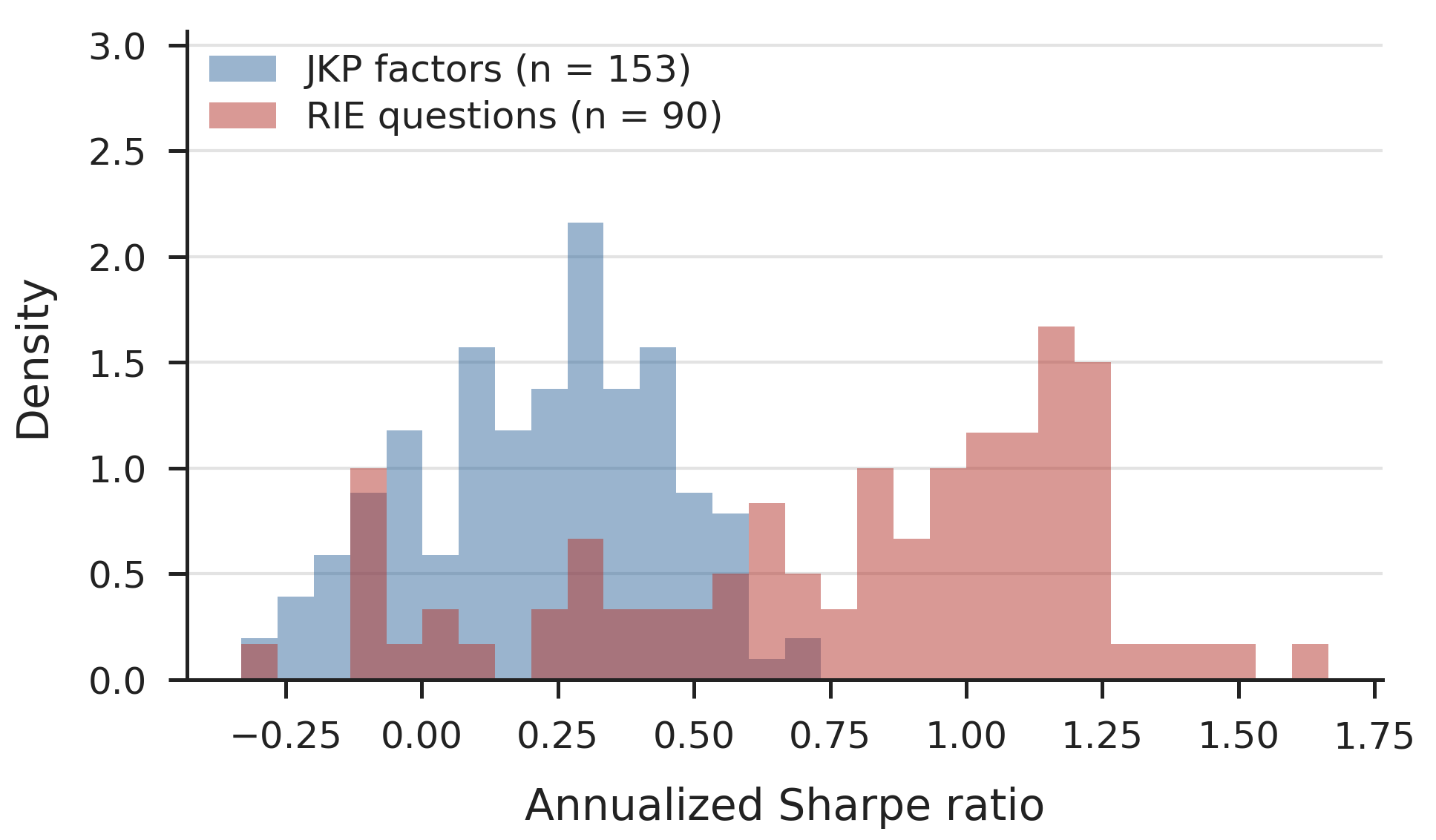}
\subcaption{By question, value-weighted}
\end{subfigure}

\medskip

\begin{subfigure}{0.49\textwidth}
\centering
\includegraphics[width=\textwidth]{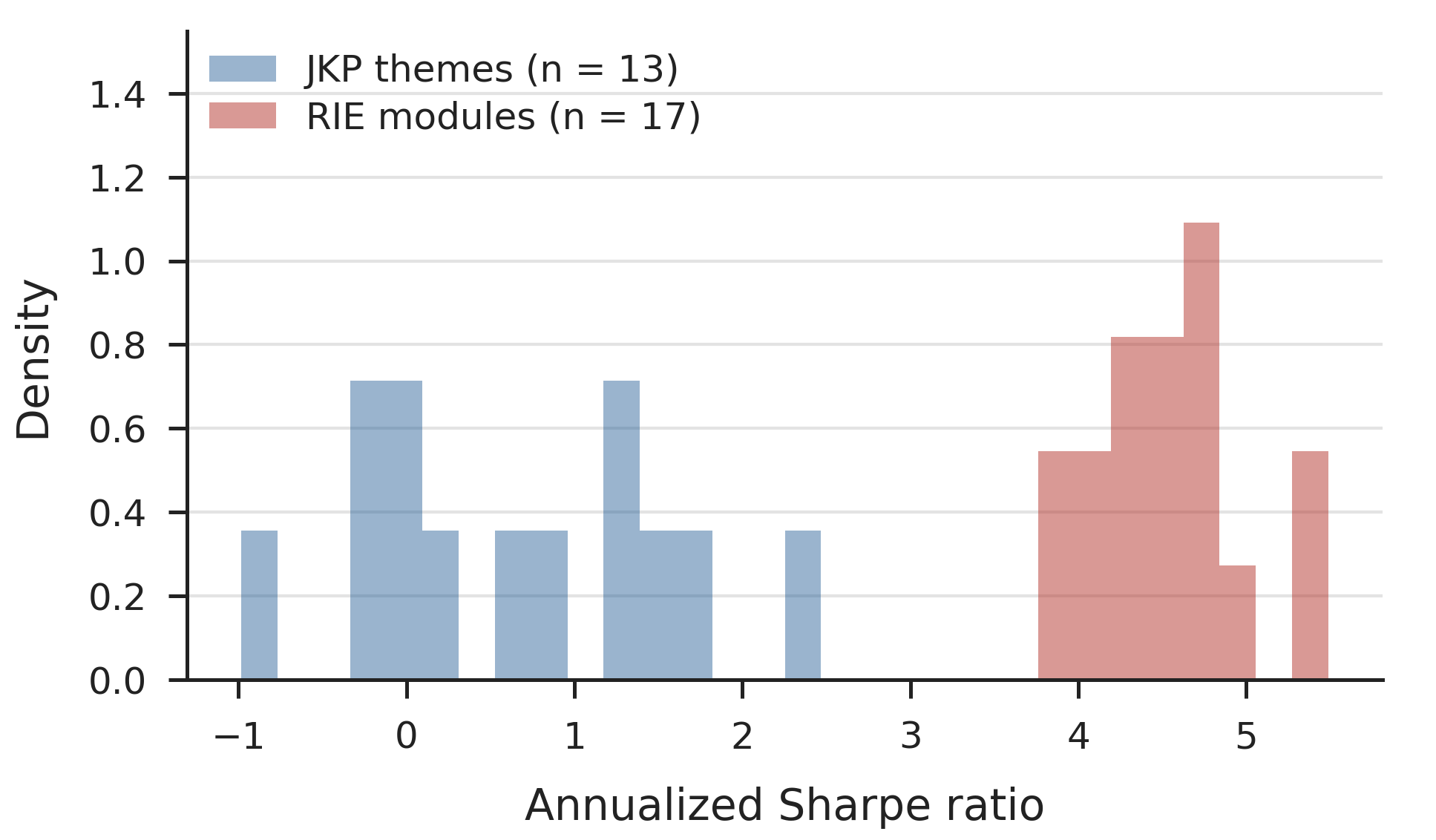}
\subcaption{By module, equal-weighted}
\end{subfigure}\hfill
\begin{subfigure}{0.49\textwidth}
\centering
\includegraphics[width=\textwidth]{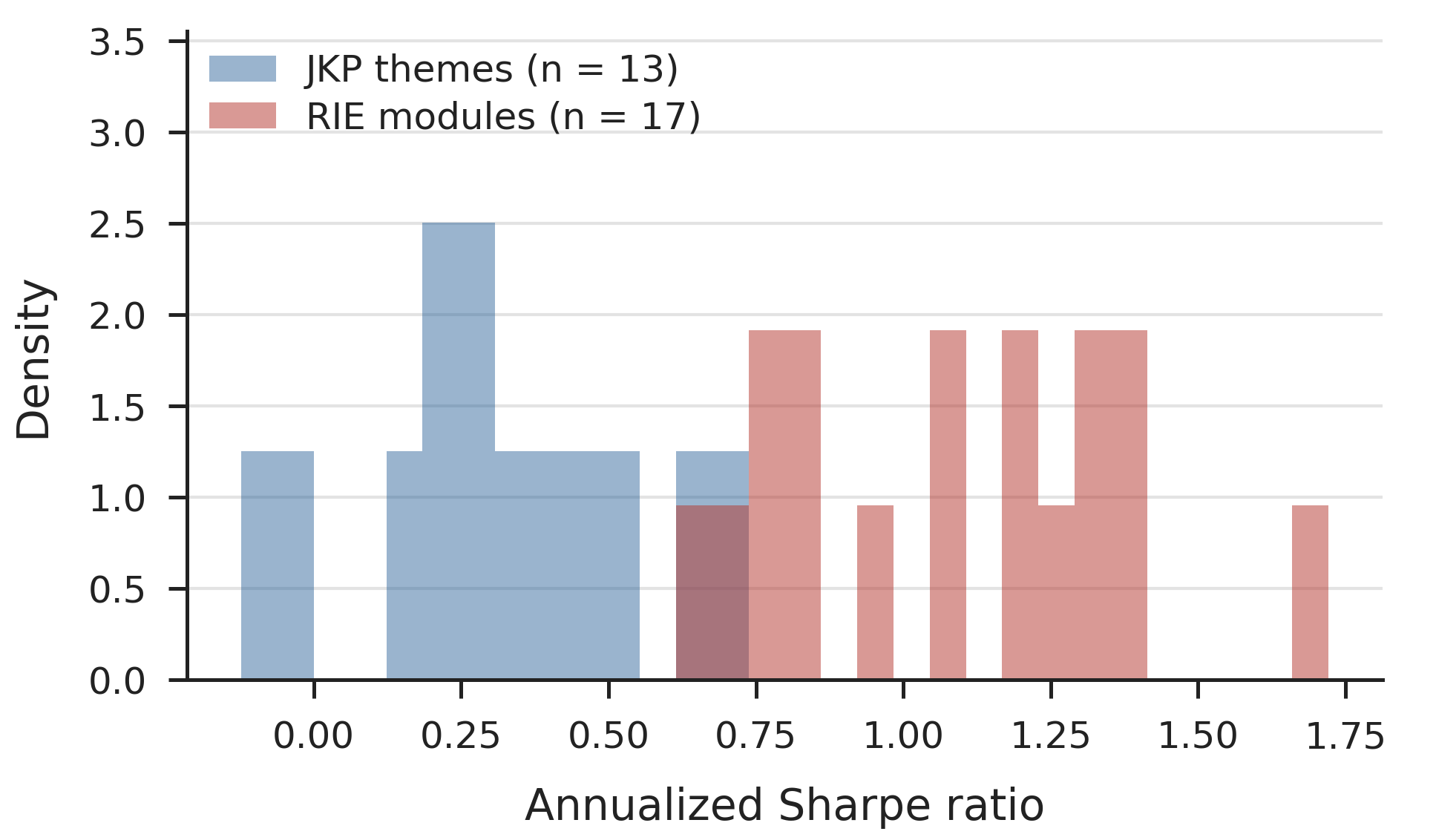}
\subcaption{By module, value-weighted}
\end{subfigure}
\end{center}
\footnotesize{Note: This figure compares the distribution of Sharpe ratios for news-based portfolios constructed from RIE with the distribution of Sharpe ratios for JKP factors. The top row compares individual question-level signals with JKP factors and the bottom row compares module-level signals with JKP themes. The left panels are equal-weighted and the right panels are value-weighted. Because the daily JKP factors are available only through December 31, 2025, both the news-based and JKP portfolios in this comparison end on that date.}
\end{figure}

We compare the news-based portfolios with the characteristic-sorted portfolios compiled by \citet{JKP}. Both approaches sort stocks cross-sectionally: the characteristic portfolios sort on firm attributes, and the RIE portfolios sort on signals from recent firm-specific news. The JKP library is organized hierarchically, grouping individual characteristic portfolios into economic themes, which mirrors the organization of RIE questions into modules. This parallel structure enables a natural comparison at both levels, between RIE questions and individual JKP portfolios and between RIE modules and JKP themes. Figure~\ref{fig:module_jkp_sr_distribution} compares the Sharpe-ratio distributions under equal and value weighting. At both levels of aggregation, the distribution for news-based portfolios lies to the right of the JKP distribution.

\FloatBarrier

\subsection{OSE: Flexible Economic Embeddings\label{sec:cross_model}}

We further compare the flexible OSE and structured RIE implementations with each other and with the word-based benchmarks. Each representation enters a ridge regression whose penalty is tuned on its own rolling validation sample, as described in Section~\ref{sec:return_prediction}. All representations share the annual reestimation schedule, the 2004--2026 out-of-sample period, and the portfolio construction of Section~\ref{sec:portform}. We compare out-of-sample forecast accuracy and portfolio performance across all representations. We also test whether news-based signals contain information beyond short-term reversal and examine how predictability changes as portfolio formation is delayed to assess the speed of information incorporation.

\subsubsection{Predictive Accuracy and Portfolio Performance\label{sec:cross_model_performance}}

In Table~\ref{tab:off_the_shelf_ret_pred_corr} we evaluate the out-of-sample return prediction performance of each representation using cross-sectional correlations between model-based return predictions formed on day $t$ and realized returns on day $t+1$. We report the time-series average of daily cross-sectional correlations as well as the pooled stock-day correlations. We further present average cross-sectional correlations for the subset of stocks with market capitalization above the NYSE median, for the subsets of stocks in the top and bottom forecast quintiles, and separately for each calendar year.

All models except Word2vec and LMMD exhibit consistently positive predictive correlations over the sample. The contextual representations dominate traditional word-based methods, with ChatGPT and RIE standing out by achieving average out-of-sample correlations exceeding 2.9 percent, thereby outperforming all other specifications. LLaMA3, the representative OSE in the remainder of the paper, is close behind at 2.86 percent. Correlations are uniformly lower for the subset of large-cap stocks. Because the portfolios trade only the extreme quintiles, we also report correlations within the top and bottom forecast quintiles.

\begin{table}[!htbp]
\begin{center}
\caption{Out-of-Sample Return Prediction Performance\label{tab:off_the_shelf_ret_pred_corr}}
\scriptsize
\setlength{\tabcolsep}{4pt}
\begin{tabular*}{\textwidth}{@{\extracolsep{\fill}} l *{10}{c}}
\toprule
 & RIE & ChatGPT & LLaMA3 & LLaMA2 & LLaMA & RoBERTa & BERT & Word2vec & SESTM & LMMD \\
\midrule
Mean             & 2.92 & 3.10 & 2.86 & 2.88 & 2.72 & 2.40 & 2.10 & 1.90 & 1.97 & 1.15 \\
Pooled           & 2.60 & 2.81 & 2.75 & 2.71 & 2.67 & 2.28 & 2.13 & 1.86 & 1.76 & 0.79 \\
Over NYSE Median & 1.12 & 1.53 & 1.34 & 1.43 & 1.34 & 1.15 & 1.10 & 0.96 & 0.83 & 0.00 \\
Top quintile     & 2.16 & 1.47 & 1.42 & 1.38 & 1.39 & 1.11 & 0.57 & 0.29 & 0.58 & -0.35 \\
Bottom quintile  & 1.86 & 2.04 & 2.32 & 2.43 & 2.38 & 1.45 & 1.35 & 1.24 & 0.83 & 0.84 \\
\midrule
2004             & 2.26 & 1.70 & 1.27 & 1.19 & 1.47 & 1.75 & 1.42 & 1.35 & 1.41 & 0.50 \\
2005             & 3.12 & 2.11 & 1.44 & 1.85 & 1.89 & 1.81 & 1.17 & 1.36 & 0.88 & 0.83 \\
2006             & 2.32 & 0.73 & 0.47 & 0.56 & 0.69 & 0.27 & 0.35 & 0.53 & 0.23 & 1.06 \\
2007             & 2.65 & 2.64 & 2.69 & 2.62 & 1.29 & 0.89 & 0.74 & 1.02 & 0.72 & 0.85 \\
2008             & 2.52 & 2.20 & 2.15 & 2.05 & 1.84 & 1.99 & 1.49 & 1.53 & 1.11 & 0.58 \\
2009             & 2.24 & 2.69 & 2.20 & 2.26 & 2.08 & 1.59 & 1.60 & 1.94 & 1.40 & 1.07 \\
2010             & 3.06 & 2.33 & 1.68 & 1.48 & 1.31 & 1.16 & 1.65 & 1.82 & 2.48 & 1.33 \\
2011             & 2.69 & 2.78 & 0.91 & 0.87 & 0.74 & 0.80 & 0.78 & 0.59 & 1.61 & 1.21 \\
2012             & 3.63 & 3.25 & 2.77 & 2.81 & 2.73 & 2.45 & 1.88 & 1.79 & 1.03 & 0.87 \\
2013             & 3.65 & 3.64 & 3.03 & 3.34 & 3.13 & 2.80 & 2.00 & 2.05 & 1.98 & 1.89 \\
2014             & 2.43 & 2.27 & 2.85 & 2.62 & 2.53 & 2.37 & 2.03 & 2.25 & 2.45 & 0.92 \\
2015             & 2.76 & 3.18 & 2.72 & 2.68 & 2.61 & 2.30 & 1.90 & 2.00 & 1.83 & 1.25 \\
2016             & 2.41 & 3.02 & 2.40 & 2.71 & 2.66 & 2.26 & 2.35 & 2.35 & 2.27 & 1.12 \\
2017             & 2.72 & 4.10 & 3.78 & 4.10 & 3.83 & 3.01 & 2.75 & 2.72 & 2.79 & 1.80 \\
2018             & 2.60 & 3.80 & 3.25 & 3.31 & 3.24 & 2.81 & 2.51 & 1.99 & 2.24 & 0.71 \\
2019             & 3.98 & 4.76 & 4.82 & 4.66 & 4.11 & 4.44 & 3.62 & 2.70 & 2.36 & 1.24 \\
2020             & 4.30 & 4.38 & 4.68 & 5.06 & 4.84 & 4.17 & 3.88 & 3.44 & 4.27 & 2.86 \\
2021             & 3.63 & 5.17 & 4.68 & 4.83 & 4.51 & 3.56 & 3.61 & 3.20 & 3.29 & 2.16 \\
2022             & 4.08 & 3.80 & 3.87 & 3.71 & 3.73 & 3.64 & 2.80 & 2.48 & 2.06 & 1.21 \\
2023             & 2.94 & 3.25 & 3.65 & 3.36 & 3.37 & 2.52 & 2.32 & 2.00 & 1.66 & 0.33 \\
2024             & 2.51 & 3.21 & 3.48 & 3.69 & 3.46 & 2.79 & 2.52 & 1.62 & 2.47 & 1.21 \\
2025             & 1.87 & 3.23 & 3.80 & 3.53 & 3.52 & 3.17 & 2.78 & 1.68 & 2.72 & 0.67 \\
2026             & 2.07 & 3.79 & 4.29 & 3.10 & 3.30 & 3.31 & 1.82 & -0.49 & 1.93 & -0.03 \\
\bottomrule
\end{tabular*}
\end{center}
\footnotesize{Note: The table reports the time-series mean of daily cross-sectional correlations (in percent) between predicted and realized daily returns across models. We also report pooled correlations across all stock-days, subsample results for large-cap stocks and for the top and bottom forecast quintiles, and year-by-year averages.}
\end{table}
\FloatBarrier

In Table~\ref{tab:dm_test} we conduct pairwise comparisons of representations to assess differences in out-of-sample predictive accuracy using the \citet{Diebold1995} test with mean squared forecast errors. A positive test statistic indicates that the column model outperforms the row model. Bold values denote significance at the 5 percent level for a one-sided test. Because Table~\ref{tab:dm_test} involves multiple comparisons, we also evaluate statistical significance using a conservative Bonferroni correction as in \citet{gu2020empirical}. For each model, the correction covers its nine pairwise comparisons, giving a one-sided critical value of 2.54 at the 5 percent level. Tests that exceed this stricter threshold are marked with an asterisk.

Every representation outperforms the word-frequency benchmark LMMD after the Bonferroni adjustment. Each LLaMA model improves on SESTM, Word2vec, and BERT at the adjusted threshold. All three also improve on RoBERTa in individual one-sided tests, although only LLaMA3 clears the adjusted threshold. Within the LLaMA family, however, performance differences are modest. Pairwise Diebold-Mariano statistics among LLaMA, LLaMA2, and LLaMA3 are small and statistically insignificant, suggesting diminishing marginal gains across generations. RIE's statistic against every alternative is positive, and after the Bonferroni adjustment it remains significantly more accurate than every representation except the three LLaMA models. RIE thus attains forecast accuracy comparable to the LLaMA models using economically labeled coordinates.

\begin{table}[!htbp]
\begin{center}
\fontsize{9}{11}\selectfont
\caption{Diebold-Mariano Tests of Out-of-Sample Predictive Accuracy\label{tab:dm_test}}
\setlength{\tabcolsep}{5.9pt}
\begin{tabular*}{\textwidth}{@{\extracolsep{\fill}}lccccccccc}
\toprule
{} &            SESTM &         Word2vec &        BERT &          RoBERTa &            LLaMA &           LLaMA2 &           LLaMA3 &          ChatGPT &  RIE \\
\midrule
LMMD            &  \textbf{3.698*} &  \textbf{3.679*} &  \textbf{3.691*} &  \textbf{3.704*} &  \textbf{3.725*} &  \textbf{3.733*} &  \textbf{3.736*} &  \textbf{3.727*} &  \textbf{3.168*} \\
SESTM           &                  &            0.066 &   \textbf{1.680} &   \textbf{1.828} &  \textbf{2.860*} &  \textbf{3.062*} &  \textbf{3.083*} &            1.485 &  \textbf{5.942*} \\
Word2vec        &                  &                  &   \textbf{1.660} &   \textbf{1.985} &  \textbf{2.971*} &  \textbf{3.040*} &  \textbf{3.019*} &            1.418 &  \textbf{5.797*} \\
BERT            &                  &                  &                  &            0.836 &  \textbf{2.556*} &  \textbf{2.828*} &  \textbf{3.028*} &            0.806 &  \textbf{5.155*} \\
RoBERTa         &                  &                  &                  &                  &   \textbf{2.456} &   \textbf{2.356} &  \textbf{2.898*} &            0.361 &  \textbf{4.540*} \\
LLaMA           &                  &                  &                  &                  &                  &            0.230 &            0.894 &           -1.555 &   \textbf{2.197} \\
LLaMA2          &                  &                  &                  &                  &                  &                  &            0.848 &           -2.072 &   \textbf{1.677} \\
LLaMA3          &                  &                  &                  &                  &                  &                  &                  &           -2.401 &            1.300 \\
ChatGPT         &                  &                  &                  &                  &                  &                  &                  &                  &  \textbf{2.943*} \\
RIE             &                  &                  &                  &                  &                  &                  &                  &                  &                  \\
\bottomrule
\end{tabular*}
\end{center}
\footnotesize{Note: The table uses pairwise Diebold--Mariano tests to compare squared forecast errors across all out-of-sample stock-days. A positive statistic favors the column model over the row model. Bold entries reject equal predictive accuracy at the 5\% level in an individual one-sided test. An asterisk indicates rejection at the 5\% level after a Bonferroni adjustment for the nine comparisons each model enters.}
\end{table}
\FloatBarrier

\begin{figure}[t!]
\begin{center}
\caption{Cumulative Returns of Forecast-Sorted Portfolios\label{fig:off_the_shelf_cumret}}
\begin{subfigure}{\textwidth}
\centering
\includegraphics[width=0.75\textwidth]{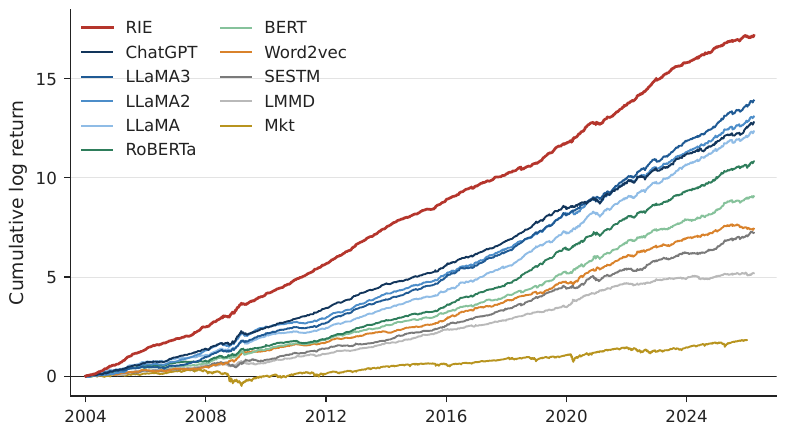}
\subcaption{Equal-weighted}
\end{subfigure}

\medskip

\begin{subfigure}{\textwidth}
\centering
\includegraphics[width=0.75\textwidth]{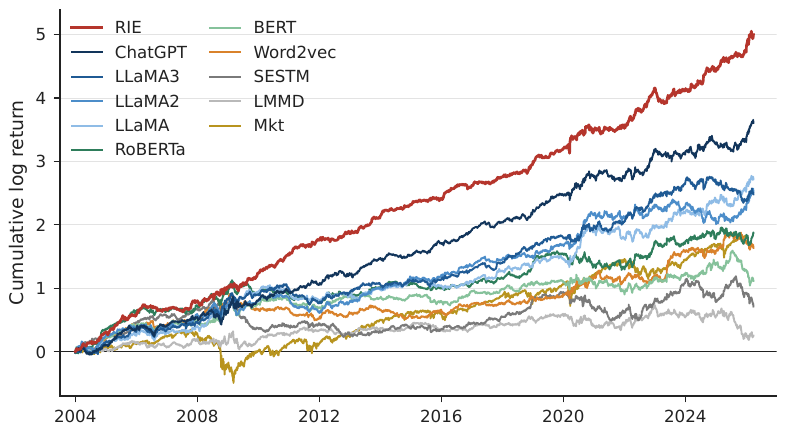}
\subcaption{Value-weighted}
\end{subfigure}
\end{center}
\footnotesize{Note: The figure reports cumulative log returns of U.S.\ long-short portfolios constructed from next-period return predictions using RIE, ChatGPT, LLaMA3, LLaMA2, LLaMA, RoBERTa, BERT, Word2vec, SESTM, and LMMD. Panel (a) reports equal-weighted portfolios, and panel (b) reports value-weighted portfolios. The line labeled ``Mkt'' is the cumulative return of the S\&P 500.}
\end{figure}

\begin{figure}[t!]
\begin{center}
\caption{Portfolio Performance of LLaMA3 Return Forecasts}
\label{fig:llama3_strategy_breakdown}
\includegraphics[width=0.8\textwidth]{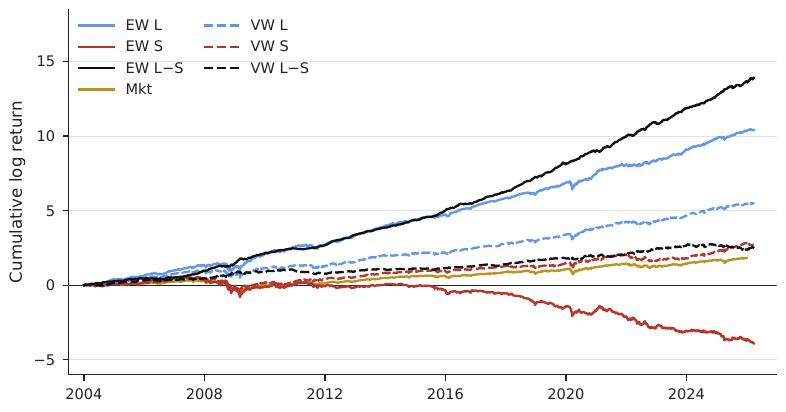}
\end{center}
\footnotesize{Note: The figure reports out-of-sample cumulative log returns of portfolios sorted on LLaMA3 expected-return forecasts. Black, blue, and red lines denote the long-short portfolio and its long and short legs, respectively. Solid and dashed lines denote equal- and value-weighted portfolios. The solid yellow line is the cumulative return of the S\&P 500. }
\end{figure}

Following the procedure in Section~\ref{sec:portform}, we translate forecast accuracy into economic terms by sorting stocks into quintiles on each representation's forecasts and forming long-short portfolios. Figure~\ref{fig:off_the_shelf_cumret} plots the cumulative out-of-sample returns of the long-short strategies for all representations. Panel (a) reports equal-weighted results. These strategies avoid major drawdowns, generate positive returns even during the financial crisis, and consistently outperform the market. The smoothness of the return paths reflects strong diversification benefits from trading a large cross section of stocks at equal weights, while the steep upward slope points to small-cap inefficiency and the representations' ability to forecast price movements from news text. Panel (b) reports value-weighted strategies, which are substantially more volatile. Because portfolio weights are concentrated in a small number of large-cap stocks, diversification is more limited and returns are driven by fewer positions, and several benchmarks end close to or below the market. Despite this increased volatility, RIE, ChatGPT, and the LLaMA family continue to outperform the market by a wide margin. Figure~\ref{fig:llama3_strategy_breakdown} further provides a closer look at a representative OSE strategy, LLaMA3, by decomposing cumulative returns into their long and short legs and comparing the equal-weighted and value-weighted implementations, paralleling Figure~\ref{fig:question_strategy_breakdown} for RIE.

\begin{table}[!htbp]
\begin{center}
\caption{Performance of Portfolios Sorted by Return Predictions}
\label{tab:off_the_shelf_portfolio}
\fontsize{9}{11}\selectfont
\begin{tabular*}{\textwidth}{@{\extracolsep{\fill}}lcccccccccccccccc}
\toprule
&&\multicolumn{7}{c}{RIE}&&\multicolumn{7}{c}{ChatGPT}\\
\cmidrule(lr){3-9} \cmidrule(lr){11-17}
{} &  & \multicolumn{3}{c}{EW} &  & \multicolumn{3}{c}{VW} &  & \multicolumn{3}{c}{EW} &  & \multicolumn{3}{c}{VW} \\
\cmidrule(lr){3-5}  \cmidrule(lr){7-9} \cmidrule(lr){11-13}  \cmidrule(lr){15-17}
{} &  &            Long & Short &  L-S &  &            Long & Short &  L-S &  &    Long & Short &  L-S &  &    Long & Short &  L-S \\
\midrule
Ret &      &            0.57 & -0.21 & 0.78 &      &            0.29 &  0.06 & 0.23 &      &    0.44 & -0.15 & 0.59 &      &    0.26 &  0.09 & 0.17 \\
Std &      &            0.22 &  0.24 & 0.13 &      &            0.20 &  0.22 & 0.14 &      &    0.22 &  0.26 & 0.15 &      &    0.20 &  0.22 & 0.15 \\
SR  &      &            2.56 & -0.87 & 5.98 &      &            1.45 &  0.28 & 1.72 &      &    2.02 & -0.59 & 3.82 &      &    1.29 &  0.40 & 1.16 \\[1ex]
&&\multicolumn{7}{c}{LLaMA3}&&\multicolumn{7}{c}{LLaMA2}\\
\cmidrule(lr){3-9} \cmidrule(lr){11-17}
{} &  & \multicolumn{3}{c}{EW} &  & \multicolumn{3}{c}{VW} &  & \multicolumn{3}{c}{EW} &  & \multicolumn{3}{c}{VW} \\
\cmidrule(lr){3-5}  \cmidrule(lr){7-9} \cmidrule(lr){11-13}  \cmidrule(lr){15-17}
{} &  &   Long & Short &  L-S &  &   Long & Short &  L-S &  &   Long & Short &  L-S &  &   Long & Short &  L-S \\
\midrule
Ret &      &   0.48 & -0.16 & 0.64 &      &   0.25 &  0.13 & 0.12 &      &   0.45 & -0.15 & 0.60 &      &   0.27 &  0.14 & 0.12 \\
Std &      &   0.22 &  0.25 & 0.14 &      &   0.21 &  0.21 & 0.14 &      &   0.22 &  0.26 & 0.15 &      &   0.21 &  0.21 & 0.14 \\
SR  &      &   2.15 & -0.64 & 4.47 &      &   1.22 &  0.60 & 0.85 &      &   2.07 & -0.57 & 4.01 &      &   1.28 &  0.67 & 0.86 \\[1ex]
&&\multicolumn{7}{c}{LLaMA}&&\multicolumn{7}{c}{RoBERTa}\\
\cmidrule(lr){3-9} \cmidrule(lr){11-17}
{} &  & \multicolumn{3}{c}{EW} &  & \multicolumn{3}{c}{VW} &  & \multicolumn{3}{c}{EW} &  & \multicolumn{3}{c}{VW} \\
\cmidrule(lr){3-5}  \cmidrule(lr){7-9} \cmidrule(lr){11-13}  \cmidrule(lr){15-17}
{} &  &  Long & Short &  L-S &  &  Long & Short &  L-S &  &    Long & Short &  L-S &  &    Long & Short &  L-S \\
\midrule
Ret &      &  0.43 & -0.14 & 0.57 &      &  0.25 &  0.12 & 0.13 &      &    0.41 & -0.09 & 0.50 &      &    0.24 &  0.15 & 0.09 \\
Std &      &  0.22 &  0.26 & 0.15 &      &  0.21 &  0.21 & 0.14 &      &    0.22 &  0.25 & 0.14 &      &    0.20 &  0.22 & 0.14 \\
SR  &      &  1.97 & -0.54 & 3.87 &      &  1.21 &  0.54 & 0.92 &      &    1.84 & -0.37 & 3.55 &      &    1.23 &  0.65 & 0.68 \\[1ex]
&&\multicolumn{7}{c}{BERT}&&\multicolumn{7}{c}{Word2vec}\\
\cmidrule(lr){3-9} \cmidrule(lr){11-17}
{} &  & \multicolumn{3}{c}{EW} &  & \multicolumn{3}{c}{VW} &  & \multicolumn{3}{c}{EW} &  & \multicolumn{3}{c}{VW} \\
\cmidrule(lr){3-5}  \cmidrule(lr){7-9} \cmidrule(lr){11-13}  \cmidrule(lr){15-17}
{} &  &      Long & Short &  L-S &  &      Long & Short &  L-S &  &     Long & Short &  L-S &  &     Long & Short &  L-S \\
\midrule
Ret &      &      0.37 & -0.05 & 0.42 &      &      0.21 &  0.14 & 0.07 &      &     0.33 & -0.01 & 0.34 &      &     0.25 &  0.17 & 0.08 \\
Std &      &      0.22 &  0.25 & 0.14 &      &      0.20 &  0.22 & 0.14 &      &     0.22 &  0.25 & 0.13 &      &     0.21 &  0.21 & 0.14 \\
SR  &      &      1.67 & -0.21 & 3.02 &      &      1.03 &  0.65 & 0.49 &      &     1.49 & -0.05 & 2.58 &      &     1.21 &  0.79 & 0.60 \\[1ex]
&&\multicolumn{7}{c}{SESTM}&&\multicolumn{7}{c}{LMMD}\\
\cmidrule(lr){3-9} \cmidrule(lr){11-17}
{} &  & \multicolumn{3}{c}{EW} &  & \multicolumn{3}{c}{VW} &  & \multicolumn{3}{c}{EW} &  & \multicolumn{3}{c}{VW} \\
\cmidrule(lr){3-5}  \cmidrule(lr){7-9} \cmidrule(lr){11-13}  \cmidrule(lr){15-17}
{} &  &  Long & Short &  L-S &  &  Long & Short &  L-S &  & Long & Short &  L-S &  & Long & Short &  L-S \\
\midrule
Ret &      &  0.29 & -0.04 & 0.33 &      &  0.20 &  0.16 & 0.04 &      & 0.26 &  0.02 & 0.24 &      & 0.17 &  0.15 & 0.02 \\
Std &      &  0.22 &  0.25 & 0.13 &      &  0.20 &  0.23 & 0.14 &      & 0.22 &  0.25 & 0.11 &      & 0.19 &  0.23 & 0.13 \\
SR  &      &  1.35 & -0.17 & 2.50 &      &  1.02 &  0.68 & 0.30 &      & 1.18 &  0.06 & 2.09 &      & 0.90 &  0.67 & 0.15 \\[1ex]
\bottomrule
\end{tabular*}
\end{center}
\footnotesize{Note: The table reports equal- and value-weighted quintile portfolio performance, including long-short portfolios and their long and short legs, for RIE, ChatGPT, LLaMA3, LLaMA2, LLaMA, RoBERTa, BERT, Word2vec, SESTM, and LMMD. Ret and Std are annualized mean returns and standard deviations in decimal units; SR is the annualized Sharpe ratio. Short-leg returns are reported before multiplying by minus one, so negative values correspond to profitable short positions.}
\end{table}

Table~\ref{tab:off_the_shelf_portfolio} reports a formal analysis of average trading strategy performance for each representation. Among all methods, RIE stands out with the highest equal-weighted annualized Sharpe ratio of 5.98. Three LLaMA variants follow with Sharpe ratios of 4.47, 4.01, and 3.87, and ChatGPT remains in a similar range at 3.82. RoBERTa and BERT come next, yielding Sharpe ratios of 3.55 and 3.02. By contrast, the word-based approaches show noticeably weaker results: Word2vec reaches 2.58, SESTM attains 2.50, and LMMD 2.09. Value-weighted portfolio performance is uniformly lower, reflecting the heavier weight placed on large-cap stocks, which are generally more informationally efficient. Nonetheless, the relative ranking remains broadly similar, and RIE again delivers the strongest performance, with a value-weighted Sharpe ratio of 1.72, ahead of every OSE, whose estimates range from 0.49 to 1.16.

Taken together, these results indicate that news articles are substantially stronger predictors of future returns for small stocks. This pattern is consistent with two economic mechanisms. First, small stocks receive less investor attention, so news, whether released overnight or during the previous trading day, may be incorporated less fully or less precisely into prices by the next market open. Second, the underlying fundamentals of small stocks are more uncertain and less transparent, making information more costly to interpret and aggregate into prices. Both mechanisms slow the incorporation of news into small-stock prices.

Decomposing performance by trade direction shows that both the long and short sides of the equal-weighted strategies are profitable, except for LMMD, although the long side typically contributes more to overall returns. For example, with LLaMA3 the equal-weighted long-side Sharpe ratio is 2.15 compared to 0.64 for the short side, and the value-weighted long-side Sharpe ratio is 1.22 compared to $-0.60$ for the short side. This can be partially attributed to the long side naturally capturing the market equity risk premium, while the short side bears the cost of it. Additionally, it is possible that investors face constraints on short sales, preventing negative news from being fully reflected in prices over short time horizons.

\FloatBarrier
\subsubsection{Complementarity between Flexible and Structured Economic Embeddings\label{sec:complementary}}

OSE and RIE impose economic structure at different stages. Representations that read the hidden state without economic structure should converge on a common reading of the news, whereas RIE, which restricts itself to prespecified economic questions, should diverge from them. We therefore test whether the two implementations are redundant, in which case their portfolio returns would be highly correlated and one would span the other.

\begin{figure}[t!]
\begin{center}
\caption{Correlations among Forecast-Sorted Portfolio Returns\label{fig:portfolio_correlation}}
\includegraphics[width=0.7\textwidth]{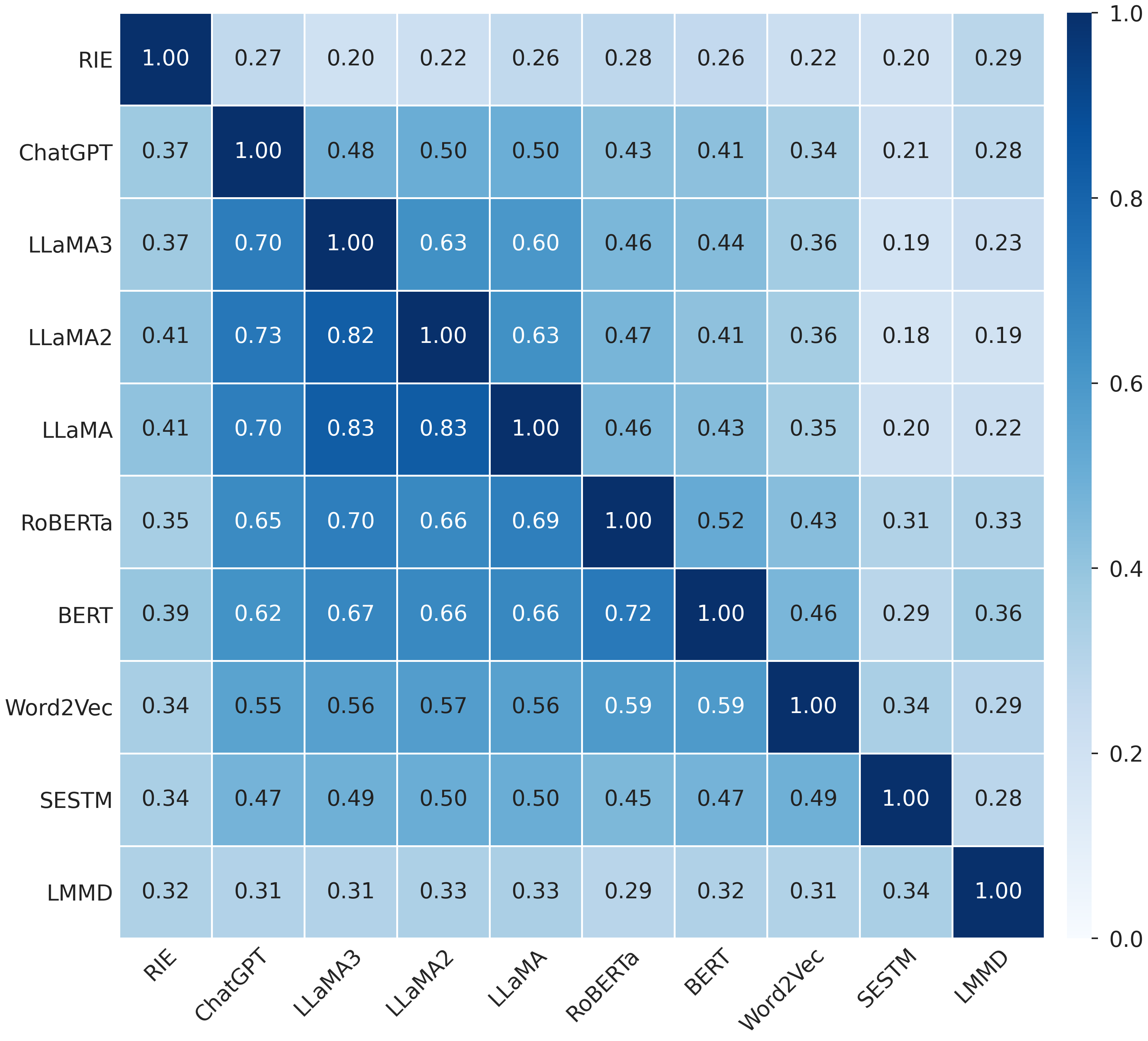}
\end{center}
\footnotesize{Note: The figure reports correlations among daily forecast-sorted portfolio returns for RIE, ChatGPT, LLaMA3, LLaMA2, LLaMA, RoBERTa, BERT, Word2vec, SESTM, and LMMD. Equal-weighted portfolio correlations appear in the lower triangle; value-weighted portfolio correlations appear in the upper triangle. These are baseline open-to-open returns over January 2004--March 2026.}
\end{figure}

Figure~\ref{fig:portfolio_correlation} reports a heatmap of pairwise correlations in daily portfolio returns. Correlations among the contextual OSE portfolios are consistently high, suggesting that these models converge on similar economic interpretations of news. Both the OSE and RIE portfolios, however, exhibit substantially lower correlations with the word-based portfolios. This pattern is consistent with fundamental differences in how the two model classes process textual information. The relatively low correlations among the word-based portfolios themselves further indicate that these methods extract heterogeneous and weakly related signals from the same news corpus.

Simple examples help illustrate the mechanism. In an article stating that ``concerns have been raised'' about IAG's post-Brexit ownership structure, word-based models can misclassify the news as positive because ``raise'' often carries positive sentiment in isolation, while contextual models infer the negative implication from the phrase-level context. A complementary case arises when negative words appear within positive constructions. For instance, an article discussing revenue improvements at INTC notes that ``INTC is set to erase all 2018 losses.'' Word-based models misinterpret this statement as negative due to the token ``losses,'' while contextual models recognize that it describes an improvement in firm performance. Together, these examples highlight that the ability to process contextual information helps rationalize both the superior performance of the contextual strategies and their closer alignment in portfolio returns. We provide additional details on these examples, together with double sorts on contextual and word-based forecasts in Internet Appendix~\ref{app:contextual_examples}.

The RIE portfolio displays a different pattern. Although RIE is itself constructed with a contextual model, its correlations with the OSE portfolios, like those with the word-based portfolios, are uniformly low, between 0.32 and 0.41 under equal weighting and below 0.30 under value weighting, among the lowest in the matrix. This low correlation suggests that the structured representation captures a distinct component of news content.

\FloatBarrier

To test whether this distinct component carries incremental return information, we estimate spanning regressions in both directions. We regress the daily RIE long-short return on the long-short return of each other representation, one at a time and jointly, using the baseline open-to-open returns, and interpret the intercept as the component of RIE's return that the benchmark signals do not span.

Tables~\ref{tab:rie_spanning} and~\ref{tab:rie_spanning_vw} report the equal- and value-weighted results. In the individual regressions, the RIE return loads positively and significantly on each benchmark return, yet the intercept remains large and significant at the 1 percent level in every column. When all nine benchmark returns are included jointly, the alpha remains 0.212 percent per day, significant at the 1 percent level. The value-weighted results tell the same story on a smaller scale, with a joint alpha of 0.075 percent per day, again significant at the 1 percent level, so the value-weighted RIE return is also unspanned. RIE's predictive content is therefore not subsumed by the flexible representations.

\begin{table}[!htbp]
\begin{center}
\caption{Spanning Regressions of the RIE Long-Short Return (Equal-Weighted)\label{tab:rie_spanning}}
\scriptsize
\setlength{\tabcolsep}{3pt}
\begin{tabular*}{\textwidth}{@{\extracolsep{\fill}}l*{10}{c}}
\toprule
Alpha (\%) & 0.237*** & 0.225*** & 0.225*** & 0.229*** & 0.247*** & 0.249*** & 0.265*** & 0.267*** & 0.276*** & 0.212*** \\
           & (0.013)  & (0.012)  & (0.013)  & (0.012)  & (0.012)  & (0.013)  & (0.012)  & (0.013)  & (0.012)  & (0.012)  \\
ChatGPT    & 0.318*** &          &          &          &          &          &          &          &          & 0.050    \\
           & (0.027)  &          &          &          &          &          &          &          &          & (0.040)  \\
LLaMA3     &          & 0.339*** &          &          &          &          &          &          &          & -0.071*  \\
           &          & (0.023)  &          &          &          &          &          &          &          & (0.038)  \\
LLaMA2     &          &          & 0.361*** &          &          &          &          &          &          & 0.127**  \\
           &          &          & (0.025)  &          &          &          &          &          &          & (0.063)  \\
LLaMA      &          &          &          & 0.363*** &          &          &          &          &          & 0.100**  \\
           &          &          &          & (0.023)  &          &          &          &          &          & (0.048)  \\
RoBERTa    &          &          &          &          & 0.324*** &          &          &          &          & -0.015   \\
           &          &          &          &          & (0.043)  &          &          &          &          & (0.067)  \\
BERT       &          &          &          &          &          & 0.369*** &          &          &          & 0.120*   \\
           &          &          &          &          &          & (0.036)  &          &          &          & (0.064)  \\
Word2vec   &          &          &          &          &          &          & 0.336*** &          &          & 0.049    \\
           &          &          &          &          &          &          & (0.027)  &          &          & (0.033)  \\
SESTM      &          &          &          &          &          &          &          & 0.329*** &          & 0.082**  \\
           &          &          &          &          &          &          &          & (0.032)  &          & (0.037)  \\
LMMD       &          &          &          &          &          &          &          &          & 0.369*** & 0.188*** \\
           &          &          &          &          &          &          &          &          & (0.039)  & (0.043)  \\
\midrule
$N$        & 5{,}595 & 5{,}595 & 5{,}595 & 5{,}595 & 5{,}595 & 5{,}595 & 5{,}595 & 5{,}595 & 5{,}595 & 5{,}595 \\
Adj.\ $R^2$ & 0.140 & 0.136 & 0.171 & 0.165 & 0.120 & 0.153 & 0.117 & 0.113 & 0.104 & 0.240 \\
\bottomrule
\multicolumn{11}{l}{\scriptsize Newey-West standard errors (10 lags) in parentheses}\\
\multicolumn{11}{l}{\scriptsize $^{*}$ $p<0.10$, $^{**}$ $p<0.05$, $^{***}$ $p<0.01$}\\
\end{tabular*}
\end{center}
\footnotesize{Note: This table reports spanning regressions of the equal-weighted RIE long-short return on returns to the other text representations. The dependent variable is the equal-weighted RIE long-short daily return in percent. The first six columns use flexible OSE portfolios (ChatGPT, LLaMA3, LLaMA2, LLaMA, RoBERTa, and BERT), the next three use word-based benchmarks (Word2vec, SESTM, and LMMD), and the final column includes all nine returns jointly. Alpha is the intercept in percent per day, and a positive and significant intercept rejects spanning of RIE by the included representation or representations.}
\end{table}

\begin{table}[!htbp]
\begin{center}
\caption{Spanning Regressions of the RIE Long-Short Return (Value-Weighted)\label{tab:rie_spanning_vw}}
\scriptsize
\setlength{\tabcolsep}{3pt}
\begin{tabular*}{\textwidth}{@{\extracolsep{\fill}}l*{10}{c}}
\toprule
Alpha (\%) & 0.076*** & 0.084*** & 0.083*** & 0.080*** & 0.083*** & 0.087*** & 0.086*** & 0.090*** & 0.091*** & 0.075*** \\
           & (0.011)  & (0.011)  & (0.011)  & (0.011)  & (0.011)  & (0.011)  & (0.011)  & (0.011)  & (0.011)  & (0.010)  \\
ChatGPT    & 0.242*** &          &          &          &          &          &          &          &          & 0.090*** \\
           & (0.028)  &          &          &          &          &          &          &          &          & (0.034)  \\
LLaMA3     &          & 0.190*** &          &          &          &          &          &          &          & -0.038   \\
           &          & (0.027)  &          &          &          &          &          &          &          & (0.050)  \\
LLaMA2     &          &          & 0.204*** &          &          &          &          &          &          & 0.007    \\
           &          &          & (0.029)  &          &          &          &          &          &          & (0.035)  \\
LLaMA      &          &          &          & 0.247*** &          &          &          &          &          & 0.104*** \\
           &          &          &          & (0.029)  &          &          &          &          &          & (0.040)  \\
RoBERTa    &          &          &          &          & 0.271*** &          &          &          &          & 0.081**  \\
           &          &          &          &          & (0.028)  &          &          &          &          & (0.039)  \\
BERT       &          &          &          &          &          & 0.261*** &          &          &          & 0.048    \\
           &          &          &          &          &          & (0.031)  &          &          &          & (0.039)  \\
Word2vec   &          &          &          &          &          &          & 0.221*** &          &          & 0.032    \\
           &          &          &          &          &          &          & (0.035)  &          &          & (0.037)  \\
SESTM      &          &          &          &          &          &          &          & 0.189*** &          & 0.059*   \\
           &          &          &          &          &          &          &          & (0.029)  &          & (0.030)  \\
LMMD       &          &          &          &          &          &          &          &          & 0.303*** & 0.181*** \\
           &          &          &          &          &          &          &          &          & (0.028)  & (0.030)  \\
\midrule
$N$        & 5{,}595 & 5{,}595 & 5{,}595 & 5{,}595 & 5{,}595 & 5{,}595 & 5{,}595 & 5{,}595 & 5{,}595 & 5{,}595 \\
Adj.\ $R^2$ & 0.070 & 0.040 & 0.046 & 0.068 & 0.076 & 0.068 & 0.050 & 0.039 & 0.083 & 0.152 \\
\bottomrule
\multicolumn{11}{l}{\scriptsize Newey-West standard errors (10 lags) in parentheses}\\
\multicolumn{11}{l}{\scriptsize $^{*}$ $p<0.10$, $^{**}$ $p<0.05$, $^{***}$ $p<0.01$}\\
\end{tabular*}
\end{center}
\footnotesize{Note: Same as Table~\ref{tab:rie_spanning}, but for value-weighted portfolios.}
\end{table}

We also reverse the spanning regressions. Tables~\ref{tab:reverse_spanning} and~\ref{tab:reverse_spanning_vw} regress the portfolio return of each other representation on the corresponding RIE return. The intercept is then the component of each representation's return that RIE does not span.
Under equal weighting, all six contextual OSE portfolios retain positive and significant alphas relative to RIE. Under value weighting, the alphas of ChatGPT and the three LLaMA portfolios remain significantly positive. Together with RIE's positive joint-spanning alpha under both weighting schemes in Tables~\ref{tab:rie_spanning} and~\ref{tab:rie_spanning_vw}, these results show that neither representation spans the other: the structured and flexible contextual representations capture overlapping but nonredundant components of return-predictive news.

\begin{table}[!htbp]
\begin{center}
\caption{Reverse Spanning Regressions across Text Representations (Equal-Weighted)\label{tab:reverse_spanning}}
\scriptsize
\setlength{\tabcolsep}{3pt}
\begin{tabular*}{\textwidth}{@{\extracolsep{\fill}}l*{9}{c}}
\toprule
 & ChatGPT & LLaMA3 & LLaMA2 & LLaMA & RoBERTa & BERT & Word2vec & SESTM & LMMD \\
\midrule
Alpha (\%)  & 0.097*** & 0.128*** & 0.092*** & 0.084*** & 0.082*** & 0.037** & 0.028* & 0.026* & 0.007 \\
            & (0.017) & (0.016) & (0.015) & (0.016) & (0.020) & (0.015) & (0.015) & (0.015) & (0.013) \\
RIE         & 0.441*** & 0.402*** & 0.474*** & 0.455*** & 0.373*** & 0.414*** & 0.349*** & 0.344*** & 0.283*** \\
            & (0.036) & (0.032) & (0.032) & (0.031) & (0.046) & (0.031) & (0.031) & (0.030) & (0.030) \\
\midrule
$N$         & 5{,}595 & 5{,}595 & 5{,}595 & 5{,}595 & 5{,}595 & 5{,}595 & 5{,}595 & 5{,}595 & 5{,}595 \\
Adj.\ $R^2$ & 0.140 & 0.136 & 0.171 & 0.165 & 0.120 & 0.153 & 0.117 & 0.113 & 0.104 \\
\bottomrule
\multicolumn{10}{l}{\scriptsize Newey-West standard errors (10 lags) in parentheses}\\
\multicolumn{10}{l}{\scriptsize $^{*}$ $p<0.10$, $^{**}$ $p<0.05$, $^{***}$ $p<0.01$}\\
\end{tabular*}
\end{center}
\footnotesize{Note: This table reports reverse spanning regressions of each text representation's equal-weighted long-short daily return, in percent, on the equal-weighted RIE long-short return. The first six columns are flexible OSE and the final three are word-based benchmarks. Alpha is the intercept in percent per day.}
\end{table}

\begin{table}[!htbp]
\begin{center}
\caption{Reverse Spanning Regressions across Text Representations (Value-Weighted)\label{tab:reverse_spanning_vw}}
\scriptsize
\setlength{\tabcolsep}{3pt}
\begin{tabular*}{\textwidth}{@{\extracolsep{\fill}}l*{9}{c}}
\toprule
 & ChatGPT & LLaMA3 & LLaMA2 & LLaMA & RoBERTa & BERT & Word2vec & SESTM & LMMD \\
\midrule
Alpha (\%)  & 0.042*** & 0.029** & 0.028** & 0.027** & 0.011 & -0.001 & 0.012 & -0.003 & -0.018* \\
            & (0.012) & (0.011) & (0.012) & (0.012) & (0.012) & (0.011) & (0.011) & (0.013) & (0.010) \\
RIE         & 0.291*** & 0.210*** & 0.227*** & 0.278*** & 0.280*** & 0.260*** & 0.226*** & 0.210*** & 0.274*** \\
            & (0.031) & (0.030) & (0.031) & (0.031) & (0.032) & (0.029) & (0.034) & (0.036) & (0.030) \\
\midrule
$N$         & 5{,}595 & 5{,}595 & 5{,}595 & 5{,}595 & 5{,}595 & 5{,}595 & 5{,}595 & 5{,}595 & 5{,}595 \\
Adj.\ $R^2$ & 0.070 & 0.040 & 0.046 & 0.068 & 0.076 & 0.068 & 0.050 & 0.039 & 0.083 \\
\bottomrule
\multicolumn{10}{l}{\scriptsize Newey-West standard errors (10 lags) in parentheses}\\
\multicolumn{10}{l}{\scriptsize $^{*}$ $p<0.10$, $^{**}$ $p<0.05$, $^{***}$ $p<0.01$}\\
\end{tabular*}
\end{center}
\footnotesize{Note: Same as Table~\ref{tab:reverse_spanning}, but for value-weighted portfolios.}
\end{table}

\FloatBarrier

\subsubsection{Speed of Information Incorporation\label{sec:news_momentum}}
Having established that structured and flexible embeddings recover distinct return-predictive information from the same articles, we now study how such information is incorporated into prices at short horizons in the cross section. A robust empirical regularity in this setting is short-term reversal, whereby stocks with high recent returns subsequently underperform, and stocks with low recent returns subsequently outperform, over horizons of days to weeks. A large literature attributes this pattern to temporary price pressure and liquidity provision, rather than to the incorporation of fundamental information \citep[e.g.,][]{jegadeesh1990,lehmann1990,campbell1993}. In these models, non-informational order flow induces transitory price movements that subsequently revert as liquidity providers unwind inventories. Under this benchmark, return continuation is not expected at short horizons when trading is dominated by liquidity demand rather than information.

We begin by examining whether this benchmark holds uniformly in the presence of firm-specific news. Table~\ref{tab:news_momentum} reports the performance of long-short portfolios sorted on past five-day cumulative returns, constructed both over the full stock universe and over the subsample of stocks associated with recent news coverage.
Consistent with prior evidence, short-term reversal is pronounced in the full universe, with negative long-short returns and Sharpe ratios of $-1.54$ for equal-weighted portfolios and $-0.94$ for value-weighted portfolios. When attention is restricted to stocks with news, the average equal-weighted reversal spread is nearly unchanged and the Sharpe ratios weaken to $-1.16$ and $-0.46$ in the equal- and value-weighted cases due to the rise of volatility. Short-term reversal therefore persists among stocks with recent news. Conditioning on news coverage alone does not eliminate short-term reversal.

\begin{table}[!htbp]
\begin{center}
\caption{Short-Term Reversal in the Cross-Section of Stock Returns\label{tab:news_momentum}}
\fontsize{9}{11}\selectfont
\begin{tabular*}{\textwidth}{@{\extracolsep{\fill}}lcccccccccccccccc}
\toprule
&&\multicolumn{7}{c}{Entire Market}&&\multicolumn{7}{c}{Stocks with News}\\
\cmidrule(lr){3-9} \cmidrule(lr){11-17}
{} & & \multicolumn{3}{c}{EW} & & \multicolumn{3}{c}{VW} & & \multicolumn{3}{c}{EW} & & \multicolumn{3}{c}{VW} \\
\cmidrule(lr){3-5} \cmidrule(lr){7-9} \cmidrule(lr){11-13} \cmidrule(lr){15-17}
{} & & Long & Short & L-S & & Long & Short & L-S & & Long & Short & L-S & & Long & Short & L-S \\
\midrule
Ret &      &          -0.27 & -0.01 & -0.26 &      &          -0.29 & -0.10 & -0.19 &      &            -0.31 & -0.04 & -0.27 &      &            -0.27 & -0.14 & -0.13 \\
Std &      &           0.25 &  0.19 &  0.17 &      &           0.28 &  0.21 &  0.20 &      &             0.31 &  0.25 &  0.23 &      &             0.32 &  0.25 &  0.29 \\
SR  &      &          -1.06 & -0.03 & -1.54 &      &          -1.06 & -0.49 & -0.94 &      &            -0.99 & -0.16 & -1.16 &      &            -0.83 & -0.54 & -0.46 \\
\bottomrule
\end{tabular*}
\end{center}
\footnotesize{Note: This table reports the performance of long-short portfolios sorted on past five-day cumulative returns. Portfolios are constructed using equal-weighted and value-weighted schemes. The left panel uses the universe of all CRSP common stocks (NYSE, AMEX, NASDAQ), while the right panel restricts the investment universe to stocks associated with recent news coverage. Ret and Std are annualized mean returns and standard deviations in decimal units; SR is the annualized Sharpe ratio.}
\end{table}

\begin{figure}[p]
\begin{center}
\caption{Double-Sorted Portfolio Returns\label{fig:double_sort_models_ret_ew}}
\scriptsize
\setlength{\tabcolsep}{2pt}
\begin{tabular}{cc}
\includegraphics[scale=0.73]{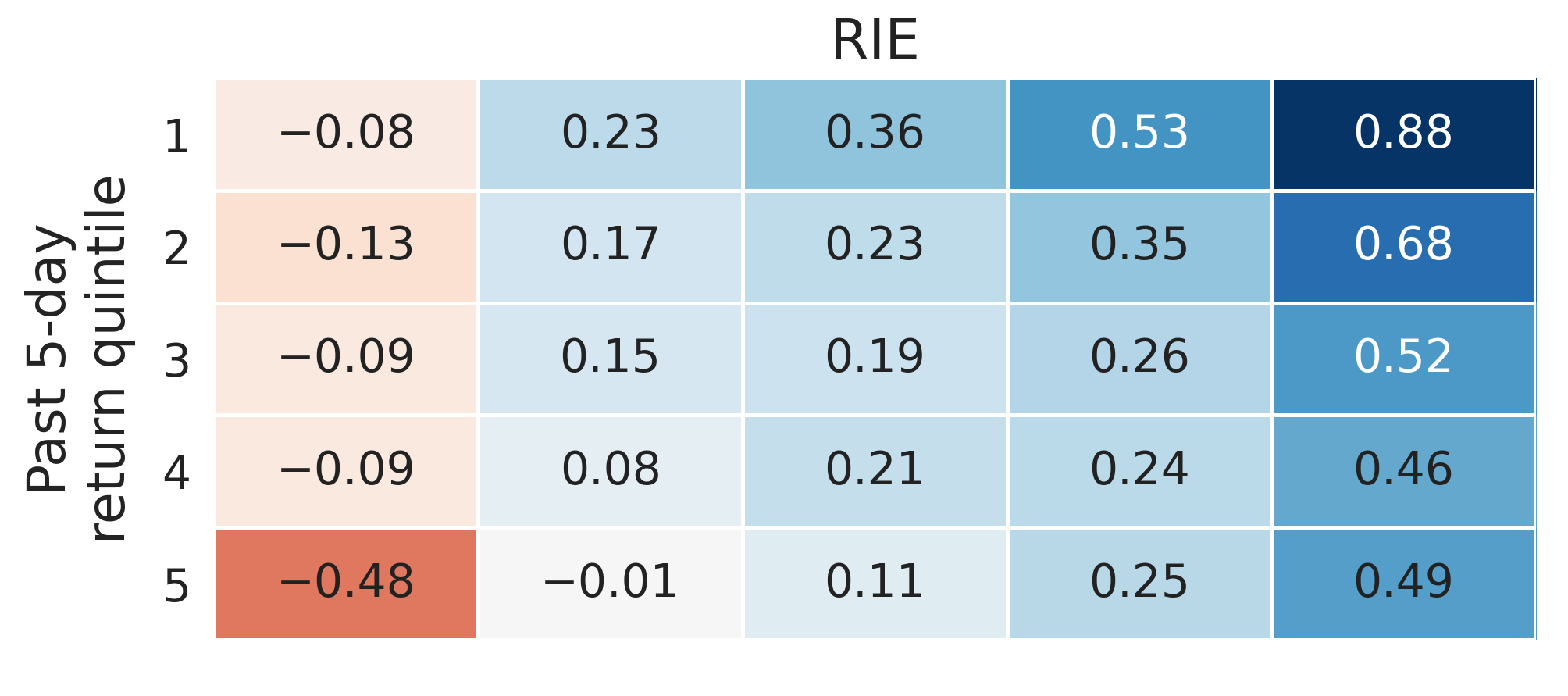} &
\includegraphics[scale=0.73]{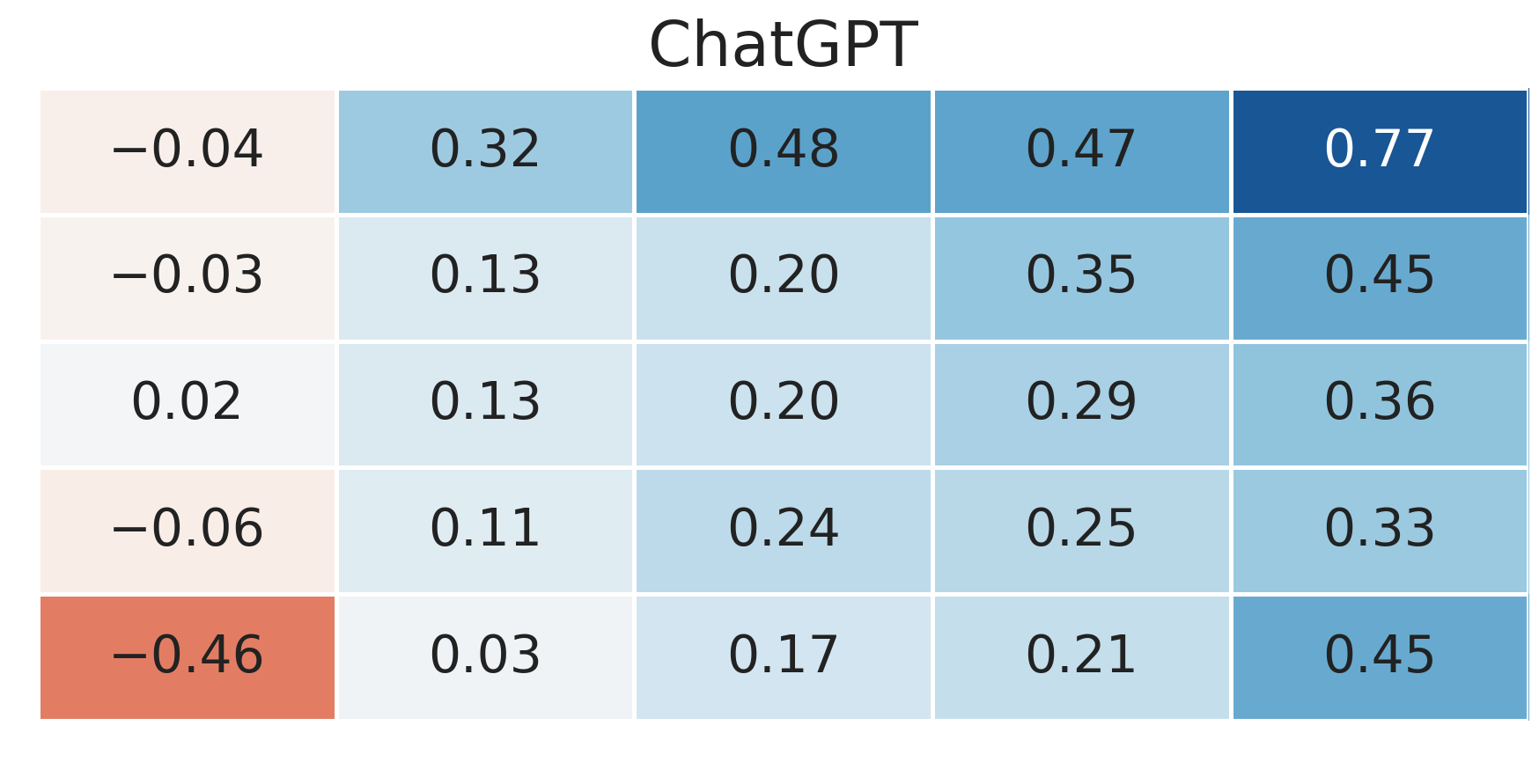} \\[0.2ex]
\includegraphics[scale=0.73]{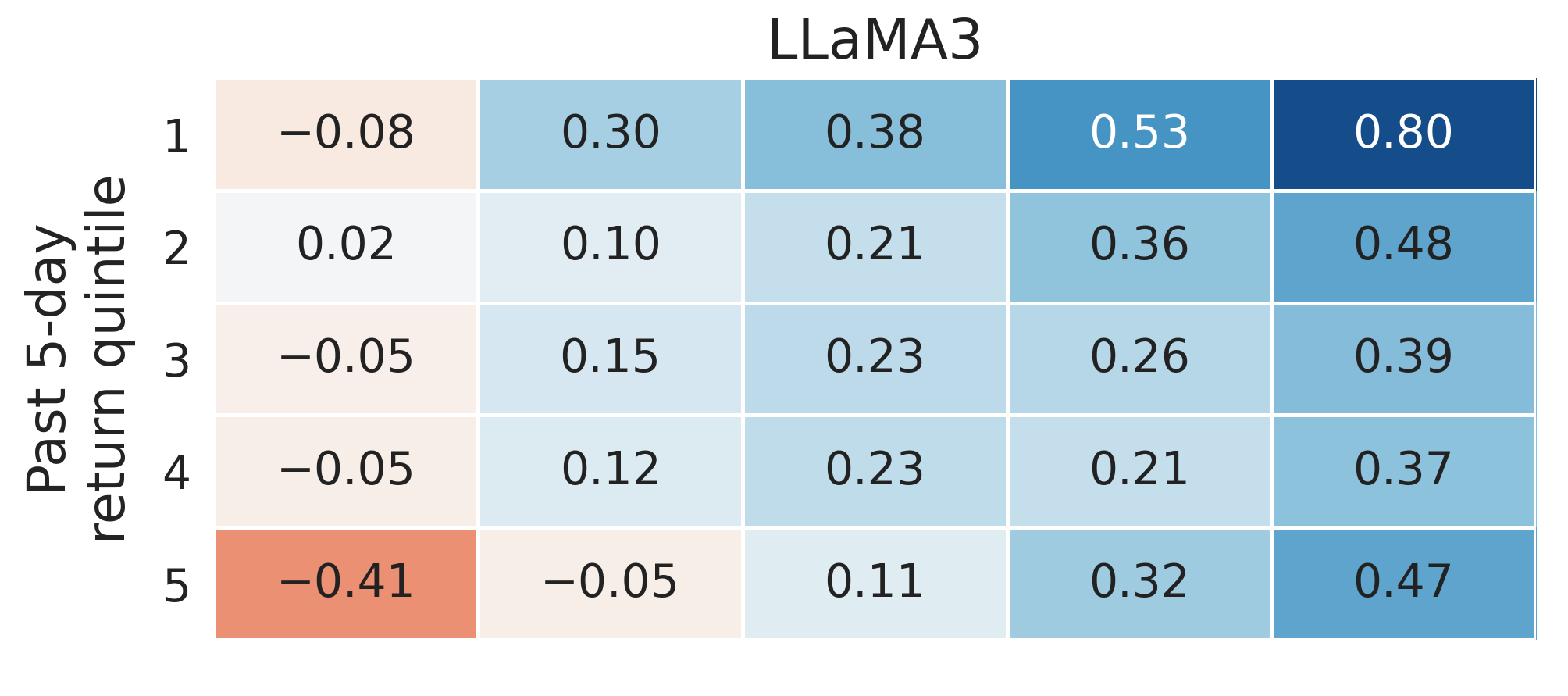} &
\includegraphics[scale=0.73]{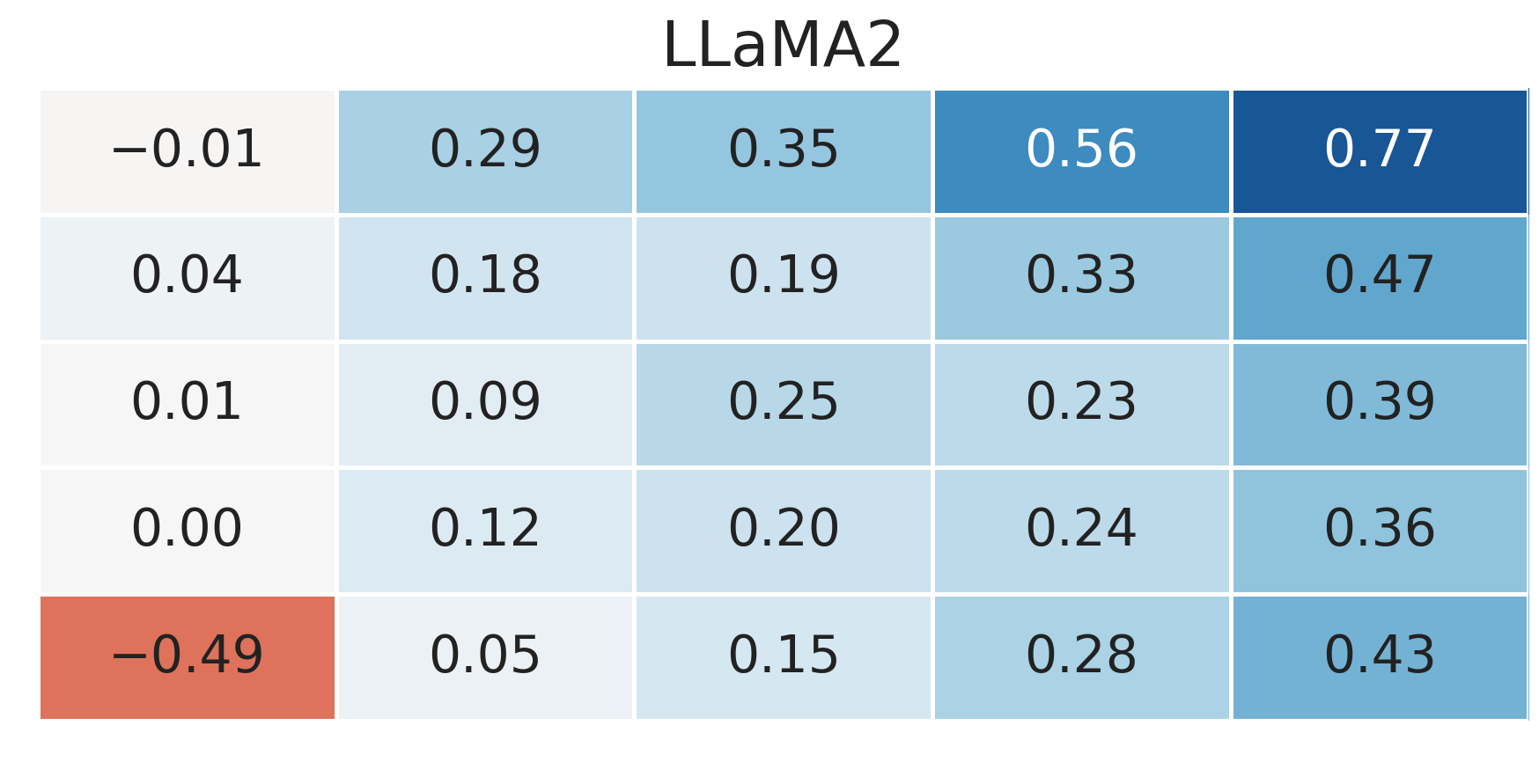} \\[0.2ex]
\includegraphics[scale=0.73]{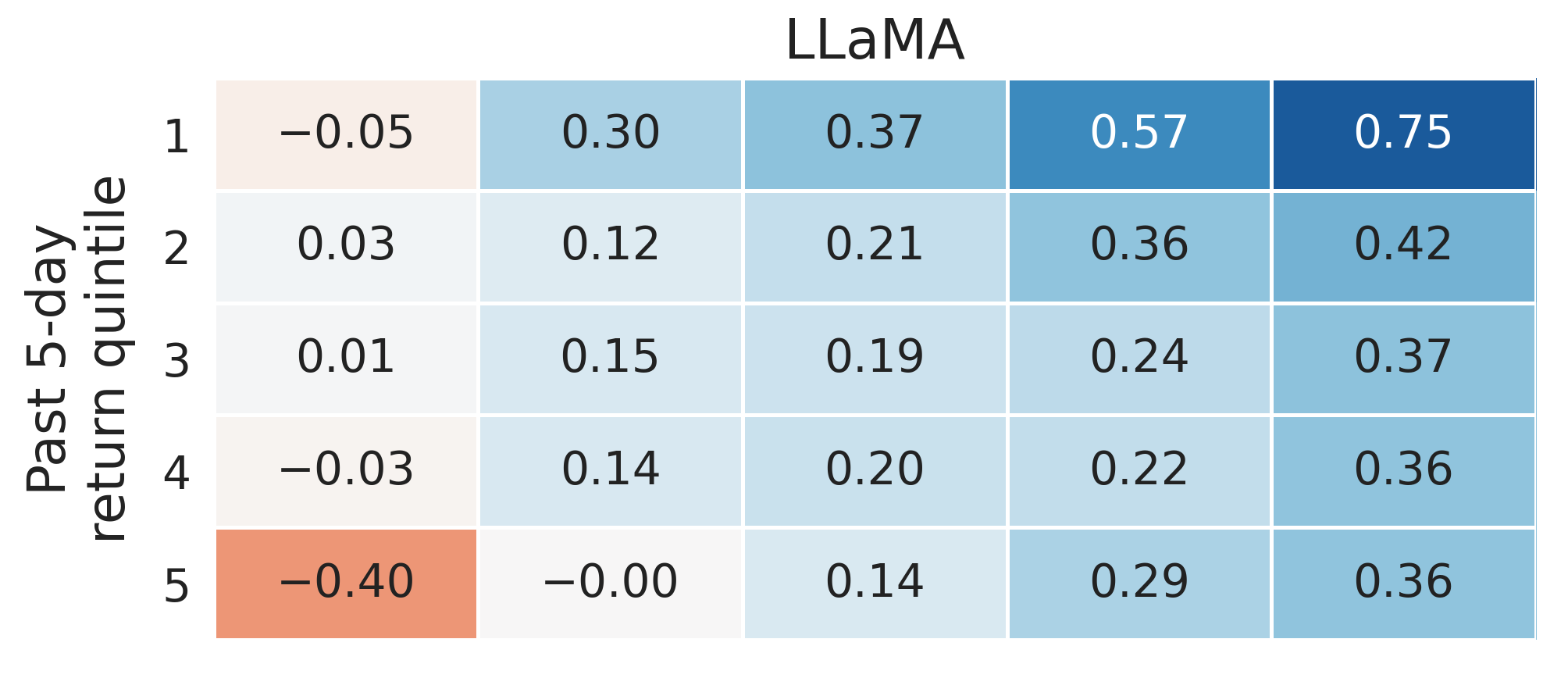} &
\includegraphics[scale=0.73]{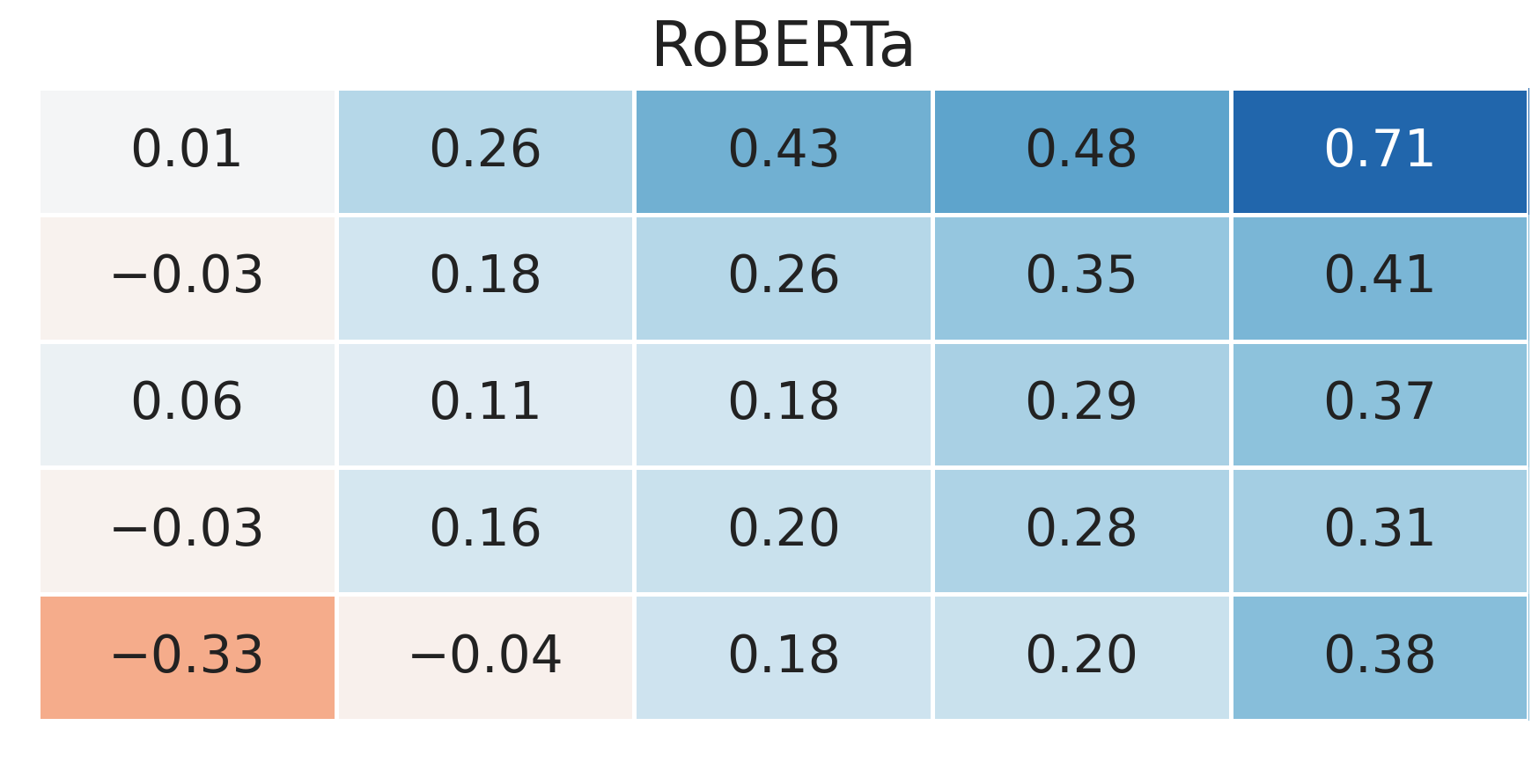} \\[0.2ex]
\includegraphics[scale=0.73]{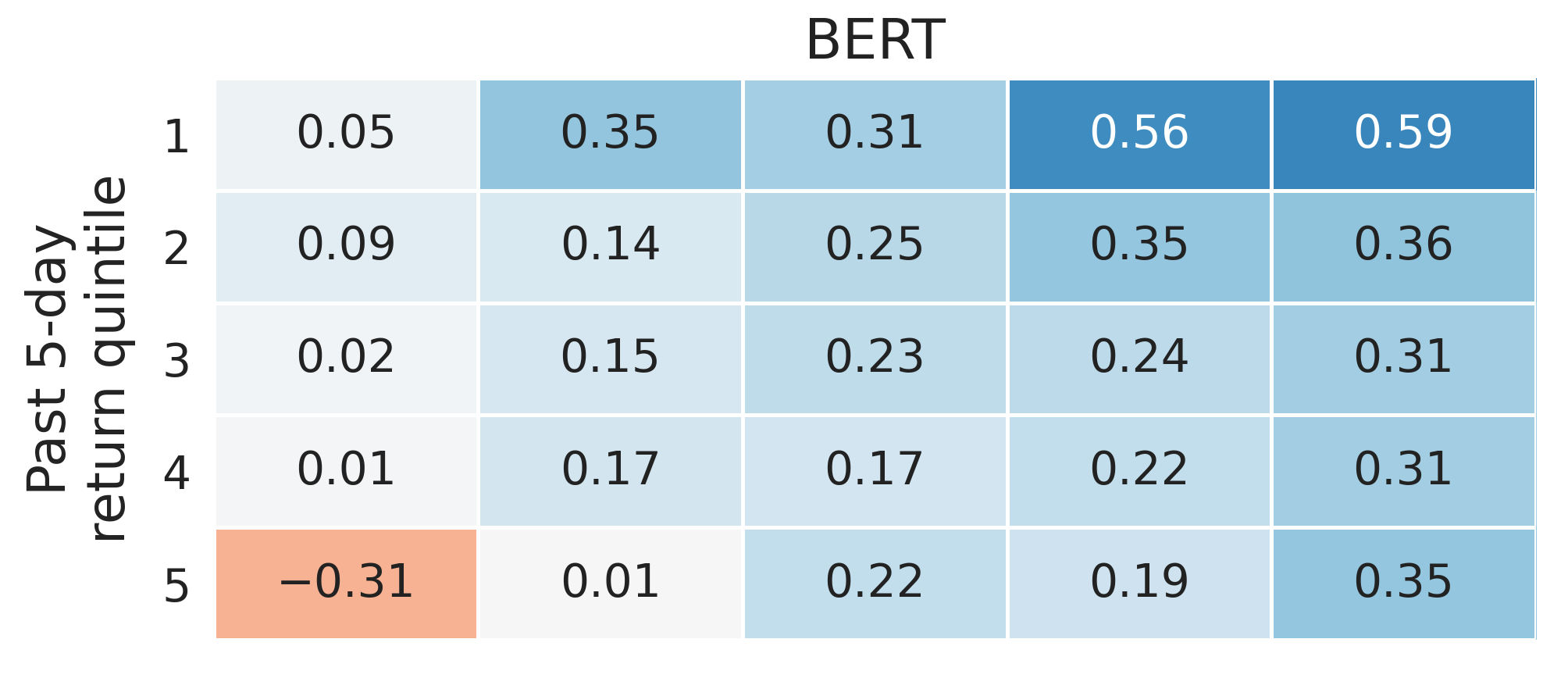} &
\includegraphics[scale=0.73]{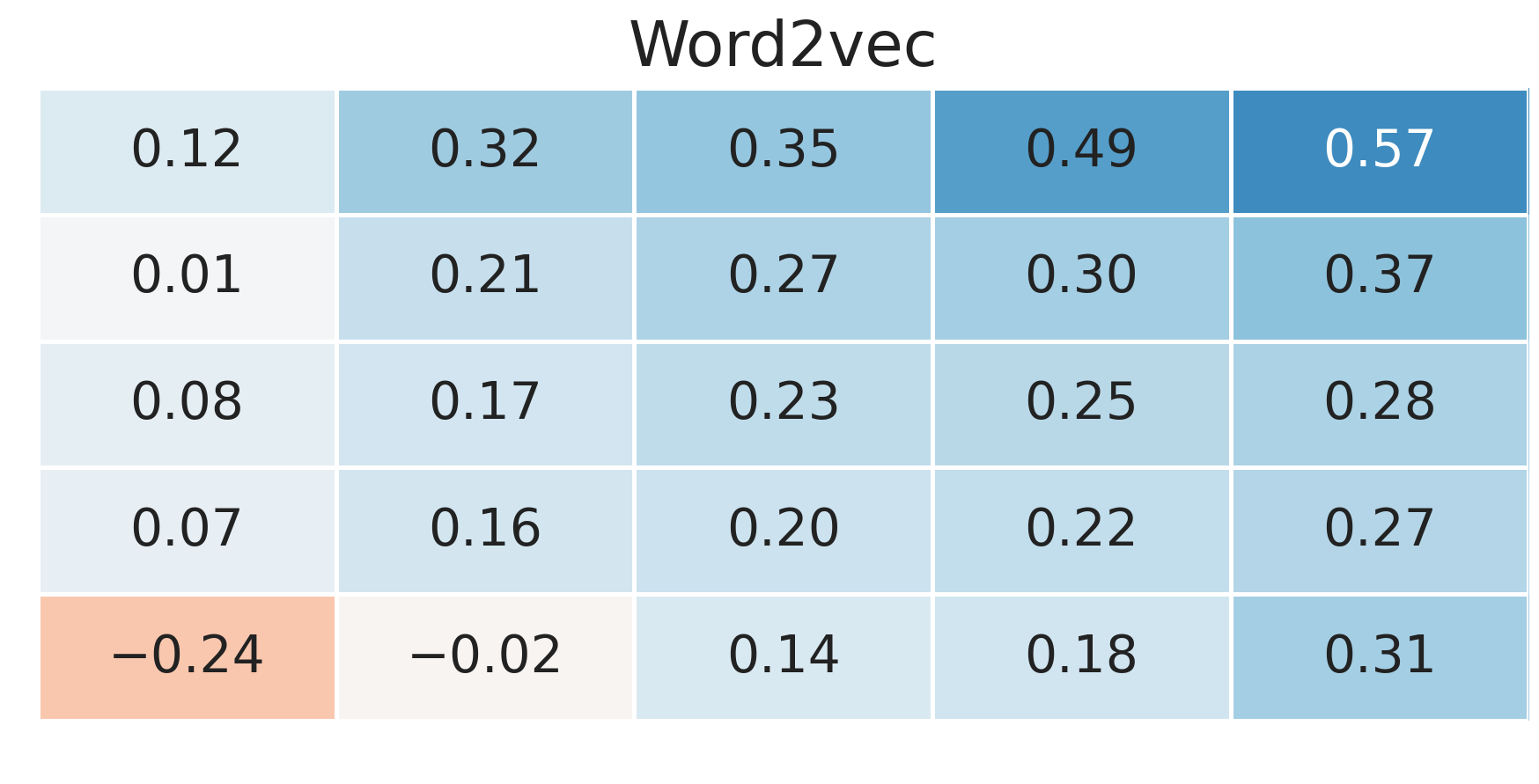} \\[0.2ex]
\includegraphics[scale=0.73]{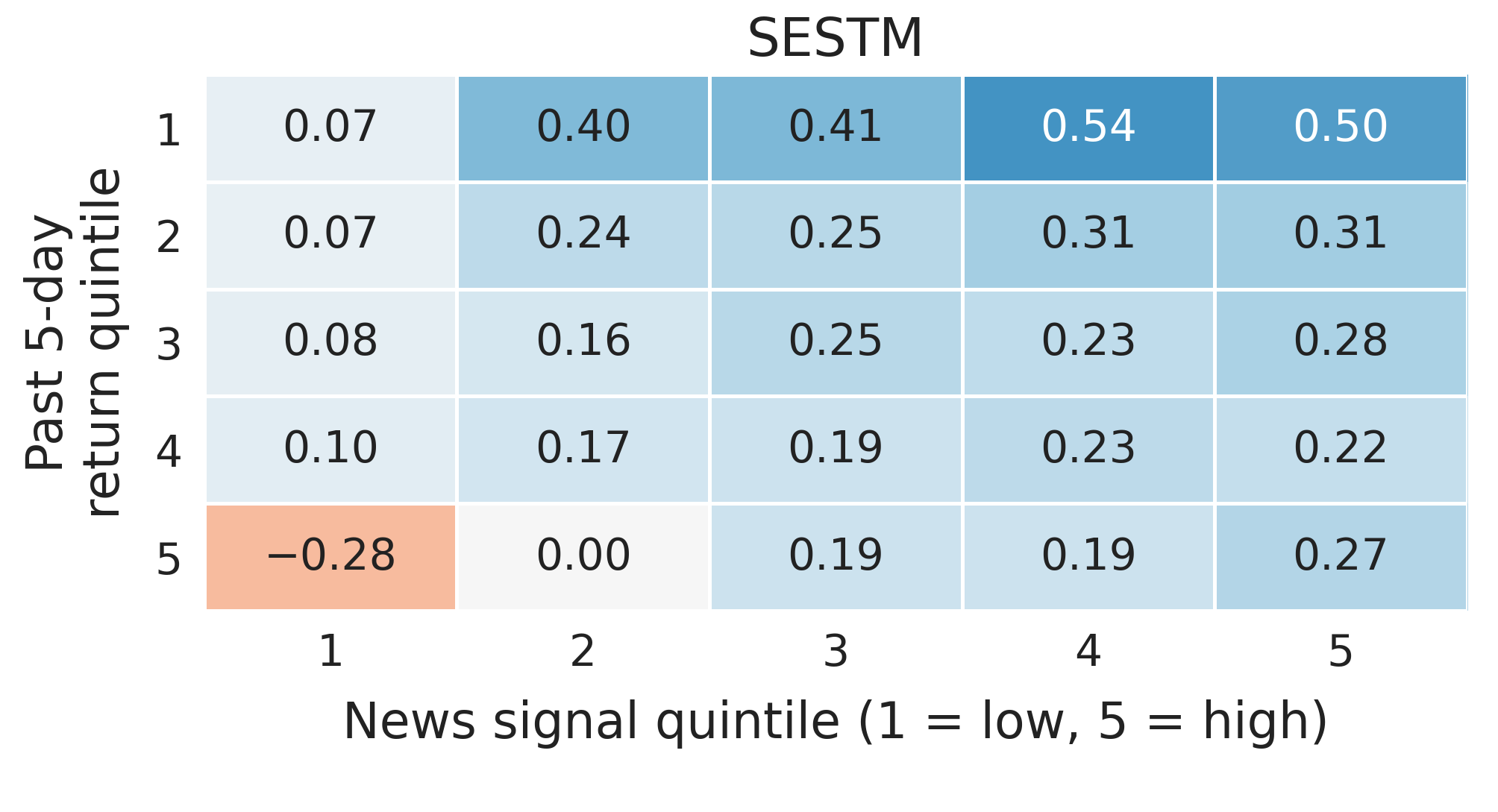} &
\includegraphics[scale=0.73]{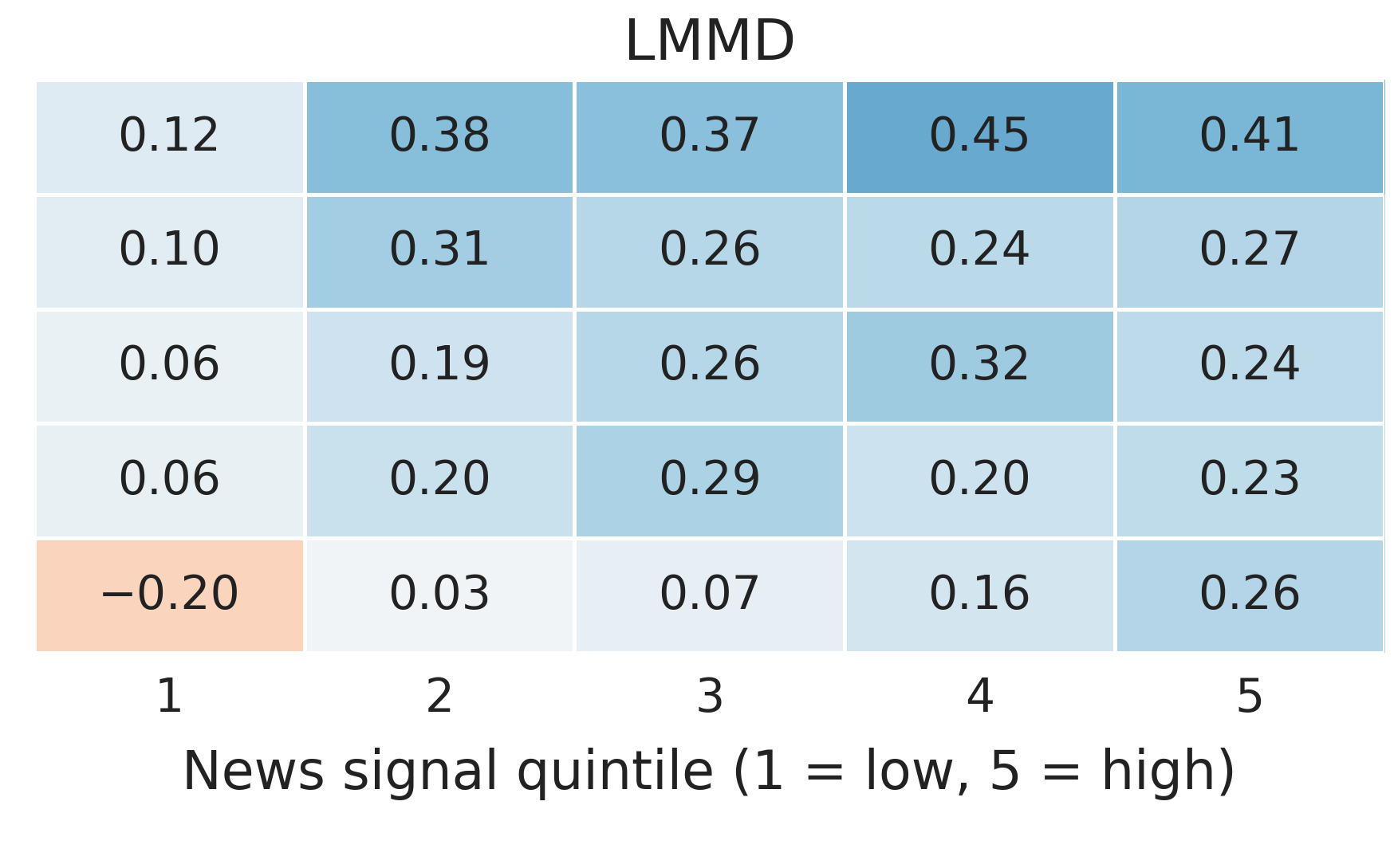}
\end{tabular}
\end{center}
\footnotesize{Note: This figure presents double-sorted equal-weighted portfolio returns across model types, with the interpretable strategy shown first and LMMD shown last. Portfolios are independently sorted into quintiles on past five-day returns and on news-based return-prediction signals. Reported returns are annualized mean returns in decimal units. Rank 1 indicates the lowest value of the sorting variable.}
\end{figure}

To assess the role of news content and distinguish more sharply between liquidity-driven effects and information-driven predictability, we next examine whether news-based signals provide incremental information beyond past returns. We conduct a double-sorting analysis in which stocks are independently sorted on past five-day returns and on news-based return predictions, forming $5\times5$ portfolios for each predictive model. Figure~\ref{fig:double_sort_models_ret_ew} reveals two clear and systematic patterns. Along the past-return dimension, average portfolio returns generally decrease as the past-return rank increases, consistent with short-term reversal. Along the news-signal dimension, returns generally increase from left to right within each past-return quintile, indicating that news-based signals contain predictive information that is incremental to past returns.

Across all past-return bins, portfolios formed using RIE and OSE signals deliver higher returns than those based on word-level representations, indicating superior informational content conditional on past returns. Taken together, these results show that contextual news information adds predictive value beyond traditional reversal signals and is not simply a transformation of recent price movements.

The role of news becomes even more pronounced when portfolios are formed directly on news-based return predictions. Table~\ref{tab:delayed_portfolio_performance} reports the performance of long-short portfolios constructed using next-period return forecasts and traded within the universe of news-tagged stocks, with portfolio formation delayed by one to six trading days after news arrival, for RIE in Panel A and LLaMA3 in Panel B. Returns are strongly positive on the first trading day following portfolio formation and fall sharply thereafter. For equal-weighted portfolios, Sharpe ratios exceed four on Day$+1$ before declining steadily. This behavior contrasts sharply with the baseline reversal pattern and indicates that when trading is conditioned on news-based information, prices exhibit short-run continuation rather than mean reversion.

\begin{table}[!htbp]
\begin{center}
\caption{Delayed Portfolio Performance\label{tab:delayed_portfolio_performance}}
\fontsize{9}{11}\selectfont
\begin{tabular*}{\textwidth}{@{\extracolsep{\fill}}lcccccccccccccccc}
\toprule
\multicolumn{17}{l}{\textbf{Panel A: RIE}}\\
&&\multicolumn{7}{c}{Day+1 Portfolio}&&\multicolumn{7}{c}{Day+2 Portfolio}\\
\cmidrule(lr){3-9} \cmidrule(lr){11-17}
{} &  & \multicolumn{3}{c}{EW} &  & \multicolumn{3}{c}{VW} &  & \multicolumn{3}{c}{EW} &  & \multicolumn{3}{c}{VW} \\
\cmidrule(lr){3-5}  \cmidrule(lr){7-9} \cmidrule(lr){11-13}  \cmidrule(lr){15-17}
{} &  &            Long & Short &  L-S &  &            Long & Short &  L-S &  &            Long & Short &  L-S &  &            Long & Short &  L-S \\
\midrule
Ret &      &            0.57 & -0.21 & 0.78 &      &            0.29 &  0.06 & 0.23 &      &            0.21 &  0.04 & 0.17 &      &            0.15 &  0.08 & 0.07 \\
Std &      &            0.22 &  0.24 & 0.13 &      &            0.20 &  0.22 & 0.14 &      &            0.21 &  0.24 & 0.11 &      &            0.20 &  0.22 & 0.13 \\
SR  &      &            2.56 & -0.87 & 5.98 &      &            1.45 &  0.28 & 1.72 &      &            0.99 &  0.16 & 1.50 &      &            0.76 &  0.38 & 0.52 \\[1ex]
&&\multicolumn{7}{c}{Day+3 Portfolio}&&\multicolumn{7}{c}{Day+4 Portfolio}\\
\cmidrule(lr){3-9} \cmidrule(lr){11-17}
{} &  & \multicolumn{3}{c}{EW} &  & \multicolumn{3}{c}{VW} &  & \multicolumn{3}{c}{EW} &  & \multicolumn{3}{c}{VW} \\
\cmidrule(lr){3-5}  \cmidrule(lr){7-9} \cmidrule(lr){11-13}  \cmidrule(lr){15-17}
{} &  &            Long & Short &  L-S &  &            Long & Short &   L-S &  &            Long & Short &  L-S &  &            Long & Short &   L-S \\
\midrule
Ret &      &            0.16 &  0.11 & 0.06 &      &            0.12 &  0.14 & -0.01 &      &            0.15 &  0.10 & 0.05 &      &            0.13 &  0.11 & 0.02 \\
Std &      &            0.21 &  0.24 & 0.11 &      &            0.20 &  0.22 &  0.13 &      &            0.21 &  0.23 & 0.10 &      &            0.20 &  0.21 & 0.13 \\
SR  &      &            0.76 &  0.44 & 0.50 &      &            0.60 &  0.63 & -0.11 &      &            0.73 &  0.44 & 0.50 &      &            0.67 &  0.53 & 0.15 \\[1ex]
&&\multicolumn{7}{c}{Day+5 Portfolio}&&\multicolumn{7}{c}{Day+6 Portfolio}\\
\cmidrule(lr){3-9} \cmidrule(lr){11-17}
{} &  & \multicolumn{3}{c}{EW} &  & \multicolumn{3}{c}{VW} &  & \multicolumn{3}{c}{EW} &  & \multicolumn{3}{c}{VW} \\
\cmidrule(lr){3-5}  \cmidrule(lr){7-9} \cmidrule(lr){11-13}  \cmidrule(lr){15-17}
{} &  &            Long & Short &  L-S &  &            Long & Short &  L-S &  &            Long & Short &  L-S &  &            Long & Short &  L-S \\
\midrule
Ret &      &            0.20 &  0.16 & 0.05 &      &            0.11 &  0.10 & 0.00 &      &            0.14 &  0.14 & -0.00 &      &            0.08 &  0.09 & -0.01 \\
Std &      &            0.22 &  0.23 & 0.12 &      &            0.20 &  0.22 & 0.13 &      &            0.21 &  0.23 & 0.11 &      &            0.20 &  0.21 & 0.13 \\
SR  &      &            0.91 &  0.67 & 0.38 &      &            0.53 &  0.48 & 0.02 &      &            0.64 &  0.59 & -0.02 &      &            0.42 &  0.44 & -0.08 \\[1ex]
\bottomrule
\noalign{\vskip\bigskipamount}
\multicolumn{17}{l}{\textbf{Panel B: LLaMA3}}\\
\toprule
&&\multicolumn{7}{c}{Day+1 Portfolio}&&\multicolumn{7}{c}{Day+2 Portfolio}\\
\cmidrule(lr){3-9} \cmidrule(lr){11-17}
{} &  & \multicolumn{3}{c}{EW} &  & \multicolumn{3}{c}{VW} &  & \multicolumn{3}{c}{EW} &  & \multicolumn{3}{c}{VW} \\
\cmidrule(lr){3-5}  \cmidrule(lr){7-9} \cmidrule(lr){11-13}  \cmidrule(lr){15-17}
{} &  &            Long & Short &  L-S &  &            Long & Short &  L-S &  &            Long & Short &  L-S &  &            Long & Short &   L-S \\
\midrule
Ret &      &            0.48 & -0.16 & 0.64 &      &            0.25 &  0.13 & 0.12 &      &            0.18 &  0.02 & 0.17 &      &            0.10 &  0.12 & -0.02 \\
Std &      &            0.22 &  0.25 & 0.14 &      &            0.21 &  0.21 & 0.14 &      &            0.21 &  0.24 & 0.12 &      &            0.20 &  0.21 &  0.14 \\
SR  &      &            2.15 & -0.64 & 4.47 &      &            1.22 &  0.60 & 0.85 &      &            0.86 &  0.08 & 1.35 &      &            0.49 &  0.56 & -0.13 \\[1ex]
&&\multicolumn{7}{c}{Day+3 Portfolio}&&\multicolumn{7}{c}{Day+4 Portfolio}\\
\cmidrule(lr){3-9} \cmidrule(lr){11-17}
{} &  & \multicolumn{3}{c}{EW} &  & \multicolumn{3}{c}{VW} &  & \multicolumn{3}{c}{EW} &  & \multicolumn{3}{c}{VW} \\
\cmidrule(lr){3-5}  \cmidrule(lr){7-9} \cmidrule(lr){11-13}  \cmidrule(lr){15-17}
{} &  &            Long & Short &  L-S &  &            Long & Short &   L-S &  &            Long & Short &  L-S &  &            Long & Short &  L-S \\
\midrule
Ret &      &            0.17 &  0.09 & 0.08 &      &            0.09 &  0.12 & -0.02 &      &            0.16 &  0.09 & 0.08 &      &            0.11 &  0.10 & 0.01 \\
Std &      &            0.21 &  0.24 & 0.12 &      &            0.20 &  0.21 &  0.13 &      &            0.21 &  0.24 & 0.11 &      &            0.21 &  0.21 & 0.14 \\
SR  &      &            0.79 &  0.38 & 0.68 &      &            0.46 &  0.57 & -0.18 &      &            0.77 &  0.38 & 0.68 &      &            0.55 &  0.50 & 0.07 \\[1ex]
&&\multicolumn{7}{c}{Day+5 Portfolio}&&\multicolumn{7}{c}{Day+6 Portfolio}\\
\cmidrule(lr){3-9} \cmidrule(lr){11-17}
{} &  & \multicolumn{3}{c}{EW} &  & \multicolumn{3}{c}{VW} &  & \multicolumn{3}{c}{EW} &  & \multicolumn{3}{c}{VW} \\
\cmidrule(lr){3-5}  \cmidrule(lr){7-9} \cmidrule(lr){11-13}  \cmidrule(lr){15-17}
{} &  &            Long & Short &  L-S &  &            Long & Short &  L-S &  &            Long & Short &  L-S &  &            Long & Short &  L-S \\
\midrule
Ret &      &            0.18 &  0.12 & 0.06 &      &            0.14 &  0.08 & 0.06 &      &            0.14 &  0.11 & 0.03 &      &            0.14 &  0.08 & 0.06 \\
Std &      &            0.21 &  0.24 & 0.12 &      &            0.21 &  0.21 & 0.14 &      &            0.22 &  0.24 & 0.11 &      &            0.21 &  0.21 & 0.13 \\
SR  &      &            0.86 &  0.50 & 0.54 &      &            0.67 &  0.39 & 0.42 &      &            0.65 &  0.47 & 0.25 &      &            0.66 &  0.37 & 0.47 \\[1ex]
\bottomrule
\end{tabular*}
\end{center}
\footnotesize{Note: This table reports the performance of equal-weighted and value-weighted long-short portfolios sorted on next-period return predictions and their long and short legs in six consecutive days. Panel A uses RIE and Panel B uses LLaMA3.}
\end{table}

These findings support an interpretation of momentum as arising from gradual information assimilation. The strong initial return response followed by overall decay suggests that markets react quickly to news, but that full price adjustment unfolds over a short sequence of trading days rather than instantaneously. Momentum therefore reflects delayed, yet directionally correct, incorporation of information, rather than price overshooting and subsequent correction.

\begin{figure}[!htbp]
\begin{center}
\caption{News Assimilation Across Firm Size\label{fig:assimilation_size}}
\includegraphics[width=\textwidth]{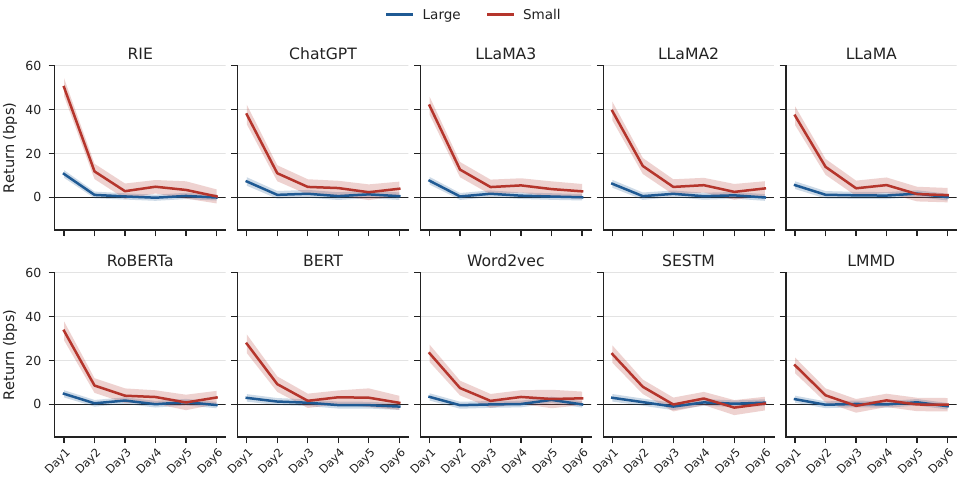}
\end{center}
\footnotesize{Note: This figure reports the rate of information incorporation across models and firm-size categories. Each panel corresponds to a specific model and uses equal-weighted portfolios. Returns are average one-day open-to-open returns to forecast-sorted portfolios, evaluated as a function of the delay between news arrival and portfolio formation. Portfolios are initiated one to six trading days after the news arrival. Reported returns are in basis points per day; shaded regions denote 95\% confidence intervals. Results are shown for RIE, ChatGPT, LLaMA3, LLaMA2, LLaMA, RoBERTa, BERT, Word2vec, SESTM, and LMMD.}
\end{figure}

We further quantify assimilation speed by examining heterogeneity across firm size. As shown in Figure~\ref{fig:assimilation_size}, all representations generate strong immediate return responses, particularly among small stocks. For large firms, return predictability dissipates quickly, with most effects absorbed within one to two trading days. In contrast, for small firms, economically meaningful return responses persist for three to four days following news arrival, especially for RIE and the contextual OSE. This size-dependent pattern indicates that while markets react promptly to news, full price adjustment occurs more slowly for smaller firms, consistent with greater information frictions and delayed interpretation at the firm level.

Taken together, these results provide a unified view of news-driven return dynamics.
Short-term reversal in past returns coexists with transient momentum in the direction of news, consistent with information being incorporated rapidly yet sequentially.
Short-term momentum emerges in the narrow window between news arrival and full assimilation, highlighting the central role of timing and contextual understanding in news-based trading strategies.

\FloatBarrier

\subsection{Factor-Adjusted Portfolio Returns\label{sec:factor_adjusted}}

An important question is whether the observed returns reflect compensation for exposure to known risk factors or represent genuine abnormal performance. To address this, we estimate factor-adjusted alphas for each representation's long-short portfolio using time-series regressions on standard expected-return benchmarks.
We consider the three Fama-French factors, together with momentum, short-term reversal, and long-term reversal from Kenneth French's data library. Our trading rule remains unchanged: portfolios are formed at the market open and held open-to-open. Because the standard factor series are reported close-to-close, we convert our portfolio returns using CRSP open and close prices together with CRSP adjusted close-to-close returns. This procedure effectively values each day's portfolio at the close while preserving the underlying open-to-open trading strategy. Tables~\ref{tab:alpha_regression_all_ew_daily} and~\ref{tab:alpha_regression_all_vw_daily} report annualized alphas and standard errors. Across representations and for both equal-weighted and value-weighted portfolios, the intercepts are positive and economically large, and in most cases are close to the corresponding average portfolio returns, while the adjusted $R^2$ values are small, indicating that standard factor exposures explain only a limited fraction of the strategy's performance.

We further broaden the analysis by benchmarking against the JKP factor portfolios. We regress each portfolio return on the 13 thematic factors, matching equal-weighted forecast portfolios with equal-weighted JKP portfolios and analogously for value weighting. Tables~\ref{tab:alpha_regression_all_ew} and~\ref{tab:alpha_regression_all_vw} report the results.\footnote{The daily JKP series ends on December 31, 2025. These regressions therefore use 5{,}535 observations rather than the 5{,}595 observations in Tables~\ref{tab:alpha_regression_all_ew_daily} and~\ref{tab:alpha_regression_all_vw_daily}.} All ten equal-weighted alphas are significant, as are the value-weighted alphas of all contextual representations. The intercepts are close to the unconditional average returns. Overall, these results suggest that the strategy's performance is not primarily driven by exposure to broad characteristic-based factor structure, and that the news-based signals contain incremental information beyond existing benchmarks, with the strongest abnormal performance concentrated among smaller stocks.

\begin{table}[t!]
\begin{center}
\caption{Factor Alphas of Daily Long-Short Returns (Equal-Weighted)}\label{tab:alpha_regression_all_ew_daily}
\scriptsize
{
\def\sym#1{\ifmmode^{#1}\else\(^{#1}\)\fi}
\setlength{\tabcolsep}{1pt}
\begin{tabularx}{\textwidth}{l *{10}{Y}}
\toprule
                    &               RIE&           ChatGPT&            LLaMA3&            LLaMA2&             LLaMA&           RoBERTa&              BERT&             SESTM&          Word2vec&              LMMD         \\
\midrule
Market              &  -0.031\sym{**}    &  -0.040\sym{**}    &   0.000             &   0.002             &  -0.022             &  -0.005             &  -0.005             &   0.009           &  -0.011             &  -0.028\sym{**}    \\
                    &(0.014)              &(0.018)              &(0.013)              &(0.014)              &(0.014)              &(0.017)              &(0.015)              &(0.015)              &(0.017)              &(0.012)              \\
\addlinespace
SMB                 &   0.019             &  -0.055             &  -0.046\sym{*}     &  -0.077\sym{**}    &  -0.066\sym{**}    &  -0.055             &  -0.048\sym{*}     &  -0.101\sym{***}    &  -0.058\sym{*}     &  -0.018             \\
                    &(0.025)              &(0.039)              &(0.027)              &(0.032)              &(0.031)              &(0.035)              &(0.029)              &(0.027)              &(0.032)              &(0.026)              \\
\addlinespace
HML                 &   0.090\sym{***}   &   0.241\sym{***}   &   0.181\sym{***}   &   0.255\sym{***}   &   0.260\sym{***}   &   0.175\sym{***}   &   0.212\sym{***}   &   0.123\sym{***}   &   0.256\sym{***}   &  -0.037             \\
                    &(0.028)              &(0.041)              &(0.033)              &(0.035)              &(0.036)              &(0.033)              &(0.034)              &(0.032)              &(0.038)              &(0.026)              \\
\addlinespace
Long-Term Reversal  &  -0.073\sym{**}    &  -0.118\sym{***}    &  -0.123\sym{***}   &  -0.163\sym{***}   &  -0.154\sym{***}   &  -0.077\sym{**}    &  -0.107\sym{***}   &  -0.166\sym{***}   &  -0.097\sym{***}   &  -0.006             \\
                    &(0.029)              &(0.040)              &(0.036)              &(0.037)              &(0.037)              &(0.033)              &(0.036)              &(0.035)              &(0.033)              &(0.027)              \\
\addlinespace
Short-Term Reversal &  -0.049\sym{***}   &  -0.059\sym{**}     &  -0.039\sym{**}    &  -0.049\sym{**}    &  -0.045\sym{**}    &  -0.048\sym{**}    &  -0.024             &  -0.043\sym{*}     &  -0.001             &  -0.060\sym{***}   \\
                    &(0.019)              &(0.026)              &(0.019)              &(0.024)              &(0.023)              &(0.023)              &(0.022)              &(0.023)              &(0.031)              &(0.021)              \\
\addlinespace
Momentum            &   0.126\sym{***}   &   0.180\sym{***}   &   0.117\sym{***}   &   0.141\sym{***}   &   0.127\sym{***}   &   0.128\sym{***}   &   0.124\sym{***}   &   0.074\sym{***}   &   0.117\sym{***}   &   0.141\sym{***}   \\
                    &(0.016)              &(0.022)              &(0.017)              &(0.020)              &(0.020)              &(0.017)              &(0.021)              &(0.017)              &(0.019)              &(0.015)              \\
\addlinespace
Constant            &   0.789\sym{***}   &   0.593\sym{***}   &   0.633\sym{***}   &   0.598\sym{***}   &   0.569\sym{***}   &   0.496\sym{***}   &   0.416\sym{***}   &   0.333\sym{***}  &   0.342\sym{***}   &   0.246\sym{***}   \\
                    &(0.030)              &(0.035)              &(0.034)              &(0.035)              &(0.035)              &(0.031)              &(0.031)              &(0.029)              &(0.030)              &(0.024)              \\
\midrule
Average return      &   0.787             &   0.593             &   0.637             &   0.603             &   0.572             &   0.498             &   0.420             &   0.338           &   0.347             &   0.243             \\
Number of obs       &   5,595             &   5,595             &   5,595             &   5,595             &   5,595             &   5,595             &   5,595             &   5,595             &   5,595             &   5,595             \\
Adj R-squared       &   0.030             &   0.048             &   0.024             &   0.039             &   0.038             &   0.030             &   0.031             &   0.025             &   0.041           &   0.066             \\
\bottomrule
\multicolumn{11}{l}{\scriptsize Newey-West standard errors (10 lags) in parentheses}\\
\multicolumn{11}{l}{\scriptsize $^{*}$ $p<0.10$, $^{**}$ $p<0.05$, $^{***}$ $p<0.01$}\\
\end{tabularx}
}
\end{center}

\footnotesize{Note: This table reports time-series regressions of daily equal-weighted long-short portfolio returns on the three Fama-French factors, momentum, short-term reversal, and long-term reversal. The portfolios are built on return predictions from RIE, ChatGPT, LLaMA3, LLaMA2, LLaMA, RoBERTa, BERT, SESTM, Word2vec, and LMMD, and are revalued close-to-close to match the factor returns. Average returns and alphas are annualized and in decimal units.}
\end{table}

\begin{table}[t!]
\begin{center}
\caption{Factor Alphas of Daily Long-Short Returns (Value-Weighted)}\label{tab:alpha_regression_all_vw_daily}
\scriptsize
{
\def\sym#1{\ifmmode^{#1}\else\(^{#1}\)\fi}
\setlength{\tabcolsep}{1pt}
\begin{tabularx}{\textwidth}{l *{10}{Y}}
\toprule
                    &               RIE&           ChatGPT&            LLaMA3&            LLaMA2&             LLaMA&           RoBERTa&              BERT&             SESTM&          Word2vec&              LMMD         \\
\midrule
Market              &  -0.060\sym{***}    &  -0.055\sym{***}             &  -0.012    &  -0.004     &  -0.031\sym{**}             &  -0.084\sym{***}             &  -0.049\sym{**}     &  -0.065\sym{***}           &  -0.026             &  -0.100\sym{***}   \\
                    &(0.019)              &(0.018)              &(0.018)              &(0.018)              &(0.015)              &(0.016)              &(0.021)              &(0.024)              &(0.017)              &(0.016)              \\
\addlinespace
SMB                 &   0.095\sym{***}   &   0.212\sym{***}    &   0.101\sym{***}             &   0.084\sym{***}    &   0.090\sym{***}     &   0.081\sym{***}             &   0.128\sym{***}    &   0.021           &   0.120\sym{***}             &   0.097\sym{***}    \\
                    &(0.027)              &(0.031)              &(0.032)              &(0.030)              &(0.028)              &(0.029)              &(0.031)              &(0.036)              &(0.025)              &(0.026)              \\
\addlinespace
HML                 &   0.100\sym{***}   &  0.011             &   0.050             &   0.082\sym{**}     &   0.080\sym{**}             &   0.069\sym{*}             &   0.128\sym{***}   &   0.090\sym{**}   &   0.087\sym{**}             &  -0.008             \\
                    &(0.032)              &(0.038)              &(0.033)              &(0.034)              &(0.036)              &(0.036)              &(0.037)              &(0.037)              &(0.037)              &(0.032)              \\
\addlinespace
Long-Term Reversal  &   0.091\sym{***}     &   -0.005             &  -0.064\sym{*}             &  -0.032             &  -0.007             &   0.080\sym{**}             &  -0.021             &  -0.111\sym{***}    &  -0.044             &   0.107\sym{***}     \\
                    &(0.034)              &(0.037)              &(0.036)              &(0.036)              &(0.039)              &(0.038)              &(0.036)              &(0.038)              &(0.035)              &(0.032)              \\
\addlinespace
Short-Term Reversal &   0.031             &   0.029             &   -0.022             &   -0.019             &   0.059\sym{*}             &  -0.048    &  0.010             &  -0.020             &   0.035    &  -0.033             \\
                    &(0.034)              &(0.034)              &(0.021)              &(0.023)              &(0.035)              &(0.033)              &(0.034)              &(0.029)              &(0.040)              &(0.022)              \\
\addlinespace
Momentum            &   0.070\sym{***}             &   0.144\sym{***}    &   0.076\sym{***}             &   0.090\sym{***}             &   0.074\sym{***}     &   0.053\sym{***}             &   0.070\sym{***}             &   0.077\sym{***}   &   0.066\sym{***}             &   0.080\sym{***}    \\
                    &(0.020)              &(0.023)              &(0.022)              &(0.021)              &(0.020)              &(0.018)              &(0.023)              &(0.022)              &(0.021)              &(0.018)              \\
\addlinespace
Constant            &   0.241\sym{***}   &   0.174\sym{***}    &   0.121\sym{***}   &   0.125\sym{***}   &   0.131\sym{***}   &   0.111\sym{***}   &   0.064\sym{**}    &   0.048           &   0.079\sym{***}             &   0.034   \\
                    &(0.027)              &(0.030)              &(0.029)              &(0.031)              &(0.031)              &(0.030)              &(0.029)              &(0.031)              &(0.028)              &(0.027)              \\
\midrule
Average return      &   0.236             &   0.174             &   0.122             &   0.127             &   0.134             &   0.098             &   0.062             &   0.045           &   0.082             &   0.020             \\
Number of obs       &   5,595             &   5,595             &   5,595             &   5,595             &   5,595             &   5,595             &   5,595             &   5,595             &   5,595             &   5,595             \\
Adj R-squared       &   0.028             &   0.047             &   0.011             &   0.011             &   0.013             &   0.034             &   0.019             &   0.019             &   0.012             &   0.055             \\
\bottomrule
\multicolumn{11}{l}{\scriptsize Newey-West standard errors (10 lags) in parentheses}\\
\multicolumn{11}{l}{\scriptsize $^{*}$ $p<0.10$, $^{**}$ $p<0.05$, $^{***}$ $p<0.01$}\\
\end{tabularx}
}
\end{center}
 \footnotesize{Note: Same as Table~\ref{tab:alpha_regression_all_ew_daily}, but for value-weighted portfolios.}
\end{table}

\begin{table}[t!]
\begin{center}
\caption{Alphas on JKP Theme Factors (Equal-Weighted)}
\label{tab:alpha_regression_all_ew}
\scriptsize
{
\def\sym#1{\ifmmode^{#1}\else\(^{#1}\)\fi}
\setlength{\tabcolsep}{1pt}
\begin{tabularx}{\textwidth}{l *{10}{Y}}
\toprule
                    &               RIE&           ChatGPT&            LLaMA3&            LLaMA2&             LLaMA&           RoBERTa&              BERT&             SESTM&          Word2vec&              LMMD         \\
\midrule
Accruals            &   0.374\sym{***}   &  0.175              &   0.217\sym{**}    &   0.197\sym{**}    &   0.286\sym{***}   &   0.241\sym{**}    &   0.178\sym{*}     &   0.135            &   0.050             &  -0.076             \\
                    &(0.094)              &(0.112)              &(0.100)              &(0.099)              &(0.102)              &(0.105)              &(0.099)              &(0.114)              &(0.100)              &(0.094)              \\
\addlinespace
Debt Issuance       &   0.074             &   0.039             &   0.039             &  -0.017             &  -0.064             &   0.059             &   0.045             &   0.085             &  -0.304\sym{**}    &  -0.144             \\
                    &(0.162)              &(0.166)              &(0.145)              &(0.163)              &(0.158)              &(0.158)              &(0.161)              &(0.154)              &(0.142)              &(0.148)              \\
\addlinespace
Investment          &   0.120             &   0.275\sym{**}     &   0.103             &   0.095             &   0.178             &   0.134             &   0.175             &   -0.109            &   0.297\sym{**}    &   0.398\sym{***}   \\
                    &(0.120)              &(0.131)              &(0.120)              &(0.123)              &(0.127)              &(0.125)              &(0.125)              &(0.121)              &(0.115)              &(0.097)              \\
\addlinespace
Low Leverage        &  -0.258\sym{**}    &  -0.448\sym{***}    &  -0.400\sym{***}   &  -0.528\sym{***}   &  -0.488\sym{***}   &  -0.598\sym{***}   &  -0.616\sym{***}   &  -0.257\sym{*}     &  -0.685\sym{***}   &  -0.079             \\
                    &(0.120)              &(0.157)              &(0.142)              &(0.144)              &(0.144)              &(0.147)              &(0.145)              &(0.146)              &(0.132)              &(0.120)              \\
\addlinespace
Low Risk            &   0.132\sym{***}   &   0.129\sym{***}    &   0.068\sym{**}    &   0.087\sym{***}   &   0.108\sym{***}   &   0.078\sym{**}    &   0.033             &   0.139\sym{***}   &  -0.038             &   0.175\sym{***}   \\
                    &(0.034)              &(0.037)              &(0.030)              &(0.033)              &(0.033)              &(0.036)              &(0.034)              &(0.033)              &(0.038)              &(0.031)              \\
\addlinespace
Momentum            &   0.067             &   0.060             &   0.015             &   0.024             &   0.026             &   0.026             &   0.017             &  -0.029             &   0.020             &  -0.010             \\
                    &(0.050)              &(0.056)              &(0.048)              &(0.051)              &(0.051)              &(0.056)              &(0.052)              &(0.051)              &(0.051)              &(0.041)              \\
\addlinespace
Profit Growth       &   0.035             &  -0.010             &   0.058             &   0.006             &  -0.054             &   0.027             &   0.089             &  -0.133             &   0.202\sym{*}     &  -0.002             \\
                    &(0.112)              &(0.140)              &(0.121)              &(0.119)              &(0.129)              &(0.119)              &(0.133)              &(0.111)              &(0.115)              &(0.096)              \\
\addlinespace
Profitability       &   0.520\sym{***}   &   0.399\sym{***}    &   0.362\sym{***}   &   0.429\sym{***}   &   0.539\sym{***}   &   0.144             &   0.230             &   0.218            &   0.037             &   0.282\sym{**}    \\
                    &(0.126)              &(0.133)              &(0.129)              &(0.128)              &(0.130)              &(0.139)              &(0.156)              &(0.136)              &(0.129)              &(0.118)              \\
\addlinespace
Quality             &   0.178\sym{*}     &   0.801\sym{***}   &   0.543\sym{***}   &   0.642\sym{***}   &   0.487\sym{***}   &   0.597\sym{***}   &   0.515\sym{***}   &   0.427\sym{***}   &   0.583\sym{***}   &   0.470\sym{***}   \\
                    &(0.096)              &(0.098)              &(0.095)              &(0.103)              &(0.096)              &(0.101)              &(0.100)              &(0.106)              &(0.095)              &(0.084)              \\
\addlinespace
Seasonality         &   0.067             &   0.151             &   0.104             &   0.055             &  -0.021             &  -0.086             &  -0.144             &  0.025              &   0.338\sym{*}     &  -0.047             \\
                    &(0.181)              &(0.200)              &(0.158)              &(0.164)              &(0.170)              &(0.165)              &(0.174)              &(0.154)              &(0.188)              &(0.144)              \\
\addlinespace
Short-Term Reversal &   0.038             &  -0.027             &   0.024             &   0.039             &   0.035             &   0.078             &  -0.004             &   0.016             &   0.016             &  -0.130\sym{**}    \\
                    &(0.075)              &(0.068)              &(0.062)              &(0.074)              &(0.062)              &(0.066)              &(0.063)              &(0.062)              &(0.071)              &(0.059)              \\
\addlinespace
Size                &   0.395\sym{***}   &   0.324\sym{***}    &   0.226\sym{***}   &   0.269\sym{***}   &   0.303\sym{***}   &   0.180\sym{**}    &   0.201\sym{***}   &   0.127\sym{*}     &   0.181\sym{***}   &   0.200\sym{***}   \\
                    &(0.058)              &(0.079)              &(0.066)              &(0.069)              &(0.068)              &(0.073)              &(0.069)              &(0.070)              &(0.066)              &(0.065)              \\
\addlinespace
Value               &  -0.366\sym{**}    &  -0.215             &  -0.242\sym{*}     &  -0.257\sym{*}     &  -0.323\sym{**}    &  -0.300\sym{*}     &  -0.301\sym{*}     &  -0.129            &  -0.174             &  -0.409\sym{***}   \\
                    &(0.143)              &(0.146)              &(0.137)              &(0.142)              &(0.144)              &(0.160)              &(0.160)              &(0.136)              &(0.138)              &(0.131)              \\
\addlinespace
Constant            &   0.772\sym{***}   &   0.541\sym{***}   &   0.605\sym{***}   &   0.570\sym{***}   &   0.539\sym{***}   &   0.466\sym{***}   &   0.400\sym{***}   &   0.321\sym{***}   &   0.320\sym{***}   &   0.224\sym{***}   \\
                    &(0.030)              &(0.032)              &(0.031)              &(0.032)              &(0.032)              &(0.030)              &(0.031)              &(0.029)              &(0.028)              &(0.024)              \\
\midrule
Average return      &   0.794             &   0.589             &   0.633             &   0.600             &   0.565             &   0.491             &   0.421             &   0.336             &   0.351             &   0.242             \\
Number of obs       &   5,535             &   5,535             &   5,535             &   5,535             &   5,535             &   5,535             &   5,535             &   5,535             &   5,535             &   5,535             \\
Adj R-squared       &   0.066             &   0.203             &   0.126             &   0.186             &   0.166             &   0.120             &   0.120             &   0.094             &   0.140             &   0.102             \\
\bottomrule
\multicolumn{11}{l}{\scriptsize Newey-West standard errors (10 lags) in parentheses}\\
\multicolumn{11}{l}{\scriptsize $^{*}$ $p<0.10$, $^{**}$ $p<0.05$, $^{***}$ $p<0.01$}\\
\end{tabularx}
}
\end{center}

\footnotesize{Note: Same as Table~\ref{tab:alpha_regression_all_ew_daily}, except that the regressors are the 13 JKP theme factors of \citet{JKP} (equal-weighted versions) and the sample ends on December 31, 2025.}
\end{table}

\begin{table}[t!]
\begin{center}
\caption{Alphas on JKP Theme Factors (Value-Weighted)}
\label{tab:alpha_regression_all_vw}
\scriptsize
{
\def\sym#1{\ifmmode^{#1}\else\(^{#1}\)\fi}
\setlength{\tabcolsep}{1pt}
\begin{tabularx}{\textwidth}{l *{10}{Y}}
\toprule
                    &               RIE&           ChatGPT&            LLaMA3&            LLaMA2&             LLaMA&           RoBERTa&              BERT&             SESTM&          Word2vec&              LMMD         \\
\midrule
Accruals            &  -0.074             &  -0.095             &  -0.054             &   -0.089     &   0.056             &   0.109             &   -0.006             &   0.128             &  -0.003             &  -0.017             \\
                    &(0.114)              &(0.111)              &(0.103)              &(0.121)              &(0.111)              &(0.115)              &(0.124)              &(0.128)              &(0.120)              &(0.087)              \\
\addlinespace
Debt Issuance       &  -0.272             &   -0.083             &  -0.100             &   -0.134             &   0.017             &   -0.197             &   -0.171             &  -0.438\sym{**}             &   0.086             &  -0.210             \\
                    &(0.192)              &(0.179)              &(0.201)              &(0.195)              &(0.199)              &(0.180)              &(0.184)              &(0.177)              &(0.184)              &(0.153)              \\
\addlinespace
Investment          &   0.254\sym{*}             &  0.164             &   0.187             &  0.134             &  0.089             &   0.389\sym{***}             &   0.377\sym{***}             &  0.009             &  0.002             &   0.467\sym{***}             \\
                    &(0.143)              &(0.138)              &(0.132)              &(0.124)              &(0.117)              &(0.116)              &(0.119)              &(0.118)              &(0.131)              &(0.098)              \\
\addlinespace
Low Leverage        &  -0.258\sym{**}    &  -0.120     &   -0.152             &  -0.116             &  -0.074             &  0.035             &  -0.149             &  -0.219\sym{*}             &  -0.358\sym{**}             &  -0.086             \\
                    &(0.127)              &(0.145)              &(0.144)              &(0.135)              &(0.147)              &(0.136)              &(0.162)              &(0.125)              &(0.144)              &(0.102)              \\
\addlinespace
Low Risk            &  -0.105\sym{**}             &  -0.126\sym{***}   &  -0.151\sym{***}             &  -0.218\sym{***}             &   -0.199\sym{***}             &  -0.002             &  -0.138\sym{***}    &  -0.008             &  -0.168\sym{***}             &   0.060             \\
                    &(0.042)              &(0.041)              &(0.039)              &(0.046)              &(0.048)              &(0.057)              &(0.049)              &(0.042)              &(0.048)              &(0.037)              \\
\addlinespace
Momentum            &  0.052             &   0.163\sym{***}             &   0.081\sym{*}             &   0.163\sym{***}             &   0.152\sym{***}     &   0.012             &  0.000             &   0.076\sym{*}             &  0.051             &   0.004             \\
                    &(0.042)              &(0.051)              &(0.046)              &(0.040)              &(0.042)              &(0.037)              &(0.051)              &(0.042)              &(0.053)              &(0.037)              \\
\addlinespace
Profit Growth       &   0.246\sym{**}    &  -0.048             &  -0.129             &  -0.334\sym{***}    &  -0.327\sym{***}             &  0.059             &   0.145             &  -0.110             &  -0.115             &  0.077             \\
                    &(0.113)              &(0.124)              &(0.124)              &(0.109)              &(0.116)              &(0.110)              &(0.124)              &(0.107)              &(0.122)              &(0.092)              \\
\addlinespace
Profitability       &  -0.174             &  -0.068             &   0.315\sym{**}             &   0.349\sym{**}     &  0.236             &   0.386\sym{***}             &   0.386\sym{***}    &   0.407\sym{***}    &   0.229             &  0.099             \\
                    &(0.163)              &(0.178)              &(0.145)              &(0.141)              &(0.160)              &(0.144)              &(0.133)              &(0.132)              &(0.162)              &(0.114)              \\
\addlinespace
Quality             &   0.302\sym{***}             &   0.684\sym{***}   &   0.201\sym{*}             &   0.190             &   0.297\sym{**}             &   0.194             &   0.210\sym{**}             &  0.150             &   0.254\sym{**}             &   0.417\sym{***}     \\
                    &(0.109)              &(0.121)              &(0.110)              &(0.116)              &(0.118)              &(0.120)              &(0.103)              &(0.104)              &(0.118)              &(0.093)              \\
\addlinespace
Seasonality         &  0.408\sym{***}             &   0.292             &  -0.258\sym{*}             &  -0.165             &   0.083             &   0.033             &  0.226             &   0.116             &   0.226    &   0.095             \\
                    &(0.152)              &(0.188)              &(0.149)              &(0.154)              &(0.162)              &(0.179)              &(0.170)              &(0.159)              &(0.198)              &(0.157)              \\
\addlinespace
Short-Term Reversal &   0.062             &  0.050             &  -0.027     &  0.011             &   0.109             &   0.030             &   0.043             &  0.143\sym{*}             &   0.142\sym{*}             &  -0.036    \\
                    &(0.064)              &(0.069)              &(0.067)              &(0.081)              &(0.074)              &(0.073)              &(0.087)              &(0.076)              &(0.081)              &(0.058)              \\
\addlinespace
Size                &   0.096\sym{*}    &  0.283\sym{***}             &   0.200\sym{***}             &   0.175\sym{***}    &   0.199\sym{***}             &   0.242\sym{***}             &   0.300\sym{***}    &   0.209\sym{***}     &   0.229\sym{***}     &   0.219\sym{***}             \\
                    &(0.058)              &(0.063)              &(0.063)              &(0.060)              &(0.053)              &(0.055)              &(0.059)              &(0.066)              &(0.050)              &(0.047)              \\
\addlinespace
Value               &  0.026             &  0.099             &  -0.227\sym{*}             &  -0.118             &   0.048             &  -0.077             &  -0.103             &   -0.117             &  -0.125             &  -0.153             \\
                    &(0.146)              &(0.163)              &(0.134)              &(0.125)              &(0.130)              &(0.111)              &(0.135)              &(0.131)              &(0.157)              &(0.101)              \\
\addlinespace
Constant            &   0.222\sym{***}   &   0.143\sym{***}     &   0.114\sym{***}   &   0.111\sym{***}   &   0.115\sym{***}   &   0.083\sym{***}   &   0.057\sym{**}    &   0.044             &   0.075\sym{***}             &   0.008   \\
                    &(0.027)              &(0.030)              &(0.029)              &(0.030)              &(0.031)              &(0.029)              &(0.028)              &(0.030)              &(0.028)              &(0.026)              \\
\midrule
Average return      &   0.230             &   0.164             &   0.118             &   0.117             &   0.130             &   0.098             &   0.071             &   0.055             &   0.085             &   0.021             \\
Number of obs       &   5,535             &   5,535             &   5,535             &   5,535             &   5,535             &   5,535             &   5,535             &   5,535             &   5,535             &   5,535             \\
Adj R-squared       &   0.024             &   0.060             &   0.019             &   0.023             &  0.025             &   0.049             &   0.048             &   0.061             &   0.024             &   0.077             \\
\bottomrule
\multicolumn{11}{l}{\scriptsize Newey-West standard errors (10 lags) in parentheses}\\
\multicolumn{11}{l}{\scriptsize $^{*}$ $p<0.10$, $^{**}$ $p<0.05$, $^{***}$ $p<0.01$}\\
\end{tabularx}
}
\end{center}
\footnotesize{Note: Same as Table~\ref{tab:alpha_regression_all_ew}, but for value-weighted portfolios and the value-weighted versions of the JKP theme factors.}
\end{table}

\subsection{Transaction Costs\label{sec:tcost}}

In the preceding sections, our evaluation focused on establishing the economic relevance and magnitude of the predictive content embedded in each representation, abstracting from transaction costs. To provide a first assessment of practical implementability, we also reported value-weighted portfolio strategies, which naturally concentrate on larger and more liquid stocks and thus mitigate implementation frictions associated with text-based return prediction.

An alternative approach to assessing practical viability is to evaluate equal-weighted portfolio strategies after explicitly accounting for transaction costs. To measure net performance, we construct a transaction cost model that allows for differential trading costs across stocks of different sizes. Following \citet{frazzini2018tradingcosts}, we assume daily transaction costs of 10 basis points (20 basis points) per 100\% turnover for large (small) stocks, where size is defined relative to the NYSE market capitalization 20$^{\text{th}}$ percentile.

In addition, we use a simple rule to reduce turnover following \citet{ke2019predicting}. Specifically, we construct trading signals using exponentially weighted calendar time (EWCT), which restricts portfolio rebalancing to a fixed fraction in each period.\footnote{An institutional investor can optimize portfolio weights by balancing the expected return implied by each stock's signal against the cost of adjusting its position.} This procedure amounts to assigning exponentially decaying weights to stocks based on the recency of their appearance in the news, thereby extending effective holding periods and further mitigating transaction costs.

\begin{table}[!htbp]
\begin{center}
\fontsize{9}{11}\selectfont
\caption{Transaction Costs: RIE Article Strategy\label{tab:tcost}}
\begin{tabular*}{\textwidth}{@{\extracolsep{\fill}}lcccccccccc}
\toprule
{} & \multicolumn{2}{c}{} &  &  Gross &  &        Gross &  &    Net &  &          Net \\
\cmidrule(lr){5-7} \cmidrule(lr){9-11}
$\gamma$ &  & Turnover (\%) &  & Return &  & Sharpe Ratio &  & Return &  & Sharpe Ratio \\
\midrule
0.10 &      &    16.61 &      &   4.39 &      &         2.07 &      &   2.16 &      &         1.02 \\
0.20 &      &    34.78 &      &   8.05 &      &         3.31 &      &   3.39 &      &         1.39 \\
0.30 &      &    53.27 &      &  11.45 &      &         4.19 &      &   4.32 &      &         1.58 \\
0.40 &      &    71.88 &      &  14.65 &      &         4.81 &      &   5.03 &      &         1.65 \\
0.50 &      &    90.53 &      &  17.69 &      &         5.26 &      &   5.58 &      &         1.66 \\
0.60 &      &   109.19 &      &  20.59 &      &         5.57 &      &   5.98 &      &         1.62 \\
0.70 &      &   127.86 &      &  23.36 &      &         5.79 &      &   6.27 &      &         1.55 \\
0.80 &      &   146.56 &      &  26.03 &      &         5.92 &      &   6.44 &      &         1.46 \\
0.90 &      &   165.38 &      &  28.60 &      &         5.98 &      &   6.50 &      &         1.36 \\
\bottomrule
\end{tabular*}
\end{center}
\footnotesize{Note: This table reports the transaction cost analysis for the RIE article strategy. Portfolios are constructed as equally weighted long-short EWCT portfolios, with the EWCT parameter denoted by $\gamma$. Average returns are reported in basis points per day, and Sharpe ratios are annualized. Portfolio average daily turnover is calculated as
$
\frac{1}{2T}\sum_{t=1}^T \left( \sum_i \left| w_{i,t+1} - \frac{w_{i,t}(1+y_{i,t+1})}{1+\sum_j w_{j,t}y_{j,t+1}} \right| \right).
$
}
\end{table}

Table~\ref{tab:tcost} evaluates the impact of transaction costs on the RIE trading strategy using ridge regressions. The table reports results for equally weighted long-short portfolios, with the EWCT smoothing parameter $\gamma$ governing portfolio turnover, such that only a $\gamma$ fraction of the portfolio is rebalanced each day.
As $\gamma$ increases, turnover rises sharply, and transaction costs increasingly offset the gains from news-based return prediction. Across the full range of $\gamma$, however, the RIE portfolio continues to deliver positive net returns and Sharpe ratios, even at relatively high turnover levels. For instance, at $\gamma=0.9$, the gross Sharpe ratio reaches 5.98, while the net Sharpe ratio remains 1.36 after transaction costs. The net Sharpe ratio peaks at 1.66 when $\gamma=0.5$, highlighting the importance of turnover control for practical implementation.

Table~\ref{tab:tcost_summary_sr} compares the full-sample net Sharpe ratios under the same rebalancing rule and size-based cost schedule. At each reported rebalancing rate, every contextual representation has a higher net Sharpe ratio than each word-based benchmark. At the lowest rate, Word2vec remains slightly profitable, while the SESTM and LMMD portfolios have negative net returns. RIE retains a positive net Sharpe ratio throughout the reported range while several OSE portfolios turn negative at higher rebalancing rates.

\begin{table}[!htbp]
\begin{center}
\scriptsize
\caption{Net Sharpe Ratios After Transaction Costs Across Models\label{tab:tcost_summary_sr}}
\setlength{\tabcolsep}{3pt}
\begin{tabularx}{\textwidth}{l*{10}{Y}}
\toprule
$\gamma$ & RIE & ChatGPT & LLaMA3 & LLaMA2 & LLaMA & RoBERTa & BERT & Word2vec & SESTM & LMMD \\
\midrule
0.10 & 1.02 & 0.71 & 0.91 & 0.82 & 0.75 & 0.57 & 0.19 & 0.05 & -0.05 & -0.49 \\
0.20 & 1.39 & 0.76 & 1.02 & 0.89 & 0.83 & 0.49 & 0.04 & -0.19 & -0.31 & -0.91 \\
0.30 & 1.58 & 0.72 & 1.00 & 0.86 & 0.78 & 0.32 & -0.14 & -0.48 & -0.58 & -1.29 \\
0.40 & 1.65 & 0.64 & 0.92 & 0.77 & 0.67 & 0.14 & -0.34 & -0.77 & -0.84 & -1.64 \\
0.50 & 1.66 & 0.54 & 0.81 & 0.65 & 0.52 & -0.04 & -0.55 & -1.03 & -1.08 & -1.96 \\
0.60 & 1.62 & 0.44 & 0.68 & 0.52 & 0.37 & -0.21 & -0.74 & -1.27 & -1.31 & -2.24 \\
0.70 & 1.55 & 0.33 & 0.55 & 0.38 & 0.21 & -0.37 & -0.93 & -1.48 & -1.51 & -2.49 \\
0.80 & 1.46 & 0.23 & 0.42 & 0.23 & 0.05 & -0.52 & -1.11 & -1.66 & -1.70 & -2.69 \\
0.90 & 1.36 & 0.12 & 0.28 & 0.09 & -0.12 & -0.66 & -1.28 & -1.83 & -1.88 & -2.86 \\
\bottomrule
\end{tabularx}

\end{center}
\footnotesize{Note: This table reports the transaction cost-adjusted performance of the news-based trading strategies across representations. Portfolios are equally weighted long-short portfolios constructed from full articles and formed using EWCT signals, with the smoothing parameter $\gamma$ governing portfolio turnover. Sharpe ratios are annualized and computed after accounting for transaction costs. Higher values of $\gamma$ correspond to higher turnover.}
\end{table}

\FloatBarrier

\subsection{Alternative Predictive Models\label{sec:rie_ml}}
Having established the robustness of the news-based signals and their predictive power under a ridge regression baseline, we next examine whether greater flexibility in the downstream prediction model can further enhance performance when applied to the same representation. Using the RIE coordinates throughout, we compare ridge regression to a set of alternative econometric and machine learning methods, Lasso, random forest, and neural networks, for predicting next-period stock returns.

The ridge and Lasso specifications follow standard penalized linear regressions, with regularization parameters selected on the rolling validation sample.\footnote{For ridge regression, the penalty parameter is chosen from a log-uniform grid spanning $10^{-1}$ to $10^{8}$, scaled by sample size and feature dimension. For Lasso, the penalty is selected from a log-uniform grid spanning $10^{-4}$ to $10^{5}$.} Random forests are implemented as regression forests designed to accommodate the high dimensionality of the feature space, using large ensembles with subsampling, leaf-size, and depth constraints chosen via grid search.\footnote{The random forest consists of 10{,}000 trees. The minimum number of samples per leaf is selected from $\{25, 50, 100\}$, the subsample ratio from $\{0.5, 0.8\}$, and the maximum depth from $\{10, 20, 30\}$. The number of candidate features per split is selected from $\{\sqrt{P}, P/3, P/5, P/10, P/20\}$, where $P$ is the number of predictors; feature counts are rounded down to integers with a minimum of one.} The neural network specification is a feedforward multilayer perceptron with three hidden layers of decreasing width, trained using stochastic gradient descent with explicit regularization and early stopping.\footnote{The network has three hidden layers with 256, 64, and 8 neurons. Each hidden layer uses batch normalization, ReLU activation, and dropout, with the dropout rate selected from $\{0.1, 0.2, 0.35, 0.5\}$, the $\ell_2$ penalty selected from $\{10^{-5}, 10^{-4}, 10^{-3}\}$, and the learning rate from $\{10^{-3}, 10^{-4}\}$. Training employs early stopping based on validation mean squared error with a patience of 10 epochs, restoring the best-performing weights.}

For each model, we construct quintile portfolios based on predicted cross-sectional returns and compute the corresponding Sharpe ratios, which are reported in Table~\ref{tab:ml_models}.
Lasso and ridge deliver nearly identical performance. Following \citet{shen2025can}, we rely on $\ell_2$ regularization, implemented via explicit penalties or early stopping, when training neural networks.

Random forest and neural networks deliver the strongest results under equal weighting, with random forest achieving the highest long-short Sharpe ratio of 6.27. In the value-weighted specification, random forest again outperforms all competing models with a Sharpe ratio of 1.87, while neural networks continue to deliver strong performance.

\begin{table}[!htbp]
\begin{center}
\fontsize{9}{11}\selectfont
\caption{RIE Performance across Predictive Models\label{tab:ml_models}}
\begin{tabular*}{\textwidth}{@{\extracolsep{\fill}}lcccccccccccccccc}
\toprule
&&\multicolumn{7}{c}{Ridge}&&\multicolumn{7}{c}{Lasso}\\
\cmidrule(lr){3-9} \cmidrule(lr){11-17}
{} &  & \multicolumn{3}{c}{EW} &  & \multicolumn{3}{c}{VW} &  & \multicolumn{3}{c}{EW} &  & \multicolumn{3}{c}{VW} \\
\cmidrule(lr){3-5}  \cmidrule(lr){7-9} \cmidrule(lr){11-13}  \cmidrule(lr){15-17}
{} &  &          Long & Short &  L-S &  &          Long & Short &  L-S &  &  Long & Short &  L-S &  &  Long & Short &  L-S \\
\midrule
Ret &      &          0.57 & -0.21 & 0.78 &      &          0.29 &  0.06 & 0.23 &      &  0.56 & -0.22 & 0.78 &      &  0.30 &  0.06 & 0.23 \\
Std &      &          0.22 &  0.24 & 0.13 &      &          0.20 &  0.22 & 0.14 &      &  0.22 &  0.24 & 0.13 &      &  0.20 &  0.22 & 0.14 \\
SR  &      &          2.56 & -0.87 & 5.98 &      &          1.45 &  0.28 & 1.72 &      &  2.50 & -0.90 & 5.94 &      &  1.48 &  0.29 & 1.71 \\[1ex]
&&\multicolumn{7}{c}{RF}&&\multicolumn{7}{c}{NN}\\
\cmidrule(lr){3-9} \cmidrule(lr){11-17}
{} &  & \multicolumn{3}{c}{EW} &  & \multicolumn{3}{c}{VW} &  & \multicolumn{3}{c}{EW} &  & \multicolumn{3}{c}{VW} \\
\cmidrule(lr){3-5}  \cmidrule(lr){7-9} \cmidrule(lr){11-13}  \cmidrule(lr){15-17}
{} &  & Long & Short &  L-S &  & Long & Short &  L-S &  & Long & Short &  L-S &  & Long & Short &  L-S \\
\midrule
Ret &      & 0.63 & -0.26 & 0.89 &      & 0.35 &  0.08 & 0.27 &      & 0.65 & -0.25 & 0.89 &      & 0.35 &  0.11 & 0.24 \\
Std &      & 0.23 &  0.25 & 0.14 &      & 0.22 &  0.22 & 0.15 &      & 0.23 &  0.25 & 0.14 &      & 0.21 &  0.22 & 0.15 \\
SR  &      & 2.75 & -1.04 & 6.27 &      & 1.61 &  0.35 & 1.87 &      & 2.82 & -0.99 & 6.18 &      & 1.70 &  0.49 & 1.62 \\[1ex]
\bottomrule
\end{tabular*}
\end{center}
\footnotesize{Note: This table compares equal- and value-weighted long-short portfolio performance across four prediction models applied to RIE: ridge regression, Lasso, random forest, and neural networks.}
\end{table}
\FloatBarrier

Overall, while nonlinear machine learning methods deliver strong portfolio performance, their relative success depends on modeling choices and portfolio construction. To remain conservative and transparent, and to emphasize the contribution of the text representations rather than the choice of prediction algorithm, we therefore carry our main analysis through ridge regression.

\FloatBarrier
\subsection{Look-Ahead Bias in News Forecasts\label{sec:lookahead}}

A central concern in evaluating these news forecasts is look-ahead bias, the possibility that models are exposed during training to information realized after a given news event, and that their predictions reflect memorized outcomes rather than inference based on contemporaneous text.
For example, suppose an investor gives ChatGPT a 2014 news article about Tesla and asks how the company's prospects looked at the time. ChatGPT might give a favorable assessment partly because it learned during pretraining how Tesla subsequently performed. An investor reading the same article in 2014 would have had no such hindsight.
The concern is not hypothetical. \citet{sarkarvafa2024lookahead} document that pretrained language models memorize economic and financial data at scale, and \citet{tragoudaras2025leakage} show that sentence embeddings carry information about the embedding model's training data, so stored pretraining information can surface in hidden-state representations as well as in generated answers. \citet{lopezlira2025memorization} further document that LLMs can recall realized economic and financial outcomes and that memorization extends to embeddings. When realized outcomes have entered the training data, predictive accuracy alone cannot distinguish inference based on contemporaneous information from recall of subsequent outcomes. In pre-cutoff data, headline sentiment predicts next-day returns more strongly when the model is more likely to recall the realized return, and the sentiment signal remains predictive after the cutoff \citep{gaojiangyan2026lookahead}.

This concern is a threat to measurement validity. If the embedding encodes subsequent outcomes, return predictability does not show that the contemporaneous news was informative. RIE may be more exposed than OSE as answering economic questions can draw more extensively on knowledge accumulated during pretraining. We evaluate this concern using model-specific knowledge cutoffs, article-level exposure regressions, and article anonymization.

\citet{he2025chronologically} address the same concern by constructing chronologically consistent large language models that restrict training data to information available up to each point in time and generate timestamped embeddings. Following our return-prediction framework, they form decile long-short portfolios based on next-day return forecasts. Despite relying exclusively on historically available text and thus eliminating exposure to future information, these models achieve portfolio performance comparable to that of state-of-the-art LLMs that do not impose such restrictions (e.g., LLaMA3). This evidence suggests that a substantial part of news-based return predictability comes from contemporaneous text.\footnote{It is worth noting that their models are considerably smaller than the ones we use, so we treat this evidence as a reference point for our tests of look-ahead bias in the news forecasts.}

\subsubsection{Knowledge Cutoff Windows\label{sec:knowledge_cutoff_windows}}

A stringent test of the economic relevance of look-ahead bias is to evaluate model performance on data that postdate the training cutoffs of the language models. To this end, we extend the evaluation sample through March 2026, allowing us to examine performance before and after the knowledge cutoff of each model. Among the language models, the cutoffs range from 2018 for BERT to December 2023 for RIE.\footnote{We use documented training-data cutoffs where available. The LLaMA2 13B base model has a September 2022 pretraining cutoff, as reported in the \href{https://huggingface.co/meta-llama/Llama-2-13b-hf\#training-data}{Meta model card}. The original LLaMA reports no cutoff, so we use August 2022, the date of the latest Wikipedia dumps in its training data \citep{LLaMA}. BERT's Wikipedia snapshot date is undocumented, so we use January 1--November 2, 2018 as its cutoff window, taking Google's \href{https://research.google/blog/open-sourcing-bert-state-of-the-art-pre-training-for-natural-language-processing/}{public-release announcement} as a conservative upper bound. Word2vec is not a language model, but its fastText vectors are also pretrained on a fixed corpus, so we assign it a window spanning June 2017, the date of the Wikipedia snapshot in that corpus (Internet Appendix~\ref{app:nonllm_benchmarks}).} Therefore, the post-cutoff period ranges from approximately two years for RIE to approximately seven years for RoBERTa and BERT, and about nine years for Word2vec.

We split the sample into pre- and post-cutoff subsamples. Each cutoff is a window rather than a single date: the pre-cutoff sample ends at the start of each model's cutoff window, the post-cutoff sample begins after the window ends, and articles inside the window are excluded because their exposure is ambiguous. For models with a documented pretraining cutoff, articles published afterward could not have entered the pretraining corpus, providing a clean out-of-sample evaluation.

\begin{table}
\begin{center}
\setlength{\smallskipamount}{2pt plus 1pt minus 1pt}
\caption{Portfolio Performance Before and After Knowledge Cutoff Windows\label{tab:lookahead}}
\fontsize{7}{8.4}\selectfont
\renewcommand{\arraystretch}{0.90}
\begin{tabular*}{\textwidth}{@{\extracolsep{\fill}}lcccccccccccc}
\toprule
\multicolumn{13}{l}{\textbf{Panel A: RIE}} \\
\midrule
Period &  & \multicolumn{3}{c}{2004-01-01 to 2026-03-31} &  & \multicolumn{3}{c}{2004-01-01 to 2023-12-01} &  & \multicolumn{3}{c}{2023-12-31 to 2026-03-31} \\
\cmidrule(lr){3-5}  \cmidrule(lr){7-9} \cmidrule(lr){11-13}
{} &  &                     Long & Short &  L-S &  &                     Long & Short &  L-S &  &                     Long & Short &  L-S \\
\midrule
Ret &      &                     0.57 & -0.21 & 0.78 &      &                     0.58 & -0.22 & 0.80 &      &                     0.47 & -0.15 & 0.63 \\
Std &      &                     0.22 &  0.24 & 0.13 &      &                     0.22 &  0.24 & 0.13 &      &                     0.24 &  0.25 & 0.17 \\
SR  &      &                     2.56 & -0.87 & 5.98 &      &                     2.62 & -0.93 & 6.38 &      &                     2.01 & -0.60 & 3.73 \\
\end{tabular*}
\smallskip

\begin{tabular*}{\textwidth}{@{\extracolsep{\fill}}lcccccccccccc}
\multicolumn{13}{l}{\textbf{Panel B: ChatGPT}} \\
\midrule
Period &  & \multicolumn{3}{c}{2004-01-01 to 2026-03-31} &  & \multicolumn{3}{c}{2004-01-01 to 2021-09-01} &  & \multicolumn{3}{c}{2021-09-30 to 2026-03-31} \\
\cmidrule(lr){3-5}  \cmidrule(lr){7-9} \cmidrule(lr){11-13}
{} &  &                     Long & Short &  L-S &  &                     Long & Short &  L-S &  &                     Long & Short &  L-S \\
\midrule
Ret &      &                     0.44 & -0.15 & 0.59 &      &                     0.44 & -0.11 & 0.54 &      &                     0.44 & -0.32 & 0.76 \\
Std &      &                     0.22 &  0.26 & 0.15 &      &                     0.21 &  0.24 & 0.13 &      &                     0.23 &  0.31 & 0.22 \\
SR  &      &                     2.02 & -0.59 & 3.82 &      &                     2.05 & -0.43 & 4.15 &      &                     1.93 & -1.03 & 3.41 \\
\end{tabular*}
\smallskip

\begin{tabular*}{\textwidth}{@{\extracolsep{\fill}}lcccccccccccc}
\multicolumn{13}{l}{\textbf{Panel C: LLaMA3}} \\
\midrule
Period &  & \multicolumn{3}{c}{2004-01-01 to 2026-03-31} &  & \multicolumn{3}{c}{2004-01-01 to 2023-03-01} &  & \multicolumn{3}{c}{2023-03-31 to 2026-03-31} \\
\cmidrule(lr){3-5}  \cmidrule(lr){7-9} \cmidrule(lr){11-13}
{} &  &                     Long & Short &  L-S &  &                     Long & Short &  L-S &  &                     Long & Short &  L-S \\
\midrule
Ret &      &                     0.48 & -0.16 & 0.64 &      &                     0.46 & -0.12 & 0.58 &      &                     0.61 & -0.36 & 0.97 \\
Std &      &                     0.22 &  0.25 & 0.14 &      &                     0.22 &  0.25 & 0.13 &      &                     0.22 &  0.29 & 0.21 \\
SR  &      &                     2.15 & -0.64 & 4.47 &      &                     2.05 & -0.51 & 4.48 &      &                     2.84 & -1.23 & 4.70 \\
\end{tabular*}
\smallskip

\begin{tabular*}{\textwidth}{@{\extracolsep{\fill}}lcccccccccccc}
\multicolumn{13}{l}{\textbf{Panel D: LLaMA2}} \\
\midrule
Period &  & \multicolumn{3}{c}{2004-01-01 to 2026-03-31} &  & \multicolumn{3}{c}{2004-01-01 to 2022-09-01} &  & \multicolumn{3}{c}{2022-09-30 to 2026-03-31} \\
\cmidrule(lr){3-5}  \cmidrule(lr){7-9} \cmidrule(lr){11-13}
{} &  &                     Long & Short &  L-S &  &                     Long & Short &  L-S &  &                     Long & Short &  L-S \\
\midrule
Ret &      &                     0.45 & -0.15 & 0.60 &      &                     0.45 & -0.10 & 0.55 &      &                     0.50 & -0.33 & 0.84 \\
Std &      &                     0.22 &  0.26 & 0.15 &      &                     0.22 &  0.25 & 0.14 &      &                     0.22 &  0.30 & 0.21 \\
SR  &      &                     2.07 & -0.57 & 4.01 &      &                     2.05 & -0.41 & 4.05 &      &                     2.34 & -1.13 & 4.06 \\
\end{tabular*}
\smallskip

\begin{tabular*}{\textwidth}{@{\extracolsep{\fill}}lcccccccccccc}
\multicolumn{13}{l}{\textbf{Panel E: LLaMA}} \\
\midrule
Period &  & \multicolumn{3}{c}{2004-01-01 to 2026-03-31} &  & \multicolumn{3}{c}{2004-01-01 to 2022-08-01} &  & \multicolumn{3}{c}{2022-08-31 to 2026-03-31} \\
\cmidrule(lr){3-5}  \cmidrule(lr){7-9} \cmidrule(lr){11-13}
{} &  &                     Long & Short &  L-S &  &                     Long & Short &  L-S &  &                     Long & Short &  L-S \\
\midrule
Ret &      &                     0.43 & -0.14 & 0.57 &      &                     0.41 & -0.10 & 0.51 &      &                     0.52 & -0.32 & 0.84 \\
Std &      &                     0.22 &  0.26 & 0.15 &      &                     0.22 &  0.25 & 0.13 &      &                     0.22 &  0.29 & 0.20 \\
SR  &      &                     1.97 & -0.54 & 3.87 &      &                     1.90 & -0.41 & 3.89 &      &                     2.38 & -1.11 & 4.17 \\
\end{tabular*}
\smallskip

\begin{tabular*}{\textwidth}{@{\extracolsep{\fill}}lcccccccccccc}
\multicolumn{13}{l}{\textbf{Panel F: RoBERTa}} \\
\midrule
Period &  & \multicolumn{3}{c}{2004-01-01 to 2026-03-31} &  & \multicolumn{3}{c}{2004-01-01 to 2019-02-01} &  & \multicolumn{3}{c}{2019-02-28 to 2026-03-31} \\
\cmidrule(lr){3-5}  \cmidrule(lr){7-9} \cmidrule(lr){11-13}
{} &  &                     Long & Short &  L-S &  &                     Long & Short &  L-S &  &                     Long & Short &  L-S \\
\midrule
Ret &      &                     0.41 & -0.09 & 0.50 &      &                     0.36 & -0.02 & 0.38 &      &                     0.49 & -0.26 & 0.75 \\
Std &      &                     0.22 &  0.25 & 0.14 &      &                     0.21 &  0.22 & 0.10 &      &                     0.25 &  0.30 & 0.20 \\
SR  &      &                     1.84 & -0.37 & 3.55 &      &                     1.75 & -0.08 & 3.63 &      &                     1.98 & -0.87 & 3.83 \\
\end{tabular*}
\smallskip

\begin{tabular*}{\textwidth}{@{\extracolsep{\fill}}lcccccccccccc}
\multicolumn{13}{l}{\textbf{Panel G: BERT}} \\
\midrule
Period &  & \multicolumn{3}{c}{2004-01-01 to 2026-03-31} &  & \multicolumn{3}{c}{2004-01-01 to 2018-01-01} &  & \multicolumn{3}{c}{2018-11-02 to 2026-03-31} \\
\cmidrule(lr){3-5}  \cmidrule(lr){7-9} \cmidrule(lr){11-13}
{} &  &                     Long & Short &  L-S &  &                     Long & Short &  L-S &  &                     Long & Short &  L-S \\
\midrule
Ret &      &                     0.37 & -0.05 & 0.42 &      &                     0.35 &  0.05 & 0.30 &      &                     0.43 & -0.22 & 0.65 \\
Std &      &                     0.22 &  0.25 & 0.14 &      &                     0.21 &  0.22 & 0.10 &      &                     0.25 &  0.30 & 0.19 \\
SR  &      &                     1.67 & -0.21 & 3.02 &      &                     1.68 &  0.23 & 2.90 &      &                     1.73 & -0.74 & 3.43 \\
\end{tabular*}
\smallskip

\begin{tabular*}{\textwidth}{@{\extracolsep{\fill}}lcccccccccccc}

\multicolumn{13}{l}{\textbf{Panel H: Word2vec}} \\
\midrule
Period &  & \multicolumn{3}{c}{2004-01-01 to 2026-03-31} &  & \multicolumn{3}{c}{2004-01-01 to 2017-06-01} &  & \multicolumn{3}{c}{2017-06-30 to 2026-03-31} \\
\cmidrule(lr){3-5}  \cmidrule(lr){7-9} \cmidrule(lr){11-13}
{} &  &                     Long & Short &  L-S &  &                     Long & Short &  L-S &  &                     Long & Short &  L-S \\
\midrule
Ret &      &                     0.33 & -0.01 & 0.34 &      &                     0.34 &  0.07 & 0.27 &      &                     0.32 & -0.14 & 0.47 \\
Std &      &                     0.22 &  0.25 & 0.13 &      &                     0.21 &  0.23 & 0.10 &      &                     0.24 &  0.27 & 0.17 \\
SR  &      &                     1.49 & -0.05 & 2.58 &      &                     1.60 &  0.31 & 2.59 &      &                     1.34 & -0.52 & 2.75 \\
\bottomrule
\end{tabular*}
\end{center}
\footnotesize{Note: This table reports the performance of equal-weighted quintile long-short portfolios, along with their respective long and short legs, for each pretrained representation. Performance is evaluated over three periods: the full sample, the pre-cutoff period ending at the start of each model's knowledge cutoff window, and the post-cutoff period beginning after the window ends. News published inside the window is excluded. BERT's window uses its public-release announcement as a conservative upper bound.}
\end{table}

Table~\ref{tab:lookahead} reports equal-weighted portfolio performance for the full, pre-cutoff, and post-cutoff samples. RIE's Sharpe ratio declines from 6.38 before its December 2023 cutoff window to 3.73 afterward, the largest pre-to-post decline among the reported representations. ChatGPT also declines from 4.15 to 3.41, whereas the post-cutoff estimates for the other models are at least as large as their pre-cutoff values. For example, LLaMA3 rises from 4.48 to 4.70 and BERT from 2.90 to 3.43. This pattern is consistent with RIE relying more heavily on stored model knowledge. Our gross portfolio Sharpe ratios express the economic magnitude of the forecasts under a common trading rule. For RIE, the post-cutoff ratio of 3.73 measures that magnitude on articles published after pretraining.

An investor's net performance would also depend on trading costs, risk limits, and how the investor uses the forecasts to set portfolio weights (Section~\ref{sec:tcost}). RIE's incremental signal relative to OSE in Section~\ref{sec:complementary} also holds in the post-cutoff period, as shown in Internet Appendix~\ref{app:post_cutoff_spanning}.
\subsubsection{Training-Corpus Exposure Regressions\label{sec:exposure_reg}}
Having established that predictability persists after each model's knowledge cutoff, we next move the cutoff comparison from the portfolio level to the article level. The portfolio comparison shows whether predictability survives the cutoff, but the pre- and post-cutoff samples also differ in market conditions and in the mix of firms and articles, so a change in performance cannot be attributed to memorization alone.
To adjust for observable differences in the firms and articles across periods, we regress article-level prediction errors on a cutoff indicator and observed article and firm characteristics.
The coefficient measures the difference in forecast errors between the pre- and post-cutoff articles.
This design follows \citet{nageltsengxiu2026}, who compare LLM forecasts across the training cutoff with task-level controls.

We begin by rank-normalizing the realized return label and each model's return forecast within each trading date to the common interval $[-1,1]$ to put outcomes and forecasts on the same scale, making prediction errors comparable across models and dates. We then define the squared prediction error, $Q_{it,m}$, as the squared difference between the normalized realized-return rank and forecast rank for article $i$ on date $t$ under model $m$.

For each pretrained model, the exposure indicator $d_{it,m}$ equals one when article $i$ predates that window and zero when it postdates the window. We then estimate
\begin{equation}
Q_{it,m} = \alpha_m + \lambda_m\, d_{it,m} + \Gamma_{it}'\eta_m + \varepsilon_{it,m},
\label{eq:exposure}
\end{equation}
and add text controls, firm characteristics, and firm fixed effects progressively. The text controls are log article length and news coverage, measured as the number of articles about the same firm on the same trading date.

If a model has memorized outcomes for articles in its training corpus, its forecasts for those articles should be more accurate, so an exposure-related advantage appears as $\lambda_m < 0$.
In Table~\ref{tab:exposure_qsq}, RIE's exposure coefficient is negative in all four specifications, but significant at the 5 percent level only in the specification with firm controls and no firm fixed effects. With firm fixed effects, the estimate shrinks in magnitude from $-0.0109$ to $-0.0039$ and is statistically insignificant. All contextual OSE coefficients are positive except one that is indistinguishable from zero, indicating higher rather than lower prediction errors for pre-cutoff articles.

The indicator identifies this effect if, conditional on the controls, pre- and post-cutoff articles differ only in their eligibility for exposure.
This assumption fails if the two periods differ in market conditions, such as the volatility environment. Article and firm characteristics do not absorb such differences, so they enter $\lambda_m$ alongside exposure. We therefore use placebo regressions for SESTM and LMMD to gauge this channel. These benchmarks use no pretrained language model. Assigning them the September 2021 and December 2023 cutoff windows of ChatGPT and RIE shows how their forecast errors vary across the same periods.

Both word-based benchmarks have positive placebo coefficients in every specification with controls at both cutoffs. The SESTM estimates are significant at the 1 percent level, while the LMMD estimates are small and statistically insignificant. Higher pre-cutoff errors can thus arise even for models without language-model pretraining. If the earlier period was also harder for the pretrained models to forecast, that calendar effect would push their coefficients upward and could mask an accuracy gain from exposure. A positive OSE coefficient is therefore compatible with some look-ahead bias.

RIE's estimated forecast errors are lower before its cutoff in all four specifications. This pattern provides suggestive evidence of look-ahead bias in RIE's pre-cutoff news forecasts. Only the specification with firm controls and without firm fixed effects distinguishes RIE's coefficient from zero at the 5 percent level.

\begin{table}[t!]
\begin{center}
\caption{Training-Corpus Exposure and Squared Prediction Errors}\label{tab:exposure_qsq}
\scriptsize
{
\def\sym#1{\ifmmode^{#1}\else\(^{#1}\)\fi}
\setlength{\tabcolsep}{1pt}
\begin{tabularx}{\textwidth}{l *{4}{Y} @{\hspace{1.5em}} *{4}{Y}}
\toprule
                    & (1)& (2)& (3)& (4)& (1)& (2)& (3)& (4) \\
\midrule
&\multicolumn{4}{c}{RIE (Dec 2023)}&\multicolumn{4}{c}{LLaMA3 (Mar 2023)} \\
\cmidrule(lr){2-5}\cmidrule(lr){6-9}
Exposure            & -0.0043& -0.0039& -0.0109\sym{**}& -0.0039& +0.0052& +0.0039& +0.0030& +0.0187\sym{***} \\
                    & (0.0037)& (0.0039)& (0.0047)& (0.0048)& (0.0039)& (0.0041)& (0.0047)& (0.0050) \\
Observations (mn)   & 3.44& 3.44& 2.82& 2.82& 3.49& 3.41& 2.81& 2.81 \\
$R^2$               & 0.000& 0.002& 0.025& 0.037& 0.000& 0.002& 0.025& 0.042 \\
\addlinespace
&\multicolumn{4}{c}{LLaMA2 (Sep 2022)}&\multicolumn{4}{c}{LLaMA (Aug 2022)} \\
\cmidrule(lr){2-5}\cmidrule(lr){6-9}
Exposure            & +0.0037& +0.0022& -0.0004& +0.0171\sym{***}& +0.0050& +0.0036& +0.0022& +0.0185\sym{***} \\
                    & (0.0038)& (0.0039)& (0.0044)& (0.0050)& (0.0037)& (0.0038)& (0.0043)& (0.0048) \\
Observations (mn)   & 3.50& 3.41& 2.81& 2.81& 3.49& 3.41& 2.81& 2.81 \\
$R^2$               & 0.000& 0.002& 0.027& 0.045& 0.000& 0.001& 0.025& 0.043 \\
\addlinespace
&\multicolumn{4}{c}{RoBERTa (Feb 2019)}&\multicolumn{4}{c}{BERT (Jan--Nov 2, 2018)} \\
\cmidrule(lr){2-5}\cmidrule(lr){6-9}
Exposure            & +0.0086\sym{**}& +0.0120\sym{***}& +0.0123\sym{***}& +0.0307\sym{***}& +0.0083\sym{**}& +0.0084\sym{**}& +0.0031& +0.0157\sym{***} \\
                    & (0.0035)& (0.0039)& (0.0044)& (0.0043)& (0.0035)& (0.0036)& (0.0040)& (0.0041) \\
Observations (mn)   & 3.52& 3.41& 2.81& 2.81& 3.30& 3.29& 2.71& 2.71 \\
$R^2$               & 0.000& 0.001& 0.024& 0.040& 0.000& 0.001& 0.022& 0.038 \\
\addlinespace
&\multicolumn{4}{c}{ChatGPT (Sep 2021)}&\multicolumn{4}{c}{Word2vec (Jun 2017)} \\
\cmidrule(lr){2-5}\cmidrule(lr){6-9}
Exposure            & +0.0144\sym{*}& +0.0131\sym{*}& +0.0092& +0.0246\sym{***}& +0.0048& +0.0059\sym{*}& +0.0011& +0.0127\sym{***} \\
                    & (0.0075)& (0.0076)& (0.0079)& (0.0088)& (0.0033)& (0.0035)& (0.0038)& (0.0037) \\
Observations (mn)   & 3.49& 3.41& 2.81& 2.81& 3.49& 3.41& 2.80& 2.80 \\
$R^2$               & 0.000& 0.001& 0.024& 0.041& 0.000& 0.013& 0.033& 0.048 \\
\addlinespace
&\multicolumn{4}{c}{SESTM (placebo, Sep 2021)}&\multicolumn{4}{c}{LMMD (placebo, Sep 2021)} \\
\cmidrule(lr){2-5}\cmidrule(lr){6-9}
Exposure            & -0.0018& +0.0229\sym{***}& +0.0210\sym{***}& +0.0251\sym{***}& +0.0033& +0.0020& +0.0035& +0.0062 \\
                    & (0.0033)& (0.0049)& (0.0054)& (0.0054)& (0.0033)& (0.0034)& (0.0039)& (0.0038) \\
Observations (mn)   & 3.60& 3.37& 2.78& 2.78& 3.49& 3.41& 2.81& 2.81 \\
$R^2$               & 0.000& 0.010& 0.028& 0.040& 0.000& 0.001& 0.016& 0.030 \\
\addlinespace
&\multicolumn{4}{c}{SESTM (placebo, Dec 2023)}&\multicolumn{4}{c}{LMMD (placebo, Dec 2023)} \\
\cmidrule(lr){2-5}\cmidrule(lr){6-9}
Exposure            & -0.0018& +0.0417\sym{***}& +0.0435\sym{***}& +0.0460\sym{***}& +0.0031& +0.0027& +0.0030& +0.0030 \\
                    & (0.0034)& (0.0054)& (0.0062)& (0.0062)& (0.0036)& (0.0037)& (0.0042)& (0.0042) \\
Observations (mn)   & 3.60& 3.38& 2.78& 2.78& 3.50& 3.41& 2.81& 2.81 \\
$R^2$               & 0.000& 0.010& 0.028& 0.040& 0.000& 0.001& 0.016& 0.030 \\
\midrule
Text controls       & & \checkmark& \checkmark& \checkmark& & \checkmark& \checkmark& \checkmark \\
Firm controls       & & & \checkmark& \checkmark& & & \checkmark& \checkmark \\
Firm FE             & & & & \checkmark& & & & \checkmark \\
\bottomrule
\multicolumn{9}{p{\dimexpr\linewidth-2\tabcolsep\relax}}{\scriptsize Standard errors in parentheses, two-way clustered by date and firm, with a Bartlett-kernel HAC adjustment (21 lags) \citep{thompson2011}}\\
\multicolumn{9}{l}{\scriptsize $^{*}$ $p<0.10$, $^{**}$ $p<0.05$, $^{***}$ $p<0.01$}\\
\end{tabularx}
}
\vspace{0.6em}

\end{center}
\footnotesize{
Note: This table reports article-level regressions of squared prediction errors on each model's training-corpus exposure indicator. The dependent variable is the squared difference between the realized return and the forecast after both are rank-normalized to $[-1,1]$ within each trading date. Exposure equals one for articles dated before the model's training-cutoff window (in parentheses in each block header) and zero for articles dated after it. Articles inside the window are excluded. A negative coefficient means lower errors on pre-cutoff articles. SESTM and LMMD have no pretraining cutoff and use the September 2021 and December 2023 windows as placebo comparisons. Specification (1) has no controls, (2) adds news coverage and log article length, (3) adds log size, book-to-market, momentum, return volatility, log dollar volume, and Amihud illiquidity, and (4) adds firm fixed effects.
}
\end{table}

\FloatBarrier

\subsubsection{Anonymized News\label{sec:anonymization}}
The knowledge-cutoff and exposure analyses evaluate leakage over calendar time. Anonymization instead targets the channel through which leakage operates. \citet{lookaheadbias} distinguish two ways in which a model's stored knowledge of a named company can contaminate a text-based signal: the model may recall the returns that followed a specific article, which is look-ahead bias in the strict sense, or its general knowledge of the company may interfere with its reading of the text, which they call a distraction effect.
Both channels require the model to know which firm the article concerns.
Masking identifiers makes it harder for the model to associate an article with a particular firm, although the event narrative can still supply clues.
 Our approach builds on their pattern-based algorithms, which identify official company names and product references using the Google Knowledge Graph, and extends them by incorporating a broader set of masking criteria. In addition to company and product names, we systematically anonymize individual identities, dates, and other salient identifiers. This comprehensive masking strategy is designed to limit the extent to which the model can associate input text with memorized training data, thereby reducing potential sources of bias. However, \citet{lopezlira2025memorization} show that LLMs can reconstruct masked entities from contextual clues. As an additional conservative check, we therefore prompt LLaMA 3.1 8B Instruct to infer the masked company name from the anonymized text. We classify observations for which the model correctly identifies the company as cases where anonymization is not verified. Details of the anonymization procedure are provided in Internet Appendix~\ref{app:anonymization}.
The masking procedure obscures firm identity in most articles, with the model recovering the correct company name in only about 22\% of cases.

\begin{table}[!htbp]
\begin{center}
\caption{Impact of Anonymization on Portfolio Performance\label{tab:masked_news}}
\fontsize{9}{11}\selectfont

\begin{tabular*}{\textwidth}{@{\extracolsep{\fill}}lcccccccccccccccc}
\toprule
\multicolumn{17}{l}{\textbf{Panel A: RIE}} \\
\midrule
&&\multicolumn{7}{c}{RIE}&&\multicolumn{7}{c}{RIE filtered}\\
\cmidrule(lr){3-9} \cmidrule(lr){11-17}
{} &  & \multicolumn{3}{c}{EW} &  & \multicolumn{3}{c}{VW} &  & \multicolumn{3}{c}{EW} &  & \multicolumn{3}{c}{VW} \\
\cmidrule(lr){3-5}  \cmidrule(lr){7-9} \cmidrule(lr){11-13}  \cmidrule(lr){15-17}
{} &  & Long & Short &  L-S &  & Long & Short &  L-S &  &       Long & Short &  L-S &  &       Long & Short &  L-S \\
\midrule
Ret &      &          0.57 & -0.21 & 0.78 &      &          0.29 &  0.06 & 0.23 &      &  0.54 & -0.23 & 0.76 &      &  0.28 &  0.07 & 0.21 \\
Std &      &          0.22 &  0.24 & 0.13 &      &          0.20 &  0.22 & 0.14 &      &  0.22 &  0.25 & 0.15 &      &  0.21 &  0.22 & 0.15 \\
SR  &      &          2.56 & -0.87 & 5.98 &      &          1.45 &  0.28 & 1.72 &      &  2.40 & -0.93 & 5.20 &      &  1.36 &  0.31 & 1.41 \\
\bottomrule
\end{tabular*}
\bigskip

\begin{tabular*}{\textwidth}{@{\extracolsep{\fill}}lcccccccccccccccc}
\toprule
\multicolumn{17}{l}{\textbf{Panel B: LLaMA3}} \\
\midrule
&&\multicolumn{7}{c}{LLaMA3}&&\multicolumn{7}{c}{LLaMA3 masked}\\
\cmidrule(lr){3-9} \cmidrule(lr){11-17}
{} &  & \multicolumn{3}{c}{EW} &  & \multicolumn{3}{c}{VW} &  & \multicolumn{3}{c}{EW} &  & \multicolumn{3}{c}{VW} \\
\cmidrule(lr){3-5}  \cmidrule(lr){7-9} \cmidrule(lr){11-13}  \cmidrule(lr){15-17}
{} &  & Long & Short & L-S &  & Long & Short & L-S &  & Long & Short & L-S &  & Long & Short & L-S \\
\midrule
Ret &      &      0.48 & -0.16 & 0.64 &      &      0.25 &  0.13 & 0.12 &      &             0.46 & -0.13 & 0.59 &      &             0.24 &  0.13 & 0.11 \\
Std &      &      0.22 &  0.25 & 0.14 &      &      0.21 &  0.21 & 0.14 &      &             0.22 &  0.25 & 0.14 &      &             0.20 &  0.22 & 0.14 \\
SR  &      &      2.15 & -0.64 & 4.47 &      &      1.22 &  0.60 & 0.85 &      &             2.05 & -0.52 & 4.23 &      &             1.21 &  0.61 & 0.81 \\[1ex]

&&\multicolumn{7}{c}{LLaMA3 filtered}&&\multicolumn{7}{c}{LLaMA3 masked $+$ filtered}\\
\cmidrule(lr){3-9} \cmidrule(lr){11-17}
{} &  & \multicolumn{3}{c}{EW} &  & \multicolumn{3}{c}{VW} &  & \multicolumn{3}{c}{EW} &  & \multicolumn{3}{c}{VW} \\
\cmidrule(lr){3-5}  \cmidrule(lr){7-9} \cmidrule(lr){11-13}  \cmidrule(lr){15-17}
{} &  & Long & Short & L-S &  & Long & Short & L-S &  & Long & Short & L-S &  & Long & Short & L-S \\
\midrule
Ret &      &      0.43 & -0.14 & 0.56 &      &      0.24 &  0.15 & 0.09 &      &             0.42 & -0.07 & 0.49 &      &             0.25 &  0.13 & 0.12 \\
Std &      &      0.22 &  0.26 & 0.16 &      &      0.21 &  0.22 & 0.15 &      &             0.22 &  0.25 & 0.15 &      &             0.20 &  0.22 & 0.14 \\
SR  &      &      1.93 & -0.53 & 3.60 &      &      1.15 &  0.69 & 0.56 &      &             1.89 & -0.29 & 3.30 &      &             1.23 &  0.60 & 0.84 \\[1ex]
\bottomrule
\end{tabular*}
\end{center}
\footnotesize{Note: This table reports equal- and value-weighted long, short, and long-short portfolio performance under alternative anonymization settings. Panel A compares RIE’s masked baseline with its filtered sample. Panel B compares original and masked LLaMA3 inputs, each with and without filtering. Filtering excludes articles whose firms remain identifiable after masking (approximately 22\%). Ret and Std are annualized mean returns and standard deviations in decimal units; SR is the annualized Sharpe ratio.}
\end{table}

Based on this procedure, we construct two anonymized datasets. The masked dataset applies anonymization to all articles, regardless of whether LLaMA 3.1 8B Instruct can still infer the underlying firm, while the filtered dataset excludes cases in which anonymization fails, approximately 22 percent of articles, yielding a stricter specification. Because every baseline RIE input is anonymized by construction, we compare its masked sample with the stricter filtered sample. For LLaMA3 OSE, whose baseline input is raw text, we report the original, masked, filtered, and masked-plus-filtered specifications. We then repeat the entire analysis, retraining the models separately using embeddings constructed from each dataset and forming return predictions via ridge regressions.

Portfolios constructed from these predictions exhibit similar performance across specifications. As shown in Table~\ref{tab:masked_news}, Sharpe ratios remain high after anonymization and after excluding potentially identifiable observations, suggesting that return predictability is not driven by firm identifiers in the text. Instead, the models appear to rely on broader informational content conveyed by the news. Taken together, these findings further alleviate concerns about look-ahead bias and underscore the robustness of the news-based signals.

\section{Earnings Announcements and Post-Announcement Drift\label{sec:earnings_application}}

Post-earnings-announcement drift (PEAD) is the tendency for stocks with positive (negative) earnings surprises to earn positive (negative) abnormal returns in the weeks following an announcement. The conventional literature measures unexpected earnings relative to time-series forecasts or analyst expectations and tracks subsequent returns across surprise portfolios \citep{ballbrown1968,bernardthomas1989,livnatmendenhall2006}. In our second application, we adapt RIE to issuer-authored earnings releases using an earnings-specific question library. We examine which attributes of a release predict cumulative abnormal returns after the initial response, using the numerical earnings surprise as a benchmark.

Earnings releases convey mixed information across many aspects of the firm, so a single sentiment score can crowd out less visible but important information. For instance, Alphabet's \href{https://abc.xyz/investor/events/event-details/2026/2026-Q3-Earnings-Call-2026-Ujou16CTw9/}{third-quarter 2026 results}
showed strong revenue growth and cloud expansion, but also substantial capital expenditures that left free cash flow negative.
Alphabet's shares therefore fell about 10\% in after-hours trading following the announcement despite the strong revenue growth.
Interpreting such a release requires distinguishing current operating performance from the investment needed to sustain growth and the financing required to support it. The same investment can expand long-run growth opportunities while reducing near-term free cash flow. An overall sentiment score does not separately identify these channels. Our earnings application measures them through prespecified economic questions and examines which dimensions of announcement content are associated with subsequent price adjustment.

Prior work relates drift both to the information in an announcement and to how investors process it. Earnings components differ in persistence, and prices respond differently to news about each component \citep{lipe1986components}. Current earnings predict price reactions at subsequent earnings announcements, a pattern consistent with investors underestimating the persistence of earnings surprises \citep{bernardthomas1990}. \citet{jegadeeshlivnat2006drift} find stronger drift when revenue and earnings surprises have the same sign. Drift is also stronger when other firms announce earnings on the same day \citep{hirshleifer2009driven}. These studies summarize earnings news using numerical surprises or their accounting components. The accompanying narrative can help investors interpret why earnings changed and whether the change is likely to persist.

\citet{engelberg2008costly} links delayed price adjustment to the costs of processing qualitative earnings news and distinguishes categories of that news using word relationships. \citet{demersvega2010soft} study soft information in earnings press releases, and \citet{feldman2010tone} relate changes in MD\&A tone to subsequent returns beyond earnings surprises and accruals. Using word and phrase frequencies in earnings-call transcripts, \citet{meursault2023peadtxt} construct a textual surprise that predicts subsequent drift and interpret its content through words, paragraphs, and business fundamentals.

We build on this literature by using large language models and RIE to construct a broader set of interpretable textual measures of earnings news. The instrument records demand, margins, earnings persistence, cash conversion, guidance, and disclosure characteristics through prespecified questions and modules. This common measurement structure makes the attributes available as separate variables and links each variable to an explicit economic definition. We first summarize them as a textual surprise and compare the associated drift with conventional earnings-surprise-based PEAD. We then examine the modules to determine which dimensions of the release distinguish subsequent returns among announcements with similar numerical surprises. The same measurements can also be used to investigate subsequent operating performance, revisions in expectations, and other announcement-related phenomena.

\subsection{Data and Earnings-Announcement Sample\label{sec:earnings_data}}

We collect issuer-authored earnings releases from SEC EDGAR for 2005 through 2025, selecting the earnings-release body furnished with Form 8-K as Exhibit 99.1. The retained text includes the headline, narrative, financial tables, executive quotations, guidance, and other accompanying material.

Return and accounting data come from three sources. Daily stock returns are from CRSP. Actual EPS, individual analyst forecasts, and announcement dates and times are from I/B/E/S. Firm characteristics are from the monthly U.S.\ panel of \citet{JKP}: log market equity, log book-to-market, 12-to-1-month momentum, and CAPM idiosyncratic volatility, each taken from the month-end preceding the announcement.

We match each release to the I/B/E/S announcement date and time and to the CRSP security identifier (PERMNO). Each observation is a release-announcement event, with no duplicate filing accessions or security-reaction-date pairs. Table~\ref{tab:earnings_sample_construction} reports announcement counts after each screen. The resulting sample contains approximately 121 thousand announcements from April 2012 through December 2025.

\begin{table}[!htbp]
\begin{center}
\caption{Earnings-Announcement Sample Construction\label{tab:earnings_sample_construction}}
\fontsize{9}{11}\selectfont
\begin{tabular*}{\textwidth}{@{\extracolsep{\fill}}lccccc}
\toprule
 & Matched & With & With Prior- & Complete & With \\
 & Predictions & SUE & Quarter Sorts & CAR & Controls \\
\midrule
\# Announcements & 159,400 & 124,903 & 122,701 & 121,188 & 120,331 \\
\# Excluded at Step & -- & 34,497 & 2,202 & 1,513 & 857 \\
\bottomrule
\end{tabular*}
\end{center}
\footnotesize{Note: This table reports the successive screens that define the earnings-announcement sample. Counts are matched out-of-sample release-announcement events from 2012 through 2025, and the full dataset spans 2005 through 2025. }
\end{table}

\subsection{Event Returns and Earnings Surprise\label{sec:earnings_event_returns}}
We use the I/B/E/S announcement timestamp to align returns with the release. I/B/E/S records the date and time at which the company's reported earnings were received, which targets the public announcement rather than the regulatory filing. An announcement before 4:00 p.m.\ Eastern Time on a trading day is assigned to that day's close-to-close return. An announcement at or after 4:00 p.m., or on a nontrading day, is assigned to the next trading day. Day 0 denotes the trading day assigned by this timing convention.\footnote{We do not date events by the EDGAR acceptance timestamp of the 8-K. Companies disseminate the release over newswires before furnishing it to EDGAR, so the acceptance time trails the public announcement by minutes to hours, and submissions accepted after 5:30 p.m.\ Eastern Time receive the next business day's filing date.}

To construct abnormal returns, we follow the literature's event-time approach of tracking cumulative benchmark-adjusted returns after the announcement \citep{bernardthomas1989}. We obtain daily close-to-close stock returns from CRSP and subtract the same-day return on the stock's matching $5\times5$ size-book-to-market benchmark portfolio \citep{hirshleifer2009driven}. For announcement $i$, cumulative abnormal return over event days $a$ through $b$ is
\[
\mathrm{CAR}_{i}[a,b]
=
\sum_{\tau=a}^{b}
\left(r_{i,\tau}-r_{p(i,\tau),\tau}\right),
\]
where $r_{i,\tau}$ is the stock return and $r_{p(i,\tau),\tau}$ is the return on its matched benchmark portfolio on event day $\tau$. We measure the announcement response as $\mathrm{CAR}[0,1]$ and subsequent drift as $\mathrm{CAR}[+2,+60]$. The two windows share no return, so the drift measure cannot inherit the immediate price response.

The benchmark for the textual measures is the analyst-based earnings surprise of \citet{livnatmendenhall2006}. We use the median analyst forecast in the 60 calendar days preceding the announcement as the consensus. The variable denoted SUE in this application is
\begin{equation}
\mathrm{SUE}_{i}=
\frac{\mathrm{EPS}^{\mathrm{actual}}_{i}-\mathrm{median\ analyst\ forecast}_{i}}
{\mathrm{split\mbox{-}adjusted\ fiscal\mbox{-}quarter\mbox{-}end\ price}_{i}}.
\label{eq:earnings_sue}
\end{equation}
The consensus and fiscal-quarter-end price are known before the announcement, so SUE can be computed when actual EPS is released.

\subsection{From RIE Measurements to Textual Surprise\label{sec:earnings_textual_surprise}}

For earnings releases, we generate a new question library and apply the construction of Section~\ref{sec:rie_framework} to it. Like the news library, the earnings library was generated by Claude Fable 5 from a researcher-authored prompt, reproduced in Internet Appendix~\ref{app:earnings_question_generation_prompt}, and the first generated list was retained without manual edits and fixed before any return model was estimated. The library contains 100 questions in 20 modules and keeps the three-layer hierarchy, with 20, 49, and 31 questions in layers A, B, and C. As in the news application, each release is anonymized with the procedure of Internet Appendix~\ref{app:anonymization} before inference. We then pose each question to the release with the prompt format in Internet Appendix~\ref{app:prompt_details_earnings} and evaluate all questions independently.

The probability readout follows Section~\ref{sec:rie_framework}, with one reference answer dropped per question. Nonbinary questions have six permitted answers, including \enquote{not disclosed or not applicable}, so the 20 binary and 80 nonbinary questions yield $20(2-1)+80(6-1)=420$ coordinates. Table~\ref{tab:earnings_rie_architecture} groups the modules into construct families and reports their literature anchors. The complete question list, including each question's module, layer, wording, and permitted answers, appears in Internet Appendix~\ref{app:earnings_question_library}, Table~\ref{tab:earnings_question_library}.

\begin{table}[!htbp]
\begin{center}
\caption{Architecture of the Earnings-Announcement RIE\label{tab:earnings_rie_architecture}}
\fontsize{9}{11}\selectfont
\setlength{\tabcolsep}{3pt}
\begin{tabularx}{\textwidth}{>{\raggedright\arraybackslash}p{3.15cm} c c c X}
\toprule
Construct family & Modules & Questions & Layers (A/B/C) & Representative literature anchors \\
\midrule
Operating fundamentals and accounting quality & M01-M07 & 35 & 7/20/8 & \citealp{lipe1986components,jegadeeshlivnat2006drift,bernardthomas1990} \\
Expectations, financing, strategy, and growth options & M08-M14 & 35 & 7/21/7 & \citealp{livnatmendenhall2006,myersmajluf1984,kogan2017innovation} \\
External conditions and causal framing & M15-M17 & 15 & 3/8/4 & \citealp{chenrollross1986,pastorveronesi2013,bakerbloomdavis2016,blankespoor2020disclosure} \\
Presentation and information processing & M18-M20 & 15 & 3/0/12 & \citealp{demersvega2010soft,feldman2010tone,engelberg2008costly} \\
\midrule
Total & 20 modules & 100 & 20/49/31 & \\
\bottomrule
\end{tabularx}
\end{center}
\footnotesize{Note: This table groups the 20 earnings-announcement modules into four construct families. Layer A detects whether the release discusses the module, layer B measures release-implied economic signals, and layer C measures disclosure and information-processing attributes. Every module contains five questions. The full question list is reported in Internet Appendix~\ref{app:earnings_question_library}.}
\end{table}

The textual-surprise literature provides a natural way to summarize the earnings measurements for the PEAD comparison. Following \citet{meursault2023peadtxt}, we use historical announcement-period abnormal returns to identify return-relevant information in the release. We fit a ridge regression to earlier earnings releases. The predictors are each release's 420 RIE coordinates, and the outcome is its realized two-day abnormal return, $\mathrm{CAR}[0,1]$. The seven years before each prediction year comprise four training years followed by three validation years. This is the estimator of Section~\ref{sec:return_prediction} with the same RIE windows and annual reestimation, applied to the announcement return instead of the next-day return. For a new release, the announcement return predicted from its RIE coordinates alone is the \emph{RIE textual surprise}. Like SUE, this signal uses event information available by Day~0, before the current announcement's realized $\mathrm{CAR}[0,1]$ is known. The underlying 420-dimensional probability vector is the embedding and retains its module structure while textual surprise is its supervised summary for this return target. We use $\mathrm{CAR}[+2,+60]$ to evaluate subsequent drift.

\subsection{Numerical and Textual Surprise in PEAD\label{sec:earnings_pead_comparison}}

\begin{figure}[t!]
\begin{center}
\caption{Post-Earnings-Announcement Drift by RIE Textual Surprise and SUE\label{fig:earnings_pead_spreads_fan}}
\begin{minipage}{0.82\textwidth}
\centering
\noindent\makebox[0.5\linewidth]{\small SUE}\makebox[0.5\linewidth]{\small RIE textual surprise}\par
\vspace{0.3em}
\includegraphics[width=\linewidth]{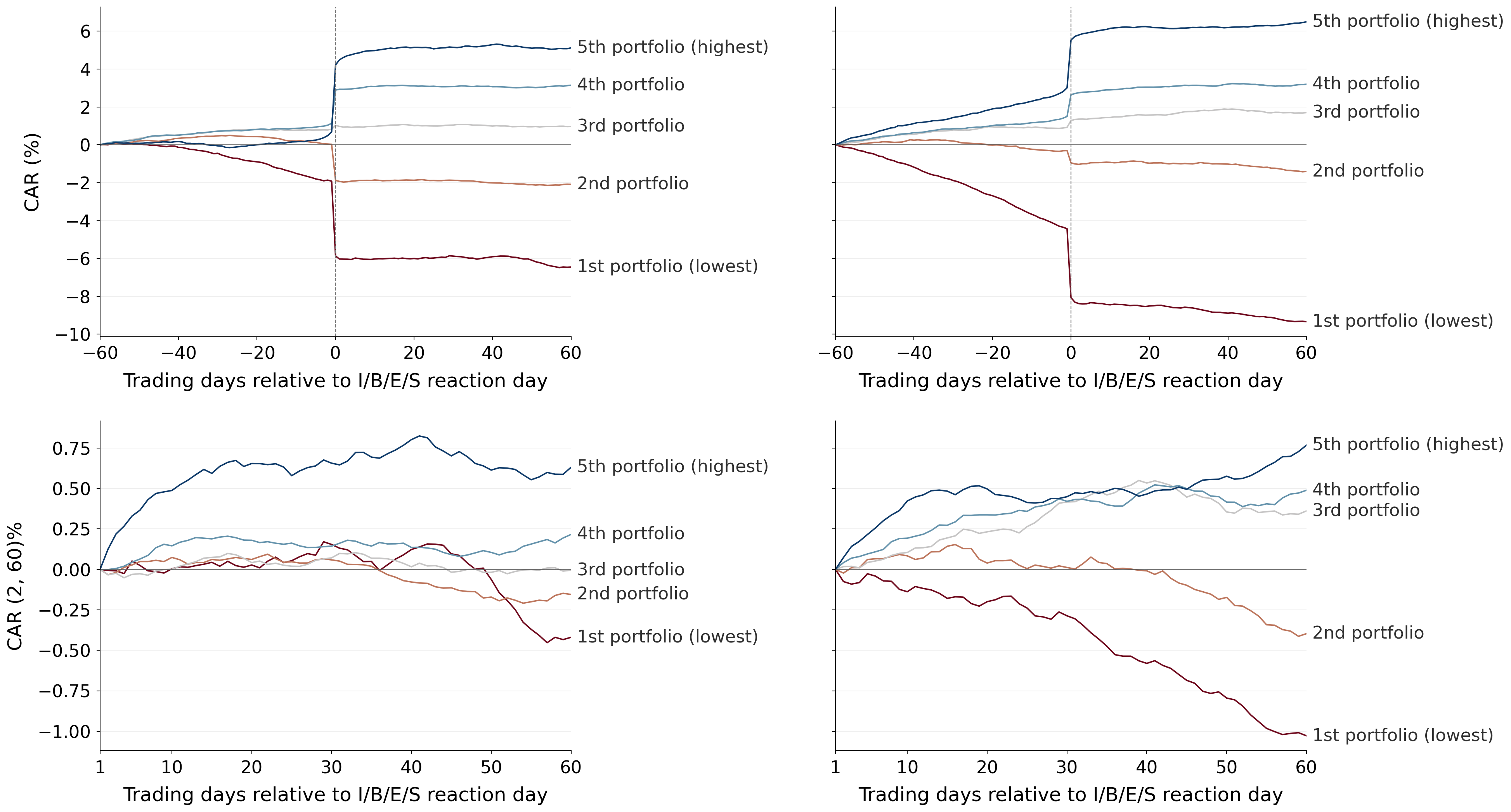}
\end{minipage}
\end{center}
\footnotesize{Note: This figure plots equal-weighted mean cumulative abnormal returns, in percent, for SUE quintiles (left) and RIE textual-surprise quintiles (right). The top panels cover Day$-60$ to Day$+60$; the bottom panels isolate post-announcement drift. Day 0 is the I/B/E/S reaction day. }

\end{figure}

We first establish the conventional PEAD benchmark and compare the return patterns associated with numerical and textual surprise. Following \citet{bernardthomas1989}, Figure~\ref{fig:earnings_pead_spreads_fan} plots cumulative abnormal returns for five portfolios sorted on SUE in the left column and RIE textual surprise in the right column. Quintiles use each signal's own breakpoints, estimated from that signal's values among all announcements in the immediately preceding announcement-calendar quarter and requiring at least 100 observations, so each announcement's realized signal determines its quintile. The two signals are sorted independently. Each path is the equal-weighted mean CAR across announcements in the quintile.

The top panels trace cumulative abnormal returns from Day$-60$ through Day$+60$, with each path normalized to zero on Day$-60$. These show pre-announcement price movements, the immediate announcement response, and subsequent drift.
Both sorts order the five portfolios monotonically after the announcement, and the announcement response separates the extreme quintiles by a comparable amount under the two signals. The sorts differ before and after the announcement. Before the announcement, the SUE portfolios other than the lowest quintile stay close to zero, whereas the RIE portfolios fan out steadily from Day$-60$, consistent with the release describing developments that were partly impounded in prices before the announcement. After the announcement, the SUE paths are largely flat, whereas the RIE paths continue to diverge.

Subsequent drift is nevertheless modest relative to the pre-announcement movements and the announcement response, so the bottom panels focus on post-announcement cumulative abnormal returns through Day$+60$, with each path reset to zero on Day$+1$. For SUE, positive drift is concentrated in the highest quintile and largely levels off after the early post-announcement period, consistent with the near disappearance of conventional PEAD documented by \citet{martineau2022rip}. For RIE, the paths show a steady trend through Day$+60$, with the highest quintile rising and the lowest falling continuously. Internet Appendix Figure~\ref{fig:earnings_pead_spreads} plots the highest-minus-lowest quintile spread for each signal. The two spreads are similar in the first week and diverge thereafter, reaching 1.84 percentage points for RIE and 1.06 for SUE by Day$+60$. Internet Appendix Figure~\ref{fig:earnings_pead_decile_fans} shows the same pattern at the decile level, where SUE drift is concentrated in the highest decile and RIE separates both tails.

\subsection{Information beyond the Earnings Surprise\label{sec:earnings_incremental}}

\begin{figure}[t!]
\begin{center}
\caption{Independent RIE Textual-Surprise and SUE Double Sort\label{fig:earnings_double_sort}}
\includegraphics[width=0.70\textwidth]{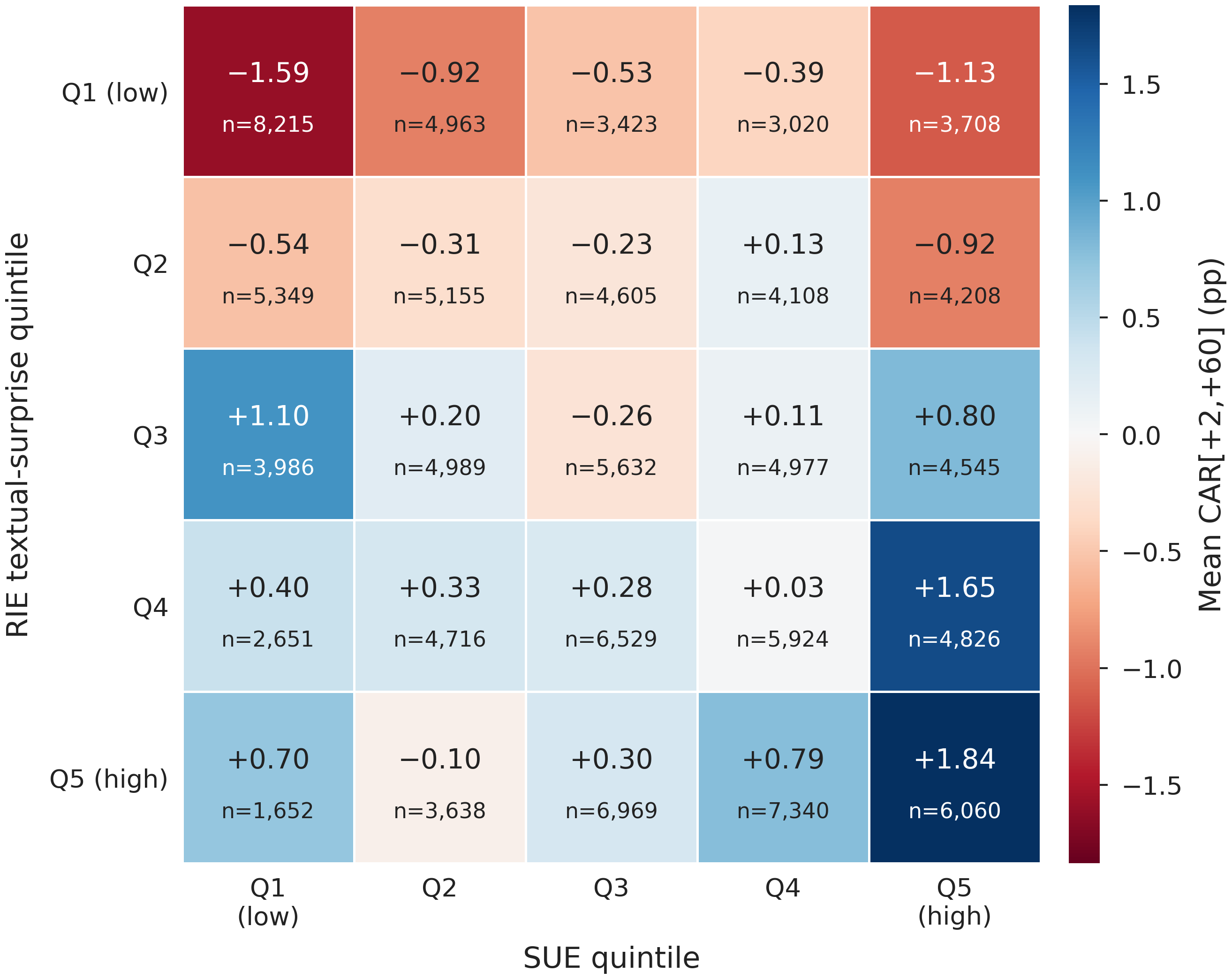}
\end{center}
\footnotesize{Note: This figure reports independent RIE textual-surprise $\times$ SUE quintile portfolios. Rows are RIE quintiles and columns are SUE quintiles, each ordered from low (Q1) to high (Q5). Each cell reports the equal-weighted mean $\mathrm{CAR}[+2,+60]$ in percentage points and the number of announcements. }
\end{figure}

Having examined numerical and textual surprises separately, we now study their joint association and dynamic relationship with subsequent returns. Figure~\ref{fig:earnings_double_sort} double-sorts announcements on the two signals. We again assign each signal to quintiles using its own prior-quarter breakpoints and intersect these independent rankings without reranking within either signal's groups. Rows correspond to textual-surprise quintiles and columns to SUE quintiles. Each of the 25 cells reports the average $\mathrm{CAR}[+2,+60]$.

Two observations emerge. First, drift is strongest when the two signals agree at their extremes. The low-RIE/low-SUE portfolio in the top-left corner has mean $\mathrm{CAR}[+2,+60]$ of $-1.59$ percentage points, while the high-RIE/high-SUE portfolio in the bottom-right corner earns 1.84 percentage points. These are the most negative and most positive cell means in the heatmap, respectively. Agreement between the two signals therefore identifies announcements for which subsequent price movements are most pronounced in the direction indicated by both the earnings number and the accompanying text.

Second, when the two rankings disagree at their extremes, subsequent returns follow the textual ranking. In the top-right corner, low textual surprise accompanies high SUE, yet subsequent abnormal return is negative, at $-1.13$ percentage points. In the bottom-left corner, high textual surprise accompanies low SUE, yet subsequent abnormal return is positive, at 0.70 percentage points. In these two portfolios, the sign of subsequent returns thus follows the textual assessment rather than the numerical earnings surprise. The broader information in the release is therefore informative not only when it agrees with numerical earnings news, but also when the two signals point in opposite directions.

We now turn to regressions to examine the incremental information in RIE textual surprise. We regress $\mathrm{CAR}[+2,+60]$ on SUE and RIE textual surprise in the four nested specifications of Table~\ref{tab:earnings_incremental_regressions}. Columns (1) and (2) include each measure alone, column (3) includes both, and column (4) adds the realized announcement response, $\mathrm{CAR}[0,1]$. The nesting isolates what the textual signal adds after the numerical surprise and the market's own initial reaction, as in \citet{meursault2023peadtxt}.

\begin{table}[!htbp]
\begin{center}
\caption{Incremental Information in RIE Textual Surprise\label{tab:earnings_incremental_regressions}}
\fontsize{9}{11}\selectfont
{
\def\sym#1{\ifmmode^{#1}\else\(^{#1}\)\fi}
\begin{tabular*}{\textwidth}{@{\extracolsep{\fill}}lcccc}
\toprule
 & (1) & (2) & (3) & (4) \\
 & SUE only & RIE only & Joint & $+\,\mathrm{CAR}[0,1]$ \\
\midrule
RIE textual surprise &  & 0.275\sym{***} & 0.266\sym{***} & 0.270\sym{***} \\
 &  & (0.058) & (0.057) & (0.055) \\
SUE analyst surprise & 0.094 &  & 0.077 & 0.078 \\
 & (0.058) &  & (0.057) & (0.057) \\
Realized $\mathrm{CAR}[0,1]$ &  &  &  & $-0.003$ \\
 &  &  &  & (0.018) \\
\midrule
Pre-announcement controls & \checkmark & \checkmark & \checkmark & \checkmark \\
Announcement-quarter fixed effects & \checkmark & \checkmark & \checkmark & \checkmark \\
$N$ & 120{,}331 & 120{,}331 & 120{,}331 & 120{,}331 \\
Adj.\ $R^2$ & 0.002 & 0.003 & 0.003 & 0.003 \\
\bottomrule
\multicolumn{5}{l}{\scriptsize Standard errors in parentheses, two-way clustered by firm and announcement quarter}\\
\multicolumn{5}{l}{\scriptsize $^{*}$ $p<0.10$, $^{**}$ $p<0.05$, $^{***}$ $p<0.01$}\\
\end{tabular*}
}
\end{center}
\footnotesize{Note: This table reports regressions of $\mathrm{CAR}[+2,+60]$ on SUE, RIE textual surprise, and the realized announcement return, $\mathrm{CAR}[0,1]$. RIE textual surprise is the out-of-sample RIE prediction of $\mathrm{CAR}[0,1]$. Pre-announcement controls are the four characteristics defined in Section~\ref{sec:earnings_data}. CARs, textual surprise, and SUE are expressed in percentage points.}
\end{table}
\FloatBarrier

The coefficient on RIE textual surprise is stable across specifications, at 0.275 alone and 0.270 alongside SUE and the realized announcement response, and significant at the 1 percent level. The SUE coefficient is statistically insignificant with or without textual surprise, and the realized announcement response is indistinguishable from zero.
Textual surprise therefore predicts drift beyond the price reaction at the release, even though it is constructed as a forecast of that reaction.
Numerical news nevertheless retains content at the extremes. When Internet Appendix Table~\ref{tab:earnings_incremental_deciles} replaces continuous SUE with decile indicators, the estimated difference between the highest and lowest SUE deciles falls from 2.00 to 1.54 percentage points when textual surprise enters the regression and remains significant.

\subsection{Economic Dimensions of the Textual Signal\label{sec:earnings_modules}}

Section~\ref{sec:earnings_incremental} establishes that aggregate textual surprise contains information about subsequent returns beyond SUE. We now use RIE's 20 prespecified modules to examine the economic content of this information. For each module, we construct an out-of-sample OLS forecast of $\mathrm{CAR}[0,1]$ from its own coordinates and sort announcements into quintiles on prior-quarter breakpoints, as we do for the aggregate signal.

\begin{figure}[!htbp]
\begin{center}
\caption{Cumulative Announcement Drift across Economic Modules\label{fig:earnings_module_pead_bar_plot}}
\includegraphics[width=\textwidth]{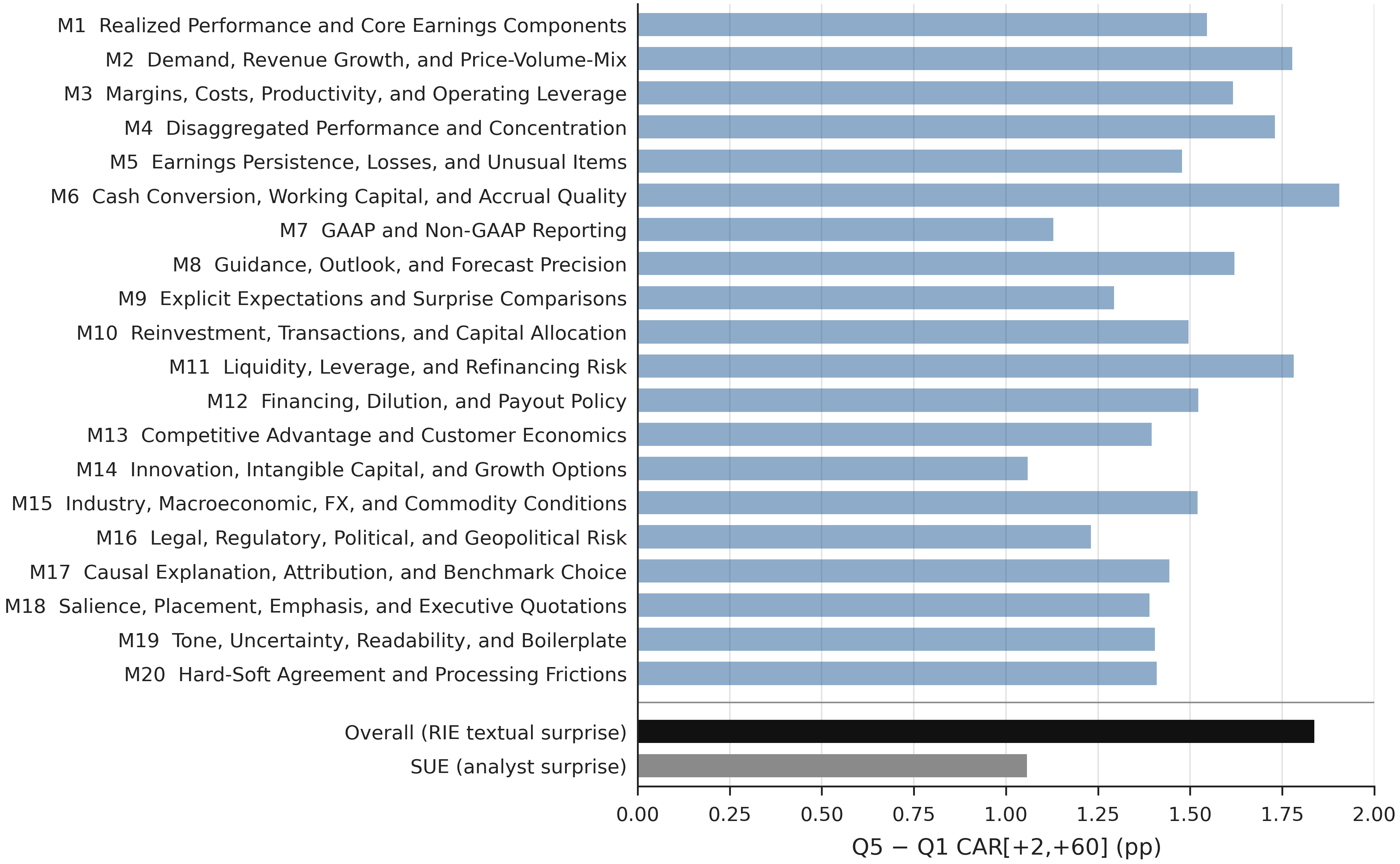}
\end{center}
\footnotesize{Note: This figure reports the highest-minus-lowest quintile spread in equal-weighted mean $\mathrm{CAR}[+2,+60]$. Blue bars sort on the 20 module-level OLS forecasts of $\mathrm{CAR}[0,1]$. The two bottom bars, labeled \enquote{Overall} and \enquote{SUE}, sort on the aggregate RIE ridge forecast and on SUE, respectively. }

\end{figure}

We first examine whether drift appears across these economic dimensions or is concentrated in a few of them. Figure~\ref{fig:earnings_module_pead_bar_plot} extends the event-time comparison in Section~\ref{sec:earnings_pead_comparison} by plotting each module's highest-minus-lowest quintile spread in cumulative abnormal returns from Day$+2$ through Day$+60$, with SUE and aggregate RIE as benchmarks.

All 20 module spreads are positive at Day$+60$, although their magnitudes differ. Positive drift appears in operating dimensions, including demand and revenue, margins, and cash conversion, as well as disclosure attributes such as tone and readability. Subsequent returns are therefore associated with a broad set of measured announcement attributes. The separate module sorts can reflect information shared across modules.

\begin{figure}[!htbp]
\begin{center}
\caption{Announcement Drift across Economic Modules and Earnings-Surprise Portfolios\label{fig:earnings_module_heatmap}}
\includegraphics[width=\textwidth]{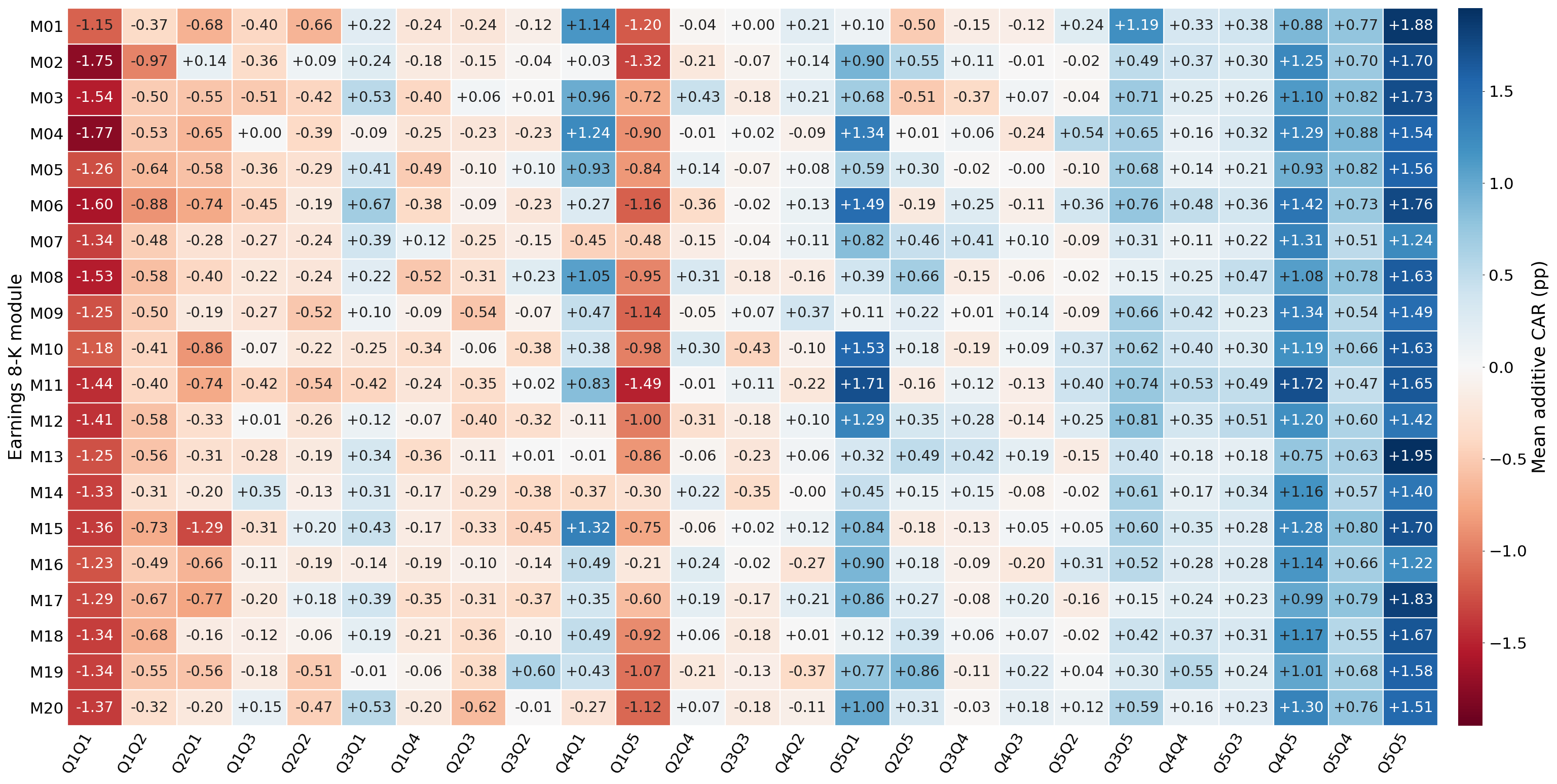}
\end{center}
\footnotesize{Note: This figure reports equal-weighted mean $\mathrm{CAR}[+2,+60]$ for independent module-forecast and SUE quintile portfolios. Rows are the 20 earnings modules; columns $Q_aQ_b$ identify module quintile $a$ and SUE quintile $b$, ordered by increasing $a+b$ and then $a$. Each module forecast uses out-of-sample OLS. Returns are additive size-book-to-market-adjusted returns in percentage points. The shared scale is centered at zero, with negative means in red and positive means in blue.}

\end{figure}

Figure~\ref{fig:earnings_module_heatmap} independently sorts announcements into quintiles on each module's out-of-sample forecast and SUE, using prior-quarter breakpoints. Rows represent the 20 modules. Columns $Q_aQ_b$ identify module-forecast quintile $a$ and SUE quintile $b$, ordered by increasing $a+b$ and then $a$. Each cell reports equal-weighted mean $\mathrm{CAR}[+2,+60]$. This figure is the module-level analogue of Figure~\ref{fig:earnings_double_sort}. The same pattern recurs: jointly low (high) signals accompany negative (positive) drift, while at conflicting extremes, drift follows the module forecast. The strength of these patterns varies across modules.

\FloatBarrier

Table~\ref{tab:earnings_module_sue_corners} combines the four corner portfolios and both conditional spreads in a $3\times3$ block for each module. The table therefore shows both how predictive separation depends on the conditioning state and how much each signal adds given the other.

\begin{table}[!htbp]
\begin{center}
\caption{Announcement Drift and Conditional Text and SUE Spreads across Modules}
\label{tab:earnings_module_sue_corners}
\fontsize{9}{11}\selectfont
\setlength{\tabcolsep}{1.5pt}
\renewcommand{\arraystretch}{1.05}

\begin{tabularx}{\textwidth}{@{}lYYY@{\hspace{8pt}}YYY@{\hspace{8pt}}YYY@{\hspace{8pt}}YYY@{}}
\toprule
 & \multicolumn{3}{c}{\parbox[t]{0.22\textwidth}{\centering M01: Realized performance}} & \multicolumn{3}{c}{\parbox[t]{0.22\textwidth}{\centering M02: Demand and revenue}} & \multicolumn{3}{c}{\parbox[t]{0.22\textwidth}{\centering M03: Margins and costs}} & \multicolumn{3}{c}{\parbox[t]{0.22\textwidth}{\centering M04: Disaggregated performance}} \\
\cmidrule(lr){2-4} \cmidrule(lr){5-7} \cmidrule(lr){8-10} \cmidrule(lr){11-13}
 & Text Q1 & Text Q5 & Diff & Text Q1 & Text Q5 & Diff & Text Q1 & Text Q5 & Diff & Text Q1 & Text Q5 & Diff \\
SUE Q1 & $-1.15$ & $+0.10$ & $1.25$ & $-1.75$ & $+0.90$ & $2.65$ & $-1.54$ & $+0.68$ & $2.22$ & $-1.77$ & $+1.34$ & $3.11$ \\
SUE Q5 & $-1.20$ & $+1.88$ & $3.08$ & $-1.32$ & $+1.70$ & $3.02$ & $-0.72$ & $+1.73$ & $2.45$ & $-0.90$ & $+1.54$ & $2.44$ \\
\cmidrule(lr){2-4} \cmidrule(lr){5-7} \cmidrule(lr){8-10} \cmidrule(lr){11-13}
Diff & $-0.05$ & $1.78$ &  & $0.43$ & $0.80$ &  & $0.82$ & $1.05$ &  & $0.87$ & $0.20$ &  \\
\addlinespace[2pt]
\hline
\addlinespace[4pt]

 & \multicolumn{3}{c}{\parbox[t]{0.22\textwidth}{\centering M05: Earnings persistence}} & \multicolumn{3}{c}{\parbox[t]{0.22\textwidth}{\centering M06: Cash conversion}} & \multicolumn{3}{c}{\parbox[t]{0.22\textwidth}{\centering M07: GAAP/non-GAAP reporting}} & \multicolumn{3}{c}{\parbox[t]{0.22\textwidth}{\centering M08: Guidance and outlook}} \\
\cmidrule(lr){2-4} \cmidrule(lr){5-7} \cmidrule(lr){8-10} \cmidrule(lr){11-13}
 & Text Q1 & Text Q5 & Diff & Text Q1 & Text Q5 & Diff & Text Q1 & Text Q5 & Diff & Text Q1 & Text Q5 & Diff \\
SUE Q1 & $-1.26$ & $+0.59$ & $1.85$ & $-1.60$ & $+1.49$ & $3.09$ & $-1.34$ & $+0.82$ & $2.16$ & $-1.53$ & $+0.39$ & $1.92$ \\
SUE Q5 & $-0.84$ & $+1.56$ & $2.40$ & $-1.16$ & $+1.76$ & $2.92$ & $-0.48$ & $+1.24$ & $1.72$ & $-0.95$ & $+1.63$ & $2.58$ \\
\cmidrule(lr){2-4} \cmidrule(lr){5-7} \cmidrule(lr){8-10} \cmidrule(lr){11-13}
Diff & $0.42$ & $0.97$ &  & $0.44$ & $0.27$ &  & $0.86$ & $0.42$ &  & $0.58$ & $1.24$ &  \\
\addlinespace[2pt]
\hline
\addlinespace[4pt]

 & \multicolumn{3}{c}{\parbox[t]{0.22\textwidth}{\centering M09: Explicit expectations}} & \multicolumn{3}{c}{\parbox[t]{0.22\textwidth}{\centering M10: Capital allocation}} & \multicolumn{3}{c}{\parbox[t]{0.22\textwidth}{\centering M11: Liquidity and refinancing}} & \multicolumn{3}{c}{\parbox[t]{0.22\textwidth}{\centering M12: Financing and payouts}} \\
\cmidrule(lr){2-4} \cmidrule(lr){5-7} \cmidrule(lr){8-10} \cmidrule(lr){11-13}
 & Text Q1 & Text Q5 & Diff & Text Q1 & Text Q5 & Diff & Text Q1 & Text Q5 & Diff & Text Q1 & Text Q5 & Diff \\
SUE Q1 & $-1.25$ & $+0.11$ & $1.36$ & $-1.18$ & $+1.53$ & $2.71$ & $-1.44$ & $+1.71$ & $3.15$ & $-1.41$ & $+1.29$ & $2.70$ \\
SUE Q5 & $-1.14$ & $+1.49$ & $2.63$ & $-0.98$ & $+1.63$ & $2.61$ & $-1.49$ & $+1.65$ & $3.14$ & $-1.00$ & $+1.42$ & $2.42$ \\
\cmidrule(lr){2-4} \cmidrule(lr){5-7} \cmidrule(lr){8-10} \cmidrule(lr){11-13}
Diff & $0.11$ & $1.38$ &  & $0.20$ & $0.10$ &  & $-0.05$ & $-0.06$ &  & $0.41$ & $0.13$ &  \\
\addlinespace[2pt]
\hline
\addlinespace[4pt]

 & \multicolumn{3}{c}{\parbox[t]{0.22\textwidth}{\centering M13: Competitive advantage}} & \multicolumn{3}{c}{\parbox[t]{0.22\textwidth}{\centering M14: Innovation and growth options}} & \multicolumn{3}{c}{\parbox[t]{0.22\textwidth}{\centering M15: Industry and macro conditions}} & \multicolumn{3}{c}{\parbox[t]{0.22\textwidth}{\centering M16: Legal and regulatory risk}} \\
\cmidrule(lr){2-4} \cmidrule(lr){5-7} \cmidrule(lr){8-10} \cmidrule(lr){11-13}
 & Text Q1 & Text Q5 & Diff & Text Q1 & Text Q5 & Diff & Text Q1 & Text Q5 & Diff & Text Q1 & Text Q5 & Diff \\
SUE Q1 & $-1.25$ & $+0.32$ & $1.57$ & $-1.33$ & $+0.45$ & $1.78$ & $-1.36$ & $+0.84$ & $2.20$ & $-1.23$ & $+0.90$ & $2.13$ \\
SUE Q5 & $-0.86$ & $+1.95$ & $2.81$ & $-0.30$ & $+1.40$ & $1.70$ & $-0.75$ & $+1.70$ & $2.45$ & $-0.21$ & $+1.22$ & $1.43$ \\
\cmidrule(lr){2-4} \cmidrule(lr){5-7} \cmidrule(lr){8-10} \cmidrule(lr){11-13}
Diff & $0.39$ & $1.63$ &  & $1.03$ & $0.95$ &  & $0.61$ & $0.86$ &  & $1.02$ & $0.32$ &  \\
\addlinespace[2pt]
\hline
\addlinespace[4pt]

 & \multicolumn{3}{c}{\parbox[t]{0.22\textwidth}{\centering M17: Explanation and benchmarks}} & \multicolumn{3}{c}{\parbox[t]{0.22\textwidth}{\centering M18: Salience and emphasis}} & \multicolumn{3}{c}{\parbox[t]{0.22\textwidth}{\centering M19: Tone and readability}} & \multicolumn{3}{c}{\parbox[t]{0.22\textwidth}{\centering M20: Hard-soft agreement}} \\
\cmidrule(lr){2-4} \cmidrule(lr){5-7} \cmidrule(lr){8-10} \cmidrule(lr){11-13}
 & Text Q1 & Text Q5 & Diff & Text Q1 & Text Q5 & Diff & Text Q1 & Text Q5 & Diff & Text Q1 & Text Q5 & Diff \\
SUE Q1 & $-1.29$ & $+0.86$ & $2.15$ & $-1.34$ & $+0.12$ & $1.46$ & $-1.34$ & $+0.77$ & $2.11$ & $-1.37$ & $+1.00$ & $2.37$ \\
SUE Q5 & $-0.60$ & $+1.83$ & $2.43$ & $-0.92$ & $+1.67$ & $2.59$ & $-1.07$ & $+1.58$ & $2.65$ & $-1.12$ & $+1.51$ & $2.63$ \\
\cmidrule(lr){2-4} \cmidrule(lr){5-7} \cmidrule(lr){8-10} \cmidrule(lr){11-13}
Diff & $0.69$ & $0.97$ &  & $0.42$ & $1.55$ &  & $0.27$ & $0.81$ &  & $0.25$ & $0.51$ &  \\
\bottomrule
\end{tabularx}

\end{center}

\footnotesize{Note: This table reports equal-weighted mean $\mathrm{CAR}[+2,+60]$, in percentage points, for the four corner portfolios of the independent module-forecast and SUE quintile sorts in Figure~\ref{fig:earnings_module_heatmap}. Q1 and Q5 are the lowest and highest quintiles of the module forecast (Text) and of SUE. Diff is Q5 minus Q1, within SUE groups in the final column and within text groups in the final row. Module definitions appear in Internet Appendix Table~\ref{tab:earnings_question_library}.}

\end{table}
\FloatBarrier

Two patterns emerge. First, the return spread associated with either signal can depend on the state indicated by the other. Some modules separate returns more strongly when the conditioning signal is favorable, others when it is unfavorable, and others exhibit little change in the spread. This dependence can be read in either direction, by conditioning on SUE or on the module's text forecast.

Competitive advantage and customer economics (M13) illustrates stronger separation under favorable conditions. Its text spread widens from $1.57$ percentage points within SUE Q1 to $2.81$ within SUE Q5. Equivalently, the SUE spread is larger within Text Q5 than within Text Q1. The two comparisons describe the same positive interaction between the signals. Pricing power, customer retention, and customer profitability can help investors assess whether earnings above expectations reflect a sustainable improvement in earning capacity. The pattern is consistent with favorable current earnings and evidence of a durable competitive position reinforcing one another in predicting subsequent returns.

Disaggregated performance and concentration (M04) exhibits the opposite dependence: text separates returns more strongly within low SUE, and SUE separates returns more strongly within low text. This module records segment, product, and geographic contributions to cash flows, concentration risk involving customers, suppliers, or distribution channels, offsets across operating activities, and the detail available to identify these exposures. When earnings disappoint, such information can distinguish a shortfall cushioned by other activities from one accompanied by concentrated exposures or weakness across the business. Conversely, a disappointing earnings number may be particularly informative when the broader release already points to operating vulnerability. The stronger conditional spreads in unfavorable states are consistent with this information helping investors assess the extent of downside exposure.

Innovation, intangible capital, and growth options (M14) exhibits little interaction. The text spread is largely unchanged across SUE groups, as is the SUE spread across text groups. Both signals retain predictive content, with an approximately additive relationship. The additive pattern is consistent with the two signals carrying separate information about cash flows at different horizons. Current earnings relative to expectations describe near-term performance, whereas product pipelines, innovation milestones, and growth opportunities describe long-term prospects, so neither signal amplifies the return separation associated with the other.

Second, text spreads within SUE groups are generally much larger than SUE spreads within text groups. RIE therefore adds far more return separation to SUE than SUE adds to RIE. The difference is particularly clear for capital allocation (M10) and liquidity, leverage, and refinancing risk (M11). M10's text spreads are about $2.6$--$2.7$ percentage points in both SUE groups, whereas its SUE spreads are only $0.1$--$0.2$ within the text groups. M11 retains text spreads of about $3.1$ percentage points, while its conditional SUE spreads are close to zero.

These two modules record information that the headline earnings surprise does not reveal. M10 captures the expected benefits and costs of investment and transactions, their implications for cash flow and growth, and the rationale disclosed by management. M11 captures financial flexibility, refinancing needs, and the capacity to meet obligations. Similar earnings surprises can therefore accompany different prospects for productive capital deployment or different funding pressures.
\FloatBarrier

\subsection{Post-Cutoff Earnings-Announcement Evidence\label{sec:earnings_post_cutoff}}

To assess look-ahead bias in the earnings application, we repeat the preceding analyses for announcements after the language model's knowledge cutoff. Earnings RIE uses LLaMA 3.1 8B Instruct, the same model as news RIE, with a documented pretraining cutoff of December 2023. As in the news cutoff tests (Section~\ref{sec:knowledge_cutoff_windows}), we restrict evaluation to announcements in 2024--2025 while retaining the original out-of-sample forecasts and portfolio classifications based on prior-quarter breakpoints.

\begin{figure}[!htbp]
\begin{center}
\caption{Post-Cutoff Earnings-Announcement Drift by Textual Surprise and SUE\label{fig:earnings_post_cutoff_spreads}}
\begin{minipage}{0.82\textwidth}
\centering
\noindent\makebox[0.5\linewidth]{\small SUE}\makebox[0.5\linewidth]{\small RIE textual surprise}\par
\vspace{0.3em}
\includegraphics[width=\linewidth]{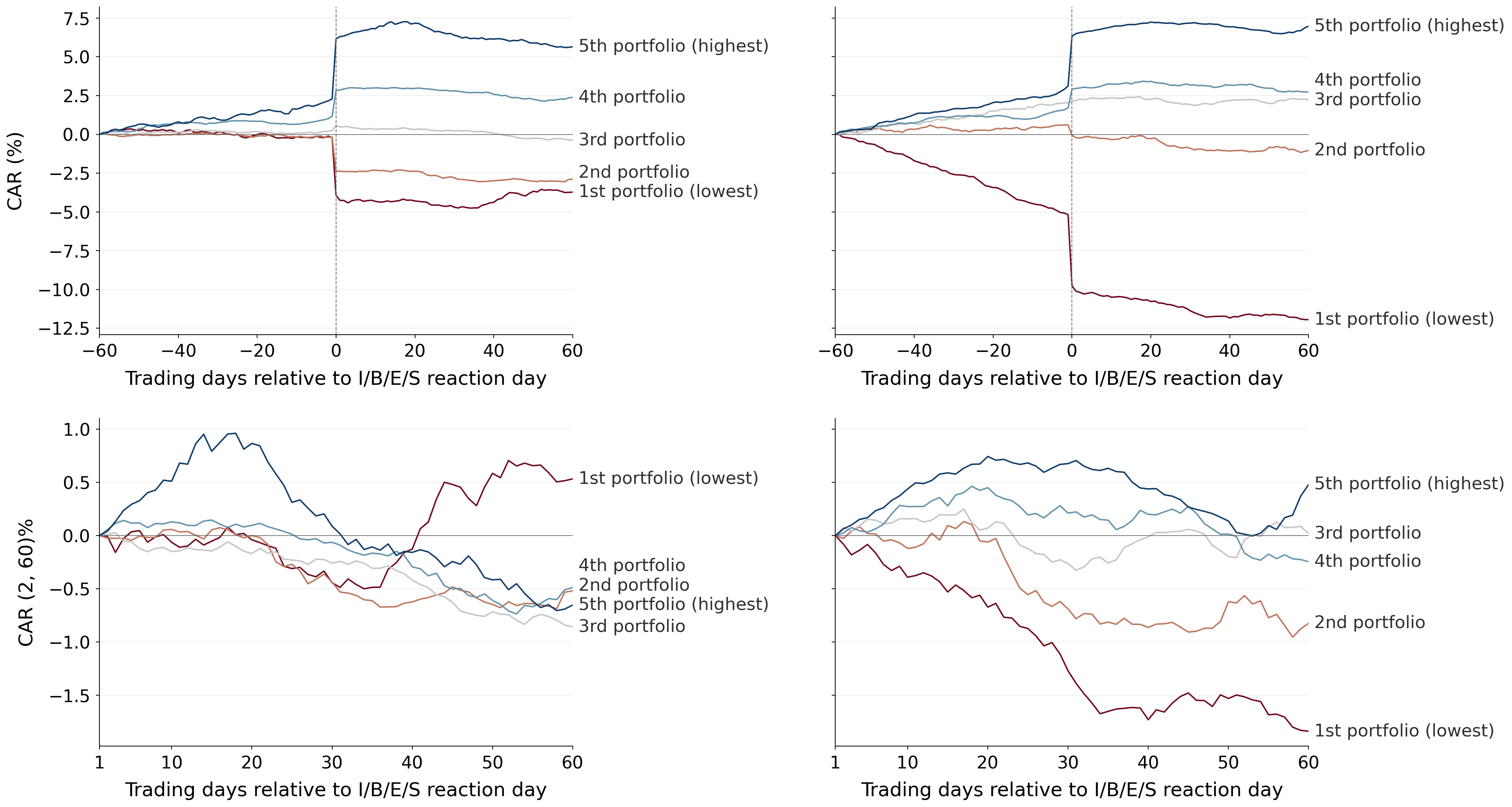}
\end{minipage}
\end{center}
\footnotesize{Note: This figure repeats Figure~\ref{fig:earnings_pead_spreads_fan} for the 2024--2025 post-cutoff sample. The left and right columns sort on SUE and RIE textual surprise, respectively; the top panels cover Day$-60$ through Day$+60$, and the bottom panels isolate post-announcement drift over $[+2,+60]$.}
\end{figure}

Figure~\ref{fig:earnings_post_cutoff_spreads} repeats Figure~\ref{fig:earnings_pead_spreads_fan} for the 2024--2025 sample. As in the full sample, RIE separates the extreme quintiles more widely than SUE before the announcement. In the drift window, the lowest RIE quintile continues to decline and the highest ends with a positive abnormal return, whereas the SUE ranking reverses: its highest quintile ends below zero and its lowest above. Textual surprise therefore continues to distinguish subsequent returns after the model's cutoff, consistent with weakening conventional PEAD \citep{martineau2022rip} and persistent textual drift \citep{meursault2023peadtxt}. Internet Appendix~\ref{app:earnings_post_cutoff} reports the incremental-information regressions, double sorts, and module results for this sample.

\section{Conclusion\label{sec:conclusion}}

This paper introduces economic embeddings as a framework for constructing reusable variables from unstructured text and develops two complementary implementations. OSE uses the model's contextual representation directly, while RIE records conditional answer probabilities for prespecified economic questions, producing named coordinates that can be examined individually or grouped into modules. Both separate document representation from the downstream outcome model, allowing the resulting variables to be reused across outcomes.
Each of these is a methodological contribution of the paper, and neither is treated as a refinement that supersedes the other.

We first apply both representations to 4.2 million U.S.\ news articles under a common return-prediction design, where both deliver strong portfolio performance. In joint spanning regressions, RIE retains positive and statistically significant alphas under both equal and value weighting after controlling for the other text portfolios. The reverse regressions show that all six contextual OSE portfolios retain positive and significant alphas relative to RIE under equal weighting, as do the ChatGPT and three LLaMA portfolios under value weighting. Neither representation therefore spans the other within the common portfolio design.

The RIE questions make it possible to relate return predictions to specific assessments of the news. Cash-flow news and expectation revisions are prominent across years, while module portfolios contain overlapping but nonidentical information. Predictability remains substantial when we subsample questions, omit individual modules, or replace the library with an independently generated one. These findings link the return signal to a range of named economic attributes and support its robustness to the reported variations in the question set.

The news results also distinguish news-based momentum from short-term reversal. The classical reversal literature shows that stocks with high recent returns tend to underperform those with low recent returns, yet within groups formed on past returns, OSE and RIE forecasts rank subsequent returns. Continuation in the direction of news weakens as portfolio formation is delayed and persists longer among smaller firms. These patterns are consistent with gradual information incorporation.

We extend our analysis to an earnings-release application, where we reuse the RIE construction method with a separate question list tailored to announcement content. RIE textual surprise, the out-of-sample prediction of announcement-window returns, predicts subsequent drift conditional on SUE, the initial announcement response, and firm characteristics. Drift is strongest when textual and numerical surprises agree at their extremes and the RIE textual signal dominates SUE when they disagree: subsequent returns are positive when textual surprise is high despite low SUE, and negative when textual surprise is low despite high SUE. Module forecasts connect these patterns to demand, margins, earnings persistence, cash conversion, guidance, and disclosure attributes. Module-level comparisons further distinguish announcements with similar SUE but different information about capital allocation and refinancing risk. This helps us understand PEAD by relating differences in subsequent drift to the economic content of the release beyond the headline earnings surprise.

Historical applications of pretrained models require explicit checks for look-ahead bias. Both OSE and RIE remain predictive after their reported knowledge cutoffs, although RIE exhibits the largest pre-to-post decline. The placebos suggest that calendar effects could mask gains from exposure. RIE's consistently lower pre-cutoff errors suggest some look-ahead bias, although the firm-fixed-effects estimate is insignificant. News-based predictability also persists under stricter anonymization. In the earnings application, textual surprise remains informative about subsequent drift in 2024--2025, after the December 2023 model cutoff. Its spread remains positive over the event window, whereas the SUE spread turns negative. The post-cutoff evidence thus extends from short-horizon news returns to subsequent earnings-announcement drift.

More broadly, the question set makes researcher judgment observable. Its validity rests on transparent construction, outcome independence, full disclosure, and stability to perturbations, not on a claim that it is uniquely optimal. OSE document vectors can be transferred to new economic outcomes without specifying the relevant attributes ex ante, while RIE probability coordinates can be reused when economic measurements tied to prespecified questions are required. Economic embeddings therefore provide two reusable measurement technologies for empirical research using unstructured economic text.

\FloatBarrier
\section*{Data Availability Statement}
The news articles are from Refinitiv RTRS and 3PTY. U.S.\ stock returns and market capitalization are from CRSP. Earnings releases are publicly available from SEC EDGAR. Actual earnings, analyst forecasts, and announcement timestamps are from I/B/E/S. Firm characteristics and characteristic-theme portfolios are from the public data library of \citet{JKP}. The news analysis also uses factor returns from Kenneth French's data library and the intraday factors of \citet{aitsahalia-jacod-xiu}. Refinitiv, CRSP, and I/B/E/S require subscriptions. Their licenses restrict redistribution of the underlying data.

\FloatBarrier
\begin{singlespace}
\small
\setlength{\bibsep}{2pt}

\end{singlespace}

\clearpage
\pdfbookmark[1]{Internet Appendix}{ssrnAppendix}
\begin{center}
{\Large\bfseries Internet Appendix\par}
\vspace{0.35em}
{\large Expected Returns and Large Language Models\par}
\end{center}
\setstretch{1.12}
\setlength{\parskip}{2pt}
\setcounter{footnote}{0}
\AddToHook{env/longtable/begin}{\singlespacing}
\appendix
\renewcommand{\thesection}{\Alph{section}}
\renewcommand{\thesubsection}{\Alph{section}.\arabic{subsection}}
\renewcommand{\thefigure}{IA\arabic{figure}}
\renewcommand{\thetable}{IA\arabic{table}}
\setcounter{section}{0}
\setcounter{figure}{0}
\setcounter{table}{0}

\section{Constructing RIE for Financial News\label{app:news_rie_construction}}

\subsection{Question-Library Generation Prompt\label{app:question_generation_prompt}}

We retained the first news question library generated by Claude Fable 5 from the prompt below, without manual edits, and fixed it before estimating any return model. Appendix~\ref{app:earnings_rie_construction} documents the same procedure for earnings releases.

The news prompt defines the theory and operational restrictions for generating the final 90-question news library. It supplies the finance and economics canon, specifies the document contract, separates detection, economic-signal, and information-processing layers, standardizes response types, horizons, and benchmarks, imposes answerability and redundancy requirements, and requires a theory-and-mechanism provenance note for every generated question.

\begin{singlespace}
\begin{lstlisting}[
  basicstyle=\ttfamily\fontsize{7.2}{8.4}\selectfont,
  breaklines=true,
  breakatwhitespace=false,
  columns=fullflexible,
  keepspaces=true,
  showstringspaces=false,
  literate={—}{{---}}3
]
You are a financial economist building a THEORY-GROUNDED measurement instrument.

The instrument is a library of questions that an LLM applies to a SINGLE financial news article about a public company. Each question extracts one return-predictive signal from that article. The answers will later be combined into a score used to predict the stock's future return.

Your job is to DERIVE each question from established valuation theory, asset-pricing theory, accounting research, behavioral finance, event studies, or empirical return-prediction research. Do NOT invent ad hoc signals. Do NOT copy a generic investment checklist. Every question must be traceable to a recognized value driver, expected-return driver, or documented mispricing / information-processing mechanism.

The goal is not to make the LLM perform a full valuation. The goal is to make the LLM measure article-implied shocks to theoretically motivated state variables: expected cash flows, expected cash-flow growth, profitability, reinvestment efficiency, earnings quality, balance-sheet risk, discount rates, expectations, surprise, information diffusion, attention, ambiguity, and ease of pricing.

============================================================
GROUNDING RULE

If the SOURCE MATERIAL block above is non-empty, ground your questions strictly in that material and cite it in the notes column. Do not use outside theories unless they appear in the supplied source material.

If the SOURCE MATERIAL block is empty, derive your questions from the expanded canon below.

============================================================
EXPANDED CANON

Use this canon as the source menu. Each question must derive from one specific theory, framework, or empirical finding below.

A) PRESENT-VALUE VALUATION AND INTRINSIC-VALUE DRIVERS

A1. Discounted cash-flow valuation and value-driver trees

* Sources: Damodaran, Investment Valuation; Koller, Goedhart & Wessels, Valuation; Copeland, Koller & Murrin.
* Core mechanism: firm value is the present value of expected future free cash flows discounted at the cost of capital.
* Question-relevant drivers: revenue growth, volume, price, mix, operating margin, EBITDA margin, tax rate, working capital, capex, reinvestment rate, ROIC, terminal growth, and WACC.

A2. Value creation through ROIC versus cost of capital

* Sources: McKinsey valuation framework; economic value added / EVA literature.
* Core mechanism: growth creates value only when returns on invested capital exceed the cost of capital.
* Question-relevant drivers: capital discipline, investment efficiency, value-creating growth, value-destroying expansion, overinvestment, underinvestment, and capital allocation quality.

A3. Residual-income and abnormal earnings valuation

* Sources: Ohlson residual income model; Penman, Financial Statement Analysis and Security Valuation.
* Core mechanism: equity value equals book value plus the present value of expected residual income / abnormal earnings.
* Question-relevant drivers: ROE relative to cost of equity, persistence of abnormal earnings, clean-surplus accounting, book value growth, and quality of accounting earnings.

A4. Fundamental security analysis and margin of safety

* Sources: Graham & Dodd; Buffett-style quality/value investing; CFA equity valuation curriculum.
* Core mechanism: securities are attractive when price is below conservative intrinsic value and fundamentals are durable.
* Question-relevant drivers: normalized earnings, durable competitive advantage, downside protection, balance-sheet strength, asset coverage, and cyclically adjusted profitability.

A5. Growth options and real-options valuation

* Sources: Myers real options; Dixit & Pindyck investment under uncertainty.
* Core mechanism: part of firm value comes from the option to expand, delay, abandon, or scale projects under uncertainty.
* Question-relevant drivers: product pipeline, patents, platform optionality, regulatory approval, exploration assets, R&D milestones, strategic flexibility, and irreversible investment.

A6. Intangible capital and innovation

* Sources: R&D capitalization literature; Peters & Taylor intangible capital; Lev on intangibles.
* Core mechanism: reported accounting numbers may understate value when firms invest heavily in intangible assets.
* Question-relevant drivers: R&D productivity, brand capital, software, data, customer relationships, human capital, patents, network effects, and platform ecosystems.

A7. Competitive advantage and economic moats

* Sources: Porter competitive strategy; industrial organization; strategic management theory.
* Core mechanism: sustainable profitability depends on barriers to entry, bargaining power, substitution risk, rivalry, and durable pricing power.
* Question-relevant drivers: market share, pricing power, switching costs, network effects, scale economies, supplier/customer bargaining power, and competitive entry.

A8. Unit economics and customer economics

* Sources: modern growth-stock valuation; SaaS and platform valuation frameworks.
* Core mechanism: long-run cash-flow value depends on customer acquisition cost, retention, lifetime value, churn, monetization, and cohort profitability.
* Question-relevant drivers: CAC, LTV, churn, ARPU, take rate, retention, engagement, cross-selling, and customer concentration.

B) ACCOUNTING QUALITY, EARNINGS PERSISTENCE, AND BALANCE-SHEET RISK

B1. Earnings quality and accruals

* Sources: Sloan accrual anomaly; Dechow & Dichev earnings quality; Richardson et al. accrual reliability.
* Core mechanism: cash-backed earnings are more persistent than accrual-heavy earnings; investors may misprice accrual quality.
* Question-relevant drivers: operating cash flow versus earnings, working-capital accruals, receivables growth, inventory build, aggressive capitalization, and non-cash gains.

B2. Earnings persistence and transitory components

* Sources: Freeman, Ohlson & Penman; Penman earnings quality framework.
* Core mechanism: recurring earnings deserve higher valuation multiples than one-time or transitory earnings.
* Question-relevant drivers: recurring revenue, one-time charges, asset sales, tax benefits, restructuring costs, temporary subsidies, and cyclical windfalls.

B3. Conservatism, restatements, and accounting credibility

* Sources: Basu accounting conservatism; restatement and fraud literature.
* Core mechanism: accounting credibility affects the reliability of reported fundamentals and the discount investors apply to earnings.
* Question-relevant drivers: restatements, auditor issues, internal controls, SEC investigations, aggressive guidance, revenue recognition, and accounting policy changes.

B4. Leverage, distress risk, and financial flexibility

* Sources: Merton structural credit model; Altman Z-score; Ohlson bankruptcy prediction; Brealey, Myers & Allen capital structure.
* Core mechanism: leverage amplifies equity risk, raises distress costs, and can constrain investment.
* Question-relevant drivers: debt maturity, refinancing risk, liquidity runway, covenant pressure, credit ratings, cash burn, default risk, and access to capital markets.

B5. Payout, issuance, and capital-structure signaling

* Sources: Myers & Majluf pecking-order theory; Miller-Modigliani with frictions; payout signaling literature; repurchase literature.
* Core mechanism: issuance, buybacks, dividends, and debt choices may signal management beliefs about valuation and financing constraints.
* Question-relevant drivers: equity issuance, debt issuance, buybacks, dividend initiations/cuts, insider selling, dilution, and capital returns.

C) ASSET-PRICING RETURN DECOMPOSITION AND EXPECTED-RETURN DRIVERS

C1. Cash-flow news versus discount-rate news

* Sources: Campbell & Shiller present-value decomposition; Vuolteenaho firm-level return decomposition.
* Core mechanism: unexpected returns reflect revisions to expected future cash flows and/or expected returns.
* Question-relevant drivers: news that changes long-run earnings expectations versus news that changes required return, risk, or discount rates.

C2. Expected return, risk, and discount rates

* Sources: CAPM; ICAPM; consumption CAPM; Merton intertemporal asset pricing.
* Core mechanism: required returns rise with systematic risk, covariance with bad states, liquidity risk, and macro sensitivity.
* Question-relevant drivers: cyclicality, beta, recession exposure, inflation exposure, interest-rate sensitivity, commodity exposure, FX exposure, liquidity, and downside risk.

C3. Fama-French and characteristic-based expected returns

* Sources: Fama-French three-factor, five-factor, and related characteristic models.
* Core mechanism: value, size, profitability, investment, and related characteristics are associated with average returns.
* Question-relevant drivers: book-to-market implications, profitability, conservative versus aggressive investment, small-firm information risk, and asset growth.

C4. Profitability and quality factors

* Sources: Novy-Marx gross profitability; quality-minus-junk; earnings quality/profitability factor literature.
* Core mechanism: profitable, high-quality firms earn higher expected returns and often command higher valuations.
* Question-relevant drivers: gross margin, operating profitability, stability, low leverage, earnings quality, and return on assets/equity.

C5. Investment and asset-growth anomalies

* Sources: Titman, Wei & Xie; Cooper, Gulen & Schill asset growth; Hou, Xue & Zhang q-factor.
* Core mechanism: aggressive investment and asset growth can predict lower future returns when investment is inefficient, overpriced, or empire-building.
* Question-relevant drivers: capex surge, acquisition spree, capacity expansion, inventory expansion, asset growth, and investment discipline.

C6. Momentum, reversal, and price continuation

* Sources: Jegadeesh & Titman momentum; De Bondt & Thaler long-term reversal; short-term reversal / liquidity-provision literature.
* Core mechanism: prices may underreact to information in the medium run and overreact or reverse in the long run or very short run.
* Question-relevant drivers: gradual fundamental news, extreme sentiment, stale narratives, liquidity-driven price pressure, and signs of continuation versus reversal.

C7. Liquidity and limits to arbitrage

* Sources: Amihud illiquidity; Pastor-Stambaugh liquidity risk; Shleifer & Vishny limits to arbitrage.
* Core mechanism: mispricing can persist when arbitrage is costly, risky, or capital-constrained.
* Question-relevant drivers: thin trading, small-cap neglect, short-sale constraints, funding stress, crowded trades, and institutional ownership.

D) EXPECTATIONS, SURPRISE, AND BELIEF UPDATING

D1. Earnings surprise and post-earnings-announcement drift

* Sources: Ball & Brown; Bernard & Thomas.
* Core mechanism: prices underreact to earnings news relative to expectations, producing drift.
* Question-relevant drivers: earnings beats/misses, guidance surprises, revenue surprises, margin surprises, analyst revision triggers, and management commentary.

D2. Analyst expectations and forecast revisions

* Sources: analyst forecast revision literature; Stickel; Gleason & Lee; Hong, Lim & Stein analyst coverage diffusion.
* Core mechanism: analyst revisions aggregate changing expectations and may diffuse slowly across investors.
* Question-relevant drivers: upgrades/downgrades, target-price revisions, estimate revisions, dispersion, coverage intensity, and delayed analyst response.

D3. Management guidance and voluntary disclosure

* Sources: Verrecchia disclosure theory; Dye disclosure; management guidance literature.
* Core mechanism: voluntary disclosure changes investors' information set and can reveal management private information.
* Question-relevant drivers: guidance initiation, guidance raise/cut, withdrawn guidance, qualitative outlook, credibility of management forecasts, and specificity of disclosure.

D4. Bayesian learning and signal precision

* Sources: Bayesian updating; Kalman filtering; rational expectations learning.
* Core mechanism: investors revise beliefs more when signals are precise, novel, and credible.
* Question-relevant drivers: signal clarity, source credibility, hard versus soft information, quantitative specificity, repeated confirmation, and noisy rumors.

D5. Disagreement and belief dispersion

* Sources: Miller short-sale constraint and disagreement; Diether, Malloy & Scherbina analyst dispersion.
* Core mechanism: high disagreement can affect prices, expected returns, and the speed of information aggregation.
* Question-relevant drivers: conflicting analyst views, uncertain outlook, controversy, polarized interpretation, and forecast dispersion mentioned in the article.

E) INFORMATION DIFFUSION, ATTENTION, AND BEHAVIORAL FINANCE

E1. Gradual information diffusion

* Sources: Hong & Stein; Hong, Lim & Stein.
* Core mechanism: information spreads slowly across investor groups, producing underreaction and momentum.
* Question-relevant drivers: complex news, low-salience firms, specialized information, local information, supplier/customer spillovers, and slow analyst coverage.

E2. Investor attention

* Sources: Barber & Odean attention-driven buying; Da, Engelberg & Gao search attention.
* Core mechanism: investors are more likely to trade on salient or attention-grabbing information; low-attention news may be underincorporated.
* Question-relevant drivers: headline salience, front-page news, extreme language, retail relevance, Google-search-like attention, media volume, and prominent events.

E3. Overconfidence and self-attribution

* Sources: Daniel, Hirshleifer & Subrahmanyam.
* Core mechanism: investors may overreact to private signals and underreact to public signals, generating momentum and reversal.
* Question-relevant drivers: narrative reinforcement, management confidence, investor extrapolation, speculative interpretation, and strong but ambiguous signals.

E4. Conservatism and representativeness

* Sources: Barberis, Shleifer & Vishny.
* Core mechanism: investors may underreact to isolated news due to conservatism and overreact to apparent patterns due to representativeness.
* Question-relevant drivers: streaks of good/bad news, regime-change narratives, extrapolated growth, and whether the article reinforces an existing pattern.

E5. Limited attention to complex information

* Sources: Hirshleifer & Teoh limited attention; complexity and delayed-response literature.
* Core mechanism: complex disclosures and multi-dimensional news are incorporated slowly.
* Question-relevant drivers: accounting complexity, legal/regulatory complexity, technical product news, multi-segment firms, footnote-like information, and hidden implications.

E6. Sentiment, media tone, and textual pessimism

* Sources: Tetlock media pessimism; Tetlock, Saar-Tsechansky & Macskassy firm news; Loughran & McDonald financial sentiment dictionaries.
* Core mechanism: media language contains sentiment and uncertainty that predict returns, sometimes through temporary price pressure or delayed information.
* Question-relevant drivers: negative tone, uncertainty words, litigation words, weak/strong modal language, sensationalism, and media framing.

E7. Narrative economics and story-driven valuation

* Sources: Shiller narrative economics; investor extrapolation literature.
* Core mechanism: narratives can affect demand for stocks and extrapolation of fundamentals beyond what hard information supports.
* Question-relevant drivers: AI narratives, turnaround narratives, disruption narratives, fraud narratives, regulatory-crackdown narratives, and hype cycles.

F) CORPORATE EVENTS AND EVENT-STUDY MECHANISMS

F1. Mergers, acquisitions, and divestitures

* Sources: Jensen free-cash-flow theory; Roll hubris hypothesis; merger event-study literature.
* Core mechanism: deals create or destroy value depending on synergies, price paid, financing, integration risk, and agency motives.
* Question-relevant drivers: acquisition premium, strategic fit, expected synergies, dilution, leverage, divestiture focus, integration risk, and regulatory approval.

F2. Equity issuance, debt issuance, and financing events

* Sources: Myers & Majluf adverse selection; market timing theory; capital-structure tradeoff theory.
* Core mechanism: financing choices reveal information about valuation, constraints, and management incentives.
* Question-relevant drivers: seasoned equity offerings, convertibles, debt refinancing, maturity extension, covenant relief, and expensive financing.

F3. Share repurchases and dividends

* Sources: signaling theory; free-cash-flow theory; payout policy literature.
* Core mechanism: repurchases and dividends may signal undervaluation, financial strength, or lack of growth opportunities.
* Question-relevant drivers: buyback authorization, accelerated repurchase, dividend increase/cut, payout sustainability, and capital-return discipline.

F4. Insider trading and managerial incentives

* Sources: Seyhun insider trading; agency theory; executive compensation literature.
* Core mechanism: insider trades and incentives can reveal private information or agency conflicts.
* Question-relevant drivers: insider purchases/sales, option exercises, compensation changes, ownership alignment, and governance conflicts.

F5. CEO turnover and governance

* Sources: agency theory; corporate-governance literature; CEO turnover event studies.
* Core mechanism: governance changes affect expected strategy, agency costs, and operating performance.
* Question-relevant drivers: CEO/CFO resignation, activist intervention, board changes, succession quality, scandal, and governance reform.

F6. Product launches, FDA approvals, patents, and innovation events

* Sources: real-options theory; innovation economics; patent valuation literature.
* Core mechanism: milestone events resolve uncertainty about future cash flows and growth options.
* Question-relevant drivers: regulatory approval, trial results, patent wins/losses, product launch success, platform expansion, and technology validation.

F7. Litigation, regulation, and political risk

* Sources: political-risk asset pricing; litigation risk; regulatory economics.
* Core mechanism: legal and regulatory events change expected cash flows, tail risk, and required returns.
* Question-relevant drivers: lawsuits, investigations, fines, antitrust actions, rule changes, subsidies, tariffs, sanctions, and licensing decisions.

G) INDUSTRY, MACRO, AND SPILLOVER CHANNELS

G1. Industry equilibrium and competitive dynamics

* Sources: industrial organization; Porter five forces; product-market competition literature.
* Core mechanism: firm value depends on competitive structure, market power, and industry capacity.
* Question-relevant drivers: price wars, entry/exit, consolidation, capacity constraints, substitution, supplier power, and customer bargaining power.

G2. Peer, supply-chain, and customer spillovers

* Sources: Cohen & Frazzini customer-supplier links; industry information-transfer literature.
* Core mechanism: news about one firm can reveal information about economically linked firms.
* Question-relevant drivers: major customer wins/losses, supplier disruptions, channel checks, peer read-through, and industry demand signals.

G3. Macro sensitivity

* Sources: intertemporal asset pricing; macro-finance literature.
* Core mechanism: cash flows and discount rates depend on inflation, interest rates, growth, employment, credit, and commodity cycles.
* Question-relevant drivers: rate sensitivity, inflation pass-through, recession exposure, commodity input/output prices, FX exposure, and credit-cycle exposure.

G4. International and geopolitical risk

* Sources: international asset pricing; exchange-rate exposure; sovereign/political risk.
* Core mechanism: cross-border operations expose firms to FX, sanctions, trade policy, capital controls, and geopolitical shocks.
* Question-relevant drivers: tariffs, export controls, China exposure, supply-chain relocation, sanctions, war risk, and foreign demand.

H) MARKET MICROSTRUCTURE, TRADING CONSTRAINTS, AND PRICE PRESSURE

H1. Liquidity, volume, and price pressure

* Sources: Kyle market microstructure; Amihud illiquidity; temporary price-pressure literature.
* Core mechanism: order flow and liquidity affect short-horizon returns and the speed of incorporation.
* Question-relevant drivers: unusual volume, liquidity shocks, block trades, forced selling, index changes, and ETF/fund-flow pressure.

H2. Short-sale constraints and limits to arbitrage

* Sources: Miller disagreement model; Shleifer & Vishny limits to arbitrage; short-interest literature.
* Core mechanism: negative information may be incorporated slowly when shorting is costly or risky.
* Question-relevant drivers: hard-to-short firms, high short interest, squeeze risk, meme-stock dynamics, and crowded bearish trades.

H3. Institutional ownership and investor clientele

* Sources: institutional trading and clientele-effects literature.
* Core mechanism: ownership structure affects attention, governance, trading pressure, and information processing.
* Question-relevant drivers: activist ownership, passive ownership, retail ownership, hedge-fund involvement, pension/fund constraints, and index inclusion.

I) TEXT, LANGUAGE MODELS, AND NEWS-BASED RETURN PREDICTION

I1. Financial text sentiment and tone

* Sources: Tetlock; Loughran & McDonald; textual analysis in finance.
* Core mechanism: word choice, tone, uncertainty, and negative language contain information about fundamentals and investor sentiment.
* Question-relevant drivers: pessimism, uncertainty, litigation tone, modal strength, negation, and forward-looking language.

I2. Firm-specific news and return predictability

* Sources: Tetlock, Saar-Tsechansky & Macskassy; Ke, Kelly & Xiu; modern ML/NLP return-prediction literature.
* Core mechanism: news text contains high-dimensional information about future returns beyond simple sentiment.
* Question-relevant drivers: article-level fundamental interpretation, context, event type, novelty, complex implications, and interaction of topics.

I3. News novelty and redundancy

* Sources: information novelty literature; media coverage and stale-news literature.
* Core mechanism: new information has stronger price impact than repeated or stale information.
* Question-relevant drivers: whether the article is new, a confirmation, a revision, a rumor, background, or recycled coverage.

I4. Hard versus soft information

* Sources: Petersen hard/soft information; disclosure and information economics.
* Core mechanism: quantitative, verifiable information is priced differently from qualitative narrative or unverifiable claims.
* Question-relevant drivers: numbers, guidance, contracts, audited results, management statements, anonymous sources, rumors, and vague commentary.

I5. Complexity, context dependence, and LLM-complementary information

* Sources: machine learning / text-as-data return prediction; context-dependent interpretation literature.
* Core mechanism: sophisticated models may extract return-relevant signals from interactions among event type, tone, accounting content, and firm context.
* Question-relevant drivers: negation, mixed news, conditional guidance, long-horizon implications, cross-sentence logic, and non-obvious second-order effects.

============================================================
THEORETICAL BACKBONE

Organize the library around the following economic logic.

First, by the present-value identity and discounted-cash-flow valuation, equity value is the discounted value of expected future cash flows. Therefore, article-level signals should measure textual news about the level, growth, persistence, and riskiness of expected cash flows, as well as news about the discount rate or cost of capital.

Second, by return-decomposition models, realized stock returns can be interpreted as revisions to expected future cash flows and revisions to expected returns / discount rates. Therefore, each fundamental question should ask whether the article implies a positive, negative, or neutral revision to either expected cash flows or required returns. The model should not attempt to estimate intrinsic value directly; it should extract article-implied directional shocks to valuation components.

Third, by accounting-based and residual-income valuation, not all earnings news has the same valuation content. Earnings are more valuable when they are persistent, cash-backed, high quality, generated with efficient capital use, and associated with ROE or ROIC above the cost of capital. Therefore, the library should include questions on earnings quality, accrual/cash conversion, recurring versus one-time items, balance-sheet strength, capital intensity, and whether growth appears value-creating or value-destroying.

Fourth, by empirical asset-pricing research, some firm characteristics and corporate actions predict returns. Therefore, the library should include theoretically motivated signals related to profitability, investment, asset growth, leverage, issuance, payout, liquidity, distress risk, and market microstructure frictions.

Fifth, by behavioral finance and information-diffusion research, some textual signals predict returns because prices incorporate information slowly or incorrectly. Therefore, separate questions should measure market-processing channels: whether the information is surprising relative to prior expectations, whether it is complex or hard to price, whether investor attention is likely high or low, whether the signal is firm-specific or common to many firms, whether the article contains ambiguous or conflicting information, and whether the article suggests short-horizon drift or longer-horizon revaluation.

Sixth, by financial text-prediction research, the wording, tone, novelty, and contextual structure of news can contain return-relevant information beyond simple event labels. Therefore, questions may measure sentiment, uncertainty, negation, mixed news, stale versus novel information, hard versus soft information, and whether the article contains non-obvious second-order implications.

============================================================
COVERAGE REQUIREMENT

The union of modules must span both intrinsic-value components and return-predictive frictions.

At minimum, include modules covering:

1. cash-flow level news;
2. cash-flow growth news;
3. profitability, margins, pricing power, and operating efficiency;
4. reinvestment, capital allocation, investment intensity, and ROIC;
5. earnings quality, persistence, accruals, and accounting credibility;
6. balance sheet, financing, leverage, liquidity, and payout;
7. discount-rate, uncertainty, systematic risk, and tail-risk news;
8. expectations, guidance, analyst revisions, and surprise;
9. corporate events such as M&A, issuance, repurchases, insider actions, governance, litigation, regulation, and product / innovation milestones;
10. industry, macro, supply-chain, customer, and geopolitical spillovers;
11. investor attention, information diffusion, novelty, complexity, and ease of pricing;
12. sentiment, narrative, ambiguity, overreaction, and noisy-media channels.

Do not treat these modules as arbitrary topics. Each module should correspond to either:
(a) a component of expected future cash flows;
(b) a component of the discount rate / required return;
(c) a documented empirical return predictor;
(d) a documented mechanism that delays or distorts price incorporation.

Questions that do not clearly map to one of these mechanisms should be omitted.

============================================================
OPERATIONALIZATION REQUIREMENT

Each question must be answerable from explicit article content or clearly stated implications in the article. Do not require the model to know external financial statements, analyst databases, historical prices, market reactions, consensus forecasts, or prior news unless the article itself provides that information.

Do not ask the model to estimate latent quantities such as WACC, required return, ROIC, abnormal accruals, factor exposure, intrinsic value, or margin of safety directly. Instead, ask about article-described developments that imply an increase, decrease, improvement, deterioration, or ambiguity in these quantities.

Examples:

* Bad: "What is the firm's WACC?"
* Good: "Does the article describe developments that would raise or lower investors' perceived financing cost or required return for the firm?"
* Bad: "Is the firm undervalued relative to intrinsic value?"
* Good: "Does the article describe fundamentals that strengthen or weaken the case for durable intrinsic value relative to current concerns?"
* Bad: "What is the firm's abnormal accrual level?"
* Good: "Does the article suggest that reported earnings are supported by cash flow or driven by non-cash / one-time items?"

============================================================
LAYER DEFINITIONS

Layer A — detection / gating:

* Binary questions asking whether a topic, event, or value-driver channel is discussed in the article.
* Format: "Does the article discuss X?"
* output_type = B
* allowed_values = "0/1"
* horizon and benchmark should be blank.

Layer B — signal extraction:

* Core return-predictive signals derived from valuation, accounting, asset-pricing, and event-study theory.
* These questions should extract the article-implied fundamental direction, expected cash-flow effect, risk effect, or value-driver implication.
* Usually output_type = C with an ordinal 5-point scale symmetric around a neutral midpoint.
* Layer B questions should not ask whether the market has already priced in the news.
* Layer B questions should not require external data unless the article explicitly states the relevant comparison.
* Phrase as a comparison or implied change whenever possible.

Layer C — market processing / efficiency:

* Questions about how the market may incorporate the signal.
* These should be derived from surprise, PEAD, information diffusion, attention, complexity, limits to arbitrage, sentiment, ambiguity, or overreaction theory.
* Layer C questions should not restate the fundamental effect already captured in Layer B.
* Layer C should assess surprise, salience, novelty, attention, complexity, disagreement, ambiguity, ease of pricing, underreaction, overreaction, or horizon of incorporation.

Info-status row:

* Include one info-status row per module where meaningful.
* question_id format: "M{mm}_IS"
* question_text template:
    "Is the {topic} information in this article new to the market, a confirmation of prior expectations, a revision of prior estimates, a rumor, or mostly noise/background?"
* output_type = C
* allowed_values = "{new, confirmation, revision, rumor, noise}"
* past_info_label = "past 1 month"
* notes must cite the source framework motivating novelty / confirmation / revision / rumor / noise.

============================================================
LAYER SEPARATION REQUIREMENT

Layer B questions extract article-implied fundamental direction or value-driver implications.

Layer C questions extract market-processing frictions.

Do not duplicate the same economic content across Layer B and Layer C.

Example:

* Layer B: "How does the article imply the news affects expected future operating cash flows?"
* Layer C: "Is the cash-flow implication likely to be underincorporated because it is complex, indirect, or low-salience?"

The first question measures the fundamental shock. The second question measures the pricing friction.

============================================================
BENCHMARK REQUIREMENT

Use the preferred benchmark vocabulary where meaningful:

* absolute
* vs. same quarter 1y ago
* vs. prior quarter
* vs. prior period
* vs. prior guidance
* vs. analyst expectations
* vs. peers

Do not create questions whose benchmark requires information not contained in the article. If a question uses "vs. analyst expectations", "vs. prior guidance", "vs. peers", "vs. prior quarter", "vs. prior period", or "vs. same quarter 1y ago", the question must be phrased so that it applies only when that comparison is stated or clearly reported in the article.

If the article does not state the benchmark, the model should not infer it from outside knowledge.

============================================================
HORIZON REQUIREMENT

Use the preferred horizon vocabulary:

* realized
* intraday
* 1-5 days
* 1 month
* 1 quarter
* 1 year
* multi-year

Choose the horizon implied by the theory and the article-level signal:

* realized: already reported realized performance.
* intraday / 1-5 days: short-horizon price pressure, attention, sentiment, liquidity, or immediate event reaction.
* 1 month: drift, attention diffusion, analyst revision, or post-news incorporation.
* 1 quarter: near-term earnings, guidance, margin, demand, or operating changes.
* 1 year: annual earnings, investment, financing, competitive effects, or accounting persistence.
* multi-year: long-run growth, moat, real options, intangibles, innovation, regulation, discount-rate regime, or strategic transformation.

============================================================
REDUNDANCY REQUIREMENT

Within and across modules, avoid near-duplicates.

If two questions would usually receive the same answer from the same sentence in an article, keep only the more theoretically central one.

Prefer a compact, theory-complete core over a long list with repeated variants.

============================================================
DERIVATION REQUIREMENT

For each question, the notes column MUST cite the specific theory, framework, or empirical finding that motivates the question.

Use this notes format:

"Source: [author/framework] — [theoretical object] — [return-predictive mechanism]."

Examples:

* "Source: Damodaran / Koller et al. — revenue growth and operating margin — revisions to expected free cash flows."
* "Source: Penman / Ohlson — residual income — persistent abnormal earnings raise intrinsic value."
* "Source: Sloan accrual anomaly — accrual quality — accrual-heavy earnings may be less persistent and mispriced."
* "Source: Campbell & Shiller / Vuolteenaho — return decomposition — cash-flow news versus discount-rate news."
* "Source: Bernard & Thomas — PEAD — delayed price response to earnings surprise."
* "Source: Hong & Stein — gradual information diffusion — complex or low-attention news may underreact."
* "Source: Tetlock / Loughran-McDonald — media tone — textual sentiment and uncertainty predict returns."
* "Source: Myers & Majluf — adverse selection — equity issuance can signal overvaluation or financing constraints."
* "Source: Jensen / Roll — M&A agency and hubris — acquisitions may destroy value when synergies are weak or price is excessive."
* "Source: Shleifer & Vishny — limits to arbitrage — mispricing can persist when arbitrage is risky or constrained."

Do not use vague citations such as:

* "Source: valuation theory"
* "Source: behavioral finance"
* "Source: finance literature"
* "Source: empirical asset pricing"

Do not fabricate page numbers, exact quotes, or findings not supported by the named framework.

============================================================
OUTPUT SCHEMA

Output a CSV with exactly these 11 columns in this exact order:

question_id,module_number,module_name,layer,question_text,output_type,allowed_values,horizon,benchmark,past_info_label,notes

Column rules:

question_id:

* Use "M{mm}_{L}{nn}" where mm = zero-padded module number, L = layer A/B/C, and nn = counter within module + layer.
* Use "M{mm}_IS" for the module info-status row.

module_number:

* Integer module index.
* Number modules from 1.

module_name:

* Short title.
* The title should name the theoretical object, not merely a news topic.

layer:

* A, B, or C.

question_text:

* Must be answerable from the text of one article alone.
* Must be operationalizable, so an LLM can answer consistently.
* Must not require external data unless the article itself states that data.
* Must not ask for a full valuation or direct estimation of latent variables.

output_type:

* "B" for binary.
* "C" for categorical.

allowed_values:

* For B use "0/1".
* For C use a brace set "{v1, v2, ...}".
* For ordinal C values, order from low to high.
* Prefer 5-point symmetric ordinal scales around a neutral midpoint for Layer B.
* Layer C may use ordinal or categorical values depending on the friction being measured.

horizon:

* Use the preferred vocabulary where meaningful.
* Leave blank if not meaningful.

benchmark:

* Use the preferred vocabulary where meaningful.
* Leave blank if not meaningful.

past_info_label:

* Fill where the question explicitly depends on past information, novelty, prior expectations, prior guidance, or confirmation.
* Otherwise leave blank.
* For info-status rows, use "past 1 month".

notes:

* Must carry the source citation using the required notes format.
* Must explain the theory object and return-predictive mechanism, not merely name an author.

============================================================
PREFERRED VOCABULARY

horizon:
realized, intraday, 1-5 days, 1 month, 1 quarter, 1 year, multi-year

benchmark:
absolute, vs. same quarter 1y ago, vs. prior quarter, vs. prior period, vs. prior guidance, vs. analyst expectations, vs. peers

info-status allowed_values:
{new, confirmation, revision, rumor, noise}

============================================================
TARGET SIZE

Aim for 80-120 questions.

Prioritize theoretical coverage, operationalizability, and non-redundancy over hitting the upper bound.

A good output should be a tight, theory-complete core. Every question should earn its place by mapping to a valuation component, expected-return driver, event-study mechanism, or documented market-processing friction.

============================================================
FORMAT EXAMPLES

These rows show the required FORMAT only. Do not simply copy them unless they fit the final module design.

M01_B01,1,Cash-Flow Level,B,How does realized operating margin compare to the same quarter last year?,C,"{far below prior year, below prior year, in-line with prior year, above prior year, far above prior year}",realized,vs. same quarter 1y ago,past 1 year,Source: Damodaran / Koller et al. — operating margin — revisions to expected free cash flows.
M04_B01,4,Discount Rate,B,Does the article describe developments that would raise or lower investors' perceived required return for the firm?,C,"{required return significantly increased, required return increased, unchanged, required return decreased, required return significantly decreased}",multi-year,absolute,,Source: Campbell & Shiller / Vuolteenaho — discount-rate news — returns reflect revisions to expected returns.
M08_C01,8,Expectations and Surprise,C,Is the article's main signal likely to generate delayed incorporation because it is a surprise relative to prior guidance or analyst expectations?,C,"{clearly already anticipated, partly anticipated, unclear, partly surprising, clearly surprising}",1 month,vs. analyst expectations,past 1 month,Source: Bernard & Thomas — PEAD — delayed price response to earnings-related surprise.

============================================================
FINAL OUTPUT INSTRUCTIONS

Output ONLY the CSV.

Do not include commentary.
Do not include markdown.
Do not include code fences.
Do not include explanations before or after the CSV.

The first row must be the header:
question_id,module_number,module_name,layer,question_text,output_type,allowed_values,horizon,benchmark,past_info_label,notes

Then output one row per question.
\end{lstlisting}
\end{singlespace}

\FloatBarrier

\subsection{Question Library\label{app:question_library}}

Dropping one reference answer per question gives the 309 coordinates used in the news application (Section~\ref{sec:rie_framework}).

Table~\ref{tab:full_question_library} reports the final 90-question news library: 17 binary module-relevance questions in layer A, 46 economic-signal questions in layer B, and 27 information-status or processing questions in layer C.

\begingroup
\scriptsize
\renewcommand{\arraystretch}{0.96}
\setlength{\tabcolsep}{2pt}

\begin{longtable}{p{1.65cm} p{0.40\linewidth} p{0.25\linewidth} p{0.21\linewidth}}
\caption{Final 90-Question Library for Regularized Interpretable Embeddings}
\label{tab:full_question_library}\\
\toprule
Question ID & Question Text & Allowed Values & Source \\
\midrule
\endfirsthead

\multicolumn{4}{l}{\footnotesize \textbf{Table~\thetable}\ (continued)}\\
\toprule
Question ID & Question Text & Allowed Values & Source \\
\midrule
\endhead

\midrule
\multicolumn{4}{r}{\footnotesize\emph{Table continued on next page}}\\
\endfoot

\bottomrule
\endlastfoot
M01\_A01 & Does the article discuss the firm's current level of revenue, earnings, or cash flow? & 0/1 & Damodaran / Koller et al. \tabularnewline
M01\_B01 & When the article states it, how does realized revenue compare to the same quarter one year ago? & \{far below prior year, below prior year, in-line with prior year, above prior year, far above prior year\} & Damodaran / Koller et al. \tabularnewline
M01\_B02 & How does the article imply realized earnings or net income compares to the prior period? & \{far below prior period, below prior period, in-line with prior period, above prior period, far above prior period\} & Penman / Koller et al. \tabularnewline
M01\_B03 & What level of operating or free cash flow does the article imply relative to the prior period? & \{far below prior period, below prior period, in-line with prior period, above prior period, far above prior period\} & Damodaran \tabularnewline
M01\_B04 & Net of all items, does the article imply an upward or downward revision to the level of expected near-term cash flows? & \{large downward revision, downward revision, no revision, upward revision, large upward revision\} & Campbell \& Shiller / Vuolteenaho \tabularnewline
M01\_IS & Is the cash-flow level information in this article new to the market, a confirmation of prior expectations, a revision of prior estimates, a rumor, or mostly noise/background? & \{new, confirmation, revision, rumor, noise\} & Ball \& Brown / news-novelty literature \tabularnewline
M02\_A01 & Does the article discuss the firm's growth rate, demand trends, order book, or sales trajectory? & 0/1 & Damodaran / Koller et al. \tabularnewline
M02\_B01 & What change in revenue growth momentum does the article imply versus the prior quarter? & \{sharp deceleration, deceleration, unchanged, acceleration, sharp acceleration\} & Koller et al. \tabularnewline
M02\_B02 & What does the article imply about underlying demand or unit/volume trends as distinct from price? & \{sharply weakening, weakening, stable, strengthening, sharply strengthening\} & Koller et al. \tabularnewline
M02\_B03 & What change in the firm's long-run growth outlook or addressable market does the article imply? & \{much lower, lower, unchanged, higher, much higher\} & Damodaran \tabularnewline
M02\_B04 & When the article describes customer economics, what change in retention, churn, or customer lifetime value does it imply? & \{strongly worsened, worsened, unchanged, improved, strongly improved\} & SaaS / unit-economics valuation \tabularnewline
M02\_IS & Is the growth information in this article new to the market, a confirmation of prior expectations, a revision of prior estimates, a rumor, or mostly noise/background? & \{new, confirmation, revision, rumor, noise\} & Ball \& Brown / news-novelty literature \tabularnewline
M03\_A01 & Does the article discuss the firm's margins, profitability, costs, or pricing power? & 0/1 & Novy-Marx / Koller et al. \tabularnewline
M03\_B01 & When the article states it, how does operating or gross margin compare to the same quarter one year ago? & \{far below prior year, below prior year, in-line with prior year, above prior year, far above prior year\} & Damodaran / Koller et al. \tabularnewline
M03\_B02 & What change in cost pressure or input costs does the article imply for future margins? & \{strong margin pressure, margin pressure, neutral, margin tailwind, strong margin tailwind\} & Koller et al. \tabularnewline
M03\_B03 & What change in the firm's pricing power or competitive moat does the article imply? & \{strongly eroding, eroding, unchanged, strengthening, strongly strengthening\} & Porter / Novy-Marx \tabularnewline
M03\_B04 & What change in the firm's operating profitability or capital efficiency does the article imply? & \{much lower, lower, unchanged, higher, much higher\} & Novy-Marx / quality-minus-junk \tabularnewline
M03\_IS & Is the profitability and margin information in this article new to the market, a confirmation of prior expectations, a revision of prior estimates, a rumor, or mostly noise/background? & \{new, confirmation, revision, rumor, noise\} & Ball \& Brown / news-novelty literature \tabularnewline
M04\_A01 & Does the article discuss capital expenditure, reinvestment, acquisitions for growth, or returns on capital? & 0/1 & McKinsey / Koller et al. \tabularnewline
M04\_B01 & Does the article describe developments implying the firm's returns on invested capital are improving or deteriorating relative to its cost of capital? & \{strongly value-destroying, value-destroying, neutral, value-creating, strongly value-creating\} & McKinsey / EVA literature \tabularnewline
M04\_B02 & What change in the firm's investment or asset-growth intensity does the article imply? & \{sharp decrease, decrease, unchanged, increase, sharp increase\} & Cooper, Gulen \& Schill / Titman, Wei \& Xie \tabularnewline
M04\_B03 & Does the article suggest the firm's investment or expansion is disciplined and value-creating versus empire-building or overinvestment? & \{clearly overinvestment, likely overinvestment, unclear, likely disciplined, clearly disciplined\} & Jensen free-cash-flow theory \tabularnewline
M04\_IS & Is the capital-allocation information in this article new to the market, a confirmation of prior expectations, a revision of prior estimates, a rumor, or mostly noise/background? & \{new, confirmation, revision, rumor, noise\} & Ball \& Brown / news-novelty literature \tabularnewline
M05\_A01 & Does the article discuss earnings quality, cash conversion, one-time items, or accounting issues? & 0/1 & Sloan / Dechow \& Dichev \tabularnewline
M05\_B01 & Does the article suggest reported earnings are supported by cash flow or driven by accruals, non-cash, or one-time items? & \{largely accrual or one-time driven, more accrual-driven, mixed, more cash-backed, largely cash-backed\} & Sloan accrual anomaly \tabularnewline
M05\_B02 & What portion of the reported result does the article imply is recurring versus one-time or transitory? & \{almost entirely one-time, mostly one-time, mixed, mostly recurring, almost entirely recurring\} & Freeman, Ohlson \& Penman \tabularnewline
M05\_B03 & Does the article describe developments affecting the credibility of the firm's accounting (restatements, auditor or control issues, aggressive recognition)? & \{credibility severely impaired, impaired, unchanged, improved, strongly improved\} & Basu conservatism / restatement literature \tabularnewline
M05\_IS & Is the earnings-quality information in this article new to the market, a confirmation of prior expectations, a revision of prior estimates, a rumor, or mostly noise/background? & \{new, confirmation, revision, rumor, noise\} & Ball \& Brown / news-novelty literature \tabularnewline
M06\_A01 & Does the article discuss the firm's leverage, debt, liquidity, covenants, credit rating, or cash burn? & 0/1 & Merton / Altman / Brealey, Myers \& Allen \tabularnewline
M06\_B01 & What change in the firm's leverage or balance-sheet risk does the article imply? & \{sharp decrease, decrease, unchanged, increase, sharp increase\} & Brealey, Myers \& Allen \tabularnewline
M06\_B02 & What change in the firm's liquidity, refinancing capacity, or distress risk does the article imply? & \{much lower distress risk, lower distress risk, unchanged, higher distress risk, much higher distress risk\} & Merton / Altman \tabularnewline
M06\_B03 & Does the article describe a change in the firm's access to or cost of external financing? & \{sharply worse access, worse access, unchanged, better access, sharply better access\} & Merton / Brealey, Myers \& Allen \tabularnewline
M06\_IS & Is the balance-sheet and financing-risk information in this article new to the market, a confirmation of prior expectations, a revision of prior estimates, a rumor, or mostly noise/background? & \{new, confirmation, revision, rumor, noise\} & Ball \& Brown / news-novelty literature \tabularnewline
M07\_A01 & Does the article describe equity or debt issuance, buybacks, dividends, or other capital-return actions? & 0/1 & Myers \& Majluf / payout signaling literature \tabularnewline
M07\_B01 & What net equity-financing action does the article describe? & \{large net issuance, net issuance, none, net repurchase, large net repurchase\} & Myers \& Majluf / Loughran \& Ritter \tabularnewline
M07\_B02 & What change in shareholder payout through dividends or buybacks does the article describe? & \{sharp cut, cut, unchanged, increase, sharp increase\} & payout signaling / Lintner \tabularnewline
M07\_B03 & What does the financing or payout action imply about management's signal regarding the firm's value? & \{strongly negative signal, negative signal, neutral, positive signal, strongly positive signal\} & Myers \& Majluf adverse selection \tabularnewline
M07\_IS & Is the financing and payout information in this article new to the market, a confirmation of prior expectations, a revision of prior estimates, a rumor, or mostly noise/background? & \{new, confirmation, revision, rumor, noise\} & Ball \& Brown / news-novelty literature \tabularnewline
M08\_A01 & Does the article discuss the firm's risk profile, cost of capital, interest-rate or credit sensitivity, or tail risk? & 0/1 & Campbell \& Shiller / CAPM \tabularnewline
M08\_B01 & Does the article describe developments that would raise or lower investors' perceived required return or cost of capital for the firm? & \{required return significantly increased, required return increased, unchanged, required return decreased, required return significantly decreased\} & Campbell \& Shiller / Vuolteenaho \tabularnewline
M08\_B02 & What change in the firm's exposure to systematic or macro risk (cyclicality, rates, FX, commodities) does the article imply? & \{much lower exposure, lower exposure, unchanged, higher exposure, much higher exposure\} & CAPM / ICAPM \tabularnewline
M08\_B03 & What change in downside or tail risk, or the dispersion of possible outcomes, does the article imply? & \{much lower tail risk, lower tail risk, unchanged, higher tail risk, much higher tail risk\} & Merton / political-risk asset pricing \tabularnewline
M08\_IS & Is the discount-rate and risk information in this article new to the market, a confirmation of prior expectations, a revision of prior estimates, a rumor, or mostly noise/background? & \{new, confirmation, revision, rumor, noise\} & Campbell \& Shiller / news-novelty literature \tabularnewline
M09\_A01 & Does the article report results, guidance, or outlook relative to analyst expectations or prior guidance? & 0/1 & Ball \& Brown / Bernard \& Thomas \tabularnewline
M09\_B01 & When the article states it, how does the reported result compare to analyst consensus expectations? & \{large miss, miss, in-line, beat, large beat\} & Ball \& Brown \tabularnewline
M09\_B02 & When the article states it, how do reported results or new guidance compare to the firm's prior guidance? & \{far below guidance, below guidance, in-line with guidance, above guidance, far above guidance\} & Verrecchia / management guidance literature \tabularnewline
M09\_B03 & What direction of analyst estimate or rating revisions does the article describe or clearly imply? & \{large downward, downward, none, upward, large upward\} & Stickel / Gleason \& Lee \tabularnewline
M09\_C01 & Is the article's main signal likely to generate post-announcement drift because it is a surprise relative to prior guidance or analyst expectations? & \{clearly already anticipated, partly anticipated, unclear, partly surprising, clearly surprising\} & Bernard \& Thomas \tabularnewline
M09\_IS & Is the expectations information in this article new to the market, a confirmation of prior expectations, a revision of prior estimates, a rumor, or mostly noise/background? & \{new, confirmation, revision, rumor, noise\} & Ball \& Brown / news-novelty literature \tabularnewline
M10\_A01 & Does the article discuss R\&D, product pipeline, patents, regulatory approvals, intangible assets, or innovation milestones? & 0/1 & Myers real options / Lev intangibles \tabularnewline
M10\_B01 & What change in the value of the firm's growth options (pipeline, optionality, expansion potential) does the article imply? & \{strongly reduced, reduced, unchanged, expanded, strongly expanded\} & Myers / Dixit \& Pindyck \tabularnewline
M10\_B02 & For a milestone event (trial result, approval, launch, patent decision), how favorable is the described outcome for future cash flows? & \{strongly unfavorable, unfavorable, mixed or neutral, favorable, strongly favorable\} & real-options theory / innovation-event studies \tabularnewline
M10\_B03 & What change in the firm's intangible or innovation capital (brand, technology, platform, network effects) does the article imply? & \{strongly weakened, weakened, unchanged, strengthened, strongly strengthened\} & Lev / Peters \& Taylor \tabularnewline
M10\_C01 & Are the cash-flow benefits of this innovation or option news long-dated and uncertain enough that the market may underreact now? & \{very unlikely to underreact, unlikely, uncertain, likely, very likely to underreact\} & Hong \& Stein / Hirshleifer \& Teoh \tabularnewline
M10\_IS & Is the innovation or growth-option information in this article new to the market, a confirmation of prior expectations, a revision of prior estimates, a rumor, or mostly noise/background? & \{new, confirmation, revision, rumor, noise\} & Ball \& Brown / news-novelty literature \tabularnewline
M11\_A01 & Does the article describe M\&A, a divestiture, insider trading, executive or board changes, or activist involvement? & 0/1 & Jensen / Roll / agency theory \tabularnewline
M11\_B01 & For a described acquisition or merger, does the deal appear value-creating or value-destroying for the focal firm given synergies, price, financing, and fit? & \{strongly value-destroying, value-destroying, neutral, value-creating, strongly value-creating\} & Jensen / Roll hubris hypothesis \tabularnewline
M11\_B02 & What does described insider trading or insider ownership change imply about insiders' private view of value? & \{strongly negative, negative, neutral, positive, strongly positive\} & Seyhun \tabularnewline
M11\_B03 & What change in governance quality or management strength does the article imply (leadership change, activist, board, scandal)? & \{strongly worsened, worsened, unchanged, improved, strongly improved\} & agency theory / governance event studies \tabularnewline
M11\_IS & Is the corporate-control or governance information in this article new to the market, a confirmation of prior expectations, a revision of prior estimates, a rumor, or mostly noise/background? & \{new, confirmation, revision, rumor, noise\} & Ball \& Brown / news-novelty literature \tabularnewline
M12\_A01 & Does the article describe litigation, investigations, fines, antitrust action, regulation, tariffs, sanctions, or licensing decisions? & 0/1 & political-risk asset pricing / litigation risk \tabularnewline
M12\_B01 & What is the net effect on expected future cash flows of the described legal or regulatory development? & \{strongly negative, negative, neutral, positive, strongly positive\} & regulatory economics / litigation risk \tabularnewline
M12\_B02 & What change in regulatory, legal, or political tail risk and uncertainty does the article imply? & \{much lower, lower, unchanged, higher, much higher\} & political-risk asset pricing \tabularnewline
M12\_IS & Is the legal or regulatory information in this article new to the market, a confirmation of prior expectations, a revision of prior estimates, a rumor, or mostly noise/background? & \{new, confirmation, revision, rumor, noise\} & Ball \& Brown / news-novelty literature \tabularnewline
M13\_A01 & Does the article discuss industry conditions, competitors, supply-chain or customers, macro conditions, or geopolitical factors affecting the firm? & 0/1 & Porter / Cohen \& Frazzini / macro-finance \tabularnewline
M13\_B01 & What change in industry or competitive conditions for the firm does the article imply (pricing, capacity, entry, consolidation)? & \{strongly adverse, adverse, neutral, favorable, strongly favorable\} & Porter five forces / industrial organization \tabularnewline
M13\_B02 & Via supply-chain, customer, or peer links, what does the article imply for the focal firm's demand or costs? & \{strongly negative, negative, neutral, positive, strongly positive\} & Cohen \& Frazzini \tabularnewline
M13\_B03 & What is the net effect on the firm of the described macro or geopolitical development (rates, inflation, FX, commodities, trade, conflict)? & \{strongly negative, negative, neutral, positive, strongly positive\} & macro-finance / international asset pricing \tabularnewline
M13\_C01 & Is the firm's exposure to this industry, macro, or spillover signal likely to be incorporated with delay because the link is indirect? & \{very unlikely, unlikely, uncertain, likely, very likely\} & Cohen \& Frazzini / Hong \& Stein \tabularnewline
M13\_IS & Is the industry or macro information in this article new to the market, a confirmation of prior expectations, a revision of prior estimates, a rumor, or mostly noise/background? & \{new, confirmation, revision, rumor, noise\} & Ball \& Brown / news-novelty literature \tabularnewline
M14\_A01 & Does the article contain genuinely new, value-relevant information rather than recap or background? & 0/1 & news-novelty literature / Tetlock et al. \tabularnewline
M14\_C01 & How much investor attention is this article likely to attract? & \{very low, low, moderate, high, very high\} & Barber \& Odean / Da, Engelberg \& Gao \tabularnewline
M14\_C02 & How complex or hard to interpret is the article's information for a typical investor? & \{very easy to interpret, easy, moderate, hard, very hard to interpret\} & Hirshleifer \& Teoh / Hong \& Stein \tabularnewline
M14\_C03 & How likely is the news to be underincorporated in the short run due to low salience, specialization, or indirectness? & \{very unlikely, unlikely, uncertain, likely, very likely\} & Hong \& Stein \tabularnewline
M14\_C04 & Over what horizon is the article's signal most likely to affect the stock's return? & \{intraday, 1-5 days, 1 month, 1 quarter, multi-year\} & Bernard \& Thomas / Hong \& Stein \tabularnewline
M14\_C05 & How easily can the market translate the article's information into a quantified valuation or earnings revision? & \{very hard, hard, moderate, easy, very easy\} & Petersen hard/soft information / Hirshleifer \& Teoh \tabularnewline
M15\_A01 & Does the article convey an evaluative tone or narrative (optimistic or pessimistic) about the firm? & 0/1 & Tetlock / Loughran \& McDonald \tabularnewline
M15\_B01 & What is the overall sentiment or tone of the article toward the firm's prospects? & \{very negative, negative, neutral, positive, very positive\} & Tetlock / Loughran \& McDonald \tabularnewline
M15\_B02 & How much uncertainty or hedged, weak-modal language does the article use about the firm's outlook? & \{very low uncertainty, low uncertainty, moderate, high uncertainty, very high uncertainty\} & Loughran \& McDonald \tabularnewline
M15\_C01 & Does the article reflect an extreme or sensational narrative likely to cause short-horizon overreaction and reversal, or gradual news likely to continue? & \{strong overreaction likely, mild overreaction likely, neither, mild continuation likely, strong continuation likely\} & De Bondt \& Thaler / Daniel, Hirshleifer \& Subrahmanyam \tabularnewline
M15\_C02 & Does the article reinforce an existing streak or narrative that investors may extrapolate? & \{strongly contradicts pattern, contradicts pattern, neutral, reinforces pattern, strongly reinforces pattern\} & Barberis, Shleifer \& Vishny \tabularnewline
M16\_A01 & Does the article attribute its key claims to identifiable sources, official disclosure, or hard data? & 0/1 & Petersen hard/soft information \tabularnewline
M16\_B01 & Is the article's core information primarily hard, quantitative, and verifiable or soft, qualitative, and unverifiable? & \{entirely soft or rumor, mostly soft, mixed, mostly hard, entirely hard or verified\} & Petersen \tabularnewline
M16\_B02 & How credible and specific is the article's main signal (source credibility and quantitative precision)? & \{very low credibility, low credibility, moderate, high credibility, very high credibility\} & Bayesian updating / signal-precision theory \tabularnewline
M16\_C01 & Does the article reveal disagreement, conflicting views, or controversy about the firm's outlook? & \{strong consensus, mild consensus, neutral, mild disagreement, strong disagreement\} & Miller / Diether, Malloy \& Scherbina \tabularnewline
M16\_C02 & Is the article likely a rumor or unverified report at risk of later revision or retraction? & \{clearly verified, likely verified, uncertain, likely rumor, clearly rumor\} & Bayesian learning / hard-soft information \tabularnewline
M17\_A01 & Does the article mention trading dynamics such as unusual volume, fund flows, index changes, short interest, or ownership and clientele? & 0/1 & Amihud / Kyle \tabularnewline
M17\_B01 & Does the article describe near-term price-pressure forces (forced selling, fund flows, index inclusion or exclusion, block trades)? & \{strong downward pressure, downward pressure, none, upward pressure, strong upward pressure\} & Kyle / temporary price-pressure literature \tabularnewline
M17\_C01 & Are limits to arbitrage (illiquidity, small or neglected firm, short-sale constraints) likely to slow correct pricing of the article's signal? & \{very unlikely, unlikely, uncertain, likely, very likely\} & Shleifer \& Vishny / Amihud \tabularnewline
M17\_C02 & If the article's signal is negative, are short-sale constraints likely to delay its incorporation into price? & \{very unlikely, unlikely, uncertain, likely, very likely\} & Miller / short-interest literature \tabularnewline

\end{longtable}
\endgroup

\FloatBarrier

\subsection{Extraction Prompt\label{app:prompt_details}}

We give LLaMA 3.1 8B Instruct one fixed news question at a time. We apply the softmax to the logits for its permitted answer labels and drop one reference answer per question, as in Section~\ref{sec:rie_framework}.

For news articles, the prompt presents the question and its labeled options, then a \emph{Past Articles (context)} block for the 29 questions that permit prior context, and finally the current article. The block contains anonymized summaries of same-firm articles published during the question's lookback window. We omit it when no such articles exist (Section~\ref{sec:rie_framework}). The article text is anonymized with the procedure of Appendix~\ref{app:anonymization} before it enters the prompt. The example below uses question M06\_B01 from the news library, which permits a one-year prior-context window.

\begin{singlespace}
\begin{verbatim}
You are a financial assistant. Read the news article and answer the question
by choosing the single best option. Use the past context if provided.

Question: What change in the firm's leverage or balance-sheet risk does
the article imply?
Options:
A. sharp decrease
B. decrease
C. unchanged
D. increase
E. sharp increase

Past Articles (context):
[Day -12] ...
---
[Day -27] ...

News Article:
{news article text}

Answer:
\end{verbatim}
\end{singlespace}

\FloatBarrier
\section{Robustness to the News Question Library\label{app:library_robustness}}

We examine how much the news return forecasts depend on the particular questions generated from the researcher-authored prompt. We draw nested subsets of questions, remove one module at a time, and remove one layer at a time. For these tests we reuse the original answer probabilities and re-estimate the ridge regression on the retained coordinates, holding the article sample and portfolio construction fixed. We then repeat the analysis with an independently generated library.

We begin with randomly selecting questions within each economic module to form three nested libraries. Using a fixed random seed of 0, we target retention rates of 50, 75, and 90 percent per module. After rounding within modules, the three libraries contain 41, 66, and 75 questions, respectively. Even the smallest library, with 41 of the original 90 questions, delivers an equal-weighted Sharpe ratio of 5.81, compared with 5.98 for the full library. The corresponding value-weighted Sharpe ratios are 1.56 and 1.72.

We further test the robustness of the results by dropping one module at a time.  Across the 17 deletions, equal-weighted Sharpe ratios
range from 5.74 to 6.01, with a median of 5.95, and value-weighted Sharpe ratios range
from 1.56 to 1.82, with a median of 1.72. Deleting Financing, Issuance and Payout
Signaling or Profitability, Margins and Pricing Power produces a statistically
significant decline in equal-weighted daily returns; the other module deletions do
not. Thus,
no single module accounts for most of the predictive performance.

The three-layer hierarchy permits a broader block-level comparison. Removing the scope questions in layer A or the interpretation questions in layer C leaves both Sharpe ratios close to their full-library values. Removing the economic-measurement questions in layer B leads to a larger decline, from 5.98 to 5.00 under equal weighting and from 1.72 to 1.21 under value weighting, but both portfolios remain profitable.

\begin{figure}[!htbp]
\begin{center}
\caption{Ablations of the RIE Question Library\label{fig:module_ablation}}
\includegraphics[width=0.92\textwidth]{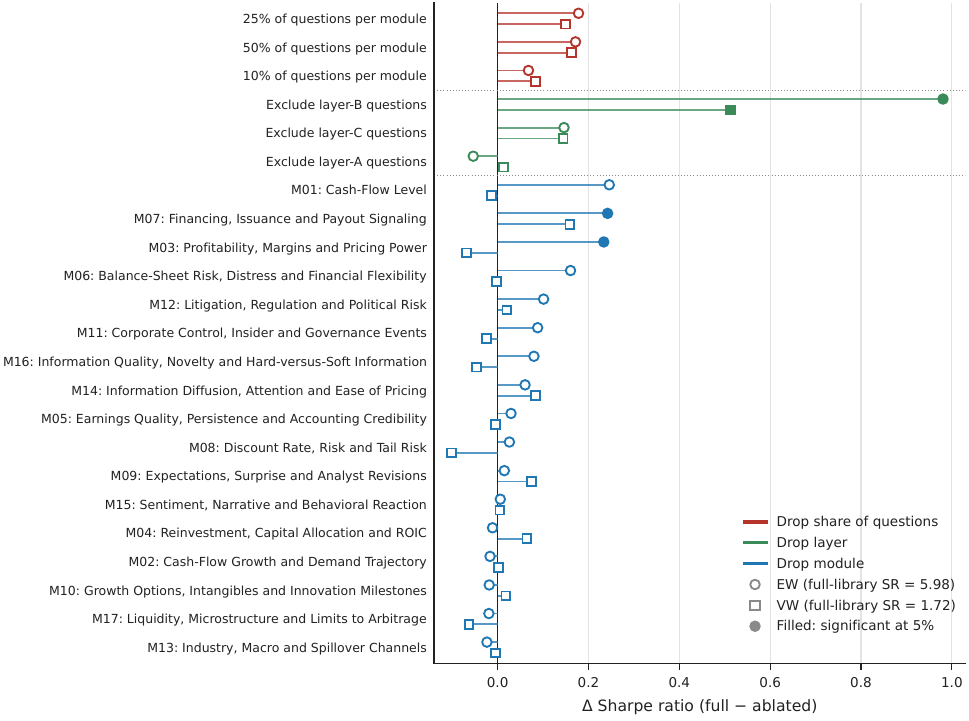}
\end{center}
\footnotesize{Note: This figure reports differences in annualized Sharpe ratios (full library minus reduced library). Filled markers indicate that mean daily long--short returns differ at the 5\% significance level.}
\end{figure}

Table~\ref{tab:library_robustness} reports the Sharpe ratios for the full and reduced libraries. Figure~\ref{fig:module_ablation} plots the difference in Sharpe ratios between the full library and each reduced library. A filled marker indicates that the two portfolios also differ significantly in mean daily long-short returns at the 5 percent level. Removing the economic-measurement layer (B) significantly reduces mean daily long-short returns under both equal and value weighting. The only other significant declines occur under equal weighting when either the Financing, Issuance and Payout Signaling module (M07) or the Profitability, Margins and Pricing Power module (M03) is removed.

The second test rebuilds RIE from a different question library. This alternative library was generated by prompting Claude directly without the finance and economics canon that the final prompt supplies, so its questions carry no source attribution. It contains 137 questions in 21 modules, with 38 layer-A, 76 layer-B, and 23 layer-C questions, and its 91 categorical questions have between three and sixteen permitted answers. Table~\ref{tab:alt_question_library} lists every question. Holding the article sample, the language model, the ridge estimator, and the portfolio construction fixed, Table~\ref{tab:alt_library_portfolio} reports portfolio performance for the alternative and original libraries. The equal-weighted long-short portfolio earns a Sharpe ratio of 5.70, compared with 5.98 for the library in the main paper, and the value-weighted Sharpe ratio is 1.62 compared with 1.72. The return forecasts thus remain predictive with different questions, modules, and permitted answers.

\begin{table}[!htbp]
\begin{center}
\caption{Robustness of RIE to the Question Library\label{tab:library_robustness}}
\fontsize{9}{11}\selectfont
\setlength{\tabcolsep}{6pt}
\begin{tabular*}{\textwidth}{@{\extracolsep{\fill}}lccc}
\toprule
 & \# Questions & Sharpe (EW) & Sharpe (VW) \\
\midrule
Full library & 90 & 5.98 & 1.72 \\
\midrule
\multicolumn{4}{l}{\textbf{Panel A: Nested random sub-libraries} (single draw per rate)} \\
\quad 50\% of questions per module & 41 & 5.81 & 1.56 \\
\quad 75\% of questions per module & 66 & 5.80 & 1.57 \\
\quad 90\% of questions per module & 75 & 5.91 & 1.64 \\
\midrule
\multicolumn{4}{l}{\textbf{Panel B: Leave-one-module-out} (min / median / max over 17 modules)} \\
\quad Across 17 modules & 84--86 & 5.74 / 5.95 / 6.01 & 1.56 / 1.72 / 1.82 \\
\midrule
\multicolumn{4}{l}{\textbf{Panel C: Leave-one-layer-out}} \\
\quad Drop layer A (scope) & 73 & 6.04 & 1.71 \\
\quad Drop layer B (signals) & 44 & 5.00 & 1.21 \\
\quad Drop layer C (interpretation) & 63 & 5.84 & 1.58 \\
\bottomrule
\end{tabular*}

\end{center}
{\footnotesize Note: This table reports annualized Sharpe ratios of long-short
quintile portfolios, equal-weighted (EW) and value-weighted (VW), when RIE is
rebuilt from a perturbed question set with the article sample, ridge estimator, and
portfolio construction held fixed. Panel~A reports one nested random draw at each
target retention rate, with question counts reflecting integer
rounding within modules. Panel~B reports the minimum, median, and maximum across the
17 leave-one-module-out variants. Panel~C drops each layer in turn.}
\end{table}

\begin{table}
  \fontsize{9}{11}\selectfont
  \begin{center}
    \caption{Portfolio Performance of RIE with the Alternative Question Library\label{tab:alt_library_portfolio}}

  \begin{tabular*}{\textwidth}{@{\extracolsep{\fill}}lcccccccccccccccc}
\hline
&&\multicolumn{7}{c}{RIE}&&\multicolumn{7}{c}{Alternative RIE}\\
\cmidrule(lr){3-9} \cmidrule(lr){11-17}
{} &  & \multicolumn{3}{c}{EW} &  & \multicolumn{3}{c}{VW} &  & \multicolumn{3}{c}{EW} &  & \multicolumn{3}{c}{VW} \\
\cmidrule(lr){3-5}  \cmidrule(lr){7-9} \cmidrule(lr){11-13}  \cmidrule(lr){15-17}
{} &  &                    Long & Short &  L-S &  &                    Long & Short &  L-S &  &            Long & Short &  L-S &  &            Long & Short &  L-S \\
\midrule
Ret &      &                    0.57 & -0.21 & 0.78 &      &                    0.29 &  0.06 & 0.23 &      &            0.56 & -0.22 & 0.78 &      &            0.30 &  0.07 & 0.23 \\
Std &      &                    0.22 &  0.24 & 0.13 &      &                    0.20 &  0.22 & 0.14 &      &            0.22 &  0.24 & 0.14 &      &            0.20 &  0.22 & 0.14 \\
SR  &      &                    2.56 & -0.87 & 5.98 &      &                    1.45 &  0.28 & 1.72 &      &            2.50 & -0.90 & 5.70 &      &            1.46 &  0.33 & 1.62 \\[1ex]
\hline
\end{tabular*}
  \end{center}
  \footnotesize{Note: The table reports equal- and value-weighted quintile portfolio performance, including long-short portfolios and their long and short legs, for RIE built from the final 90-question library and from the alternative 137-question library of Table~\ref{tab:alt_question_library}. Ret and Std are annualized mean returns and standard deviations in decimal units; SR is the annualized Sharpe ratio. Short-leg returns are reported before multiplying by minus one, so negative values correspond to profitable short positions.}
\end{table}

\FloatBarrier
\begingroup
\lccode47=0\relax
\scriptsize
\renewcommand{\arraystretch}{1.00}
\setlength{\tabcolsep}{2pt}

\begin{longtable}{p{1.65cm} p{0.40\linewidth} p{0.25\linewidth} p{0.21\linewidth}}
\caption{Alternative 137-Question Library for Regularized Interpretable Embeddings}
\label{tab:alt_question_library}\\
\toprule
Question ID & Question Text & Allowed Values & Module \\
\midrule
\endfirsthead

\multicolumn{4}{l}{\footnotesize \textbf{Table~\thetable}\ (continued)}\\
\toprule
Question ID & Question Text & Allowed Values & Module \\
\midrule
\endhead

\midrule
\multicolumn{4}{r}{\footnotesize\emph{Table continued on next page}}\\
\endfoot

\bottomrule
\endlastfoot
M00\_C01 & Is the return signal likely to be incorporated faster for large-cap than small-cap stocks? & 0/1 & Cross-Cutting Market Mapping \tabularnewline
M00\_C02 & Is this article likely to trigger follow-on analyst forecast revisions? & 0/1 & Cross-Cutting Market Mapping \tabularnewline
M00\_C03 & Is this article likely to generate follow-on media coverage in the next few days? & 0/1 & Cross-Cutting Market Mapping \tabularnewline
M00\_C04 & Is the implied return effect likely to reverse after initial price adjustment or continue (underreaction/drift)? & \{likely reversal, neutral, likely drift, unclear\} & Cross-Cutting Market Mapping \tabularnewline
M00\_IS & Overall, does this article represent new information to the market, a confirmation of prior expectations, a revision of prior estimates, a rumor, or mostly noise/background? & \{new, confirmation, revision, rumor, noise\} & Cross-Cutting Market Mapping \tabularnewline
M01\_A01 & Is the focal firm the primary subject of this article? & 0/1 & Scope \& Object \tabularnewline
M01\_A02 & Is the news market-wide rather than firm-specific or industry-specific? & 0/1 & Scope \& Object \tabularnewline
M01\_A03 & Are competitor firms mentioned by name? & 0/1 & Scope \& Object \tabularnewline
M01\_A04 & Is an industry-wide trend described? & 0/1 & Scope \& Object \tabularnewline
M01\_B01 & What is the primary level of impact described in this article? & \{firm, competitor, industry, macro, market-wide, policy/regulatory, others\} & Scope \& Object \tabularnewline
M01\_B02 & Is this article primarily about the firm's fundamentals or about investor/market reaction to the firm? & \{fundamentals, investor reaction, both, unclear\} & Scope \& Object \tabularnewline
M02\_A01 & What is the primary event type reported in this article? & \{earnings, guidance, analyst action, M\&A, financing, regulation, litigation, product/innovation, operations, management change, macro exposure, customer/supplier, payout, ESG/reputation, multiple simultaneous, other\} & Event Classification \tabularnewline
M02\_A02 & What is the secondary event type (same set as primary; null if none)? & \{earnings, guidance, analyst action, M\&A, financing, regulation, litigation, product/innovation, operations, management change, macro exposure, customer/supplier, payout, ESG/reputation, multiple simultaneous, other\} & Event Classification \tabularnewline
M02\_A03 & Is the primary event scheduled/anticipated or unscheduled/unexpected? & \{scheduled, unscheduled, mixed\} & Event Classification \tabularnewline
M02\_C01 & Is the event described in this article economically material for the stock price? & \{clearly immaterial, likely immaterial, borderline, likely material, clearly material\} & Event Classification \tabularnewline
M02\_C02 & Does the article mix positive and negative events simultaneously? & 0/1 & Event Classification \tabularnewline
M03\_A01 & Is revenue or sales explicitly discussed in this article? & 0/1 & Revenue \& Sales \tabularnewline
M03\_A02 & Is a specific revenue figure or percentage change explicitly stated? & 0/1 & Revenue \& Sales \tabularnewline
M03\_B01 & How does the realized revenue compare to the same quarter last year (YoY)? & \{far below prior year, below prior year, in-line with prior year, above prior year, far above prior year\} & Revenue \& Sales \tabularnewline
M03\_B02 & How does the realized revenue compare to the prior quarter (QoQ)? & \{far below prior quarter, below prior quarter, in-line with prior quarter, above prior quarter, far above prior quarter\} & Revenue \& Sales \tabularnewline
M03\_B03 & How does the short-term revenue outlook compare to analyst expectations for next quarter? & \{far below expectations, below expectations, in-line with expectations, above expectations, far above expectations\} & Revenue \& Sales \tabularnewline
M03\_B04 & How does the short-term revenue outlook compare to prior guidance for next quarter? & \{far below guidance, below guidance, in-line with guidance, above guidance, far above guidance\} & Revenue \& Sales \tabularnewline
M03\_B05 & How does the long-term revenue growth trajectory compare to peers (multi-year outlook)? & \{significantly behind peers, behind peers, in-line with peers, ahead of peers, significantly ahead of peers\} & Revenue \& Sales \tabularnewline
M03\_IS & Is the revenue and sales information in this article new to the market, a confirmation of prior expectations, a revision of prior estimates, a rumor, or mostly noise/background? & \{new, confirmation, revision, rumor, noise\} & Revenue \& Sales \tabularnewline
M03\_C01 & Is the revenue news firm-specific or industry-wide? & \{firm-specific, industry-wide, both, unclear\} & Revenue \& Sales \tabularnewline
M04\_A01 & Are margins, profitability, or cost efficiency explicitly discussed? & 0/1 & Margins \& Profitability \tabularnewline
M04\_A02 & Is a specific margin figure or profitability metric explicitly stated? & 0/1 & Margins \& Profitability \tabularnewline
M04\_B01 & How does the realized gross or operating margin compare to the same quarter last year? & \{far below prior year, below prior year, in-line with prior year, above prior year, far above prior year\} & Margins \& Profitability \tabularnewline
M04\_B02 & How does the realized margin compare to analyst expectations? & \{far below expectations, below expectations, in-line with expectations, above expectations, far above expectations\} & Margins \& Profitability \tabularnewline
M04\_B03 & What is the short-term margin outlook for next quarter? & \{significant deterioration, moderate deterioration, stable, moderate improvement, significant improvement\} & Margins \& Profitability \tabularnewline
M04\_B04 & How does the long-term structural margin trajectory compare to peers (multi-year)? & \{significantly behind peers, behind peers, in-line with peers, ahead of peers, significantly ahead of peers\} & Margins \& Profitability \tabularnewline
M04\_B05 & What is the implied direction of cost pressure for the firm? & \{costs rising sharply, costs rising, neutral, costs falling, costs falling sharply\} & Margins \& Profitability \tabularnewline
M04\_IS & Is the margins, profitability, and cost information in this article new to the market, a confirmation of prior expectations, a revision of prior estimates, a rumor, or mostly noise/background? & \{new, confirmation, revision, rumor, noise\} & Margins \& Profitability \tabularnewline
M04\_C01 & Is this a margin-driven underreaction candidate (signal is complex, qualitative, or buried)? & 0/1 & Margins \& Profitability \tabularnewline
M05\_A01 & Is long-term growth, R\&D, innovation, or capital investment discussed? & 0/1 & Growth \& Investment \tabularnewline
M05\_A02 & Is a specific capex or investment figure explicitly stated? & 0/1 & Growth \& Investment \tabularnewline
M05\_B01 & What is the implied change in the firm's long-term organic growth opportunities? & \{significantly worsened, worsened, unchanged, improved, significantly improved\} & Growth \& Investment \tabularnewline
M05\_B02 & What is the implied change in the firm's strategic capex or R\&D commitment? & \{significantly reduced, reduced, unchanged, increased, significantly increased\} & Growth \& Investment \tabularnewline
M05\_B03 & What is the implied growth mode for the firm? & \{organic, acquisition-driven, both, contraction, unclear\} & Growth \& Investment \tabularnewline
M05\_B04 & What is the implied market share trajectory vs. peers (multi-year)? & \{losing significant share, losing share, stable, gaining share, gaining significant share\} & Growth \& Investment \tabularnewline
M05\_IS & Is the growth and investment information in this article new to the market, a confirmation of prior expectations, a revision of prior estimates, a rumor, or mostly noise/background? & \{new, confirmation, revision, rumor, noise\} & Growth \& Investment \tabularnewline
M05\_C01 & Is this growth or investment news likely already priced in? & \{yes, partially, no, unclear\} & Growth \& Investment \tabularnewline
M05\_C02 & Is the growth signal more relevant to long-horizon returns than short-horizon? & 0/1 & Growth \& Investment \tabularnewline
M06\_A01 & Is financing, capital structure, issuance, or payout discussed? & 0/1 & Financing \& Capital Structure \tabularnewline
M06\_A02 & What is the primary financing event described? & \{equity issuance, debt issuance, refinancing, buyback, dividend, none\} & Financing \& Capital Structure \tabularnewline
M06\_B01 & What is the implied change in the firm's financing conditions or access to capital? & \{significantly deteriorated, deteriorated, unchanged, improved, significantly improved\} & Financing \& Capital Structure \tabularnewline
M06\_B02 & What is the implied change in the firm's balance-sheet strength or liquidity? & \{significantly weakened, weakened, unchanged, strengthened, significantly strengthened\} & Financing \& Capital Structure \tabularnewline
M06\_B03 & Is there dilution risk for current equity shareholders implied by this article? & \{yes, no, unclear\} & Financing \& Capital Structure \tabularnewline
M06\_B04 & What is the implied payout signal (dividend or buyback) from this article? & \{significant cut, cut, no change, increase, significant increase\} & Financing \& Capital Structure \tabularnewline
M06\_IS & Is the financing, capital structure, and payout information in this article new to the market, a confirmation of prior expectations, a revision of prior estimates, a rumor, or mostly noise/background? & \{new, confirmation, revision, rumor, noise\} & Financing \& Capital Structure \tabularnewline
M06\_C01 & Is the financing news likely to affect short-horizon trading (e.g., dilution concern, forced selling)? & 0/1 & Financing \& Capital Structure \tabularnewline
M06\_C02 & Is the financing news more relevant to credit/bond investors than equity investors? & 0/1 & Financing \& Capital Structure \tabularnewline
M07\_A01 & Is firm-specific risk, litigation, regulatory action, or uncertainty explicitly discussed? & 0/1 & Risk \& Uncertainty \tabularnewline
M07\_B01 & What is the implied change in firm-specific operational risk? & \{risk significantly increased, risk increased, unchanged, risk decreased, risk significantly decreased\} & Risk \& Uncertainty \tabularnewline
M07\_B02 & What is the implied change in litigation or legal risk? & \{risk significantly increased, risk increased, unchanged, risk decreased, risk significantly decreased\} & Risk \& Uncertainty \tabularnewline
M07\_B03 & What is the implied change in regulatory or political risk? & \{risk significantly increased, risk increased, unchanged, risk decreased, risk significantly decreased\} & Risk \& Uncertainty \tabularnewline
M07\_B04 & Does this article mainly change the uncertainty around the firm's outlook rather than the expected level? & 0/1 & Risk \& Uncertainty \tabularnewline
M07\_B05 & How ambiguous or conflicted is the overall signal in this article? & \{low, medium, high\} & Risk \& Uncertainty \tabularnewline
M07\_IS & Is the risk and uncertainty information in this article new to the market, a confirmation of prior expectations, a revision of prior estimates, a rumor, or mostly noise/background? & \{new, confirmation, revision, rumor, noise\} & Risk \& Uncertainty \tabularnewline
M07\_C01 & Is the risk news more relevant to long-horizon investors than short-horizon traders? & 0/1 & Risk \& Uncertainty \tabularnewline
M07\_C02 & How easy is the risk signal for investors to quantify and price? & \{very difficult to quantify, difficult to quantify, moderately quantifiable, easy to quantify, very easy to quantify\} & Risk \& Uncertainty \tabularnewline
M08\_B01 & What is the implied change in the required return or discount rate for this firm? & \{required return significantly increased, required return increased, unchanged, required return decreased, required return significantly decreased\} & Discount Rate \tabularnewline
M08\_B02 & Is the dominant effect on firm value implied by this article a cash-flow revision or a discount-rate revision? & \{cash flow, discount rate, both, unclear\} & Discount Rate \tabularnewline
M08\_IS & Is the discount rate information in this article new to the market, a confirmation of prior expectations, a revision of prior estimates, a rumor, or mostly noise/background? & \{new, confirmation, revision, rumor, noise\} & Discount Rate \tabularnewline
M08\_C01 & Is this rate-exposure news firm-specific or shared by the whole industry? & \{firm-specific, industry-wide, market-wide\} & Discount Rate \tabularnewline
M09\_A01 & Does this article explicitly state a comparison to analyst consensus or prior guidance? & 0/1 & Expectations \& Surprise \tabularnewline
M09\_B01 & What is the direction and magnitude of the main surprise vs. market expectations? & \{large negative surprise, negative surprise, in-line with expectations, positive surprise, large positive surprise\} & Expectations \& Surprise \tabularnewline
M09\_B02 & What dimension is the surprise primarily about? & \{earnings, revenue, guidance, margins, macro, transaction, product, risk, other\} & Expectations \& Surprise \tabularnewline
M09\_B03 & Is the surprise likely already partially anticipated before this article's publication? & \{yes, partly, no, unclear\} & Expectations \& Surprise \tabularnewline
M09\_B04 & What is the implied short-term expectation revision for the next quarter? & \{significantly revised down, revised down, unchanged, revised up, significantly revised up\} & Expectations \& Surprise \tabularnewline
M09\_B05 & What is the implied long-term expectation revision (multi-year trajectory)? & \{significantly worsened, worsened, unchanged, improved, significantly improved\} & Expectations \& Surprise \tabularnewline
M09\_C01 & Is the surprise large enough to matter for short-term price adjustment? & \{clearly too small, likely too small, borderline, likely large enough, clearly large enough\} & Expectations \& Surprise \tabularnewline
M09\_C02 & How easy is the surprise for investors to interpret and act on quickly? & \{very difficult, difficult, moderate, easy, very easy\} & Expectations \& Surprise \tabularnewline
M10\_A01 & Is insider buying or selling mentioned? & 0/1 & Management Tone \& Credibility \tabularnewline
M10\_B01 & What is the overall management tone in this article? & \{confident, cautious, defensive, mixed, not present\} & Management Tone \& Credibility \tabularnewline
M10\_B02 & Is the management language in this article primarily forward-looking or backward-looking? & \{forward, balanced, backward, not present\} & Management Tone \& Credibility \tabularnewline
M10\_B03 & What is the implied change in management credibility? & \{significantly damaged, damaged, unchanged, enhanced, significantly enhanced\} & Management Tone \& Credibility \tabularnewline
M10\_B04 & What is the direction of the management guidance revision? & \{significantly revised down, revised down, unchanged, revised up, significantly revised up\} & Management Tone \& Credibility \tabularnewline
M10\_IS & Is the management tone, credibility, and guidance information in this article new to the market, a confirmation of prior expectations, a revision of prior estimates, a rumor, or mostly noise/background? & \{new, confirmation, revision, rumor, noise\} & Management Tone \& Credibility \tabularnewline
M10\_C01 & Is management commentary the primary driver of the return signal in this article (vs. hard facts)? & 0/1 & Management Tone \& Credibility \tabularnewline
M11\_A01 & Is an industry read-through or sector-wide implication stated? & 0/1 & Industry \& Competitive Position \tabularnewline
M11\_A02 & Is the focal firm described as a winner or loser in an industry development? & 0/1 & Industry \& Competitive Position \tabularnewline
M11\_B01 & What is the implied change in the firm's competitive position vs. peers (short-term)? & \{significantly weakened, weakened, unchanged, strengthened, significantly strengthened\} & Industry \& Competitive Position \tabularnewline
M11\_B02 & What is the implied change in the firm's structural competitive advantage (long-term)? & \{significantly weakened, weakened, unchanged, strengthened, significantly strengthened\} & Industry \& Competitive Position \tabularnewline
M11\_B03 & Is the focal firm outperforming or underperforming recent industry trends? & \{significantly underperforming, underperforming, in-line, outperforming, significantly outperforming\} & Industry \& Competitive Position \tabularnewline
M11\_B04 & Does this article reveal an industry-wide trend or a firm-specific story? & \{firm-specific, industry trend, both, unclear\} & Industry \& Competitive Position \tabularnewline
M11\_B05 & Is the competitive development in this article driven by firm actions or exogenous industry forces? & \{firm actions, exogenous, both, unclear\} & Industry \& Competitive Position \tabularnewline
M11\_IS & Is the industry and competitive position information in this article new to the market, a confirmation of prior expectations, a revision of prior estimates, a rumor, or mostly noise/background? & \{new, confirmation, revision, rumor, noise\} & Industry \& Competitive Position \tabularnewline
M11\_C01 & Does this article have industry read-through implications beyond the focal firm? & 0/1 & Industry \& Competitive Position \tabularnewline
M11\_C02 & Is the competitive news likely to trigger peer or competitor responses? & 0/1 & Industry \& Competitive Position \tabularnewline
M12\_A01 & Is this article primarily reporting hard verifiable information or soft interpretation/opinion? & \{hard, mixed, soft\} & Information Quality \tabularnewline
M12\_A02 & What is the primary source credibility of this article? & \{official filing/statement, major media, analyst note, rumor/unverified, unclear\} & Information Quality \tabularnewline
M12\_A03 & Is the information in this article new to the public, or a repetition or update of prior known information? & \{new, update, repetition, unclear\} & Information Quality \tabularnewline
M12\_B01 & How credible does the primary claim in this article appear? & \{very low credibility, low credibility, moderate credibility, high credibility, very high credibility\} & Information Quality \tabularnewline
M12\_B02 & Is this article likely the original source of the information, or a secondary report? & \{original, secondary, unclear\} & Information Quality \tabularnewline
M13\_B01 & How likely is this article to attract broad immediate investor attention? & \{very low attention, low attention, moderate attention, high attention, very high attention\} & Attention \& Processing Difficulty \tabularnewline
M13\_B02 & How easy is the information in this article for a typical investor to interpret and act on? & \{very difficult, difficult, moderate, easy, very easy\} & Attention \& Processing Difficulty \tabularnewline
M13\_B03 & Is this article likely to matter more for sophisticated investors than retail investors? & 0/1 & Attention \& Processing Difficulty \tabularnewline
M13\_C01 & Is the return effect of this article likely short-lived (fast processing) or persistent (slow processing)? & \{short-lived, medium, persistent, unclear\} & Attention \& Processing Difficulty \tabularnewline
M14\_B01 & Could this article trigger a regulatory or legal response? & 0/1 & Cascade \& Second-Order Effects \tabularnewline
M15\_A01 & Is the macro environment, interest rates, FX, or broader economic conditions discussed? & 0/1 & Macro Factor Exposure \tabularnewline
M15\_B01 & Does this news change the firm's sensitivity to interest rate moves? & \{increases, decreases, unchanged, unclear\} & Macro Factor Exposure \tabularnewline
M15\_B02 & Does this news change the firm's FX revenue or cost exposure? & \{increases, decreases, unchanged, unclear\} & Macro Factor Exposure \tabularnewline
M15\_B03 & Does this news change the firm's business-cycle sensitivity (cyclicality)? & \{more cyclical, less cyclical, unchanged, unclear\} & Macro Factor Exposure \tabularnewline
M15\_IS & Is the macro information in this article new to the market, a confirmation of prior expectations, a revision of prior estimates, a rumor, or mostly noise/background? & \{new, confirmation, revision, rumor, noise\} & Macro Factor Exposure \tabularnewline
M15\_C01 & Is this factor exposure change news likely already priced in? & \{yes, partially, no, unclear\} & Macro Factor Exposure \tabularnewline
M16\_B01 & Over what horizon is the main economic effect of this article likely to materialize? & \{intraday, 1-5 days, 1 month, 1 quarter, 1 year, multi-year\} & Timing \& Persistence \tabularnewline
M16\_B02 & Does this article contain a catalyst with a specific short-term date (e.g., vote, ruling, product launch)? & 0/1 & Timing \& Persistence \tabularnewline
M16\_B03 & Is this news primarily about current-period realization or future prospects? & \{current realization, mixed, future prospects\} & Timing \& Persistence \tabularnewline
M17\_A01 & Is there a directly stated numeric guidance revision in this article? & 0/1 & Extracted Quantities \tabularnewline
M17\_A02 & What type is the central numeric figure in this article? & \{level, change, surprise vs. expectations, probability/guidance range, none\} & Extracted Quantities \tabularnewline
M18\_A01 & Is technology, AI, software, data, or platform capability central to the article? & 0/1 & Technology \& Innovation \tabularnewline
M18\_A02 & Is a cyber incident, outage, breach, or major technology failure mentioned? & 0/1 & Technology \& Innovation \tabularnewline
M18\_A03 & Is a technology partnership, licensing, IP, or commercialization deal discussed? & 0/1 & Technology \& Innovation \tabularnewline
M18\_B01 & What is the implied change in the firm's technology-driven competitive position versus peers (multi-year)? & \{significantly weakened, weakened, unchanged, strengthened, significantly strengthened\} & Technology \& Innovation \tabularnewline
M18\_B02 & What is the implied effect of the technology initiative on revenue over the next year? & \{significant negative impact, negative impact, neutral, positive impact, significant positive impact\} & Technology \& Innovation \tabularnewline
M18\_B03 & What is the implied effect of software, AI, or automation on productivity or cost efficiency over the next year? & \{significant deterioration, deterioration, neutral, improvement, significant improvement\} & Technology \& Innovation \tabularnewline
M18\_B04 & What is the implied change in technology execution, cyber, or obsolescence risk over the next year? & \{risk much higher, risk higher, unchanged, risk lower, risk much lower\} & Technology \& Innovation \tabularnewline
M18\_IS & Relative to prior technology-related information, is the main technology implication new, a confirmation, a revision, rumor/speculation, or mostly background/noise? & \{new information, confirmation/follow-through, revision/update, rumor/speculation, mostly background/noise, mixed, unclear\} & Technology \& Innovation \tabularnewline
M19\_A01 & Is a geopolitical event, conflict, or war explicitly discussed? & 0/1 & Global Crisis \& Macro Shocks \tabularnewline
M19\_A02 & Is an energy, commodity, or supply-disruption shock mentioned? & 0/1 & Global Crisis \& Macro Shocks \tabularnewline
M19\_A03 & Is a financial crisis, banking stress, or systemic risk event described? & 0/1 & Global Crisis \& Macro Shocks \tabularnewline
M19\_A04 & Is a trade war, tariff, sanction, export control, or cross-border restriction discussed? & 0/1 & Global Crisis \& Macro Shocks \tabularnewline
M19\_B01 & What is the implied change in the firm's direct exposure or resilience to the shock? & \{much more exposed, more exposed, unchanged, more resilient, much more resilient\} & Global Crisis \& Macro Shocks \tabularnewline
M19\_B02 & What is the implied change in input, energy, freight, or logistics cost pressure due to the shock (next quarter)? & \{significantly increased, increased, unchanged, decreased, significantly decreased\} & Global Crisis \& Macro Shocks \tabularnewline
M19\_B03 & What is the implied change in funding conditions, required return, or access to capital due to the shock (next year)? & \{significantly deteriorated, deteriorated, unchanged, improved, significantly improved\} & Global Crisis \& Macro Shocks \tabularnewline
M19\_B04 & What is the main transmission channel through which the shock affects the firm? & \{demand, supply chain/logistics, input or energy costs, funding/discount rate, sanctions/regulation, multiple, unclear\} & Global Crisis \& Macro Shocks \tabularnewline
M19\_IS & Relative to prior crisis-related information, is the main shock implication new, a confirmation, a revision, rumor/speculation, or mostly background/noise? & \{new information, confirmation/follow-through, revision/update, rumor/speculation, mostly background/noise, mixed, unclear\} & Global Crisis \& Macro Shocks \tabularnewline
M20\_A01 & Is a CEO, CFO, founder, chair, or other key executive appointment or departure announced? & 0/1 & Human Capital \& Labor \tabularnewline
M20\_A02 & Is a layoff, restructuring, workforce reduction, or reorganization announced? & 0/1 & Human Capital \& Labor \tabularnewline
M20\_A03 & Is significant hiring, talent acquisition, skill shortage, or workforce expansion discussed? & 0/1 & Human Capital \& Labor \tabularnewline
M20\_A04 & Is a strike, labor dispute, union action, or labor-relations issue mentioned? & 0/1 & Human Capital \& Labor \tabularnewline
M20\_A05 & Are compensation, incentives, retention packages, or benefit changes discussed? & 0/1 & Human Capital \& Labor \tabularnewline
M20\_B01 & What is the implied change in management quality, succession quality, or leadership capability (next year)? & \{significantly worsened, worsened, unchanged, improved, significantly improved\} & Human Capital \& Labor \tabularnewline
M20\_B02 & What is the implied change in labor cost pressure, staffing flexibility, or workforce productivity (next year)? & \{significantly worsened, worsened, unchanged, improved, significantly improved\} & Human Capital \& Labor \tabularnewline
M20\_B03 & What is the implied change in key-man risk --- the firm's dependence on one or a few specific individuals? & \{much lower risk, lower risk, unchanged, higher risk, much higher risk\} & Human Capital \& Labor \tabularnewline
M20\_IS & Relative to prior human-capital information, is the main human-capital implication new, a confirmation, a revision, rumor/speculation, or mostly background/noise? & \{new information, confirmation/follow-through, revision/update, rumor/speculation, mostly background/noise, mixed, unclear\} & Human Capital \& Labor \tabularnewline

\end{longtable}
\endgroup

\FloatBarrier
\section{Off-the-Shelf Language Models and Word-Based Benchmarks\label{app:offtheshelf_models}}

Section~\ref{sec:ose} constructs OSE from six pretrained language models. The models differ in architecture, training data, training method, size, language coverage, and accessibility, as summarized in Table~\ref{tab:off_the_shelf_model_summary}.

\begin{table}[!htbp]
\begin{center}
\caption{Language Models Used to Construct Off-the-Shelf Embeddings}
\label{tab:off_the_shelf_model_summary}
\fontsize{9}{11}\selectfont
\begin{tabular*}{\textwidth}{@{\extracolsep{\fill}}lccccccc}
\toprule
\textbf{Model} & \textbf{Dir.} & \textbf{Vocab} & \textbf{Params} & \textbf{Emb. Dim.} & \textbf{Multi- ling.} & \textbf{Release} & \textbf{Cut-off} \\
              &               & \textbf{Size}  &                 &                    &                        & \textbf{Date}    & \textbf{Window}    \\
\midrule
BERT Large      & Bi    & 30K     & 345M    & 1{,}024  & No   & Nov 2018 & Jan--Nov 2, 2018 \\
RoBERTa Large   & Bi    & 50K     & 355M    & 1{,}024  & No   & Jul 2019 & Feb 2019 \\
LLaMA (13B)     & Uni   & 32K     & 13B     & 5{,}120  & Yes  & Feb 2023 & Aug 2022 \\
LLaMA2 (13B)    & Uni   & 32K     & 13B     & 5{,}120  & Yes  & Jul 2023 & Sep 2022 \\
LLaMA3 (8B)     & Uni   & 128K    & 8B      & 4{,}096  & No   & Apr 2024 & Mar 2023 \\
ChatGPT embedding & --  & 100K    & --      & 3{,}072  & Yes  & Jan 2024 & Sep 2021 \\
\bottomrule
\end{tabular*}
\end{center}
\noindent\footnotesize{Note: This table summarizes the key characteristics of the large language models used to construct off-the-shelf embeddings. \textbf{Model} refers to the specific version used in our experiments. \textbf{Dir.} (Direction) indicates whether the model processes text using bidirectional attention (Bi), which considers both preceding and following context, or unidirectional attention (Uni), which considers only preceding context. \textbf{Vocab Size} denotes the number of distinct text tokens the model recognizes. \textbf{Params} shows the number of model parameters, providing a rough measure of model scale. \textbf{Emb. Dim.} (Embedding Dimension) refers to the dimensionality of each token's vector representation produced by the model. For the ChatGPT embedding, it is the dimension of the single document vector returned by the API. \textbf{Multi- ling.} indicates whether the model supports multiple languages. \textbf{Release Date} is the public release date of the model, and \textbf{Cut-off Window} reports the date or exclusion window used in the portfolio cutoff analysis. LLaMA2 is the 13B base model, whose pretraining data end in September 2022. LLaMA's window is August 2022, the date of the latest Wikipedia dumps in its training data. BERT's window runs from January 1 through November 2, 2018, with the public-release announcement providing a conservative upper bound because the Wikipedia snapshot date is undocumented. Entries marked ``--'' are not publicly documented.}
\end{table}

\subsection{BERT}

We begin with BERT  \citep[Bidirectional Encoder Representations from Transformers][]{devlin2018bert}, which serves as our baseline, and introduce other models in sequence, highlighting how each one differs from or builds upon its predecessors. BERT represents a foundational advance in the development of language models. Released in 2018, it introduces a new approach to understanding tokens in the context of surrounding language. The core goal of BERT is text understanding rather than text generation. Because of this, it models word predictions bi-directionally---i.e., in the context of language that comes both before and after the token being forecasted. This bi-directional contextual approach results in large improvements across a range of language tasks relative to BERT's predecessors.

BERT leverages the transformer architecture introduced by \citet{vaswani2017attention}, a model design that processes entire sequences of text in parallel and uses an attention mechanism \citep{bahdanau2014neural, luong2015effective} to identify relationships between words regardless of their position. This design, which has since become standard in modern LLMs, replaced earlier approaches that processed text sequentially and had difficulty capturing long-range dependencies.

BERT is trained as a masked language model, meaning that some words in a sentence are hidden, and the model learns to predict them based on the surrounding (bi-directional) context. It is also trained using next sentence prediction, whose goal is to determine if two candidate sentences are consecutive in their original text. Since our news text is in English, the version we study is BERT-large.  It is trained on BookCorpus (roughly 11,000 English language books) and English Wikipedia, and has 345 million parameters. It uses a fixed vocabulary of around 30{,}000 tokens and can take in sequences of up to 512 tokens, and produces embeddings with dimension 1{,}024. BERT models are open source.

\subsection{RoBERTa}

RoBERTa \citep[Robustly Optimized BERT Pretraining Approach,][]{liu2019roberta} builds directly on BERT by modifying the training process. It removes the next sentence prediction objective, uses a more dynamic approach to masking words, and expands the BERT training data by a factor of five through its inclusion of CommonCrawl internet text. These changes consistently improve performance across a range of benchmark language tasks.

RoBERTa retains BERT's architecture but uses a different tokenizer. Its vocabulary is larger than BERT at around 50{,}000 distinct tokens. RoBERTa-large has 355 million parameters. Like BERT, RoBERTa is open source and has a context window of 512 tokens and embedding dimension 1{,}024.

\subsection{LLaMA Family}

The family of LLaMA models \citep[Large Language Model Meta AI][]{LLaMA} comprises improvements in scale, data quality, and efficiency relative to the models above. We include three generations in the OSE comparison. All three versions are transformer-based and are trained to predict the next word in a sequence using only preceding words. This uni-directional attention architecture is particularly effective for tasks that involve generating or completing text and sequential reasoning, and is a major divergence from the bi-directional framework of BERT.  Each version of LLaMA introduces specific enhancements:
\begin{itemize}
    \item[-] {LLaMA (February 2023)} uses a vocabulary of around 32{,}000 tokens. We use the 13 billion parameter version, which is trained on 1.0 trillion tokens. Its context window is 2{,}048 tokens and its embedding dimension is 5{,}120.
    \item[-] {LLaMA2 (July 2023)} expands to 2 trillion training tokens that have been filtered for quality. We again use the 13 billion parameter version.  The context window is extended to 4{,}096 tokens and its embedding dimension is also 5{,}120.
    \item[-] {LLaMA3 (April 2024)}, increases the vocabulary to 128{,}000 tokens and uses improved tokenization.  In this case we use the 8 billion parameter base model.  It supports a context window of 8{,}000 tokens and its embedding dimension is 4{,}096. RIE uses the later LLaMA 3.1 8B Instruct model to score the questions (Section~\ref{sec:rie_framework}).
\end{itemize}

\subsection{ChatGPT}

We use OpenAI's \texttt{text-embedding-3-large} API, released in January 2024, and label its document vectors ChatGPT embeddings throughout. The API accepts inputs of up to 8{,}192 tokens and returns a 3{,}072-dimensional vector. The \href{https://developers.openai.com/api/docs/guides/embeddings}{OpenAI embeddings guide} documents the \texttt{cl100k\_base} token encoding and a September 2021 knowledge cutoff. The parameter count is undisclosed.

\subsection{Non-LLM Benchmarks\label{app:nonllm_benchmarks}}

We retain three non-LLM benchmarks: the Loughran--McDonald dictionary method \citep{loughran2011liability}, SESTM \citep{ke2019predicting}, and Word2vec. We evaluate them on the same return-prediction task as OSE and RIE. SESTM is a fully specified model that avoids the need for a pre-defined dictionary or domain-specific knowledge. Its simplicity, theoretical foundations, and powerful empirical performance make SESTM a valuable bag-of-words benchmark for our analysis, and Appendix~\ref{app:SESTM} discusses its structure and training. For Word2vec, we use pretrained word vectors from the \href{https://fasttext.cc/docs/en/english-vectors.html}{fastText} platform \citep{bojanowski2017enriching}, specifically the \texttt{wiki-news-300d-1M} release \citep{mikolov2018advances}, trained on the June 2017 English Wikipedia dump, the UMBC webbase corpus, and statmt.org news data from 2007 to 2016.

To close our discussion of benchmarks, we note that bag-of-words methods (like Loughran-McDonald and SESTM) as well as shallow distributional embeddings like Word2vec, require meticulous data pre-processing.  We follow the procedure outlined in \citet{ke2019predicting} and use the  natural language toolkit (NLTK) in Python for pre-processing.  This extensive procedure includes converting text to lowercase, expanding contractions (e.g., ``haven't'' to ``have n't''), performing lemmatization (reducing words to their root forms), tokenization, and removal of pronouns, proper nouns, punctuation, special symbols, numbers, and common stop words like
``and,'' ``the,'' and ``is.''   By contrast, modern LLMs ingest raw text as sequences of tokens and do not require lemmatization or stop-word removal, largely eliminating the burden of extensive data cleaning.

\subsection{SESTM Training\label{app:SESTM}}

SESTM differs from other prediction methodologies we study in that it introduces distinctive structural assumptions on the bag-of-words representation of article $i$ at time $t$, denoted as $d_{i,t}$, and its associated sentiment score $p_{i, t}$:
\begin{align*}
\mathrm{P}(sgn(y_{i, t}) = 1) = g(p_{i,t}), \quad d_{[S], i, t} \sim Multinomial(s_{i,t}, p_{i, t} O_+ + (1-p_{i,t}) O_-),
\end{align*}
where $g(\cdot)$ is some increasing function, $s_{i,t}$ is the total number of sentiment charged words for article $i$ at time $t$, $O_+$ and $O_-$ are $|S|\times 1$ vectors of parameters. The set $S$ is subset of the vocabulary with an exclusive list of sentiment-charged words, and $d_{[S], i,t}$ is a subvector of $d_{i,t}$ with rows corresponding to words in set $S$. \citet{ke2019predicting} proposes this model and suggests that SESTM's training involves the construction of in-sample estimates for various variables. To be more specific, we construct $\widehat{S}$ by screening words based on their frequency in positive articles and construct $\widehat{O}_{\pm}$ by running regressions of sentiment word frequencies of each article onto pilot estimates of in-sample sentiment scores. Based on the estimated $\widehat{O}_{\pm}$ and $\widehat{S}$, we estimate the sentiment score for an out-of-sample article using maximum likelihood estimation. Several tuning parameters will be involved in the process, including three in the screening step, and one shrinkage parameter in the (penalized) likelihood estimation step. \citet{ke2019predicting} use the sign of the three-day return around firm news as a classification target. For comparability across methods, we instead use next-day returns as the prediction target.

\FloatBarrier
\section{Module- and Question-Level News Portfolios\label{app:module_details}}

Table~\ref{tab:top_modules} reports the out-of-sample performance of the 17 module-level portfolios. Each portfolio combines the questions within a single module. Expectations, Surprise and Analyst Revisions has the highest equal-weighted long-short Sharpe ratio, 5.49, followed by Profitability, Margins and Pricing Power at 5.33 and Financing, Issuance and Payout Signaling at 4.93. Under value weighting, Profitability, Margins and Pricing Power has the highest long-short Sharpe ratio, 1.72.

\begin{figure}[t!]
\begin{center}
\caption{Correlation of Question-Level Portfolio Returns\label{fig:question_pf_corr}}
\includegraphics[width=0.95\textwidth]{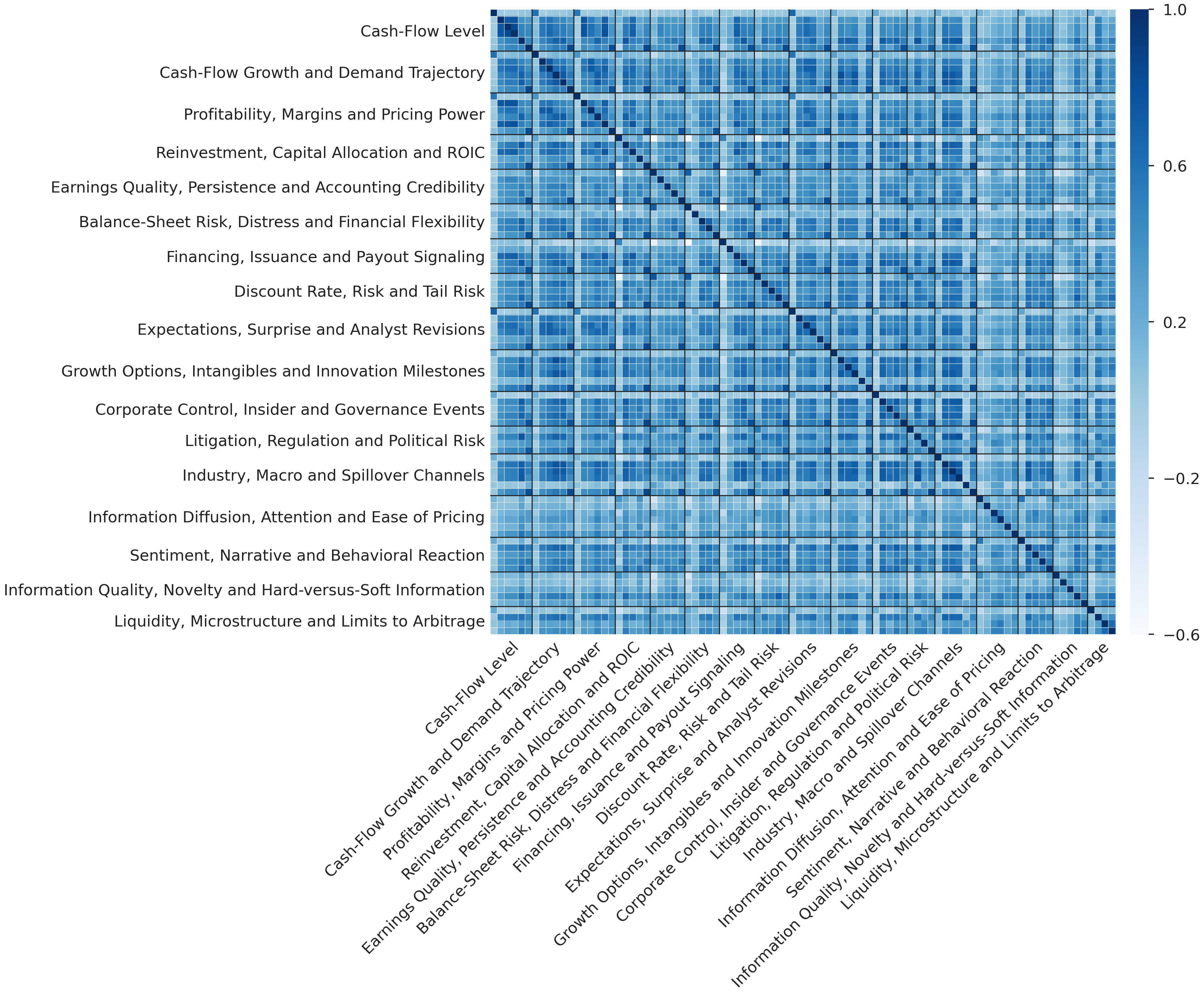}
\end{center}
\footnotesize{Note: This figure reports pairwise Pearson correlations among the daily equal-weighted long-short returns of the 90 question-level RIE portfolios, ordered and grouped by module. Darker shading indicates higher correlations. The out-of-sample period is 2004--2026.}
\end{figure}

Figure~\ref{fig:question_pf_corr} reports the analogous correlations among the 90 question-level portfolios whose Sharpe ratios appear in Figure~\ref{fig:question_factors} of the main text, with questions ordered and grouped by module. Correlations are higher on average within modules, which form visible blocks along the diagonal. Most correlations across modules are also positive, although some question pairs are negatively correlated. The taxonomy therefore groups related economic attributes without making the question signals identical.

\begin{figure}[t!]
\begin{center}
\caption{Cumulative Returns of Sign-Constrained Question-Level Portfolios\label{fig:question_factors_signed}}
\begin{subfigure}{\textwidth}
\centering
\includegraphics[width=0.9\textwidth]{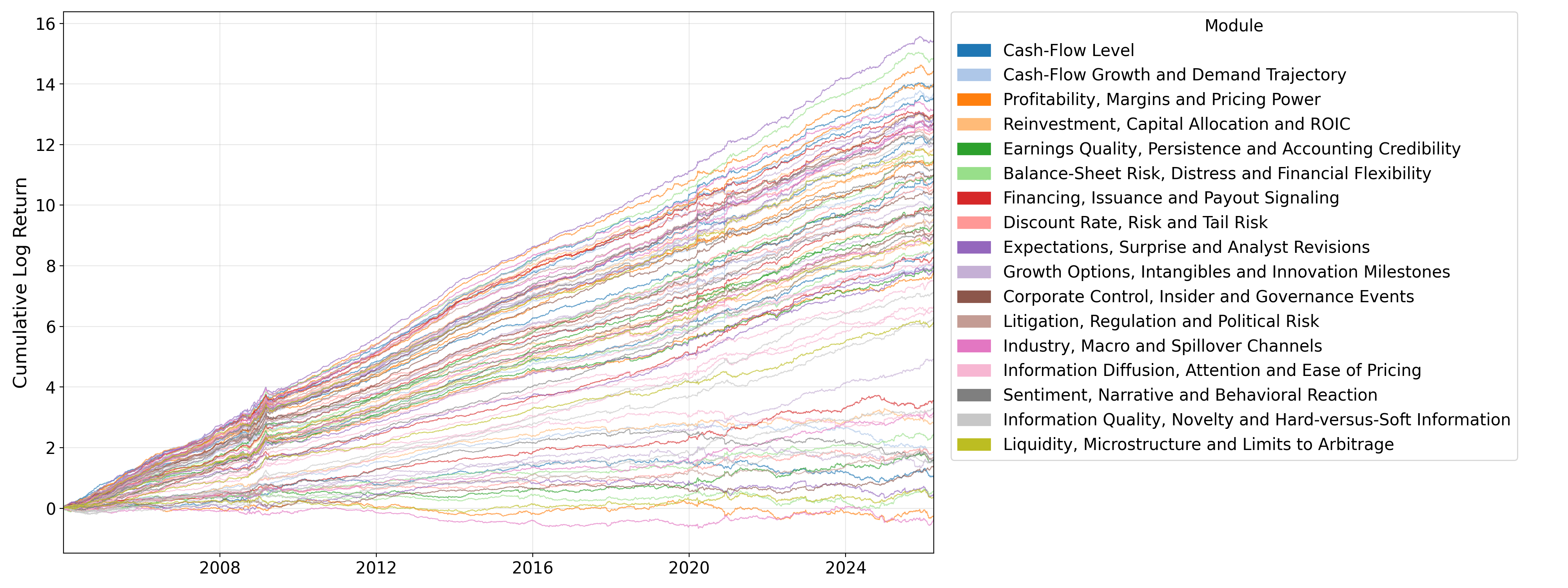}
\subcaption{Equal-weighted}
\end{subfigure}

\medskip

\begin{subfigure}{\textwidth}
\centering
\includegraphics[width=0.9\textwidth]{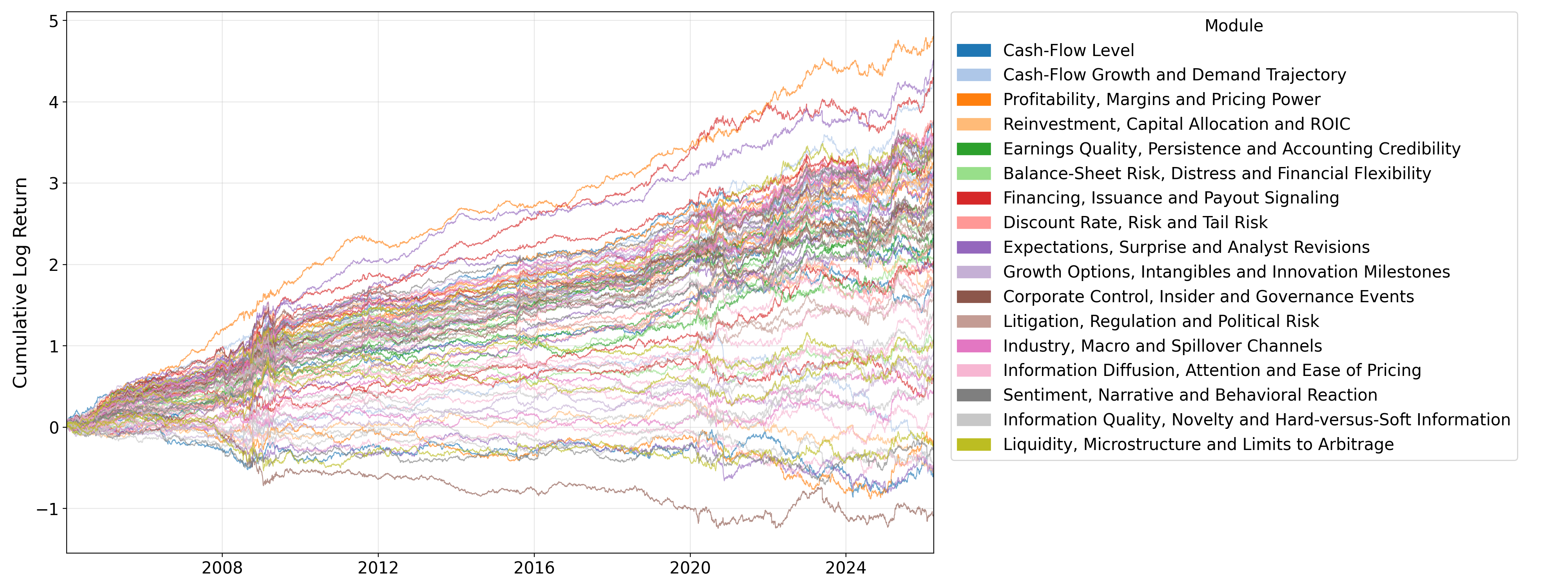}
\subcaption{Value-weighted}
\end{subfigure}
\end{center}
\footnotesize{Note: This figure plots cumulative returns for the question-level portfolios whose unconstrained Sharpe ratios are reported in Figure~\ref{fig:question_factors}, after applying the prior economic-sign constraint to the 41 questions listed in Table~\ref{tab:expected_sign_questions}. Each line is a question-level top-minus-bottom quintile portfolio, with colors identifying modules. The top panel is equal-weighted and the bottom panel is value-weighted. For a signed question, the portfolio is retained only when the trailing seven-year mean daily Spearman correlation between its expectation score and the next-day return agrees with the prior sign.}
\end{figure}

Table~\ref{tab:expected_sign_questions} lists the 41 questions to which economic reasoning assigns an ex ante return sign, 36 positive and five negative, together with each question's agreement rate. The agreement rate is the fraction of out-of-sample trading days on which the trailing seven-year mean of the daily cross-sectional Spearman correlation between the question's expectation score, as defined in Section~\ref{sec:rie_question_evidence}, and the next-day return has the assigned sign. Following \citet{campbell2008predicting}, the sign-constrained portfolio holds the question's univariate long-short position only on days when the trailing correlation agrees with the assigned sign and holds nothing otherwise. The agreement rate is 100 percent for 40 of the 41 questions, so the constraint never binds for them. The exception is the leverage and balance-sheet-risk question, M06\_B01, which carries a negative sign and agrees with it on 94.67 percent of days. Figure~\ref{fig:question_factors_signed} plots the cumulative returns of the sign-constrained portfolios under equal and value weighting, with colors identifying modules. Because the constraint binds on 5.3 percent of days for one question and never for the others, these paths are nearly identical to those of the unconstrained portfolios.

\begin{table}[!htbp]
    \begin{center}
        \caption{Module-Level Portfolio Performance\label{tab:top_modules}}
  \setstretch{1}
  \fontsize{7}{8.4}\selectfont
  \setlength{\tabcolsep}{1.5pt}
  \setlength{\aboverulesep}{0.5pt}
  \setlength{\belowrulesep}{0.75pt}
  \renewcommand{\arraystretch}{0.88}
  \begin{tabularx}{\textwidth}{@{}l*{4}{cYYY}@{}}
\hline
&&\multicolumn{7}{c}{Expectations, Surprise and Analyst Revisions}&&\multicolumn{7}{c}{Profitability, Margins and Pricing Power}\\
\cmidrule(lr){3-9} \cmidrule(lr){11-17}
{} &  & \multicolumn{3}{c}{EW} &  & \multicolumn{3}{c}{VW} &  & \multicolumn{3}{c}{EW} &  & \multicolumn{3}{c}{VW} \\
\cmidrule(lr){3-5}  \cmidrule(lr){7-9} \cmidrule(lr){11-13}  \cmidrule(lr){15-17}
{} &  &                                         Long & Short &    L-S &  &                                         Long & Short &    L-S &  &                                     Long & Short &    L-S &  &                                     Long & Short &   L-S \\
\midrule
Ret      &      &                                         0.54 & -0.16 &   0.70 &      &                                         0.27 &  0.09 &   0.18 &      &                                     0.53 & -0.16 &   0.69 &      &                                     0.33 &  0.10 &  0.23 \\
Std      &      &                                         0.23 &  0.24 &   0.13 &      &                                         0.20 &  0.22 &   0.13 &      &                                     0.23 &  0.24 &   0.13 &      &                                     0.20 &  0.22 &  0.14 \\
SR       &      &                                         2.37 & -0.68 &   5.49 &      &                                         1.31 &  0.40 &   1.33 &      &                                     2.32 & -0.68 &   5.33 &      &                                     1.62 &  0.44 &  1.72 \\[1ex]
&&\multicolumn{7}{c}{Financing, Issuance and Payout Signaling}&&\multicolumn{7}{c}{Balance-Sheet Risk, Distress and Financial Flexibility}\\
\cmidrule(lr){3-9} \cmidrule(lr){11-17}
{} &  & \multicolumn{3}{c}{EW} &  & \multicolumn{3}{c}{VW} &  & \multicolumn{3}{c}{EW} &  & \multicolumn{3}{c}{VW} \\
\cmidrule(lr){3-5}  \cmidrule(lr){7-9} \cmidrule(lr){11-13}  \cmidrule(lr){15-17}
{} &  &                                     Long & Short &    L-S &  &                                     Long & Short &    L-S &  &                                                   Long & Short &    L-S &  &                                                   Long & Short &    L-S \\
\midrule
Ret      &      &                                     0.49 & -0.18 &   0.67 &      &                                     0.27 &  0.08 &   0.20 &      &                                               0.46 & -0.16 &   0.62 &      &                                               0.26 &  0.09 &   0.17 \\
Std      &      &                                     0.22 &  0.24 &   0.14 &      &                                     0.20 &  0.23 &   0.14 &      &                                               0.23 &  0.24 &   0.13 &      &                                               0.20 &  0.23 &   0.14 \\
SR       &      &                                     2.22 & -0.73 &   4.93 &      &                                     1.41 &  0.35 &   1.40 &      &                                               2.05 & -0.66 &   4.82 &      &                                               1.32 &  0.39 &   1.28 \\[1ex]
&&\multicolumn{7}{c}{Reinvestment, Capital Allocation and ROIC}&&\multicolumn{7}{c}{Cash-Flow Level}\\
\cmidrule(lr){3-9} \cmidrule(lr){11-17}
{} &  & \multicolumn{3}{c}{EW} &  & \multicolumn{3}{c}{VW} &  & \multicolumn{3}{c}{EW} &  & \multicolumn{3}{c}{VW} \\
\cmidrule(lr){3-5}  \cmidrule(lr){7-9} \cmidrule(lr){11-13}  \cmidrule(lr){15-17}
{} &  &                                      Long & Short &    L-S &  &                                      Long & Short &    L-S &  &            Long & Short &    L-S &  &            Long & Short &    L-S \\
\midrule
Ret      &      &                                      0.46 & -0.17 &   0.63 &      &                                      0.27 &  0.08 &   0.20 &      &            0.46 & -0.17 &   0.62 &      &            0.26 &  0.10 &   0.16 \\
Std      &      &                                      0.22 &  0.25 &   0.13 &      &                                      0.20 &  0.23 &   0.14 &      &            0.22 &  0.24 &   0.13 &      &            0.19 &  0.22 &   0.14 \\
SR       &      &                                      2.08 & -0.68 &   4.75 &      &                                      1.39 &  0.33 &   1.40 &      &            2.04 & -0.68 &   4.70 &      &            1.34 &  0.45 &   1.18 \\[1ex]
&&\multicolumn{7}{c}{Cash-Flow Growth and Demand Trajectory}&&\multicolumn{7}{c}{Industry, Macro and Spillover Channels}\\
\cmidrule(lr){3-9} \cmidrule(lr){11-17}
{} &  & \multicolumn{3}{c}{EW} &  & \multicolumn{3}{c}{VW} &  & \multicolumn{3}{c}{EW} &  & \multicolumn{3}{c}{VW} \\
\cmidrule(lr){3-5}  \cmidrule(lr){7-9} \cmidrule(lr){11-13}  \cmidrule(lr){15-17}
{} &  &                                   Long & Short &    L-S &  &                                   Long & Short &   L-S &  &                                   Long & Short &    L-S &  &                                   Long & Short &    L-S \\
\midrule
Ret      &      &                                   0.47 & -0.16 &   0.62 &      &                                   0.25 &  0.07 &  0.17 &      &                                   0.41 & -0.17 &   0.58 &      &                                   0.25 &  0.09 &   0.16 \\
Std      &      &                                   0.23 &  0.24 &   0.13 &      &                                   0.20 &  0.22 &  0.13 &      &                                   0.23 &  0.24 &   0.13 &      &                                   0.20 &  0.23 &   0.14 \\
SR       &      &                                   2.04 & -0.64 &   4.66 &      &                                   1.24 &  0.33 &  1.30 &      &                                   1.83 & -0.71 &   4.54 &      &                                   1.27 &  0.42 &   1.18 \\[1ex]
&&\multicolumn{7}{c}{Litigation, Regulation and Political Risk}&&\multicolumn{7}{c}{Corporate Control, Insider and Governance Events}\\
\cmidrule(lr){3-9} \cmidrule(lr){11-17}
{} &  & \multicolumn{3}{c}{EW} &  & \multicolumn{3}{c}{VW} &  & \multicolumn{3}{c}{EW} &  & \multicolumn{3}{c}{VW} \\
\cmidrule(lr){3-5}  \cmidrule(lr){7-9} \cmidrule(lr){11-13}  \cmidrule(lr){15-17}
{} &  &                                      Long & Short &    L-S &  &                                      Long & Short &    L-S &  &                                             Long & Short &    L-S &  &                                             Long & Short &    L-S \\
\midrule
Ret      &      &                                      0.41 & -0.17 &   0.59 &      &                                      0.21 &  0.10 &   0.11 &      &                                             0.41 & -0.17 &   0.58 &      &                                             0.21 &  0.10 &   0.11 \\
Std      &      &                                      0.22 &  0.24 &   0.13 &      &                                      0.19 &  0.23 &   0.13 &      &                                             0.22 &  0.25 &   0.13 &      &                                             0.20 &  0.23 &   0.13 \\
SR       &      &                                      1.86 & -0.72 &   4.52 &      &                                      1.09 &  0.45 &   0.82 &      &                                             1.86 & -0.68 &   4.49 &      &                                             1.08 &  0.44 &   0.83 \\[1ex]
&&\multicolumn{7}{c}{Discount Rate, Risk and Tail Risk}&&\multicolumn{7}{c}{Growth Options, Intangibles and Innovation Milestones}\\
\cmidrule(lr){3-9} \cmidrule(lr){11-17}
{} &  & \multicolumn{3}{c}{EW} &  & \multicolumn{3}{c}{VW} &  & \multicolumn{3}{c}{EW} &  & \multicolumn{3}{c}{VW} \\
\cmidrule(lr){3-5}  \cmidrule(lr){7-9} \cmidrule(lr){11-13}  \cmidrule(lr){15-17}
{} &  &                              Long & Short &    L-S &  &                              Long & Short &    L-S &  &                                                  Long & Short &    L-S &  &                                                  Long & Short &    L-S \\
\midrule
Ret      &      &                              0.39 & -0.16 &   0.55 &      &                              0.23 &  0.08 &   0.15 &      &                                               0.41 & -0.16 &   0.57 &      &                                               0.24 &  0.09 &   0.14 \\
Std      &      &                              0.22 &  0.25 &   0.12 &      &                              0.19 &  0.23 &   0.13 &      &                                               0.22 &  0.25 &   0.13 &      &                                               0.20 &  0.22 &   0.13 \\
SR       &      &                              1.78 & -0.64 &   4.39 &      &                              1.19 &  0.37 &   1.09 &      &                                               1.86 & -0.65 &   4.37 &      &                                               1.21 &  0.42 &   1.08 \\[1ex]
&&\multicolumn{7}{c}{Sentiment, Narrative and Behavioral Reaction}&&\multicolumn{7}{c}{Earnings Quality, Persistence and Accounting Credibility}\\
\cmidrule(lr){3-9} \cmidrule(lr){11-17}
{} &  & \multicolumn{3}{c}{EW} &  & \multicolumn{3}{c}{VW} &  & \multicolumn{3}{c}{EW} &  & \multicolumn{3}{c}{VW} \\
\cmidrule(lr){3-5}  \cmidrule(lr){7-9} \cmidrule(lr){11-13}  \cmidrule(lr){15-17}
{} &  &                                         Long & Short &    L-S &  &                                         Long & Short &    L-S &  &                                                     Long & Short &    L-S &  &                                                     Long & Short &    L-S \\
\midrule
Ret      &      &                                         0.40 & -0.17 &   0.56 &      &                                         0.22 &  0.10 &   0.12 &      &                                               0.38 & -0.13 &   0.52 &      &                                               0.20 &  0.10 &   0.11 \\
Std      &      &                                         0.22 &  0.25 &   0.13 &      &                                         0.19 &  0.23 &   0.13 &      &                                               0.22 &  0.25 &   0.12 &      &                                               0.19 &  0.23 &   0.14 \\
SR       &      &                                         1.78 & -0.68 &   4.32 &      &                                         1.15 &  0.43 &   0.93 &      &                                               1.77 & -0.54 &   4.14 &      &                                               1.07 &  0.41 &   0.79 \\[1ex]
&&\multicolumn{7}{c}{\shortstack{Information Quality, Novelty and\\Hard-versus-Soft Information}}&&\multicolumn{7}{c}{Liquidity, Microstructure and Limits to Arbitrage}\\
\cmidrule(lr){3-9} \cmidrule(lr){11-17}
{} &  & \multicolumn{3}{c}{EW} &  & \multicolumn{3}{c}{VW} &  & \multicolumn{3}{c}{EW} &  & \multicolumn{3}{c}{VW} \\
\cmidrule(lr){3-5}  \cmidrule(lr){7-9} \cmidrule(lr){11-13}  \cmidrule(lr){15-17}
{} &  &                                                          Long & Short &   L-S &  &                                                          Long & Short &    L-S &  &                                              Long & Short &    L-S &  &                                              Long & Short &    L-S \\
\midrule
Ret      &      &                                               0.35 & -0.14 &  0.49 &      &                                               0.21 &  0.12 &   0.09 &      &                                              0.40 & -0.12 &   0.51 &      &                                              0.20 &  0.11 &   0.09 \\
Std      &      &                                               0.22 &  0.25 &  0.12 &      &                                               0.19 &  0.23 &   0.13 &      &                                              0.22 &  0.25 &   0.13 &      &                                              0.19 &  0.23 &   0.13 \\
SR       &      &                                               1.60 & -0.58 &  4.12 &      &                                               1.10 &  0.50 &   0.69 &      &                                              1.79 & -0.47 &   3.95 &      &                                              1.04 &  0.49 &   0.66 \\[1ex]
&&\multicolumn{7}{c}{Information Diffusion, Attention and Ease of Pricing}&&\multicolumn{7}{c}{}\\
\cmidrule(lr){3-9}
{} &  & \multicolumn{3}{c}{EW} &  & \multicolumn{3}{c}{VW} &  & \multicolumn{3}{c}{} &  & \multicolumn{3}{c}{}  \\
\cmidrule(lr){3-5}  \cmidrule(lr){7-9}
{} &  &                                                 Long & Short &    L-S &  &                                                 Long & Short &    L-S &  &  &  &  &  &  &  &   \\
\cmidrule(lr){1-9}
Ret      &      &                                               0.43 & -0.07 &   0.50 &      &                                               0.24 &  0.14 &   0.10 &  &  &  &  &  &  &  &   \\
Std      &      &                                               0.22 &  0.24 &   0.13 &      &                                               0.19 &  0.22 &   0.13 &  &  &  &  &  &  &  &   \\
SR       &      &                                               1.90 & -0.31 &   3.94 &      &                                               1.24 &  0.63 &   0.75 &  &  &  &  &  &  &  &   \\[1ex]
\hline
\end{tabularx}
    \end{center}
\footnotesize{Note: This table reports out-of-sample portfolio performance for the 17 modules in the final 90-question library, ordered by the equal-weighted long-short Sharpe ratio. For each module, the return-prediction model uses only that module's RIE probability coordinates. Ret and Std are the annualized mean return and standard deviation in decimal units; SR is the annualized Sharpe ratio. The Short column reports the return of the bottom quintile before multiplying by minus one, so L-S equals Long minus Short.}

\end{table}
\FloatBarrier
\FloatBarrier
\begingroup
\scriptsize
\setlength{\tabcolsep}{2pt}
\renewcommand{\arraystretch}{1.08}
\begin{longtable}{>{\raggedright\arraybackslash}p{1.35cm}>{\raggedright\arraybackslash}p{3.45cm}>{\raggedright\arraybackslash}p{7.5cm}>{\centering\arraybackslash}p{0.75cm}>{\centering\arraybackslash}p{1.8cm}}
\caption{Questions with a Non-Zero Prior Expected Return Sign}
\label{tab:expected_sign_questions}\\
\toprule
ID & Module & Question & Sign & Agreement rate (\%) \\
\midrule
\endfirsthead

\multicolumn{5}{l}{\footnotesize \textbf{Table~\thetable}\ (continued)}\\
\toprule
ID & Module & Question & Sign & Agreement rate (\%) \\
\midrule
\endhead

\midrule
\multicolumn{5}{r}{\footnotesize\emph{Table continued on next page}}\\
\endfoot

\bottomrule
\endlastfoot
M01\_B01 & Cash-Flow Level & When the article states it, how does realized revenue compare to the same quarter one year ago? & +1 & 100.00 \\
M01\_B02 & Cash-Flow Level & How does the article imply realized earnings or net income compares to the prior period? & +1 & 100.00 \\
M01\_B03 & Cash-Flow Level & What level of operating or free cash flow does the article imply relative to the prior period? & +1 & 100.00 \\
M01\_B04 & Cash-Flow Level & Net of all items, does the article imply an upward or downward revision to the level of expected near-term cash flows? & +1 & 100.00 \\
M02\_B01 & Cash-Flow Growth and Demand Trajectory & What change in revenue growth momentum does the article imply versus the prior quarter? & +1 & 100.00 \\
M02\_B02 & Cash-Flow Growth and Demand Trajectory & What does the article imply about underlying demand or unit/volume trends as distinct from price? & +1 & 100.00 \\
M02\_B03 & Cash-Flow Growth and Demand Trajectory & What change in the firm's long-run growth outlook or addressable market does the article imply? & +1 & 100.00 \\
M02\_B04 & Cash-Flow Growth and Demand Trajectory & When the article describes customer economics, what change in retention, churn, or customer lifetime value does it imply? & +1 & 100.00 \\
M03\_B01 & Profitability, Margins and Pricing Power & When the article states it, how does operating or gross margin compare to the same quarter one year ago? & +1 & 100.00 \\
M03\_B02 & Profitability, Margins and Pricing Power & What change in cost pressure or input costs does the article imply for future margins? & +1 & 100.00 \\
M03\_B03 & Profitability, Margins and Pricing Power & What change in the firm's pricing power or competitive moat does the article imply? & +1 & 100.00 \\
M03\_B04 & Profitability, Margins and Pricing Power & What change in the firm's operating profitability or capital efficiency does the article imply? & +1 & 100.00 \\
M04\_B01 & Reinvestment, Capital Allocation and ROIC & Does the article describe developments implying the firm's returns on invested capital are improving or deteriorating relative to its cost of capital? & +1 & 100.00 \\
M04\_B03 & Reinvestment, Capital Allocation and ROIC & Does the article suggest the firm's investment or expansion is disciplined and value-creating versus empire-building or overinvestment? & +1 & 100.00 \\
M05\_B01 & Earnings Quality, Persistence and Accounting Credibility & Does the article suggest reported earnings are supported by cash flow or driven by accruals, non-cash, or one-time items? & +1 & 100.00 \\
M05\_B02 & Earnings Quality, Persistence and Accounting Credibility & What portion of the reported result does the article imply is recurring versus one-time or transitory? & +1 & 100.00 \\
M05\_B03 & Earnings Quality, Persistence and Accounting Credibility & Does the article describe developments affecting the credibility of the firm's accounting (restatements, auditor or control issues, aggressive recognition)? & +1 & 100.00 \\
M06\_B01 & Balance-Sheet Risk, Distress and Financial Flexibility & What change in the firm's leverage or balance-sheet risk does the article imply? & $-$1 & 94.67 \\
M06\_B02 & Balance-Sheet Risk, Distress and Financial Flexibility & What change in the firm's liquidity, refinancing capacity, or distress risk does the article imply? & $-$1 & 100.00 \\
M06\_B03 & Balance-Sheet Risk, Distress and Financial Flexibility & Does the article describe a change in the firm's access to or cost of external financing? & +1 & 100.00 \\
M07\_B02 & Financing, Issuance and Payout Signaling & What change in shareholder payout through dividends or buybacks does the article describe? & +1 & 100.00 \\
M07\_B03 & Financing, Issuance and Payout Signaling & What does the financing or payout action imply about management's signal regarding the firm's value? & +1 & 100.00 \\
M08\_B01 & Discount Rate, Risk and Tail Risk & Does the article describe developments that would raise or lower investors' perceived required return or cost of capital for the firm? & +1 & 100.00 \\
M08\_B03 & Discount Rate, Risk and Tail Risk & What change in downside or tail risk, or the dispersion of possible outcomes, does the article imply? & $-$1 & 100.00 \\
M09\_B01 & Expectations, Surprise and Analyst Revisions & When the article states it, how does the reported result compare to analyst consensus expectations? & +1 & 100.00 \\
M09\_B02 & Expectations, Surprise and Analyst Revisions & When the article states it, how do reported results or new guidance compare to the firm's prior guidance? & +1 & 100.00 \\
M09\_B03 & Expectations, Surprise and Analyst Revisions & What direction of analyst estimate or rating revisions does the article describe or clearly imply? & +1 & 100.00 \\
M10\_B01 & Growth Options, Intangibles and Innovation Milestones & What change in the value of the firm's growth options (pipeline, optionality, expansion potential) does the article imply? & +1 & 100.00 \\
M10\_B02 & Growth Options, Intangibles and Innovation Milestones & For a milestone event (trial result, approval, launch, patent decision), how favorable is the described outcome for future cash flows? & +1 & 100.00 \\
M10\_B03 & Growth Options, Intangibles and Innovation Milestones & What change in the firm's intangible or innovation capital (brand, technology, platform, network effects) does the article imply? & +1 & 100.00 \\
M11\_B01 & Corporate Control, Insider and Governance Events & For a described acquisition or merger, does the deal appear value-creating or value-destroying for the focal firm given synergies, price, financing, and fit? & +1 & 100.00 \\
M11\_B02 & Corporate Control, Insider and Governance Events & What does described insider trading or insider ownership change imply about insiders' private view of value? & +1 & 100.00 \\
M11\_B03 & Corporate Control, Insider and Governance Events & What change in governance quality or management strength does the article imply (leadership change, activist, board, scandal)? & +1 & 100.00 \\
M12\_B01 & Litigation, Regulation and Political Risk & What is the net effect on expected future cash flows of the described legal or regulatory development? & +1 & 100.00 \\
M12\_B02 & Litigation, Regulation and Political Risk & What change in regulatory, legal, or political tail risk and uncertainty does the article imply? & $-$1 & 100.00 \\
M13\_B01 & Industry, Macro and Spillover Channels & What change in industry or competitive conditions for the firm does the article imply (pricing, capacity, entry, consolidation)? & +1 & 100.00 \\
M13\_B02 & Industry, Macro and Spillover Channels & Via supply-chain, customer, or peer links, what does the article imply for the focal firm's demand or costs? & +1 & 100.00 \\
M13\_B03 & Industry, Macro and Spillover Channels & What is the net effect on the firm of the described macro or geopolitical development (rates, inflation, FX, commodities, trade, conflict)? & +1 & 100.00 \\
M15\_B01 & Sentiment, Narrative and Behavioral Reaction & What is the overall sentiment or tone of the article toward the firm's prospects? & +1 & 100.00 \\
M15\_B02 & Sentiment, Narrative and Behavioral Reaction & How much uncertainty or hedged, weak-modal language does the article use about the firm's outlook? & $-$1 & 100.00 \\
M17\_B01 & Liquidity, Microstructure and Limits to Arbitrage & Does the article describe near-term price-pressure forces (forced selling, fund flows, index inclusion or exclusion, block trades)? & +1 & 100.00 \\
\end{longtable}
\footnotesize{Note: This table reports the questions with a non-zero prior sign. \textit{Sign} is the assumed direction of the daily cross-sectional rank correlation between the question's expectation score and the next-day return. \textit{Agreement rate} is the share of out-of-sample trading days on which the trailing seven-year mean daily Spearman correlation matches the prior sign. A rate of 100\% means the constraint never binds.}
\endgroup

\FloatBarrier
\section{Information beyond Word-Based Signals\label{app:contextual_examples}\label{app:iag_example}}

Contextual representations add information when economic meaning depends on how words are combined. The IAG and INTC examples in Section~\ref{sec:complementary} illustrate this for negative and positive news, respectively. Double sorts then test for additional return information within word-based signal groups.

\begin{figure}[!htbp]
\begin{center}
\caption{Contextual and Word-Based Interpretations of an IAG News Article\label{fig:iag_shap_comparison}}
\begin{minipage}{\textwidth}
\centering
LLaMA3\\[0.5ex]
\includegraphics[width=\linewidth]{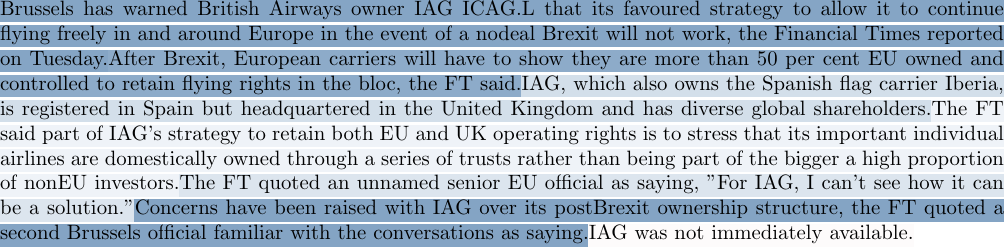}
\end{minipage}

\medskip
\begin{minipage}[b]{0.48\textwidth}
\centering
SESTM\\[0.5ex]
\includegraphics[width=\linewidth]{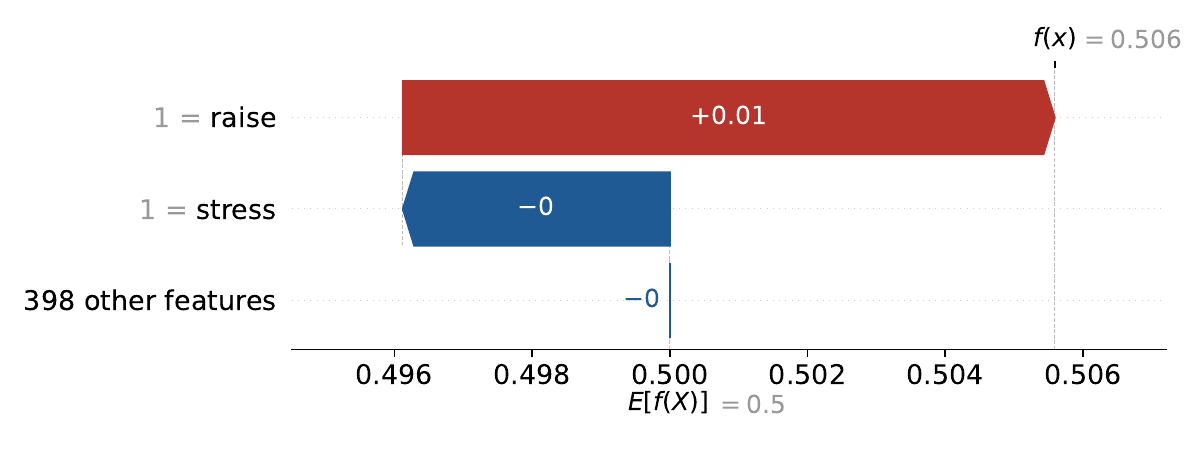}
\end{minipage}\hfill
\begin{minipage}[b]{0.48\textwidth}
\centering
Word2vec\\[0.5ex]
\includegraphics[width=\linewidth]{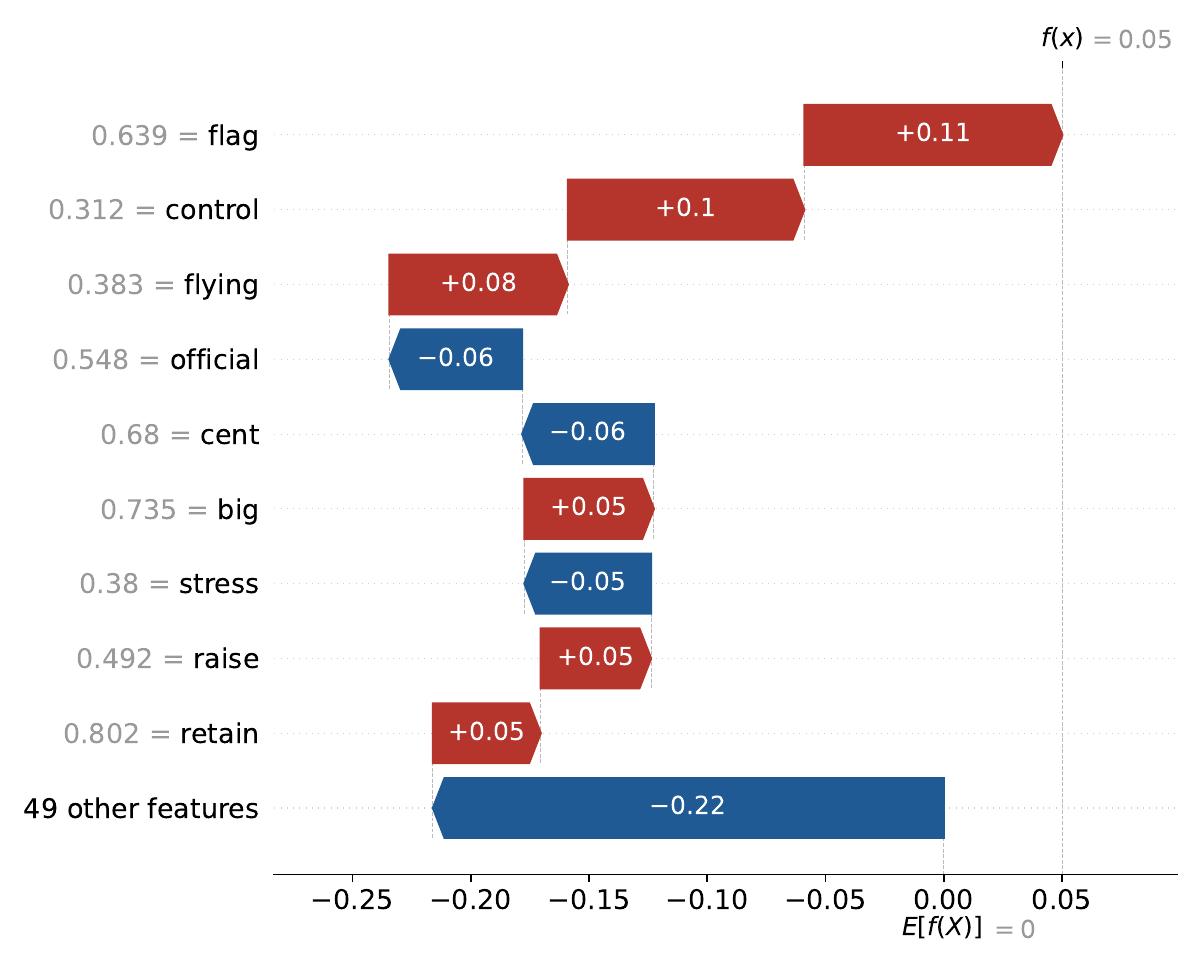}
\end{minipage}
\end{center}
{\footnotesize\noindent Note: This figure reports SHAP (SHapley Additive exPlanations) values for the IAG article. The upper panel colors text by contributions to the LLaMA3 output: red is positive, blue negative, and intensity reflects magnitude. The lower panels show SESTM and Word2vec waterfall plots from baseline output $E[f(X)]$ to article-specific output $f(x)$. Each model has its own numerical scale.\par}
\end{figure}

The IAG article warns that the airline could lose its European flying rights after a no-deal Brexit. LLaMA3 assigns a negative signal; SESTM and Word2vec assign positive signals. The SHAP values in Figure~\ref{fig:iag_shap_comparison} trace this disagreement \citep{lundberg2017unified}. The token ``raise'' contributes positively to both word-based signals, although ``concerns have been raised'' describes adverse news. LLaMA3 assigns negative contributions to this passage and the warning about operating rights.

\FloatBarrier

\begin{figure}[!htbp]
\begin{center}
\caption{Contextual and Word-Based Interpretations of an INTC News Article\label{fig:intc_shap_comparison}}
\begin{minipage}{\textwidth}
\centering
LLaMA3\\[0.5ex]
\includegraphics[width=\linewidth]{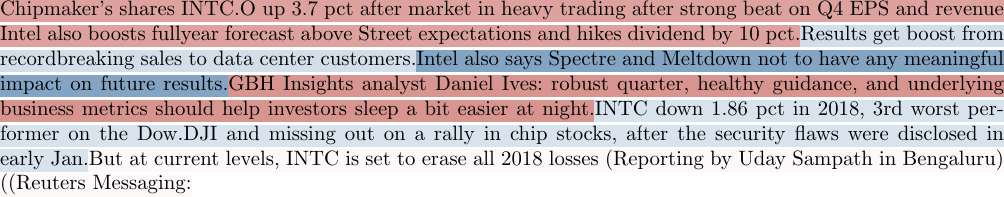}
\end{minipage}

\medskip
\begin{minipage}[t]{0.48\textwidth}
\centering
SESTM\\[0.5ex]
\includegraphics[width=\linewidth]{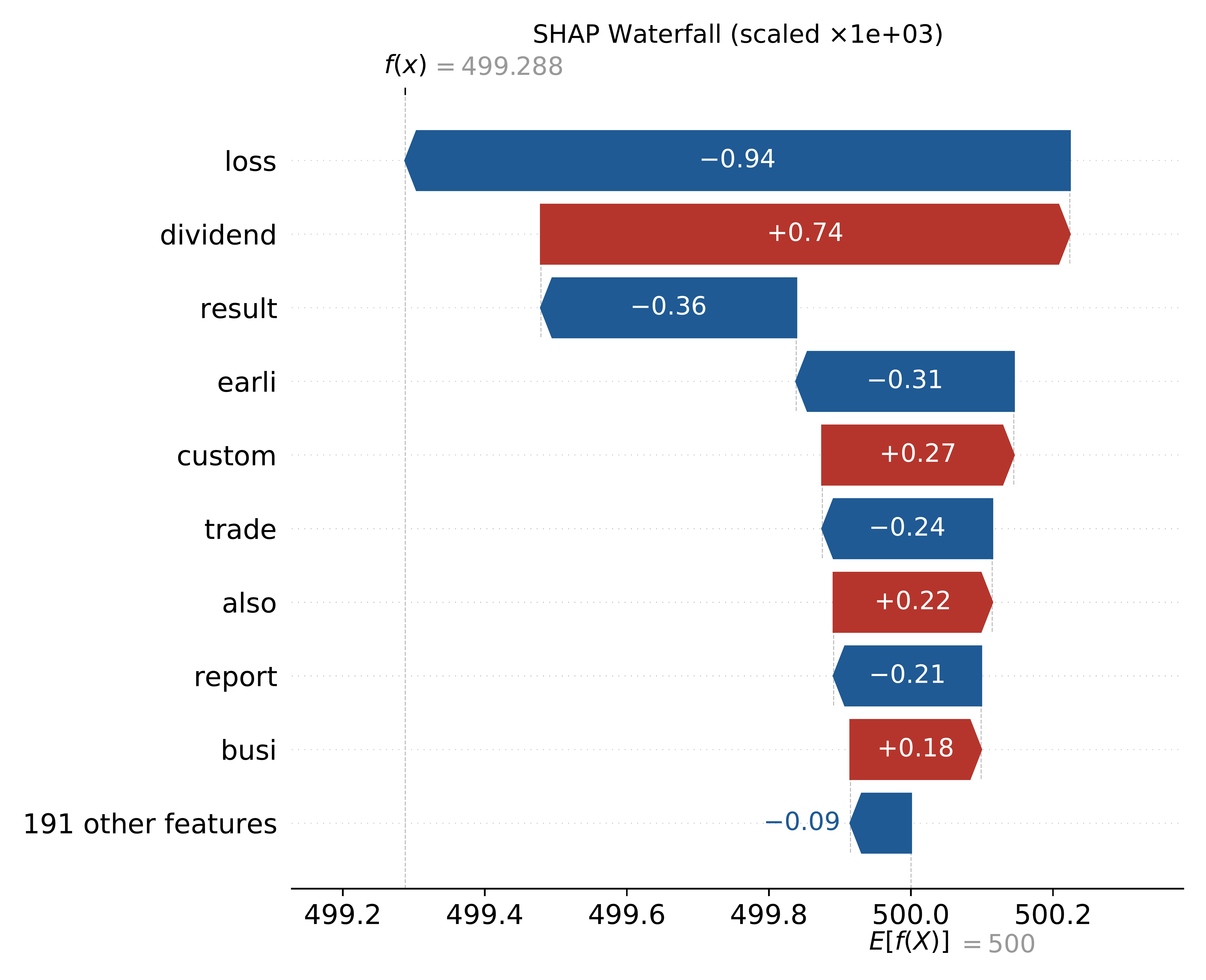}
\end{minipage}\hfill
\begin{minipage}[t]{0.48\textwidth}
\centering
Word2vec\\[0.5ex]
\includegraphics[width=\linewidth]{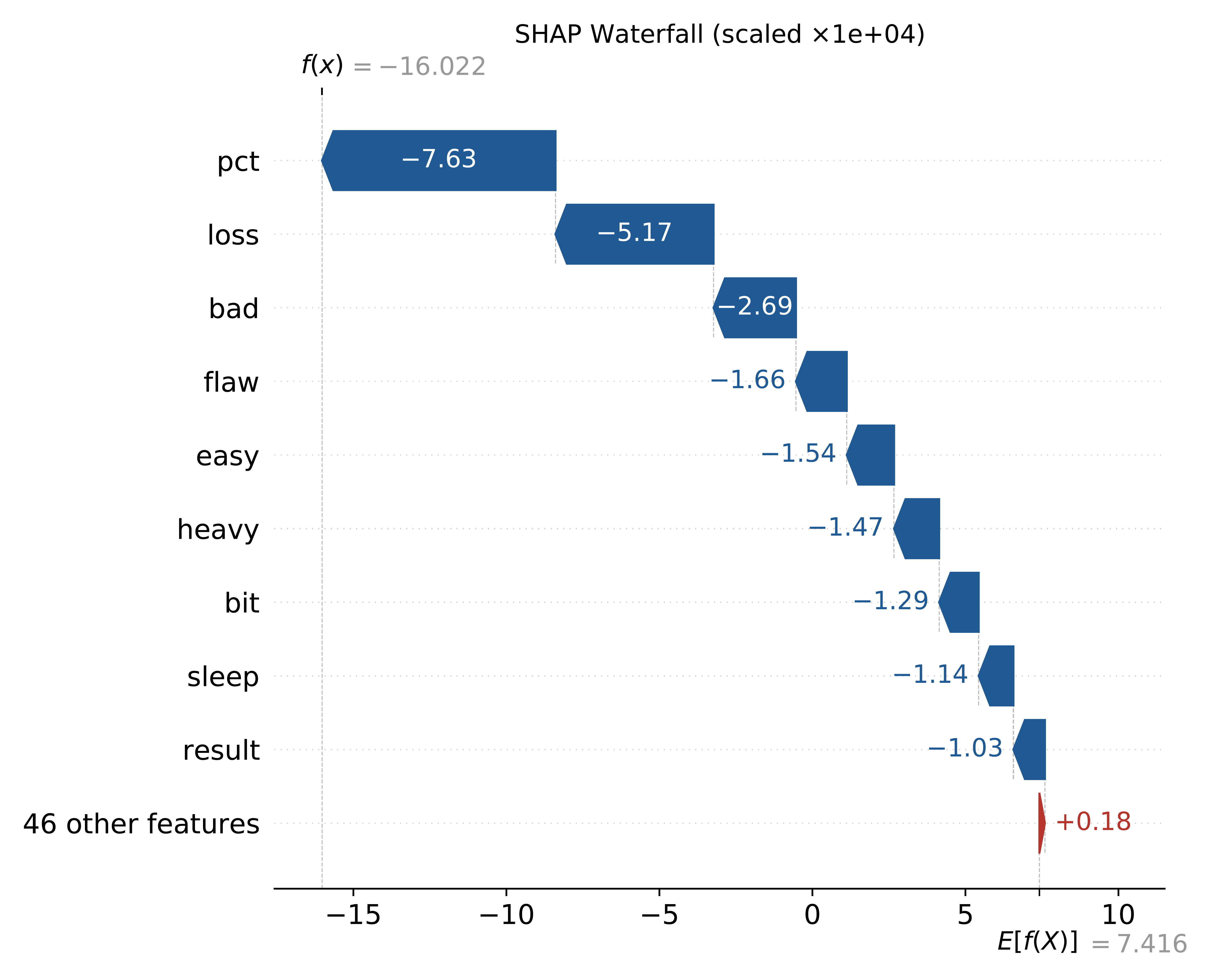}
\end{minipage}
\end{center}
{\footnotesize\noindent Note: This figure reports SHAP values for the INTC article. The upper panel colors text by contributions to the LLaMA3 output: red is positive, blue negative, and intensity reflects magnitude. The lower panels show SESTM and Word2vec waterfall plots from baseline output $E[f(X)]$ to article-specific output $f(x)$. The displayed outputs and contributions are multiplied by $10^3$ for SESTM and $10^4$ for Word2vec. Feature labels retain the preprocessing used by each model.\par}
\end{figure}

The INTC article in Figure~\ref{fig:intc_shap_comparison} illustrates the reverse disagreement. It reports earnings and revenue above expectations, stronger full-year guidance, and a dividend increase. LLaMA3 assigns a positive signal, whereas SESTM and Word2vec assign negative signals. The token ``loss'' contributes negatively in both word-based models, although ``erase all 2018 losses'' describes a recovery. LLaMA3 assigns positive contributions to the earnings and guidance news and the analyst's favorable assessment, alongside negative contributions to passages about security flaws. The two examples illustrate how context changes the economic implications of individual words: raising concerns is adverse news, while erasing losses is favorable news.

\FloatBarrier

\begin{figure}[!htbp]
\begin{center}
\caption{Double-Sorted Returns: Contextual and Word-Based Signals\label{fig:context_word_double_sort}}
\begin{minipage}[t]{0.49\textwidth}
\centering
\small LLaMA3 and LMMD\\[0.5ex]
\includegraphics[width=\linewidth]{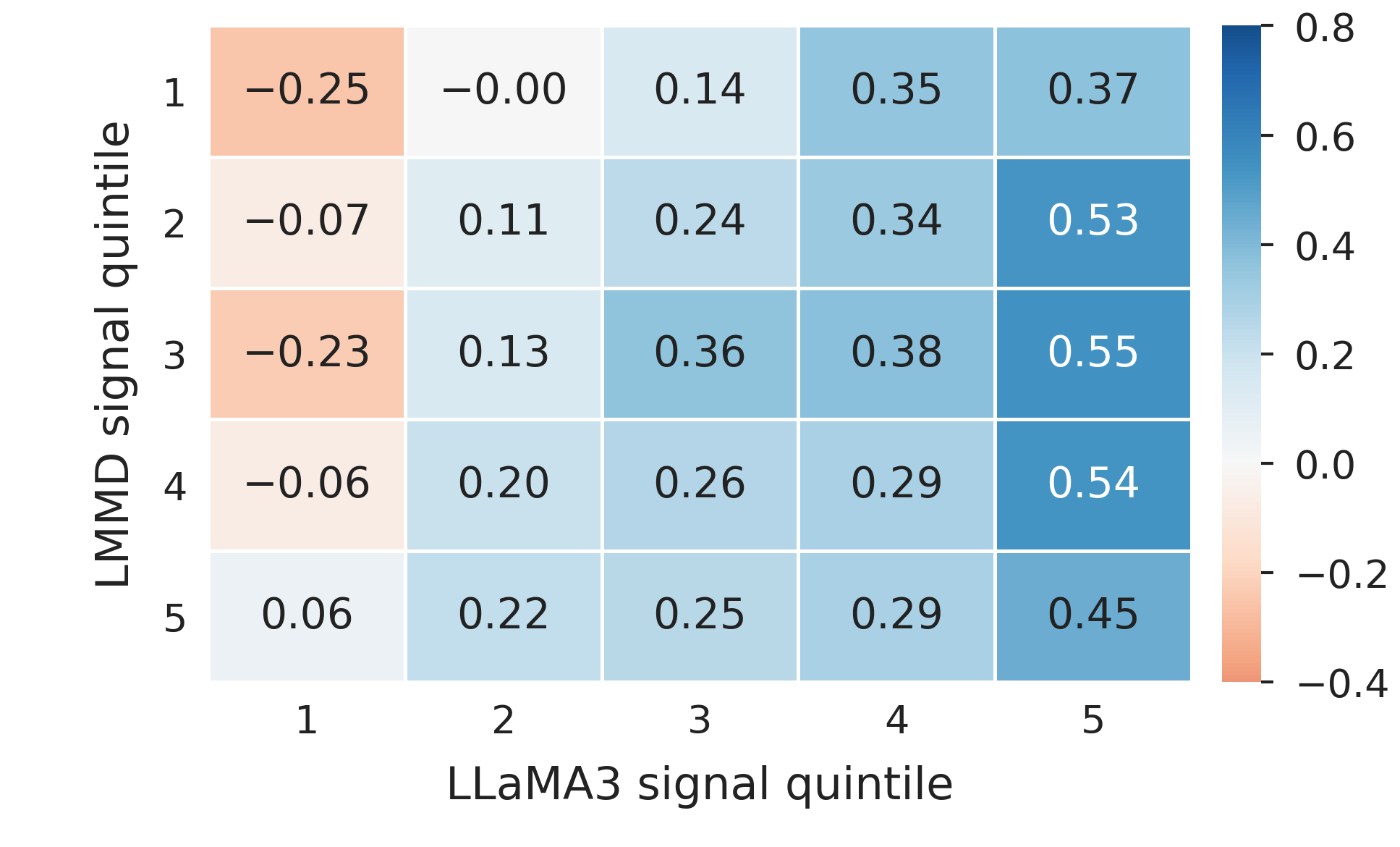}
\end{minipage}\hfill
\begin{minipage}[t]{0.49\textwidth}
\centering
\small LLaMA3 and SESTM\\[0.5ex]
\includegraphics[width=\linewidth]{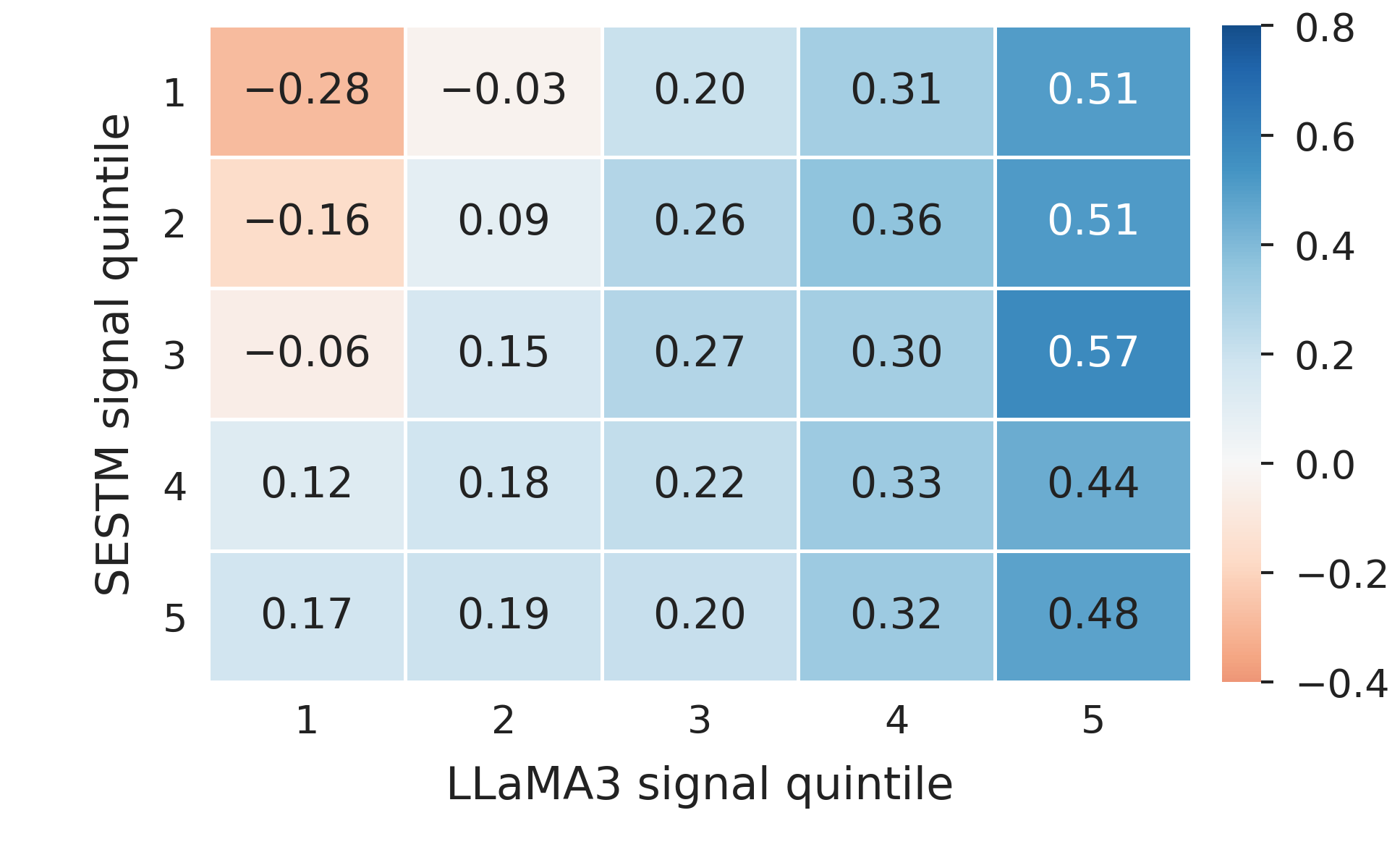}
\end{minipage}

\medskip
\begin{minipage}[t]{0.49\textwidth}
\centering
\small RIE and LMMD\\[0.5ex]
\includegraphics[width=\linewidth]{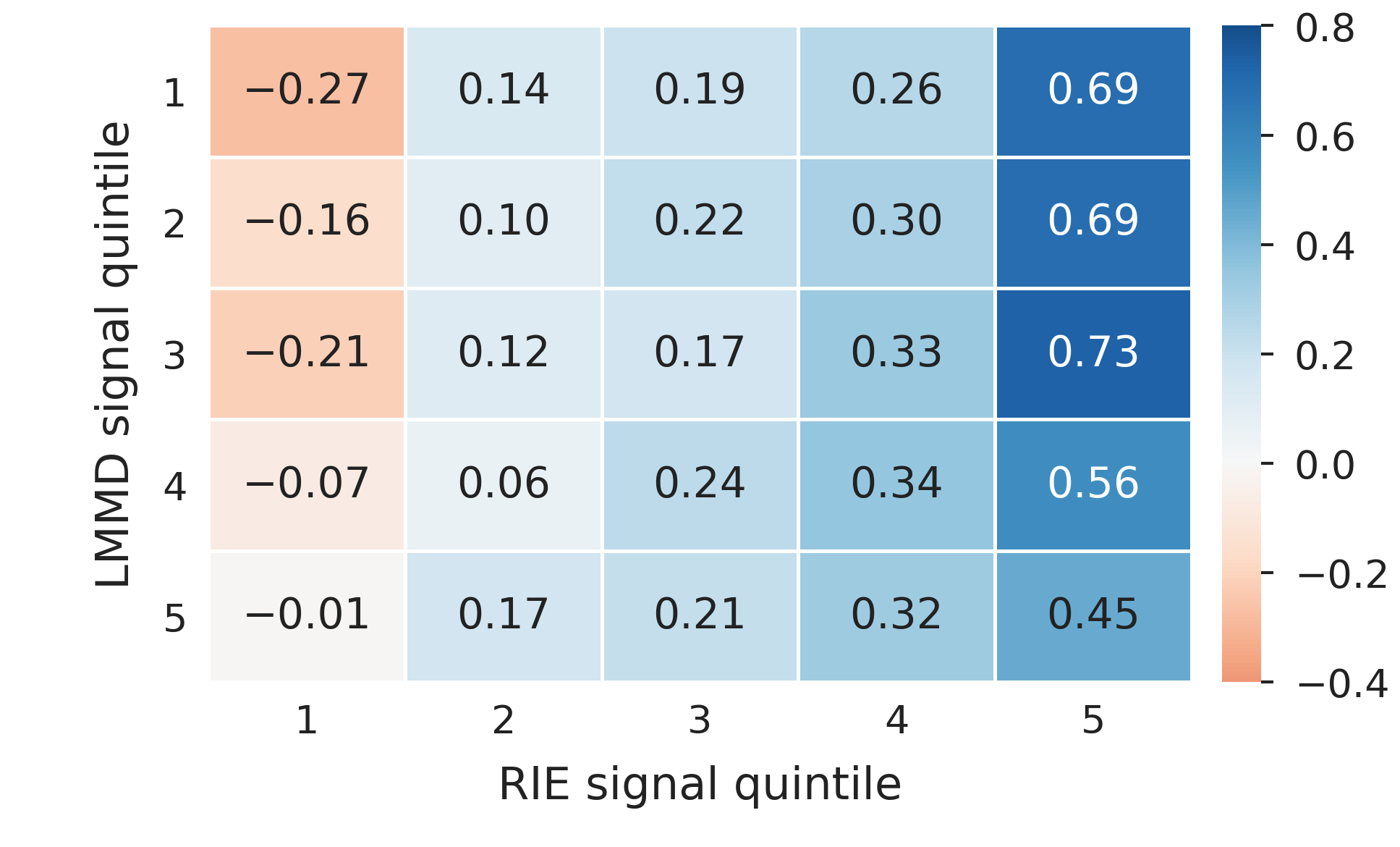}
\end{minipage}\hfill
\begin{minipage}[t]{0.49\textwidth}
\centering
\small RIE and SESTM\\[0.5ex]
\includegraphics[width=\linewidth]{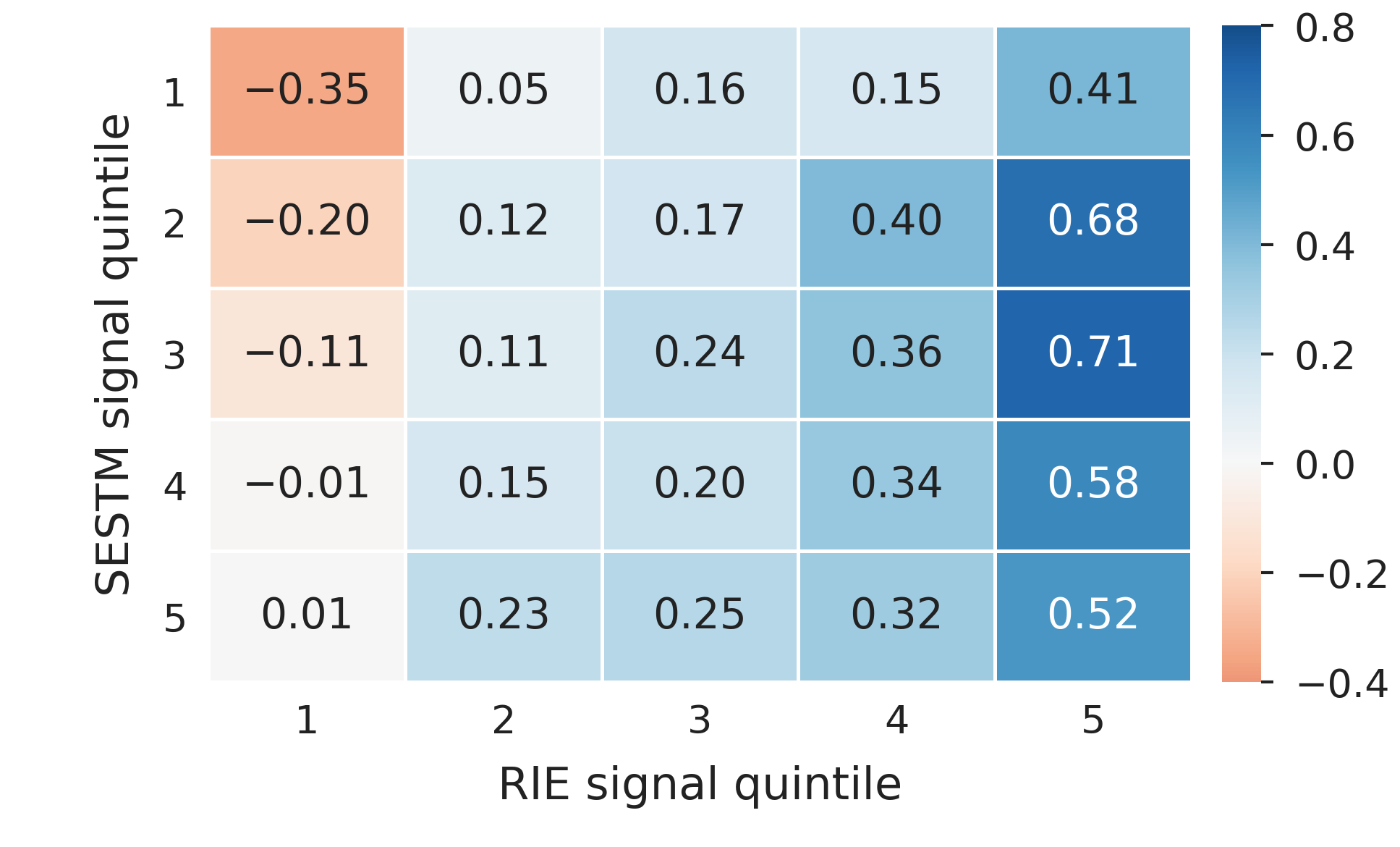}
\end{minipage}
\end{center}
{\footnotesize\noindent Note: This figure reports annualized mean open-to-open returns in decimal units for equal-weighted portfolios over January 2004--March 2026, gross of transaction costs. Portfolios are formed by intersecting independent daily quintile rankings of the two forecast signals, after averaging article forecasts within each firm-day. Within each heatmap, rows correspond to LMMD or SESTM quintiles and columns to LLaMA3 or RIE quintiles; rank 1 is the lowest signal and rank 5 the highest. The top row of panels uses LLaMA3 and the bottom row RIE. \par}
\end{figure}

\FloatBarrier
To assess whether these differences extend beyond individual articles, Figure~\ref{fig:context_word_double_sort} independently sorts stocks into quintiles on LLaMA3 or RIE forecasts and on LMMD or SESTM forecasts. Intersecting the daily rankings forms 25 equal-weighted portfolios, with the timing in Section~\ref{sec:portform}. Within each heatmap, rows hold the word-based quintile fixed and columns vary the contextual quintile.

Both contextual signals separate subsequent returns within every word-based quintile. For example, in the lowest LMMD group, annualized mean returns increase from $-0.25$ to $0.37$ across the extreme LLaMA3 quintiles, and from $-0.27$ to $0.69$ for RIE. The SESTM comparisons show the same pattern. These sorts document predictive information beyond word-based rankings; the article examples illustrate how contextual interpretation can contribute to that information.

\FloatBarrier

\FloatBarrier
\section{Post-Cutoff Spanning of News Portfolios\label{app:lookahead}\label{app:post_cutoff_spanning}}

We repeat the spanning regressions of Section~\ref{sec:complementary} from January 2024 through March 2026, after all reported pretraining cutoff windows (Section~\ref{sec:knowledge_cutoff_windows}). Table~\ref{tab:rie_spanning_postcutoff} reports the equal-weighted results. The RIE return loads positively and significantly on each benchmark return individually. Its alpha is significant at the 1 percent level in every column, ranging from 0.127 percent per day against LLaMA3 to 0.235 percent against LMMD. With all nine benchmarks, the alpha is 0.149 percent per day, about 70 percent of the full-sample estimate of 0.212 percent in Table~\ref{tab:rie_spanning}. The difference can reflect both training exposure and changes in market conditions or news coverage. In the article-level tests of Section~\ref{sec:exposure_reg}, RIE's lower pre-cutoff errors are consistent with look-ahead bias, though three of the four estimates are statistically insignificant.

Table~\ref{tab:rie_spanning_postcutoff_vw} reports the value-weighted results. The intercept is significant at the 1 percent level in every column, and the joint alpha is 0.127 percent per day with a standard error of 0.041, no smaller than the full-sample estimate of 0.075 percent in Table~\ref{tab:rie_spanning_vw}. Tables~\ref{tab:reverse_spanning_postcutoff} and~\ref{tab:reverse_spanning_postcutoff_vw} reverse the regressions and regress each other representation's return on the RIE return. Under equal weighting, all six contextual OSE portfolios retain positive alphas relative to RIE, from 0.096 percent per day for BERT to 0.250 for LLaMA3. The BERT alpha is significant at the 10 percent level and the others at the 5 percent level or better. Under value weighting, none of the reverse alphas is significant. The post-cutoff sample therefore supports two-way complementarity under equal weighting, while RIE's unspanned component remains significant under both weighting schemes.

\begin{table}[!htbp]
\begin{center}
\caption{Post-Cutoff Spanning Regressions of the RIE Long-Short Return (Equal-Weighted)\label{tab:rie_spanning_postcutoff}}
\scriptsize
\setlength{\tabcolsep}{3pt}
\begin{tabular*}{\textwidth}{@{\extracolsep{\fill}}l*{10}{c}}
\toprule
Alpha (\%) & 0.157*** & 0.127*** & 0.131*** & 0.148*** & 0.171*** & 0.168*** & 0.212*** & 0.192*** & 0.235*** & 0.149*** \\
           & (0.050)  & (0.047)  & (0.046)  & (0.046)  & (0.047)  & (0.045)  & (0.042)  & (0.046)  & (0.047)  & (0.044)  \\
ChatGPT    & 0.308*** &          &          &          &          &          &          &          &          & 0.121    \\
           & (0.073)  &          &          &          &          &          &          &          &          & (0.099)  \\
LLaMA3     &          & 0.323*** &          &          &          &          &          &          &          & -0.059   \\
           &          & (0.045)  &          &          &          &          &          &          &          & (0.076)  \\
LLaMA2     &          &          & 0.355*** &          &          &          &          &          &          & 0.276*** \\
           &          &          & (0.043)  &          &          &          &          &          &          & (0.076)  \\
LLaMA      &          &          &          & 0.324*** &          &          &          &          &          & -0.098   \\
           &          &          &          & (0.047)  &          &          &          &          &          & (0.066)  \\
RoBERTa    &          &          &          &          & 0.284*** &          &          &          &          & -0.060   \\
           &          &          &          &          & (0.078)  &          &          &          &          & (0.089)  \\
BERT       &          &          &          &          &          & 0.370*** &          &          &          & 0.135    \\
           &          &          &          &          &          & (0.063)  &          &          &          & (0.087)  \\
Word2vec   &          &          &          &          &          &          & 0.408*** &          &          & 0.218*** \\
           &          &          &          &          &          &          & (0.059)  &          &          & (0.066)  \\
SESTM      &          &          &          &          &          &          &          & 0.305*** &          & -0.068   \\
           &          &          &          &          &          &          &          & (0.063)  &          & (0.052)  \\
LMMD       &          &          &          &          &          &          &          &          & 0.275*   & 0.095    \\
           &          &          &          &          &          &          &          &          & (0.155)  & (0.132)  \\
\midrule
$N$        & 561 & 561 & 561 & 561 & 561 & 561 & 561 & 561 & 561 & 561 \\
Adj.\ $R^2$ & 0.165 & 0.164 & 0.210 & 0.162 & 0.125 & 0.182 & 0.194 & 0.099 & 0.063 & 0.284 \\
\bottomrule
\multicolumn{11}{l}{\scriptsize Newey-West standard errors (10 lags) in parentheses}\\
\multicolumn{11}{l}{\scriptsize $^{*}$ $p<0.10$, $^{**}$ $p<0.05$, $^{***}$ $p<0.01$}\\
\end{tabular*}
\end{center}
\footnotesize{Note: This table reports spanning regressions of the equal-weighted RIE long-short return on returns to the other text representations in the post-cutoff sample, January 2024 through March 2026. The dependent variable is the equal-weighted RIE long-short daily return in percent. The first six columns use flexible OSE portfolios (ChatGPT, LLaMA3, LLaMA2, LLaMA, RoBERTa, and BERT), the next three use word-based benchmarks (Word2vec, SESTM, and LMMD), and the final column includes all nine returns jointly. Alpha is the intercept in percent per day, and a positive and significant intercept rejects spanning of RIE by the included representation or representations.}
\end{table}

\begin{table}[!htbp]
\begin{center}
\caption{Post-Cutoff Spanning Regressions of the RIE Long-Short Return (Value-Weighted)\label{tab:rie_spanning_postcutoff_vw}}
\scriptsize
\setlength{\tabcolsep}{3pt}
\begin{tabular*}{\textwidth}{@{\extracolsep{\fill}}l*{10}{c}}
\toprule
Alpha (\%) & 0.140*** & 0.170*** & 0.156*** & 0.138*** & 0.156*** & 0.168*** & 0.165*** & 0.172*** & 0.177*** & 0.127*** \\
           & (0.050)  & (0.051)  & (0.050)  & (0.048)  & (0.051)  & (0.053)  & (0.053)  & (0.051)  & (0.049)  & (0.041)  \\
ChatGPT    & 0.270*** &          &          &          &          &          &          &          &          & 0.177**  \\
           & (0.081)  &          &          &          &          &          &          &          &          & (0.070)  \\
LLaMA3     &          & 0.146**  &          &          &          &          &          &          &          & -0.113   \\
           &          & (0.073)  &          &          &          &          &          &          &          & (0.108)  \\
LLaMA2     &          &          & 0.211**  &          &          &          &          &          &          & 0.038    \\
           &          &          & (0.091)  &          &          &          &          &          &          & (0.079)  \\
LLaMA      &          &          &          & 0.270*** &          &          &          &          &          & 0.175**  \\
           &          &          &          & (0.072)  &          &          &          &          &          & (0.073)  \\
RoBERTa    &          &          &          &          & 0.293*** &          &          &          &          & 0.173**  \\
           &          &          &          &          & (0.070)  &          &          &          &          & (0.069)  \\
BERT       &          &          &          &          &          & 0.095    &          &          &          & -0.086   \\
           &          &          &          &          &          & (0.060)  &          &          &          & (0.082)  \\
Word2vec   &          &          &          &          &          &          & 0.090*   &          &          & -0.043   \\
           &          &          &          &          &          &          & (0.051)  &          &          & (0.059)  \\
SESTM      &          &          &          &          &          &          &          & 0.085    &          & -0.032   \\
           &          &          &          &          &          &          &          & (0.086)  &          & (0.089)  \\
LMMD       &          &          &          &          &          &          &          &          & 0.230*** & 0.190*** \\
           &          &          &          &          &          &          &          &          & (0.063)  & (0.060)  \\
\midrule
$N$        & 561 & 561 & 561 & 561 & 561 & 561 & 561 & 561 & 561 & 561 \\
Adj.\ $R^2$ & 0.080 & 0.023 & 0.049 & 0.088 & 0.085 & 0.006 & 0.006 & 0.005 & 0.041 & 0.162 \\
\bottomrule
\multicolumn{11}{l}{\scriptsize Newey-West standard errors (10 lags) in parentheses}\\
\multicolumn{11}{l}{\scriptsize $^{*}$ $p<0.10$, $^{**}$ $p<0.05$, $^{***}$ $p<0.01$}\\
\end{tabular*}
\end{center}
\footnotesize{Note: Same as Table~\ref{tab:rie_spanning_postcutoff}, but for value-weighted portfolios.}
\end{table}

\begin{table}[!htbp]
\begin{center}
\caption{Post-Cutoff Reverse Spanning Regressions across Text Representations (Equal-Weighted)\label{tab:reverse_spanning_postcutoff}}
\scriptsize
\setlength{\tabcolsep}{3pt}
\begin{tabular*}{\textwidth}{@{\extracolsep{\fill}}l*{9}{c}}
\toprule
 & ChatGPT & LLaMA3 & LLaMA2 & LLaMA & RoBERTa & BERT & Word2vec & SESTM & LMMD \\
\midrule
Alpha (\%)  & 0.163** & 0.250*** & 0.183*** & 0.187*** & 0.165*** & 0.096* & -0.028 & 0.106* & -0.006 \\
            & (0.069) & (0.064) & (0.064) & (0.064) & (0.058) & (0.051) & (0.047) & (0.058) & (0.040) \\
RIE         & 0.542*** & 0.513*** & 0.597*** & 0.505*** & 0.447*** & 0.495*** & 0.479*** & 0.330*** & 0.235* \\
            & (0.103) & (0.087) & (0.086) & (0.085) & (0.090) & (0.090) & (0.085) & (0.074) & (0.121) \\
\midrule
$N$         & 561 & 561 & 561 & 561 & 561 & 561 & 561 & 561 & 561 \\
Adj.\ $R^2$ & 0.165 & 0.164 & 0.210 & 0.162 & 0.125 & 0.182 & 0.194 & 0.099 & 0.063 \\
\bottomrule
\multicolumn{10}{l}{\scriptsize Newey-West standard errors (10 lags) in parentheses}\\
\multicolumn{10}{l}{\scriptsize $^{*}$ $p<0.10$, $^{**}$ $p<0.05$, $^{***}$ $p<0.01$}\\
\end{tabular*}
\end{center}
\footnotesize{Note: This table reports reverse spanning regressions of each text representation's equal-weighted long-short daily return, in percent, on the equal-weighted RIE long-short return in the post-cutoff sample, January 2024 through March 2026. The first six columns are flexible OSE and the final three are word-based benchmarks. Alpha is the intercept in percent per day.}
\end{table}

\begin{table}[!htbp]
\begin{center}
\caption{Post-Cutoff Reverse Spanning Regressions across Text Representations (Value-Weighted)\label{tab:reverse_spanning_postcutoff_vw}}
\scriptsize
\setlength{\tabcolsep}{3pt}
\begin{tabular*}{\textwidth}{@{\extracolsep{\fill}}l*{9}{c}}
\toprule
 & ChatGPT & LLaMA3 & LLaMA2 & LLaMA & RoBERTa & BERT & Word2vec & SESTM & LMMD \\
\midrule
Alpha (\%)  & 0.049 & -0.047 & 0.013 & 0.051 & -0.010 & -0.022 & 0.005 & -0.071 & -0.075 \\
            & (0.052) & (0.049) & (0.051) & (0.051) & (0.054) & (0.058) & (0.049) & (0.059) & (0.052) \\
RIE         & 0.303*** & 0.173** & 0.241** & 0.332*** & 0.297*** & 0.079 & 0.082 & 0.076 & 0.186*** \\
            & (0.086) & (0.080) & (0.100) & (0.091) & (0.068) & (0.051) & (0.050) & (0.075) & (0.066) \\
\midrule
$N$         & 561 & 561 & 561 & 561 & 561 & 561 & 561 & 561 & 561 \\
Adj.\ $R^2$ & 0.080 & 0.023 & 0.049 & 0.088 & 0.085 & 0.006 & 0.006 & 0.005 & 0.041 \\
\bottomrule
\multicolumn{10}{l}{\scriptsize Newey-West standard errors (10 lags) in parentheses}\\
\multicolumn{10}{l}{\scriptsize $^{*}$ $p<0.10$, $^{**}$ $p<0.05$, $^{***}$ $p<0.01$}\\
\end{tabular*}
\end{center}
\footnotesize{Note: Same as Table~\ref{tab:reverse_spanning_postcutoff}, but for value-weighted portfolios.}
\end{table}

\FloatBarrier
\section{Text Anonymization and Firm Identification\label{app:anonymization}}

We mask explicit identifiers before scoring news articles, prior-news summaries, and issuer-authored earnings releases with RIE. The procedure replaces company names, including abbreviations and ambiguous names, and masks product names, brands, references to individuals, and dates. Table~\ref{tab:example_transformations} illustrates these changes.

\begin{table}[!htbp]
  \begin{center}
  \scriptsize
  \renewcommand{\arraystretch}{1.2}
  \setlength{\tabcolsep}{4pt}
  \caption{Example Transformations}
  \label{tab:example_transformations}
  \resizebox{\textwidth}{!}{
    \begin{tabular}{lll}
      \toprule
      \textbf{Function} & \textbf{Before} & \textbf{After} \\
      \midrule
      Products & Microsoft introduces new \textbf{Windows} feature. & Microsoft introduces new \textbf{SOME\_PRODUCT} feature. \\
      Same Company Names & \textbf{Microsoft} corp (\textbf{MSFT.O}) announced earnings. & \textbf{SOME\_COMPANY} corp (\textbf{SOME\_COMPANY}) announced earnings. \\
      Similar Company Names & \textbf{Microsft} is rumored to launch a new device. & \textbf{SOME\_COMPANY} is rumored to launch a new device. \\
      Person Names & \textbf{Satya Nadella}, CEO of Microsoft, introduced ... & \textbf{SOME\_NAME}, CEO of Microsoft, introduced ... \\
      Year Info & The company expects growth in \textbf{2022}. & The company expects growth in \textbf{SOME\_YEAR}. \\
      Abbreviations & \textbf{G.S.} has announced a new investment initiative. & \textbf{SOME\_COMPANY} has announced a new investment initiative. \\
      \bottomrule
    \end{tabular}
  }
  \end{center}
 \footnotesize{Note: This table provides examples of the transformations applied to the text data during the anonymization process, including replacing company products, names, year information, and abbreviations.}
\end{table}

To measure how often the firm can still be identified from a masked article, we adapt the exercise of \citet{BREITUNG2025104007}. We give LLaMA 3.1 8B Instruct the following prompt.

\begin{quote}
\textit{``You are a financial analyst with expertise in recognizing companies based on news context, even when their names are masked. If you have potential leads regarding the company in question, output the company name without additional text. If you cannot identify the company, simply output `unknown'.''}
\end{quote}

On approximately 78\% of news articles, the model names a different firm or reports that the firm is unknown. Section~\ref{sec:anonymization} reports portfolio performance for this subset.

\FloatBarrier
\section{Constructing RIE for Earnings Releases\label{app:earnings_rie_construction}}

\subsection{Question-Library Generation Prompt\label{app:earnings_question_generation_prompt}}

We retained the first earnings library generated by Claude Fable 5 from the prompt below, without manual edits, and fixed it before estimating any return model (Section~\ref{sec:earnings_application}). Here the sole source is an issuer-authored Form 8-K Exhibit 99.1 earnings release. The prompt supplies the valuation, accounting, disclosure, and textual-analysis canon from which each question must derive; requires every question to be answerable from the current release alone, without prior releases, call transcripts, or external forecasts; defines the detection, economic-signal, and disclosure layers; requires a ``not disclosed / not applicable'' category in every categorical answer set; standardizes benchmarks and horizons; and specifies the output schema.

\begin{singlespace}
\lstinputlisting[
  basicstyle=\ttfamily\fontsize{7.2}{8.4}\selectfont,
  breaklines=true,
  breakatwhitespace=false,
  columns=fullflexible,
  keepspaces=true,
  showstringspaces=false,
  literate={—}{{---}}3
]{earnings_exhibit_question_library_prompt.txt}
\end{singlespace}

\FloatBarrier

\subsection{Question Library\label{app:earnings_question_library}}

Table~\ref{tab:earnings_question_library} reports the complete 100-question earnings library: 20 binary scope questions in layer A, 49 economic-signal questions in layer B, and 31 disclosure and processing questions in layer C. Dropping one reference answer per question gives 420 coordinates.

\begingroup
\scriptsize
\renewcommand{\arraystretch}{1.00}
\setlength{\tabcolsep}{2pt}

\begin{longtable}{p{1.65cm} p{0.40\linewidth} p{0.25\linewidth} p{0.21\linewidth}}
\caption{Complete Earnings-Announcement RIE Question Library}
\label{tab:earnings_question_library}\\
\toprule
Question ID & Question Text & Allowed Values & Source \\
\midrule
\endfirsthead

\multicolumn{4}{l}{\footnotesize \textbf{Table~\thetable}\ (continued)}\\
\toprule
Question ID & Question Text & Allowed Values & Source \\
\midrule
\endhead

\midrule
\multicolumn{4}{r}{\footnotesize\emph{Table continued on next page}}\\
\endfoot

\bottomrule
\endlastfoot
M01\_A01 & Does the release report realized revenue, operating earnings, EPS, or operating cash flow? & 0/1 & Damodaran / Koller et al. / Lipe \tabularnewline
M01\_B01 & Based on the results and comparisons presented in the release, what direction of realized revenue performance does the release imply? & \{not disclosed / not applicable, large deterioration, deterioration, neutral or offsetting, improvement, large improvement\} & Damodaran / Koller et al. \tabularnewline
M01\_B02 & Based on the results and comparisons presented in the release, what direction of realized operating earnings or EPS performance does the release imply? & \{not disclosed / not applicable, large deterioration, deterioration, neutral or offsetting, improvement, large improvement\} & Lipe / Francis-Schipper-Vincent \tabularnewline
M01\_B03 & Based on the cash-flow information presented in the release, what direction of realized operating cash flow or free cash flow performance does the release imply? & \{not disclosed / not applicable, large deterioration, deterioration, neutral or offsetting, improvement, large improvement\} & Damodaran / Koller et al. \tabularnewline
M01\_C01 & How clearly does the release decompose the reported bottom-line result into revenue, expense, margin, tax, and cash-flow components? & \{not disclosed / not applicable, not decomposed, weakly decomposed, moderately decomposed, clearly decomposed, highly detailed and quantitatively bridged\} & Lipe / Meursault \tabularnewline
M02\_A01 & Does the release discuss customer demand, unit volume, pricing, product mix, bookings, backlog, or customer growth? & 0/1 & Damodaran / Koller et al. / Porter \tabularnewline
M02\_B01 & What effect do the release-described demand, customer, or unit-volume developments imply for near-term revenue? & \{not disclosed / not applicable, large negative effect, negative effect, neutral or offsetting effect, positive effect, large positive effect\} & Koller et al. / Porter \tabularnewline
M02\_B02 & What effect do the release-described pricing and product-mix developments imply for near-term revenue and gross profit? & \{not disclosed / not applicable, large negative effect, negative effect, neutral or offsetting effect, positive effect, large positive effect\} & Koller et al. / Novy-Marx \tabularnewline
M02\_B03 & What do the release-described bookings, backlog, orders, subscriptions, or comparable leading demand indicators imply for expected near-term revenue? & \{not disclosed / not applicable, large downward implication, downward implication, neutral or offsetting implication, upward implication, large upward implication\} & Forward-looking operating-information literature / Meursault \tabularnewline
M02\_C01 & How specifically and quantitatively does the release separate revenue changes into price, volume, mix, bookings, backlog, and customer drivers? & \{not disclosed / not applicable, no usable separation, vague separation, moderate separation, specific separation, comprehensive quantified bridge\} & Bayesian learning / Meursault \tabularnewline
M03\_A01 & Does the release discuss gross margin, operating margin, input costs, labor costs, productivity, capacity utilization, or operating leverage? & 0/1 & Koller et al. / Novy-Marx / operating-leverage literature \tabularnewline
M03\_B01 & What direction of gross-margin performance is implied by the pricing, mix, input-cost, and production information presented in the release? & \{not disclosed / not applicable, large contraction, contraction, stable or offsetting, expansion, large expansion\} & Koller et al. / Novy-Marx \tabularnewline
M03\_B02 & What effect do the release-described operating-expense, productivity, or cost-control developments imply for near-term operating profitability? & \{not disclosed / not applicable, large negative effect, negative effect, neutral or offsetting effect, positive effect, large positive effect\} & Koller et al. / operating-leverage literature \tabularnewline
M03\_B03 & What effect do the release-described utilization, fixed-cost absorption, and operating-leverage developments imply for profit sensitivity to demand? & \{not disclosed / not applicable, much more adverse sensitivity, more adverse sensitivity, unchanged or offsetting sensitivity, more favorable sensitivity, much more favorable sensitivity\} & Operating-leverage literature \tabularnewline
M03\_C01 & How clearly and quantitatively does the release explain the bridge from revenue changes to gross margin and operating margin changes? & \{not disclosed / not applicable, no usable explanation, vague explanation, moderately specific explanation, specific quantified explanation, comprehensive quantified bridge\} & Baginski-Hassell-Kimbrough / Bayesian learning \tabularnewline
M04\_A01 & Does the release provide performance information by segment, product, geography, customer, supplier, or distribution channel? & 0/1 & Segment-disclosure research / customer-supplier links / industrial organization \tabularnewline
M04\_B01 & What net effect do the segment, product, and geographic developments described in the release imply for expected operating cash flows? & \{not disclosed / not applicable, large negative effect, negative effect, neutral or offsetting effect, positive effect, large positive effect\} & Segment-disclosure research \tabularnewline
M04\_B02 & What effect do the release-described customer, supplier, or channel concentrations imply for the durability and risk of future cash flows? & \{not disclosed / not applicable, large increase in concentration risk, increase in concentration risk, neutral or offsetting effect, reduction in concentration risk, large reduction in concentration risk\} & Customer-supplier links / industrial organization \tabularnewline
M04\_B03 & What do the cross-segment, cross-product, or cross-geography offsets described in the release imply for operating diversification? & \{not disclosed / not applicable, much weaker diversification, weaker diversification, unchanged or offsetting diversification, stronger diversification, much stronger diversification\} & Segment-disclosure research \tabularnewline
M04\_C01 & How sufficient is the release's disaggregation for identifying which segments, products, geographies, customers, suppliers, or channels drove the consolidated result? & \{not disclosed / not applicable, wholly insufficient, insufficient, moderately sufficient, sufficient, highly granular and decision-useful\} & Meursault / segment-disclosure research \tabularnewline
M05\_A01 & Does the release discuss recurring versus transitory performance, operating losses, restructuring charges, impairments, asset sales, tax items, litigation items, or other unusual gains or expenses? & 0/1 & Freeman-Ohlson-Penman / Fairfield-Sweeney-Yohn \tabularnewline
M05\_B01 & Based on the explanations in the release, how recurring or transitory is the reported earnings result? & \{not disclosed / not applicable, almost entirely transitory, mostly transitory, mixed recurring and transitory, mostly recurring, almost entirely recurring\} & Freeman-Ohlson-Penman / Fairfield et al. \tabularnewline
M05\_B02 & What effect do the unusual gains, charges, impairments, tax items, asset sales, or litigation items described in the release have on reported earnings? & \{not disclosed / not applicable, substantially depress reported earnings, moderately depress reported earnings, neutral or offsetting effect, moderately boost reported earnings, substantially boost reported earnings\} & Penman / earnings-quality literature \tabularnewline
M05\_B03 & What does the release imply about the persistence of current operating losses or the durability of an operating recovery? & \{not disclosed / not applicable, losses likely to intensify or recovery likely to reverse, losses likely to persist or recovery looks fragile, mixed or indeterminate persistence, losses likely to narrow or recovery looks durable, losses likely to end or recovery looks highly durable\} & Fairfield-Sweeney-Yohn / Penman \tabularnewline
M05\_C01 & How clearly does the release separate recurring operating performance from transitory, unusual, or nonoperating items? & \{not disclosed / not applicable, not separated, weakly separated, moderately separated, clearly separated, fully reconciled and quantitatively isolated\} & Earnings-quality literature / Meursault \tabularnewline
M06\_A01 & Does the release discuss operating cash flow, free cash flow, receivables, inventory, payables, deferred revenue, capitalization, or other non-cash earnings components? & 0/1 & Sloan / Dechow-Dichev / Richardson et al. \tabularnewline
M06\_B01 & What does the release imply about the conversion of reported earnings into operating cash flow? & \{not disclosed / not applicable, very weak conversion, weak conversion, moderate or mixed conversion, strong conversion, very strong conversion\} & Sloan / Dechow-Dichev \tabularnewline
M06\_B02 & What effect do the receivables, inventory, payables, deferred-revenue, or other working-capital developments described in the release imply for near-term cash flow and operating health? & \{not disclosed / not applicable, large negative effect, negative effect, neutral or offsetting effect, positive effect, large positive effect\} & Dechow-Dichev / Richardson et al. \tabularnewline
M06\_B03 & What do the release-described capitalization choices, non-cash gains, or other accrual-dependent items imply for the quality of reported earnings? & \{not disclosed / not applicable, much lower earnings quality, lower earnings quality, neutral or offsetting implication, higher earnings quality, much higher earnings quality\} & Sloan / Richardson et al. \tabularnewline
M06\_C01 & How clearly and quantitatively does the release reconcile reported earnings to operating cash flow or free cash flow? & \{not disclosed / not applicable, no usable reconciliation, weak reconciliation, moderate reconciliation, clear quantified reconciliation, comprehensive driver-level reconciliation\} & Dechow-Dichev / Bayesian learning \tabularnewline
M07\_A01 & Does the release present a non-GAAP performance measure or a GAAP-to-non-GAAP reconciliation? & 0/1 & Bradshaw-Sloan / Bhattacharya et al. / Bowen-Davis-Matsumoto \tabularnewline
M07\_B01 & Based on the nature and explanation of the exclusions presented in the release, how recurring are the costs or gains excluded from non-GAAP performance? & \{not disclosed / not applicable, almost entirely nonrecurring, mostly nonrecurring, mixed recurring and nonrecurring, mostly recurring, almost entirely recurring\} & Doyle-Lundholm-Soliman / Bradshaw-Sloan \tabularnewline
M07\_B02 & How economically material are the costs or gains excluded from the release's non-GAAP performance measures? & \{not disclosed / not applicable, immaterial, small, moderate, large, extremely large\} & Bhattacharya et al. / Bowen-Davis-Matsumoto \tabularnewline
M07\_C01 & How complete and decision-useful is the release's reconciliation between each non-GAAP measure and the corresponding GAAP measure? & \{not disclosed / not applicable, absent or unusable, incomplete, moderately complete, complete, comprehensive and economically explained\} & Bradshaw-Sloan / Bhattacharya et al. \tabularnewline
M07\_C02 & How prominently does the release emphasize non-GAAP performance relative to the corresponding GAAP performance? & \{not disclosed / not applicable, GAAP far more prominent, GAAP more prominent, balanced prominence, non-GAAP more prominent, non-GAAP far more prominent\} & Bowen-Davis-Matsumoto / Bradshaw-Sloan \tabularnewline
M08\_A01 & Does the release provide formal guidance, a qualitative outlook, forecast ranges, forecast assumptions, or scenario conditions? & 0/1 & Verrecchia / Dye / Skinner / management-forecast literature \tabularnewline
M08\_B01 & What direction of near-term revenue or demand does the release's guidance or substantive outlook imply? & \{not disclosed / not applicable, large downward implication, downward implication, neutral or offsetting implication, upward implication, large upward implication\} & Verrecchia / management-guidance literature \tabularnewline
M08\_B02 & What direction of near-term margin, earnings, or cash-flow performance does the release's guidance or substantive outlook imply? & \{not disclosed / not applicable, large downward implication, downward implication, neutral or offsetting implication, upward implication, large upward implication\} & Management-forecast literature / Koller et al. \tabularnewline
M08\_B03 & When the release explicitly compares current guidance with prior guidance, what revision does it report? & \{not disclosed / not applicable, large downward revision, downward revision, reaffirmed or unchanged, upward revision, large upward revision\} & Verrecchia / management-guidance literature \tabularnewline
M08\_C01 & How precise, quantitatively supported, and assumption-specific is the release's guidance or substantive outlook? & \{not disclosed / not applicable, very vague and unsupported, vague, moderately precise, precise and supported, highly precise with ranges assumptions and sensitivities\} & Baginski-Conrad-Hassell / Pownall-Waymire / Hutton-Miller-Skinner \tabularnewline
M09\_A01 & Does the release explicitly compare realized results or current guidance with analyst expectations, prior guidance, or peer benchmarks? & 0/1 & Ball-Brown / Bernard-Thomas / Schrand-Walther \tabularnewline
M09\_B01 & When the release states analyst expectations, how does reported revenue compare with those expectations? & \{not disclosed / not applicable, far below expectations, below expectations, in line with expectations, above expectations, far above expectations\} & Ball-Brown / Bernard-Thomas \tabularnewline
M09\_B02 & When the release states analyst expectations, how do reported earnings or EPS compare with those expectations? & \{not disclosed / not applicable, far below expectations, below expectations, in line with expectations, above expectations, far above expectations\} & Ball-Brown / Bernard-Thomas \tabularnewline
M09\_B03 & When the release states analyst expectations for forward guidance, how does current guidance compare with those expectations? & \{not disclosed / not applicable, far below expectations, below expectations, in line with expectations, above expectations, far above expectations\} & Management-forecast literature / Bernard-Thomas \tabularnewline
M09\_C01 & When the release presents multiple explicit performance benchmarks, how balanced is its emphasis on favorable and unfavorable comparisons? & \{not disclosed / not applicable, strongly emphasizes unfavorable comparisons, somewhat emphasizes unfavorable comparisons, balanced emphasis, somewhat emphasizes favorable comparisons, strongly emphasizes favorable comparisons\} & Schrand-Walther / Krische \tabularnewline
M10\_A01 & Does the release discuss capital expenditures, capacity expansion, R\&D, acquisitions, divestitures, restructuring, strategic reviews, or other capital-allocation actions? & 0/1 & Koller et al. / Jensen / q-theory / Myers real options \tabularnewline
M10\_B01 & Based on the demand rationale, expected benefits, return thresholds, synergies, or strategic fit stated in the release, what value-creation implication does the announced investment or transaction have? & \{not disclosed / not applicable, strongly value-destructive implication, value-destructive implication, neutral or uncertain implication, value-creating implication, strongly value-creating implication\} & Koller et al. / economic-value-added framework / Jensen \tabularnewline
M10\_B02 & What effect do the capital expenditures, acquisitions, restructuring programs, or other investments described in the release imply for near-term free cash flow? & \{not disclosed / not applicable, large negative effect, negative effect, neutral or offsetting effect, positive effect, large positive effect\} & Discounted-cash-flow valuation / q-theory \tabularnewline
M10\_B03 & What effect do the announced investments, divestitures, product expansions, or strategic actions imply for the firm's long-run growth options and strategic flexibility? & \{not disclosed / not applicable, large reduction, reduction, neutral or offsetting effect, increase, large increase\} & Myers / Dixit-Pindyck \tabularnewline
M10\_C01 & How specifically and quantitatively does the release explain the economic rationale, expected benefits, costs, timing, and risks of its major capital-allocation actions? & \{not disclosed / not applicable, no usable rationale, vague rationale, moderately specific rationale, specific quantified rationale, comprehensive economics and milestones\} & Disclosure theory / Jensen / Bayesian learning \tabularnewline
M11\_A01 & Does the release discuss cash balances, cash burn, debt, maturities, covenants, interest expense, refinancing, credit ratings, or access to capital? & 0/1 & Merton / Altman / Ohlson / Brealey-Myers-Allen \tabularnewline
M11\_B01 & What do the cash-balance, cash-burn, borrowing-capacity, and funding-access developments described in the release imply for liquidity and financial flexibility? & \{not disclosed / not applicable, much weaker liquidity, weaker liquidity, neutral or offsetting effect, stronger liquidity, much stronger liquidity\} & Brealey-Myers-Allen / Altman \tabularnewline
M11\_B02 & What do the leverage, interest-expense, refinancing, and credit-rating developments described in the release imply for financial risk? & \{not disclosed / not applicable, much lower financial risk, lower financial risk, neutral or offsetting effect, higher financial risk, much higher financial risk\} & Merton / Ohlson / Altman \tabularnewline
M11\_B03 & What do the debt-maturity and covenant developments described in the release imply for near-term funding pressure? & \{not disclosed / not applicable, much lower pressure, lower pressure, neutral or offsetting pressure, higher pressure, much higher pressure\} & Structural credit and bankruptcy-prediction frameworks \tabularnewline
M11\_C01 & How specifically and quantitatively does the release disclose liquidity sources, debt maturities, covenant conditions, refinancing needs, and funding contingencies? & \{not disclosed / not applicable, no usable detail, limited detail, moderate detail, specific quantified detail, comprehensive maturity and contingency detail\} & Credit-risk disclosure / Bayesian learning \tabularnewline
M12\_A01 & Does the release discuss equity issuance, share-based dilution, debt issuance, refinancing, repurchases, dividends, or changes in payout policy? & 0/1 & Myers-Majluf / Lintner / Jensen / repurchase literature \tabularnewline
M12\_B01 & What do the equity issuance, convertible financing, or share-based compensation developments described in the release imply for dilution of existing shareholders? & \{not disclosed / not applicable, large reduction in dilution pressure, reduction in dilution pressure, neutral or offsetting effect, increase in dilution pressure, large increase in dilution pressure\} & Myers-Majluf / capital-structure literature \tabularnewline
M12\_B02 & What do the dividend and share-repurchase actions described in the release imply for the sustainability of capital returns? & \{not disclosed / not applicable, much less sustainable, less sustainable, unchanged or mixed sustainability, more sustainable, much more sustainable\} & Lintner / payout-signaling literature / Jensen \tabularnewline
M12\_B03 & What net effect do the financing choices described in the release imply for the firm's future financial flexibility? & \{not disclosed / not applicable, large reduction, reduction, neutral or offsetting effect, increase, large increase\} & Myers-Majluf / Brealey-Myers-Allen \tabularnewline
M12\_C01 & How specifically does the release explain the rationale, size, timing, and intended use of financing or payout actions? & \{not disclosed / not applicable, no usable explanation, vague explanation, moderately specific explanation, specific quantified explanation, comprehensive rationale and use-of-funds detail\} & Disclosure theory / payout-signaling literature \tabularnewline
M13\_A01 & Does the release discuss pricing power, market share, customer retention, churn, recurring revenue, customer acquisition cost, lifetime value, average revenue per user, take rate, or customer concentration? & 0/1 & Porter / industrial organization / unit-economics frameworks \tabularnewline
M13\_B01 & What do the pricing-power, market-share, competitive-intensity, and substitution developments described in the release imply for the firm's competitive position? & \{not disclosed / not applicable, much weaker position, weaker position, neutral or offsetting effect, stronger position, much stronger position\} & Porter / industrial organization \tabularnewline
M13\_B02 & What do the retention, churn, renewal, recurring-revenue, or customer-concentration developments described in the release imply for revenue durability? & \{not disclosed / not applicable, much lower durability, lower durability, neutral or offsetting implication, higher durability, much higher durability\} & Unit-economics and platform-valuation frameworks \tabularnewline
M13\_B03 & What do the customer-acquisition cost, lifetime value, average revenue per user, take rate, or comparable unit-economics developments described in the release imply for customer profitability? & \{not disclosed / not applicable, much worse unit economics, worse unit economics, neutral or offsetting unit economics, better unit economics, much better unit economics\} & Unit-economics frameworks \tabularnewline
M13\_C01 & How specifically and quantitatively does the release support its claims about pricing power, retention, market share, and customer unit economics? & \{not disclosed / not applicable, unsupported claims, weak support, moderate support, specific quantitative support, comprehensive cohort or unit-level support\} & Bayesian learning / Porter \tabularnewline
M14\_A01 & Does the release discuss product pipelines, launches, regulatory milestones, patents, software, data, brand, human capital, network effects, platform expansion, or R\&D productivity? & 0/1 & Myers / Dixit-Pindyck / Peters-Taylor / Lev \tabularnewline
M14\_B01 & What effect do the product, platform, regulatory, or commercialization milestones described in the release imply for long-run growth options? & \{not disclosed / not applicable, large reduction, reduction, neutral or offsetting effect, increase, large increase\} & Myers / Dixit-Pindyck \tabularnewline
M14\_B02 & What do the R\&D output, product-development, software, data, patent, or other intangible-investment developments described in the release imply for innovation productivity? & \{not disclosed / not applicable, much lower productivity, lower productivity, neutral or offsetting implication, higher productivity, much higher productivity\} & Peters-Taylor / Lev \tabularnewline
M14\_B03 & What do the release-described options to expand, delay, scale, partner, license, or abandon projects imply for strategic flexibility? & \{not disclosed / not applicable, large reduction, reduction, neutral or offsetting effect, increase, large increase\} & Myers / Dixit-Pindyck \tabularnewline
M14\_C01 & How specific, measurable, and externally verifiable are the release's innovation milestones, development timelines, and commercialization claims? & \{not disclosed / not applicable, vague and unverifiable, weakly specified, moderately specified, specific and measurable, highly specific with dated verifiable milestones\} & Bayesian learning / growth-options disclosure \tabularnewline
M15\_A01 & Does the release discuss industry demand, competition, inflation, interest rates, foreign exchange, commodity prices, labor markets, recession exposure, or credit conditions? & 0/1 & Porter / macro-finance / international asset pricing \tabularnewline
M15\_B01 & What effect do the industry-demand, recession, employment, or end-market conditions described in the release imply for near-term operating cash flows? & \{not disclosed / not applicable, large negative effect, negative effect, neutral or offsetting effect, positive effect, large positive effect\} & Macro-finance / Porter \tabularnewline
M15\_B02 & What effect do the inflation, labor-cost, commodity-cost, or supply-condition developments described in the release imply for operating margins? & \{not disclosed / not applicable, large negative effect, negative effect, neutral or offsetting effect, positive effect, large positive effect\} & Porter / macro-finance \tabularnewline
M15\_B03 & What effect do the foreign-exchange, interest-rate, or credit-condition developments described in the release imply for cash flows and financial risk? & \{not disclosed / not applicable, large adverse effect, adverse effect, neutral or offsetting effect, favorable effect, large favorable effect\} & International asset pricing / corporate-finance theory \tabularnewline
M15\_C01 & How specifically and quantitatively does the release identify its exposure, sensitivity, and pass-through response to industry, macroeconomic, FX, commodity, labor, or rate conditions? & \{not disclosed / not applicable, no usable detail, vague detail, moderate detail, specific quantified exposure, comprehensive sensitivity and mitigation detail\} & Bayesian learning / macro-finance disclosure \tabularnewline
M16\_A01 & Does the release discuss litigation, investigations, fines, antitrust, licensing, regulation, tariffs, sanctions, export controls, trade restrictions, political developments, or geopolitical disruptions? & 0/1 & Litigation-risk research / regulatory economics / political-risk asset pricing \tabularnewline
M16\_B01 & What effect do the legal, regulatory, political, or geopolitical developments described in the release imply for expected operating cash flows? & \{not disclosed / not applicable, large negative effect, negative effect, neutral or offsetting effect, positive effect, large positive effect\} & Litigation-risk research / regulatory economics \tabularnewline
M16\_B02 & What effect do the described legal, regulatory, political, or geopolitical developments imply for operating flexibility and long-run growth options? & \{not disclosed / not applicable, large reduction, reduction, neutral or offsetting effect, increase, large increase\} & Regulatory economics / real-options theory \tabularnewline
M16\_B03 & What do the legal, regulatory, political, or geopolitical developments described in the release imply for uncertainty and tail risk? & \{not disclosed / not applicable, much lower risk, lower risk, neutral or offsetting effect, higher risk, much higher risk\} & Political-risk asset pricing / litigation-risk research \tabularnewline
M16\_C01 & How specifically does the release quantify the status, potential exposure, timing, contingencies, and mitigation of material legal, regulatory, political, or geopolitical developments? & \{not disclosed / not applicable, no usable detail, vague status only, moderate detail, specific exposure and timing, comprehensive scenario and mitigation detail\} & Disclosure-credibility research / Bayesian learning \tabularnewline
M17\_A01 & Does the release provide causal explanations for performance or explicitly select among year-over-year, sequential, prior-guidance, adjusted, expectation, or peer benchmarks? & 0/1 & Baginski-Hassell-Kimbrough / Schrand-Walther / Krische \tabularnewline
M17\_B01 & Based on the causes stated in the release, how persistent are the main drivers of the reported performance? & \{not disclosed / not applicable, highly transitory, mostly transitory, mixed persistence, mostly persistent, highly persistent\} & Baginski-Hassell-Kimbrough / earnings-persistence literature \tabularnewline
M17\_B02 & Based on the causes stated in the release, how controllable by the firm are the main drivers of future operating performance? & \{not disclosed / not applicable, largely uncontrollable, mostly uncontrollable, mixed controllability, mostly controllable, largely controllable\} & Attribution research / Wu et al. \tabularnewline
M17\_C01 & How balanced is the release's attribution of favorable and unfavorable outcomes between internal actions and external conditions? & \{not disclosed / not applicable, highly asymmetric attribution, materially asymmetric attribution, mixed or moderately balanced attribution, mostly balanced attribution, highly balanced attribution\} & Attribution and impression-management research \tabularnewline
M17\_C02 & When the release states multiple available comparisons for the same performance item, how favorable is the benchmark receiving the greatest emphasis relative to the alternatives disclosed within the release? & \{not disclosed / not applicable, much less favorable than alternatives, less favorable than alternatives, similarly favorable, more favorable than alternatives, much more favorable than alternatives\} & Schrand-Walther / Krische \tabularnewline
M18\_A01 & Does the release use headline metrics, first-page highlights, repeated performance claims, prominent tables, or executive quotations to emphasize information? & 0/1 & Hirshleifer-Teoh / Bowen-Davis-Matsumoto / Meursault \tabularnewline
M18\_C01 & How closely do the headline and opening highlights align with the economically most material results and outlook information presented elsewhere in the release? & \{not disclosed / not applicable, strongly misaligned, somewhat misaligned, mixed alignment, mostly aligned, strongly aligned\} & Hirshleifer-Teoh / Meursault \tabularnewline
M18\_C02 & How prominently are material adverse results, risks, or guidance changes placed within the release? & \{not disclosed / not applicable, deeply buried, relatively buried, neutrally placed, relatively prominent, highly prominent\} & Limited-attention literature / impression-management research \tabularnewline
M18\_C03 & How balanced is the release's repetition and emphasis of favorable versus unfavorable operating metrics? & \{not disclosed / not applicable, strongly favors unfavorable metrics, somewhat favors unfavorable metrics, balanced emphasis, somewhat favors favorable metrics, strongly favors favorable metrics\} & Bowen-Davis-Matsumoto / Huang-Teoh-Zhang \tabularnewline
M18\_C04 & How substantive are the executive quotations in explaining operating drivers, future implications, and measurable actions rather than providing ceremonial or promotional language? & \{not disclosed / not applicable, purely ceremonial or promotional, mostly ceremonial, mixed substance, mostly substantive, highly substantive and operationally specific\} & Meursault / disclosure-salience research \tabularnewline
M19\_A01 & Does the release contain substantive narrative language sufficient to assess outlook tone, uncertainty, readability, or disclosure complexity beyond standard safe-harbor language? & 0/1 & Davis-Piger-Sedor / Henry / Loughran-McDonald / Li \tabularnewline
M19\_C01 & How pessimistic or optimistic is the release's substantive outlook language after excluding standard safe-harbor and generic promotional wording? & \{not disclosed / not applicable, strongly pessimistic, somewhat pessimistic, balanced or mixed, somewhat optimistic, strongly optimistic\} & Davis-Piger-Sedor / Henry / Loughran-McDonald \tabularnewline
M19\_C02 & How much observable uncertainty, hedging, conditionality, or weak modal language appears in the release's substantive discussion of future operations? & \{not disclosed / not applicable, very low uncertainty language, low uncertainty language, moderate uncertainty language, high uncertainty language, very high uncertainty language\} & Loughran-McDonald / disclosure-uncertainty research \tabularnewline
M19\_C03 & How difficult is the substantive economic content of the release to read and integrate because of sentence structure, jargon, accounting detail, cross-references, or multi-segment interactions? & \{not disclosed / not applicable, very easy to process, easy to process, moderately difficult, difficult to process, very difficult to process\} & Li / Rennekamp / limited-attention research \tabularnewline
M19\_C04 & How dominated is the release by generic boilerplate, legal disclaimers, standard non-GAAP definitions, or ceremonial corporate language relative to substantive operating information? & \{not disclosed / not applicable, minimally dominated, slightly dominated, moderately dominated, heavily dominated, overwhelmingly dominated\} & Li / Loughran-McDonald \tabularnewline
M20\_A01 & Does the release present numerical and narrative evidence, current results and outlook, or multiple operating signals that can be assessed for agreement or inconsistency? & 0/1 & Bayesian signal extraction / Meursault / Wu et al. \tabularnewline
M20\_C01 & How consistent is the qualitative narrative with the numerical results presented within the same release? & \{not disclosed / not applicable, strongly inconsistent, somewhat inconsistent, mixed or unclear, mostly consistent, strongly consistent\} & Bayesian learning / Meursault / Wu et al. \tabularnewline
M20\_C02 & How consistent are the release's realized results with its formal guidance or substantive forward-looking operating discussion? & \{not disclosed / not applicable, strongly conflicting, somewhat conflicting, mixed or unresolved, mostly consistent, strongly consistent\} & Bayesian signal extraction / disclosure-credibility research \tabularnewline
M20\_C03 & How much ambiguity remains after jointly considering the release's numerical results, segment trends, causal explanations, and outlook? & \{not disclosed / not applicable, very low ambiguity, low ambiguity, moderate ambiguity, high ambiguity, very high ambiguity\} & Disagreement literature / Bayesian signal extraction \tabularnewline
M20\_C04 & How difficult is it to translate the release's combined hard and soft information into a coherent revision to expected earnings or operating cash flows? & \{not disclosed / not applicable, very easy to translate, easy to translate, moderately difficult, difficult to translate, very difficult to translate\} & Hong-Stein / Hirshleifer-Teoh / Bernard-Thomas \tabularnewline

\end{longtable}
\endgroup

\FloatBarrier

\subsection{Extraction Prompt\label{app:prompt_details_earnings}}

We use the same probability readout as for news (Appendix~\ref{app:prompt_details}) and score each earnings release using only its own text. The release text is anonymized with the procedure of Appendix~\ref{app:anonymization} before it enters the prompt. The example below uses question M06\_B01 from the earnings library.

\begin{verbatim}
You are a financial assistant. Read the earnings announcement and answer
the question. Choose exactly one option.

Question: What does the release imply about the conversion of reported
earnings into operating cash flow?

Options:
A. not disclosed / not applicable
B. very weak conversion
C. weak conversion
D. moderate or mixed conversion
E. strong conversion
F. very strong conversion

Earnings Announcement:
{earnings release text}

Answer:
\end{verbatim}

\FloatBarrier
\section{Additional Earnings-Announcement Results\label{app:earnings_additional_results}}

This appendix supplements Section~\ref{sec:earnings_application}. Appendix~\ref{app:earnings_full_sample} reports additional full-sample results, and Appendix~\ref{app:earnings_post_cutoff} repeats the incremental-information regressions and double sorts for the 2024--2025 post-cutoff sample.

\subsection{Full-Sample Results\label{app:earnings_full_sample}}

\begin{figure}[t!]
\begin{center}
\caption{Post-Earnings-Announcement Drift by RIE Textual Surprise and SUE\label{fig:earnings_pead_spreads}}
\includegraphics[width=0.82\textwidth]{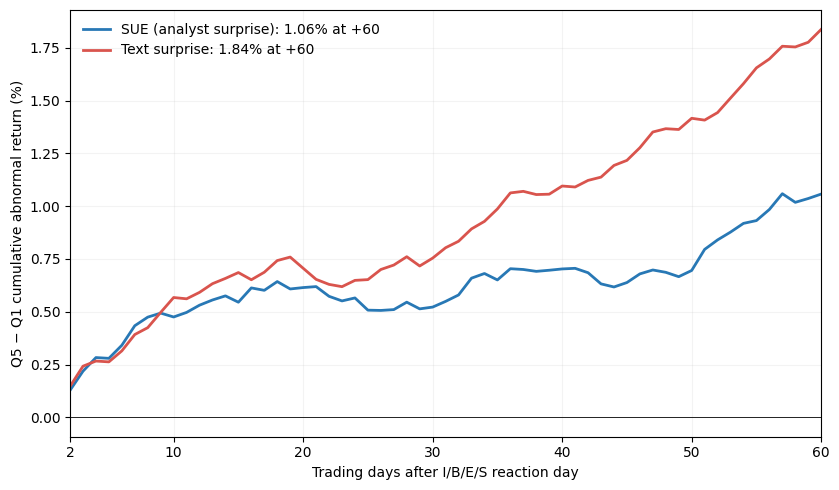}
\end{center}
\footnotesize{Note: This figure plots the top-minus-bottom quintile spread in equal-weighted cumulative abnormal returns, in percent, from Day$+2$ through day $k$. The red line sorts on RIE textual surprise, and the blue line sorts on SUE. Day 0 is the I/B/E/S reaction day.}
\end{figure}

\begin{figure}[!htbp]
\begin{center}
\caption{Decile Paths of Post-Earnings-Announcement Drift\label{fig:earnings_pead_decile_fans}}
\noindent\hspace*{0.05\textwidth}\makebox[0.46\textwidth]{\small Panel A: SUE}\makebox[0.49\textwidth]{\small Panel B: RIE textual surprise}\par
\vspace{0.3em}
\includegraphics[width=\textwidth]{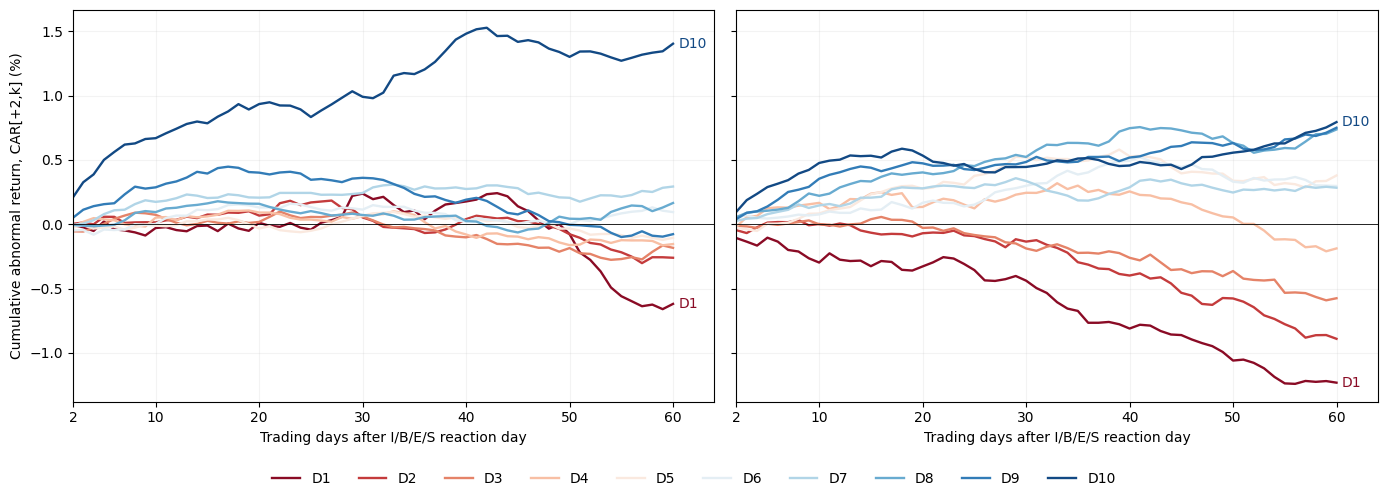}
\end{center}
\footnotesize{Note: This figure plots equal-weighted mean cumulative abnormal returns, $\mathrm{CAR}[+2,k]$, in percent, for individual surprise deciles. Panel A sorts on SUE and Panel B on RIE textual surprise. Colors run from red for the lowest decile (D1) to blue for the highest (D10). Day 0 is the I/B/E/S reaction day.}
\end{figure}

Figure~\ref{fig:earnings_pead_spreads} reports the highest-minus-lowest quintile spreads for numerical and textual surprise. Figure~\ref{fig:earnings_pead_decile_fans} shows the individual decile return paths. Table~\ref{tab:earnings_incremental_deciles} allows the relation between numerical surprise and subsequent returns to vary across SUE deciles.

On the matched release sample, the highest-minus-lowest SUE quintile spread rises from 0.279 percentage points at Day$+5$ to 1.057 percentage points at Day$+60$. Numerical earnings news therefore continues to rank subsequent abnormal returns in this sample.

The RIE textual-surprise spread is similar initially, at 0.263 percentage points at Day$+5$, and is larger from Day$+10$ onward: 0.567 versus 0.475 percentage points at Day$+10$, 0.706 versus 0.614 at Day$+20$, and 1.837 versus 1.057 at Day$+60$. These point estimates connect the release-based measurements to the textual drift documented by \citet{demersvega2010soft,meursault2023peadtxt}. The figure establishes that the broader announcement attributes summarized by RIE carry information about returns realized well after the release, and that this content accumulates through the drift window rather than dissipating after the initial response. The decile paths in Figure~\ref{fig:earnings_pead_decile_fans} show that SUE drift is concentrated in its highest decile, whereas RIE separates both negative- and positive-drift portfolios, with intermediate deciles crossing rather than ranking monotonically.

\FloatBarrier

\FloatBarrier

\begin{table}[!htbp]
\begin{center}
\caption{Incremental Textual Information with SUE Decile Indicators\label{tab:earnings_incremental_deciles}}
\fontsize{9}{11}\selectfont
\begin{tabular*}{\textwidth}{@{\extracolsep{\fill}}lcccc}
\toprule
 & (1) & (2) & (3) & (4) \\
 & SUE only & RIE only & Joint & $+\,\mathrm{CAR}[0,1]$ \\
\midrule
RIE textual surprise &  & 0.275$^{***}$ & 0.262$^{***}$ & 0.267$^{***}$ \\
 &  & (0.058) & (0.056) & (0.054) \\
SUE D2 (vs. D1) & 0.287 &  & 0.219 & 0.225 \\
 & (0.504) &  & (0.501) & (0.494) \\
SUE D3 (vs. D1) & 0.298 &  & 0.130 & 0.140 \\
 & (0.598) &  & (0.589) & (0.577) \\
SUE D4 (vs. D1) & 0.385 &  & 0.099 & 0.115 \\
 & (0.568) &  & (0.558) & (0.553) \\
SUE D5 (vs. D1) & 0.403 &  & 0.020 & 0.040 \\
 & (0.643) &  & (0.620) & (0.613) \\
SUE D6 (vs. D1) & 0.596 &  & 0.148 & 0.173 \\
 & (0.649) &  & (0.628) & (0.617) \\
SUE D7 (vs. D1) & 0.743 &  & 0.271 & 0.301 \\
 & (0.620) &  & (0.585) & (0.570) \\
SUE D8 (vs. D1) & 0.651 &  & 0.160 & 0.194 \\
 & (0.632) &  & (0.602) & (0.580) \\
SUE D9 (vs. D1) & 0.420 &  & -0.076 & -0.036 \\
 & (0.597) &  & (0.577) & (0.561) \\
SUE D10 (vs. D1) & 2.000$^{***}$ &  & 1.538$^{**}$ & 1.588$^{**}$ \\
 & (0.679) &  & (0.677) & (0.673) \\
Realized $\mathrm{CAR}[0,1]$ &  &  &  & -0.006 \\
 &  &  &  & (0.018) \\
\midrule
Pre-announcement controls & \checkmark & \checkmark & \checkmark & \checkmark \\
Announcement-quarter fixed effects & \checkmark & \checkmark & \checkmark & \checkmark \\
$N$ & 120{,}331 & 120{,}331 & 120{,}331 & 120{,}331 \\
Adj.\ $R^2$ & 0.002 & 0.003 & 0.003 & 0.003 \\
\bottomrule
\multicolumn{5}{l}{\scriptsize Standard errors in parentheses, two-way clustered by firm and announcement quarter}\\
\multicolumn{5}{l}{\scriptsize $^{*}$ $p<0.10$, $^{**}$ $p<0.05$, $^{***}$ $p<0.01$}\\
\end{tabular*}
\end{center}
\footnotesize{Note: This table reports regressions of $\mathrm{CAR}[+2,+60]$ on SUE decile indicators, RIE textual surprise, and the realized announcement return, $\mathrm{CAR}[0,1]$. SUE deciles use immediately preceding announcement-calendar-quarter breakpoints, and decile 1 is omitted. RIE textual surprise is the out-of-sample RIE prediction of $\mathrm{CAR}[0,1]$. Pre-announcement controls are the four characteristics defined in Section~\ref{sec:earnings_data}. CARs and textual surprise are expressed in percentage points.}
\end{table}
\FloatBarrier

\FloatBarrier
\subsection{Post-Cutoff Results\label{app:earnings_post_cutoff}}

This subsection supports Section~\ref{sec:earnings_post_cutoff}. RIE coordinates for earnings releases are extracted using LLaMA 3.1 8B Instruct, the same model as news RIE, whose documented pretraining data end in December 2023. We restrict evaluation to I/B/E/S announcement dates after December 31, 2023. The sample contains 17,598 announcements from January 3, 2024, through December 22, 2025; requiring complete controls leaves 17,504 observations. Forecasts, event weights, return windows, and historical prior-quarter classifications are retained from the full-sample analysis. These results evaluate predictive information after the model's cutoff without estimating the amount of historical leakage.

\begin{figure}[!htbp]
\begin{center}
\caption{Post-Cutoff Independent Textual-Surprise and SUE Double Sort\label{fig:earnings_post_cutoff_double_sort}}
\includegraphics[width=0.85\textwidth]{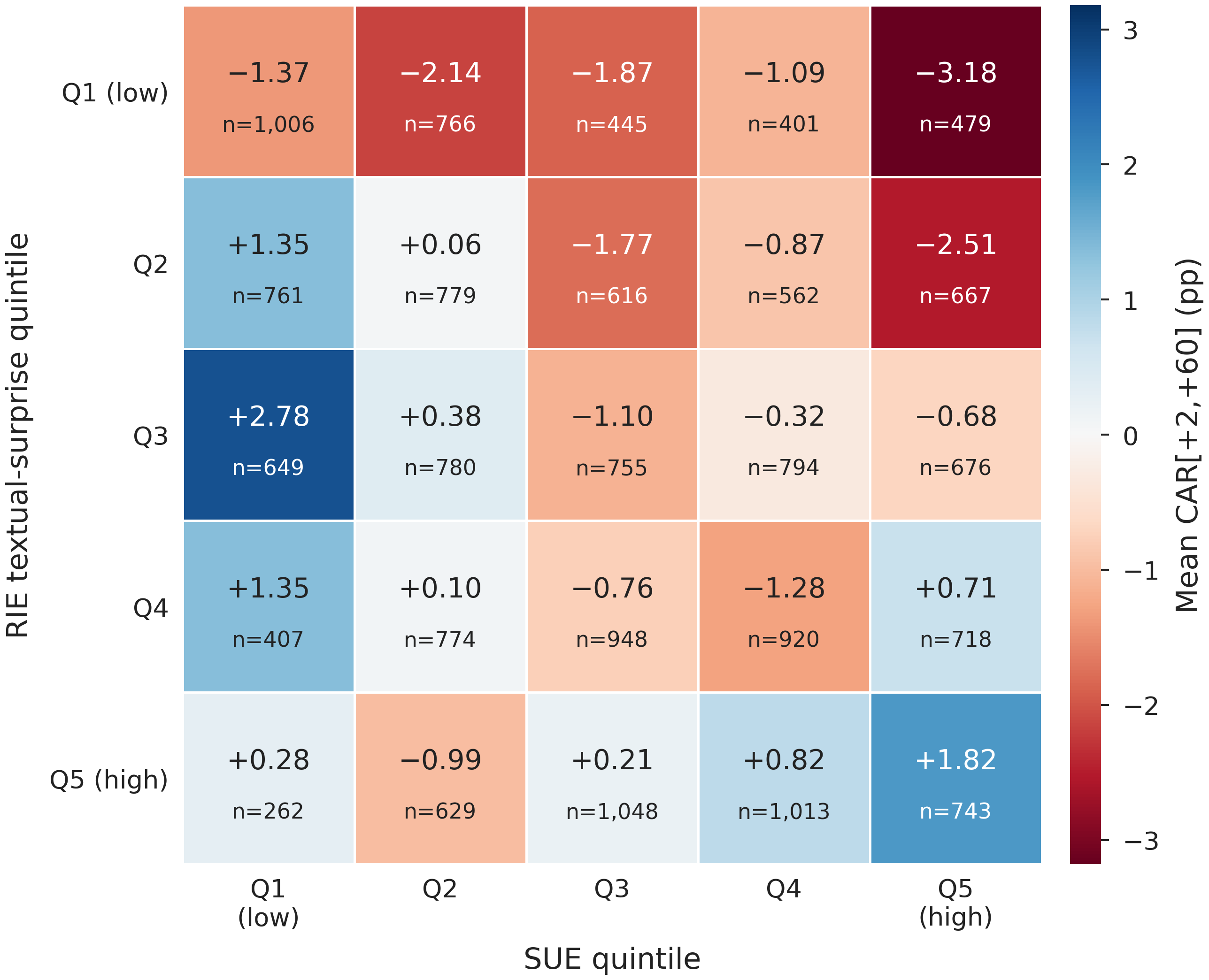}
\end{center}
\footnotesize{Note: This figure reports independent RIE textual-surprise $\times$ SUE quintile portfolios for the 2024--2025 post-cutoff sample. Rows are RIE quintiles and columns are SUE quintiles, each ordered from low (Q1) to high (Q5). Each cell reports the equal-weighted mean $\mathrm{CAR}[+2,+60]$ in percentage points and the number of announcements.}
\end{figure}

\begin{figure}[!htbp]
\begin{center}
\caption{Post-Cutoff Announcement Drift across Economic Modules\label{fig:earnings_post_cutoff_modules}}
\includegraphics[width=\textwidth]{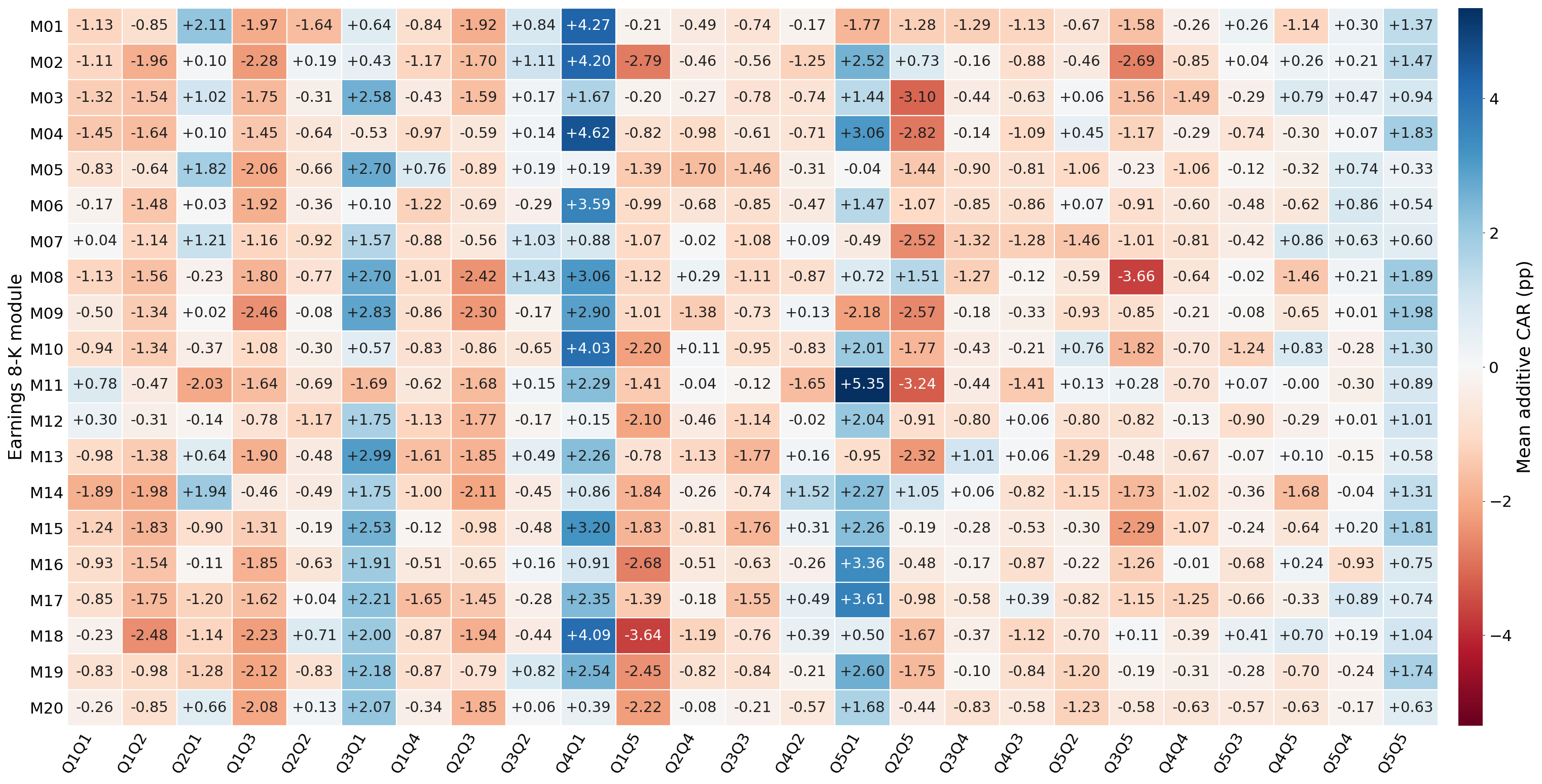}
\end{center}
\footnotesize{Note: This figure reports equal-weighted mean $\mathrm{CAR}[+2,+60]$ for independent module-forecast and SUE quintile portfolios in the 2024--2025 post-cutoff sample. Rows are the 20 earnings modules; columns $Q_aQ_b$ identify module quintile $a$ and SUE quintile $b$, ordered by increasing $a+b$ and then $a$. Each module forecast uses out-of-sample OLS. Returns are additive size-book-to-market-adjusted returns in percentage points. The color scale is centered at zero and set from this sample, with negative means in red and positive means in blue.}
\end{figure}

Tables~\ref{tab:earnings_post_cutoff_continuous} and \ref{tab:earnings_post_cutoff_deciles} repeat the incremental-information regressions for this sample. The coefficient on RIE textual surprise is statistically significant in every specification that includes it. With continuous SUE, the realized announcement return, and firm controls, the coefficient is 0.327, compared with 0.270 in the corresponding full-sample specification (Table~\ref{tab:earnings_incremental_regressions}). The continuous SUE coefficient is insignificant, and the SUE decile coefficients are negative relative to the lowest decile. Figure~\ref{fig:earnings_post_cutoff_double_sort} shows that the highest textual quintile earns higher drift than the lowest within every SUE quintile, while the SUE spread is negative within four of the five textual quintiles. Figure~\ref{fig:earnings_post_cutoff_modules} shows the same asymmetry for all 20 modules: drift is positive when both the module forecast and SUE are high and negative when the module forecast is low and SUE is high. After the cutoff, textual surprise therefore retains its incremental information about drift while the conventional SUE relation is absent or reversed, so the predictive content of the text is not confined to the period the model could have seen in training.

\begin{table}[!htbp]
\begin{center}
\caption{Post-Cutoff Incremental Textual Information with Continuous SUE\label{tab:earnings_post_cutoff_continuous}}
\fontsize{9}{11}\selectfont
\begin{tabular*}{\textwidth}{@{\extracolsep{\fill}}lcccc}
\toprule
 & (1) & (2) & (3) & (4) \\
 & SUE only & RIE only & Joint & $+\,\mathrm{CAR}[0,1]$ \\
\midrule
RIE textual surprise &  & 0.364$^{**}$ & 0.370$^{**}$ & 0.327$^{**}$ \\
 &  & (0.148) & (0.154) & (0.135) \\
SUE analyst surprise & -0.027 &  & -0.044 & -0.051 \\
 & (0.074) &  & (0.077) & (0.082) \\
Realized $\mathrm{CAR}[0,1]$ &  &  &  & 0.033 \\
 &  &  &  & (0.031) \\
\midrule
Pre-announcement controls & \checkmark & \checkmark & \checkmark & \checkmark \\
Announcement-quarter fixed effects & \checkmark & \checkmark & \checkmark & \checkmark \\
$N$ & 17{,}504 & 17{,}504 & 17{,}504 & 17{,}504 \\
Adj.\ $R^2$ & 0.003 & 0.004 & 0.004 & 0.004 \\
\bottomrule
\multicolumn{5}{l}{\scriptsize Standard errors in parentheses, two-way clustered by firm and announcement quarter}\\
\multicolumn{5}{l}{\scriptsize $^{*}$ $p<0.10$, $^{**}$ $p<0.05$, $^{***}$ $p<0.01$}\\
\end{tabular*}
\end{center}
\footnotesize{Note: This table reports regressions of $\mathrm{CAR}[+2,+60]$ on SUE, RIE textual surprise, and the realized announcement return, $\mathrm{CAR}[0,1]$, for announcements in the 2024--2025 post-cutoff sample. RIE textual surprise is the out-of-sample RIE prediction of $\mathrm{CAR}[0,1]$. Pre-announcement controls are the four characteristics defined in Section~\ref{sec:earnings_data}. CARs, textual surprise, and SUE are expressed in percentage points.}
\end{table}

\begin{table}[!htbp]
\begin{center}
\caption{Post-Cutoff Incremental Textual Information with SUE Decile Indicators\label{tab:earnings_post_cutoff_deciles}}
\fontsize{9}{11}\selectfont
\begin{tabular*}{\textwidth}{@{\extracolsep{\fill}}lcccc}
\toprule
 & (1) & (2) & (3) & (4) \\
 & SUE only & RIE only & Joint & $+\,\mathrm{CAR}[0,1]$ \\
\midrule
RIE textual surprise &  & 0.364$^{**}$ & 0.451$^{**}$ & 0.404$^{***}$ \\
 &  & (0.148) & (0.131) & (0.114) \\
SUE D2 (vs. D1) & -1.201 &  & -1.231 & -1.263$^{*}$ \\
 & (0.698) &  & (0.683) & (0.644) \\
SUE D3 (vs. D1) & -2.003 &  & -2.167 & -2.200 \\
 & (1.365) &  & (1.351) & (1.335) \\
SUE D4 (vs. D1) & -2.549 &  & -3.009$^{*}$ & -3.079$^{*}$ \\
 & (1.458) &  & (1.377) & (1.327) \\
SUE D5 (vs. D1) & -2.832$^{*}$ &  & -3.442$^{**}$ & -3.535$^{**}$ \\
 & (1.356) &  & (1.264) & (1.215) \\
SUE D6 (vs. D1) & -2.810$^{*}$ &  & -3.509$^{**}$ & -3.649$^{***}$ \\
 & (1.194) &  & (1.079) & (0.977) \\
SUE D7 (vs. D1) & -2.521$^{*}$ &  & -3.246$^{**}$ & -3.414$^{**}$ \\
 & (1.306) &  & (1.176) & (1.069) \\
SUE D8 (vs. D1) & -2.052 &  & -2.809$^{*}$ & -2.990$^{**}$ \\
 & (1.417) &  & (1.300) & (1.202) \\
SUE D9 (vs. D1) & -2.731$^{**}$ &  & -3.422$^{***}$ & -3.685$^{***}$ \\
 & (1.028) &  & (0.947) & (0.815) \\
SUE D10 (vs. D1) & -1.428 &  & -2.088$^{*}$ & -2.403$^{*}$ \\
 & (0.992) &  & (1.062) & (1.176) \\
Realized $\mathrm{CAR}[0,1]$ &  &  &  & 0.042 \\
 &  &  &  & (0.032) \\
\midrule
Pre-announcement controls & \checkmark & \checkmark & \checkmark & \checkmark \\
Announcement-quarter fixed effects & \checkmark & \checkmark & \checkmark & \checkmark \\
$N$ & 17{,}504 & 17{,}504 & 17{,}504 & 17{,}504 \\
Adj.\ $R^2$ & 0.003 & 0.004 & 0.005 & 0.005 \\
\bottomrule
\multicolumn{5}{l}{\scriptsize Standard errors in parentheses, two-way clustered by firm and announcement quarter}\\
\multicolumn{5}{l}{\scriptsize $^{*}$ $p<0.10$, $^{**}$ $p<0.05$, $^{***}$ $p<0.01$}\\
\end{tabular*}
\end{center}
\footnotesize{Note: Same as Table~\ref{tab:earnings_post_cutoff_continuous}, except that continuous SUE is replaced by indicators for prior-quarter SUE deciles, with decile 1 omitted.}
\end{table}

\FloatBarrier

\FloatBarrier

\end{document}